%% file: main.tex
\documentclass[11pt,a4paper]{article}
\usepackage[T1]{fontenc}
\usepackage[a4paper,textwidth=454pt,textheight=692pt,headheight=15pt,headsep=16pt,centering]{geometry}
\usepackage{amsmath,amsthm}
\allowdisplaybreaks[4]
\usepackage{newtxtext}
\usepackage[subscriptcorrection]{newtxmath}
\usepackage{microtype}
\usepackage{graphicx,booktabs,multirow,pdflscape,placeins}
\usepackage[font=small,labelfont=bf,skip=6pt,hypcap=false]{caption}
\usepackage[authoryear,round]{natbib}
\usepackage{fancyhdr,xcolor,xurl}
\definecolor{linkblue}{HTML}{194B69}
\usepackage[unicode,colorlinks=true,allcolors=linkblue,bookmarksnumbered=true,bookmarksopen=false]{hyperref}
\usepackage{bookmark,accsupp}
\hypersetup{
  pdftitle={From Distances to Hazards: Cox Regression with Metric-Space Covariates},
  pdfauthor={Renwen Luo, Chuoxin Ma and Jianxin Pan},
  pdfkeywords={Cox model, Fr\'echet mean, Metric space, Non-Euclidean statistics, Object-valued covariate},
  pdfdisplaydoctitle=true}
\newtheorem{theorem}{Theorem}
\newtheorem{lemma}{Lemma}
\newtheorem{corollary}{Corollary}
\theoremstyle{definition}
\newtheorem{condition}{Condition}

\newcommand{\ProofHeading}{\par\noindent\textit{Proof.}\quad}
\newlength{\figwidth}
\newenvironment{tabnote}{\par\smallskip\begingroup\footnotesize\raggedright\noindent}{\par\endgroup}
\newcommand{\preprintfigure}[3]{%
  \BeginAccSupp{method=pdfstringdef,unicode,Alt={#3}}%
  \includegraphics[#1]{#2}%
  \EndAccSupp{}}
\newenvironment{widepages}{%
  \begin{landscape}\pagestyle{empty}%
  \AddToHook{shipout/foreground}[widehead]{%
    \put(49,-768.5){\rotatebox{90}{%
      \parbox[b]{692pt}{\small\itshape Supplementary Material\hfill
      \upshape R. Luo, C. Ma and J. Pan\quad\textbar\quad\thepage\par
      \vspace{-6pt}\noindent\rule{\linewidth}{.32pt}}}}}%
}{%
  \end{landscape}%
  \RemoveFromHook{shipout/foreground}[widehead]%
}
\title{From Distances to Hazards: Cox Regression with Metric-Space Covariates}
\author{Renwen Luo \and Chuoxin Ma \and Jianxin Pan}
\date{}
\begin{document}
\thispagestyle{plain}
\begin{center}
{\fontsize{20}{23}\selectfont\bfseries From Distances to Hazards:\\[2pt]
 Cox Regression with Metric-Space Covariates\par}
\vspace{14pt}
{\large Renwen Luo\qquad Chuoxin Ma\qquad Jianxin Pan\par}
\vspace{7pt}
{\small Guangdong Provincial Key Laboratory of\\
Interdisciplinary Research and Application for Data Science,\\
Beijing Normal-Hong Kong Baptist University, Zhuhai 519000, China\par}
\vspace{5pt}
{\small\href{mailto:renwenluo@bnbu.edu.cn}{renwenluo@bnbu.edu.cn}\quad
\href{mailto:chuoxinma@bnbu.edu.cn}{chuoxinma@bnbu.edu.cn}\\
\href{mailto:jianxinpan@bnbu.edu.cn}{jianxinpan@bnbu.edu.cn} (corresponding author)\par}
\end{center}

\begin{abstract}
We propose a Cox proportional hazards model for right-censored data with
covariates in general metric spaces. The model relates covariates to the
hazard function through a contrast of squared distances that extends the
Euclidean inner product to general metric spaces. It requires neither
geodesics nor a Euclidean embedding. The regression parameter lies in the
same metric space as the covariate. Among covariate values at the same
distance from a given anchor, those closer to the regression parameter
correspond to higher hazards. We therefore call this parameter the
\emph{high-risk reference object}. We give conditions under which the
regression parameter is identifiable and its maximum partial likelihood
estimator is consistent. We also develop asymptotic theory for
estimators of the cumulative baseline hazard, the conditional cumulative
hazard and the conditional survival function. In simulations, the
proposed survival estimator has smaller mean integrated squared prediction
error than nearest-neighbor and kernel survival estimators. In our
analysis of gut microbiome data from patients with liver disease, the
estimated high-risk reference object is a combination of species
associated with elevated 90-day mortality.
\end{abstract}
\input{main-content}

\enlargethispage{\baselineskip}
\section*{Acknowledgement}
This research was funded by the National Natural Science Foundation of China (12271047), the Guangdong Provincial Key Laboratory of IRADS (2022B1212010006), Guangdong and Hong Kong Universities ``1+1+1'' Joint Research Collaboration Scheme (2025A0505000010) and Guangdong Higher Education Upgrading Plan (R0400008-26).
\section*{Supplementary material}
The Supplementary Material includes proofs of the theoretical
results, details of the generalized LIPO algorithm, additional
simulation results and further analyses of the gut microbiome data.
It also provides the code used for the simulations and the analysis of the gut microbiome data.

\clearpage
\fancyhead[L]{\small\itshape Supplementary Material}
\setcounter{section}{0}
\setcounter{equation}{0}
\setcounter{table}{0}
\setcounter{figure}{0}
\renewcommand{\thesection}{S\arabic{section}}
\renewcommand{\thesubsection}{\thesection.\arabic{subsection}}
\renewcommand{\theequation}{S\arabic{equation}}
\renewcommand{\thefigure}{S\arabic{figure}}
\renewcommand{\thetable}{S\arabic{table}}
\renewcommand{\theHsection}{supp.\arabic{section}}
\renewcommand{\theHsubsection}{\theHsection.\arabic{subsection}}
\renewcommand{\theHequation}{supp.\arabic{equation}}
\renewcommand{\theHtable}{supp.\arabic{table}}
\renewcommand{\theHfigure}{supp.\arabic{figure}}
\pdfbookmark[0]{Supplementary Material}{supplement}
\bookmarksetup{level=1}
\begin{center}
  {\LARGE\bfseries Supplementary Material\par}
\end{center}
\phantomsection
\begingroup
\makeatletter
\def\@currentlabel{}
\label{sec:appendix}
\endgroup
\input{appendix-proofs}

\clearpage
\fancyhead[L]{\small\itshape References}
\pdfbookmark[0]{References}{references}
\bibliographystyle{plainnat}
\bibliography{paper-ref}
\end{document}

%% file: main-content.tex
\section{Introduction}
The Cox proportional hazards model is a cornerstone of survival
analysis, traditionally relating time-to-event outcomes to Euclidean
covariates \citep{Cox1972}. Advances in data collection increasingly
produce complex observations, such as sets, networks, and probability
distributions \citep{MarronAlonso2014}. Such observations are naturally
modeled as random objects taking values in metric spaces, where
distances quantify differences between objects and a vector space structure or an inner product is not required. Much of the existing
regression literature concerns object-valued responses with Euclidean
predictors \citep{PetersenMuller2019}, binary responses with object-valued covariates \citep{LinLin2025},
distribution-on-distribution regression \citep{ChenLinMuller2023},
and, more recently, object-valued responses with random-object
predictors \citep{BhattacharjeeLiXue2025}. Cox regression with
object-valued covariates in general metric spaces has received
comparatively little attention. We propose a new Cox model
that extends the Euclidean inner-product predictor through a contrast
of squared distances. By retaining both covariates and the regression parameter
in the original metric space, it provides an interpretable framework
for relating complex objects, such as microbial communities, to survival. The regression parameter in our proposed model has a
direct interpretation: among covariate values at the same distance
from a given anchor, those closer to the regression parameter
correspond to higher mortality probabilities at a given follow-up time. We therefore refer to the regression parameter as the \emph{high-risk reference object}.
In our motivating application using the gut microbiome data
\citep{OdenwaldEtAl2023}, the estimated high-risk reference object is a
combination of gut microbial species associated with elevated 90-day
mortality in patients with liver disease.

Extending the Cox model to covariates in general metric spaces
presents several challenges. Existing Fr{\'e}chet regression methods
extend least-squares regression \citep{PetersenMuller2019} or use
weak conditional expectations to accommodate random-object predictors
\citep{BhattacharjeeLiXue2025}, but neither formulation directly
provides a model or 
estimation procedure for survival data. Some regression models
require geodesics, or shortest paths between objects
\citep{LinLin2025}, whereas K-Nearest-Neighbor (KNN) and kernel survival
estimators rely on sufficient local data and have convergence rates
that deteriorate with increasing intrinsic dimension
\citep{Chen2019}. Although both methods can estimate the conditional survival
function at a given covariate value, neither models the association
between metric-space covariates and survival time through a regression
coefficient with a direct statistical and scientific interpretation,
such as our high-risk reference object.
Euclidean embedding provides another route
to regression \citep{Faraway2014}, including Cox modeling after
dimension reduction \citep{SalosensaariEtAl2021}, but requires choosing
an embedding dimension and may distort distances, obscuring
associations with survival. Related work on
Wasserstein--Kaplan--Meier survival regression examines how subgroup
survival distributions vary with Euclidean covariates
\citep{ZhouMuller2025}, whereas we investigate how individual hazards
depend on covariates in a general metric space.

\begin{figure}[!htbp]
\centering
\setlength{\figwidth}{\textwidth}
\preprintfigure{width=0.90\textwidth}{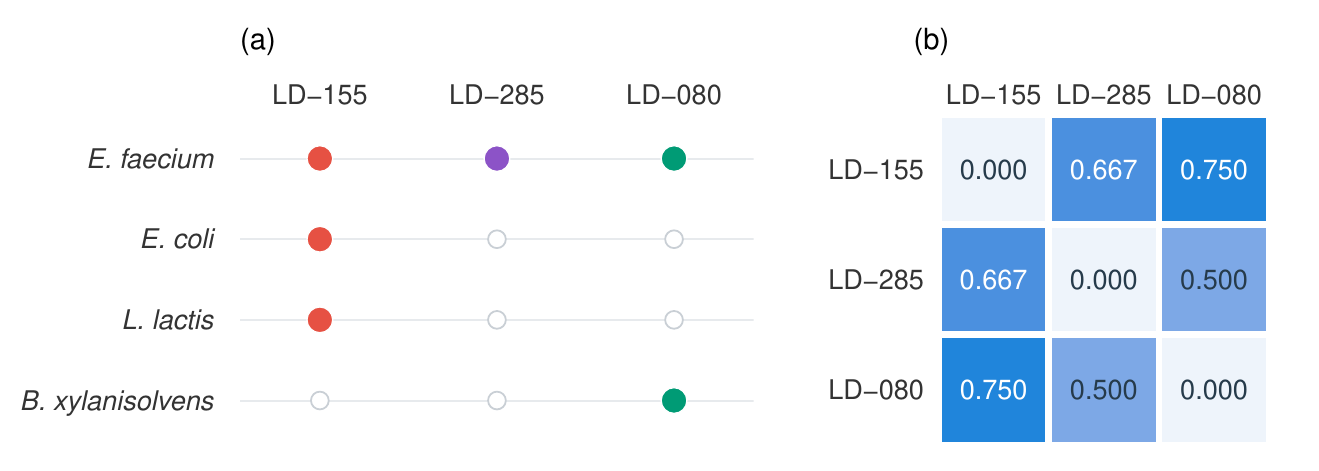}{Two panels show species detected in the communities observed for LD-155, LD-285 and LD-080 and the Jaccard distances between these communities.}
\caption{(a) Species detected in three observed microbial communities for three patients in the gut microbiome data.
(b) Jaccard distances between microbial communities. Filled circles indicate detected species.
LD-155, LD-285, and LD-080 are patient IDs. \textit{E. faecium}, \textit{E. coli},
\textit{L. lactis}, and \textit{B. xylanisolvens} are abbreviations
for species \textit{Enterococcus faecium}, \textit{Escherichia coli},
\textit{Lactococcus lactis}, and \textit{Bacteroides xylanisolvens},
respectively.}
\label{fig:application-covariates}
\end{figure}

Metric spaces may contain isolated points, each separated from all other points by a positive distance, or have no isolated points. Motivated by gut microbiome data from patients with liver disease
\citep{OdenwaldEtAl2023}, we study parameter estimation for the Cox
model with covariates in general metric spaces and develop
statistical inference 
when the covariate space is a finite metric space \citep{Linial2002}. Our scientific objective is to identify combinations of microbial species associated with the highest probability of death within 90 days. We pursue this objective by estimating the high-risk reference object in our proposed model. For each patient, we represent the microbial community as the set of indices of detected species, as shown in Figure \ref{fig:application-covariates}. The covariate space consists of all subsets of a fixed finite catalogue of microbial species and is equipped with the Jaccard distance, which measures the proportion of species present in only one of two communities relative to their union \citep{Kosub2019}. This yields a finite metric space in which every community is an isolated point and distinct communities cannot be connected by geodesics, providing a natural application for regression based solely on distances.

Our contributions are fourfold. First, we introduce a Cox model for metric-space covariates using a squared-distance contrast that extends the Euclidean inner product and retains an interpretable regression parameter, called the \emph{high-risk reference object}, in the covariate space. The proposed model requires only the metric, 
without vector operations, geodesic, manifold structure, local smoothing and Euclidean
embedding. Second, we develop partial-likelihood estimation and establish the consistency of the regression parameter estimator. When the true regression parameter is an isolated point, which always holds for a finite parameter space, we derive Gaussian process limits for the estimated baseline cumulative hazard function, conditional cumulative hazard function and conditional survival function given the covariate, enabling pointwise confidence intervals and simultaneous confidence bands for these functions. Third, simulations on a finite metric space demonstrate applicability without geodesic structure and improved survival prediction over nearest-neighbor and kernel survival estimators \citep{Chen2019} in finite sample scenarios. Finally, applying the proposed method to the gut microbiome data \citep{OdenwaldEtAl2023}, we find that the combination of \textit{Enterococcus faecium}, \textit{Escherichia coli}, and \textit{Lactococcus lactis} has the highest estimated 90-day mortality risk among the observed communities. The inclusion of \textit{E. faecium} is consistent with previous evidence linking its enrichment to poor short-term survival in patients with cirrhosis \citep{SoleEtAl2021}.

The following notations are used throughout this paper. Let $||\cdot||$ denote the Euclidean norm for vectors and $L_{2}$ operator norm for matrices. Let $\Vert g\Vert_\infty=\sup_{0\leq t\leq\tau}|g(t)|$ for a real
function $g$ on $[0,\tau]$, where $\tau$ is the end of the follow-up period, and $D([0,\tau],\mathbb R^3)$ collect all functions from $[0,\tau]$ to $\mathbb R^3$ that are right-continuous and have left limits. We use $\xrightarrow{a.s}$, $\xrightarrow{p}$ and $\xrightarrow{d}$ to denote almost sure convergence, convergence in probability and weak convergence. For any set $\mathcal{U}$, we use $2^{\mathcal{U}}$ to denote the collection of all the subsets of $\mathcal{U}$ and $|\mathcal{U}|$ to denote the cardinality of $\mathcal{U}$.

\section{Cox Model with Metric-Space Covariates}
\label{sec:model}

\subsection{Right censored survival data and classical Cox model}
\label{subsec:observations}

Let $T$ denote the event time, $C$ the censoring time, and $X$
a covariate observed at baseline. We observe independent and
identically distributed copies
\[
(U_i,\delta_{i},X_i), \qquad
U_i=\min(T_i,C_i), \qquad
\delta_{i}=\mathbf{1}\{T_i\leq C_i\},
\qquad i=1,\ldots,n.
\]
Here $\mathbf{1}\{\cdot\}$ denotes the indicator function. Thus, $\delta_{i}=1$ indicates an observed event, whereas
$\delta_{i}=0$ indicates right censoring. We assume that
$T$ and $C$ are conditionally independent given $X$. Follow-up is administratively censored at the end $\tau$,
which is incorporated into the censoring time $C$, so that
all observed follow-up times satisfy $U\leq\tau$.

Assuming that $T$ is a continuous event time, its conditional hazard function given $X$ is
\[
h(t\mid X)
=
\lim_{\epsilon\downarrow0}
\frac{
\operatorname{pr}(t\leq T<t+\epsilon\mid T\geq t,X)
}{\epsilon},
\]
which describes the instantaneous event rate among individuals
who have not experienced the event before time $t$. For $X\in\mathbb R^p$, the classical Cox proportional hazards model \citep{Cox1972} specifies
\begin{equation}
h(t\mid X)
=
h_0(t)\exp(X^\top \beta),
\qquad \beta\in\mathbb R^p,
\label{eq:classical-cox}
\end{equation}
where $h_0$ is the true baseline hazard function and $\beta$ is the
regression parameter. Writing
$H_0(t)=\int_0^t h_0(u)\,du$ as the true cumulative baseline hazard function, the corresponding conditional cumulative hazard function and 
conditional survival function given $X$ are
\begin{align*}
    H(t\mid X)=H_0(t)\exp(X^\top \beta),\quad
S(t\mid X)=
\exp\{-H_0(t)\exp(X^\top \beta)\},
\end{align*}
respectively.

\subsection{Metric-space Cox model}
\label{subsec:metric-cox}
Before presenting the proposed Cox model with metric-space covariates, we first discuss how to extend the inner product between Euclidean vectors to objects in a general metric space, where a vector space structure or an inner product is not required. For Euclidean vectors $a$ and $b$, the inner product
$a^\top b$ can be viewed as the inner product of $a-0$ and
$b-0$, with the origin $0$ serving as a common anchor point.
More generally, for an anchor point $g\in\mathbb R^p$, the inner product $(a-g)^{\top}(b-g)$ can be written as
\begin{equation}
(a-g)^\top(b-g)
=
\frac12
\left\{
||a-g||^2+||b-g||^2-||a-b||^2
\right\}.
\label{eq:euclidean-polarization}
\end{equation}
The right-hand side involves only distances between $a$ and $g$, $b$ and $g$, and $a$ and $b$. This observation
suggests a natural extension of the inner product to covariates in a general metric space, where
the differences $a-g$ and $b-g$ need not be
defined and only the distance between different objects in this metric space is retained.

Let $(\mathcal M,d)$ be a separable metric space equipped with
its Borel sigma-field, and suppose that the covariate $X$, the regression parameter $\beta$ and an anchor point $\mu$ take values in
$\mathcal M$. Define
\begin{equation}
q_\mu(X,\beta)
=
\frac12
\left\{
d^2(X,\mu)+d^2(\beta,\mu)-d^2(X,\beta)
\right\}.
\label{eq:distance-contrast}
\end{equation}
Note that when $\mathcal M=\mathbb R^p$ and
$d(x,y)=||x-y||$ for $x,y\in\mathbb R^p$,
\eqref{eq:euclidean-polarization} yields
$q_\mu(X,\beta)=(X-\mu)^\top(\beta-\mu)$. Consequently, $q_{\mu}(X,\beta)$ can be viewed as an extension of the inner product to covariates in a general metric space. In fact, if $d^2$ is of negative type, $(\mathcal M,d)$ admits an
isometric embedding $\Phi:\mathcal M\to\mathcal H$ into a
Hilbert space $\mathcal H$ with inner product $\langle \cdot,\cdot \rangle_{\mathcal{H}}$ \citep{SejdinovicEtAl2013}. And $q_{\mu}(X,\beta)$ in \eqref{eq:distance-contrast}
has the inner-product representation $q_\mu(X,\beta)
=
\left\langle
\Phi(X)-\Phi(\mu),\,
\Phi(\beta)-\Phi(\mu)
\right\rangle_{\mathcal H}$. A related use of contrasts of squared distances appears in
\citet{DubeyMuller2020}, who define metric covariance to study
time-varying random objects. In this paper, the contrast
$q_\mu(X,\beta)$ relates a covariate object to hazard function through a regression
parameter object, and determines covariate effect on the hazard function. 

Inspired by the classical Cox model (\ref{eq:classical-cox}), where the covariate effect enters through the Euclidean
inner product $X^\top \beta=(X-0)^{\top}(\beta-0)$, we propose the following Cox model with metric-space covariate $X$,
\begin{equation}
h(t\mid X)
=
h_0(t)\exp\{q_\mu(X,\beta)\},
\qquad \beta\in\mathcal B,
\label{eq:metric-cox}
\end{equation}
where $\mathcal B\subseteq\mathcal M$ is the
parameter space of $\beta$. The corresponding conditional cumulative hazard function and conditional survival function given $X$ are given by
\begin{equation}
\begin{aligned}
H(t\mid X)
&=
H_0(t)\exp\{q_\mu(X,\beta)\},\\
S(t\mid X)
&=
\exp\left[-H_0(t)\exp\{q_\mu(X,\beta)\}\right],
\end{aligned}
\label{eq:metric-survival}
\end{equation}
respectively. We refer to the proposed model (\ref{eq:metric-cox}) as the metric-space Cox (MCox) model, which requires only distances between objects in the metric space $\mathcal{M}$,
without vector operations, geodesic, manifold structure, local smoothing and Euclidean
embedding. 

The parameter object $\beta$ has a direct interpretation
through relative risks. For two covariate objects $X,X'\in
\mathcal M$, at times when $h_0(t)>0$,
\begin{align}
\log\frac{h(t\mid X)}{h(t\mid X')}
&=
q_\mu(X,\beta)-q_\mu(X',\beta)
\nonumber\\*
&=
\frac12\{d^2(X,\mu)-d^2(X',\mu)\}
-\frac12\{d^2(X,\beta)-d^2(X',\beta)\}.
\label{eq:hazard-ratio}
\end{align}
If $d(X,\mu)=d(X',\mu)$, then (\ref{eq:hazard-ratio}) becomes
\begin{equation*}
\log\frac{h(t\mid X)}{h(t\mid X')}
=
\frac12\{d^2(X',\beta)-d^2(X,\beta)\}.
\end{equation*}
Therefore, $d(X,\beta)<d(X',\beta)$ implies a higher
hazard function at $X$. We therefore refer to the regression parameter $\beta$ as the
\emph{high-risk reference object} of the MCox model (\ref{eq:metric-cox}). For any $t$ with $0<H_0(t)<\infty$,
\eqref{eq:metric-survival} also gives
\[
S(t\mid X)
=
\exp\{-H_0(t)e^{q_\mu(X,\beta)}\}
<
\exp\{-H_0(t)e^{q_\mu(X',\beta)}\}
=
S(t\mid X').
\]
Thus, among covariate objects at the same distance from the
anchor point $\mu$, a covariate object closest to $\beta$ has the largest
hazard function and the largest probability of experiencing the event
by time $t$. To illustrate this interpretation, consider the gut microbiome application
in Section~\ref{sec:application}, where both $X$ and $\beta$ are sets of microbial species.
For two microbial communities of equal size and at the same Jaccard
distance from the anchor, the community sharing more species with the
high-risk reference object $\beta$ has the higher mortality risk.

To apply the proposed model (\ref{eq:metric-cox}) in real applications, we need to choose the anchor point $\mu$. A default choice is the Fr\'echet mean of $X$ \citep{Frechet1948},
\begin{equation}
\mu
=
\mathop{\arg\min}_{z\in\mathcal M}
E\{d^2(X,z)\}.
\label{eq:frechet-reference}
\end{equation}
On the finite metric space considered in our gut microbiome
application, the Fr\'echet mean always exists. A sufficient
condition for uniqueness is that $E\{d^2(X,z_1)\}\neq E\{d^2(X,z_2)\}$
for all distinct $z_1,z_2\in\mathcal M$. The Fr\'echet mean serves as an extension of the mean of a Euclidean random variable to the mean of a random object in a general metric space. Alternatively, a scientifically meaningful object
$\eta\in\mathcal M$ can be used by replacing $\mu$ with $\eta$
throughout the model. For example, when a microbial community
is represented by its detected species, $\eta=\varnothing$
represents the absence of detected species within the specified
species catalogue. Our theoretical analysis uses the
Fr\'echet mean $\mu$ in \eqref{eq:frechet-reference} as the anchor point.
\section{Estimation, Theory and Inference}
We write $\beta_{0}$ and $\mu_{0}$ for the true values of the regression parameter $\beta$ and the Fr\'echet mean $\mu$,
respectively. Throughout this paper, we assume that $\mu_{0}$ exists and is unique. We consider a fixed follow-up interval $[0,\tau]$ for the event time $T$ and censoring time
$C$. 

In this section, Lemma \ref{lem:identification} and Theorem \ref{thm:consistency} apply to general metric spaces under their stated conditions. When $\mu_{0}$ is known, Corollary \ref{cor:recovery} and Theorem \ref{thm:curves} additionally require that the true parameter \(\beta_0\) be isolated in \(\mathcal B\), while the metric space \(\mathcal M\) may be infinite. Theorems \ref{thm:estimated-anchor}–\ref{thm:bands} assume that \(\mathcal M\) is finite and address estimation and inference with $\mu_{0}$ replaced by its estimator, tackling the issue that $\mu_{0}$ is unknown in real applications. Proofs of all theoretical results in this section are given in Sections~\ref{app:identification}--\ref{app:bands} of the Supplementary Material.
\subsection{Parameter Identifiability}
Before estimating the proposed model (\ref{eq:metric-cox}), we first discuss its parameter identifiability for the
model parameters $H_{0}$ and $\beta$. The unspecified baseline hazard function $h_{0}$ can absorb an additive
constant in the sense that $h_{0}(t)\exp\{q_{\mu}(X,\beta)\}=\{h_{0}(t)\exp(-c)\}\exp\{q_{\mu}(X,\beta)+c\}$ for any constant
$c$. Parameter identifiability therefore requires that for different regression parameters $\beta$ and $\beta_{0}$ in
$\mathcal{B}$, we cannot have $q_{\mu}(X, \beta) = q_{\mu}(X, \beta_{0}) + c$ for some constant $c$. Together with other regularity
conditions, we make this requirement precise below. Let $P_{X}$ denote the distribution of $X$ and $\text{supp}(P_{X})$ its support.

\begin{condition}\label{cond:identification}
For every $\beta\in\mathcal B$ and $c\in\mathbb R$, if $q_{\mu_0}(x,\beta)-q_{\mu_0}(x,\beta_0)=c$ holds for $P_{X}$-almost every $x$, then $\beta=\beta_{0}$.
\end{condition}
\begin{condition}\label{cond:followup}
For the end $\tau$ of the follow-up period, $0<H_0(\tau)<\infty$, and $\operatorname{pr}(C\geq\tau\mid X=x)>0$ holds for $P_{X}$-almost every $x$.
\end{condition}
\begin{lemma}\label{lem:identification}
If $\mathcal{B}\subset \text{supp}(P_{X})$, then Condition \ref{cond:identification} holds. Under Conditions \ref{cond:identification} and \ref{cond:followup}, $\beta_0$ and $H_0$ in the proposed MCox model (\ref{eq:metric-cox}) are identifiable from the distribution of $(U,\delta,X)$.   
\end{lemma}
Condition \ref{cond:identification} guarantees the parameter identifiability for the proposed model (\ref{eq:metric-cox}). A sufficient
condition shown in Lemma~\ref{lem:identification} to guarantee C1 with a direct geometric interpretation is $\mathcal{B}\subset\text{supp}(P_{X})$: the
parameter space of the regression parameter $\beta$ is contained in the support of the covariate $X$. Condition~\ref{cond:followup} is standard in survival analysis \citep{FlemingHarrington2013}, except that here $X$ belongs to a general metric space $\mathcal{M}$. It
ensures that events can occur during the follow-up period with a positive probability, given each covariate value outside a $P_{X}$ -null
set. 

\subsection{Estimation}
\label{subsec:estimation}
\begingroup
\setlength{\abovedisplayskip}{4pt plus 1pt minus 2pt}
\setlength{\belowdisplayskip}{4pt plus 1pt minus 2pt}
Maximizing the partial likelihood function \citep{Cox1972} is a standard method to estimate the Euclidean regression parameter in the classical Cox model (\ref{eq:classical-cox}). For a specified anchor $\mu$ in our proposed MCox model (\ref{eq:metric-cox}), the partial likelihood
is given by
\begin{equation}
L_n(\beta;\mu)=
\prod_{i=1}^{n}\left[
\frac{\exp\{q_\mu(X_i,\beta)\}}
{\sum_{j:U_j\geq U_i}\exp\{q_\mu(X_j,\beta)\}}\right]^{\delta_{i}}.
\label{eq:partial-likelihood}
\end{equation}
And a natural method to estimate $\beta_{0}$ is to maximize the partial likelihood function $L_{n}(\beta;\mu_{0})$ in (\ref{eq:partial-likelihood}). For clear exposition of our estimating procedure and theoretical results, we assume $\mu_{0}$ is known until Theorem \ref{thm:estimated-anchor}, in which we will replace $\mu_{0}$ with its estimator in our estimating procedure and theoretical results.

For notational convenience, define
\begin{equation}
R_n(t;\beta,\mu)
=
\frac1n\sum_{j=1}^n
\mathbf{1}\{U_j\geq t\}
\exp\{q_\mu(X_j,\beta)\},
\label{eq:risk-average}
\end{equation}
and the log partial likelihood function as
\begin{align}
\ell_n(\beta;\mu)=\frac1n\sum_{i=1}^{n}\delta_{i}
\{q_\mu(X_i,\beta)-\log R_n(U_i;\beta,\mu)\}.
\label{eq:normalized-likelihood}
\end{align}
We estimate the true value $\beta_{0}$ of the regression parameter $\beta$ by
\begin{equation}
\widehat\beta_n(\mu_{0})\in
\mathop{\arg\max}_{\beta\in\mathcal B}\ell_n(\beta;\mu_{0}).
\label{eq:beta-estimator}
\end{equation}
For a general compact parameter space $\mathcal B$, we take
$\widehat\beta_n(\mu_0)$ to be a measurable maximizer of
$\ell_n(\beta;\mu_0)$, whose existence follows from the measurable maximum theorem.
For compact $\mathcal B$, continuity of the log partial likelihood function with respect to $\beta$ ensures
that a maximizer $\widehat{\beta}_{n}$ exists. If $\mathcal{B}$ is a finite parameter space, as considered in our gut microbiome application, evaluating  $\ell_{n}(\beta;\mu_{0})$ at every
point in $\mathcal{B}$ gives a global maximizer $\widehat{\beta}_{n}$. If multiple parameter values maximize the log partial
likelihood, we select the first maximizer in a prespecified ordering of the elements of $\mathcal{B}$. When $\mathcal B$ is finite, Theorem~\ref{thm:consistency}
implies that, almost surely, the log partial likelihood
$\ell_n(\beta;\mu_0)$ has a unique maximizer over $\mathcal B$
for all sufficiently large $n$. For a general compact set $\mathcal{B}$, a derivative-free algorithm to approximate $\widehat{\beta}_{n}$ is the
generalized LIPO algorithm of \citet{LinLin2025}. This algorithm can be applied if  $\ell_{n}(\beta;\mu_{0})$ is Lipschitz with respect to $\beta$, as shown in \eqref{eq:app-sample-lipschitz} in Section~\ref{app:consistency} of the Supplementary Material. During iteration, this algorithm requires a distribution for generating candidate
parameter values whose support is $\mathcal B$.

Using \eqref{eq:distance-contrast}, we define the
Breslow estimator \citep{Breslow1974} of the true cumulative baseline hazard function $H_{0}$ by
\begin{equation}
\widehat H_{0,n}(t;\mu_{0})
=\frac1n\sum_{i=1}^{n}
\frac{\delta_{i}\mathbf1\{U_{i}\leq t\}}{R_n(U_i;\widehat\beta_n(\mu_{0}),\mu_{0})},
\qquad 0\leq t\leq\tau.
\label{eq:breslow}
\end{equation}
Define the true conditional cumulative hazard function  and survival function given $X$ as
\begin{align*}
    H_{0}(t\mid X)
&=
H_0(t)\exp\{q_{\mu_{0}}(X,\beta_{0})\},\\
S_{0}(t\mid X)
&=
\exp\left[-H_0(t)\exp\{q_{\mu_{0}}(X,\beta_{0})\}\right],
\end{align*}
respectively. Their estimators are
\begin{align}
\widehat H_n(t\mid X;\mu_{0})
&=\widehat H_{0,n}(t;\mu_{0})
  \exp\{q_{\mu_{0}}(X,\widehat\beta_n(\mu_{0}))\},
\label{eq:fitted-hazard}\\
\widehat S_n(t\mid X;\mu_{0})
&=\exp\{-\widehat H_n(t\mid X;\mu_{0})\},
\label{eq:fitted-survival}
\end{align}
respectively. 
\endgroup
\subsection{Asymptotic theory}
\label{subsec:theory}
To study the asymptotic properties of the proposed estimators (\ref{eq:beta-estimator})-(\ref{eq:fitted-survival}), we additionally require the following notations and conditions.
For $\beta\in\mathcal B$, define
\begin{align}
s_\beta(t)
&=E[\mathbf1\{U\geq t\}\exp\{q_{\mu_0}(X,\beta)\}],
\label{eq:population-risk}\\
\mathcal L(\beta)
&=E[\delta\mathbf1\{0<U\leq\tau\}
       \{q_{\mu_0}(X,\beta)-\log s_\beta(U)\}],
\label{eq:population-criterion}
\end{align}
and
\begin{equation}
f_0(x)=q_{\mu_0}(x,\beta_0),\qquad
A_{0}(t)=\int_0^t\frac{dH_0(u)}{s_{\beta_0}(u)}.
\label{eq:variance-time}
\end{equation}
\begin{condition}\label{cond:bounded}
There exists $K<\infty$ such that, on a common set having probability
one under $P_X$, $|q_{\mu_0}(X,\beta)|\leq K$ for all $\beta\in\mathcal B$.
\end{condition}
\begin{condition}\label{cond:compact}
The parameter space $\mathcal B$ is a nonempty compact subset of
$\mathcal M$ containing $\beta_0$.
\end{condition}

Condition~\ref{cond:bounded} bounds $\exp\{q_{\mu_{0}}(X,\beta)\}$ above and away
from zero. Together with Condition~\ref{cond:followup}, it keeps $s_{\beta}(t)$ in (\ref{eq:population-risk}) positive over $\mathcal{B}$ throughout the follow-up period. It holds,
specifically, when the covariate support $\text{supp}(P_{X})$ and parameter space $\mathcal{B}$ are
bounded, since $|q_{\mu_0}(x,\beta)|\leq
d(x,\mu_0)d(\beta,\mu_0)$. Condition~\ref{cond:compact} ensures that, for any radius
$r>0$, the parameter space $\mathcal B$ can be covered by
finitely many balls of radius $r$. This property can be used to prove uniform convergence of $\ell_{n}(\beta;\mu_{0})$ to $\mathcal{L}(\beta)$ over $\mathcal B$. It also
ensures that every nonempty set
$\{\beta\in\mathcal B:d(\beta,\beta_0)\geq\varepsilon\}$,
with $\varepsilon>0$, is compact. Since the population
log partial likelihood $\mathcal{L}(\beta)$ is continuous and uniquely
maximized at $\beta_0$, its supremum over $\{\beta\in\mathcal B:d(\beta,\beta_0)\geq\varepsilon\}$ is
strictly smaller than its value at $\beta_0$. This property is important to prove the consistency of $\widehat{\beta}_{n}(\mu_{0})$.

\begin{theorem}\label{thm:consistency}
Suppose Conditions~\ref{cond:identification}--\ref{cond:compact} hold. Then
$\mathcal L$ is continuous and uniquely maximized at $\beta_0$, and
\begin{align*}
\sup_{\beta\in\mathcal B}
|\ell_n(\beta;\mu_0)-\mathcal L(\beta)|\xrightarrow{a.s}0,\qquad d\{\widehat\beta_n(\mu_{0}),\beta_0\}\xrightarrow{a.s}0.
\end{align*}
\end{theorem}
When $\beta_0$ is an isolated point in $\mathcal{B}$, as considered in our gut microbiome application, the consistency of $\widehat{\beta}_{n}(\mu_{0})$ has a stronger consequence.

\begin{corollary}\label{cor:recovery}
Under the conditions of Theorem~\ref{thm:consistency}, suppose
$\beta_0$ is an isolated point in $\mathcal B$. Then
\[
\operatorname{pr}(\widehat\beta_n(\mu_{0})=\beta_0)\to 1.
\]
For every fixed $x\in\mathcal M$ and deterministic real sequence
$\{a_j\}_{j=1}^{\infty}$,
\[
a_n d\{\widehat\beta_n(\mu_{0}),\beta_0\}\xrightarrow{p}0,
\qquad
a_n\{q_{\mu_0}(x,\widehat{\beta}_{n}(\mu_{0}))
           -q_{\mu_0}(x,\beta_0)\}\xrightarrow{p}0.
\]
\end{corollary}

An isolated true value $\beta_{0}$ of $\beta$ is separated from every other parameter value
by a positive distance. Then, Corollary \ref{cor:recovery} shows that the estimation of $\beta_{0}$ and
$q_{\mu_{0}}(x,\beta_{0})$ is eventually exact with probability tending to one, and there does not exist a 
deterministic sequence such that $a_n d\{\widehat\beta_n(\mu_{0}),\beta_0\}$ or $a_n\{q_{\mu_0}(x,\widehat{\beta}_{n}(\mu_{0}))
           -q_{\mu_0}(x,\beta_0)\}$ has a nondegenerate Gaussian
asymptotic distribution. In other words, the asymptotic distribution of $\widehat{\beta}_{n}(\mu_{0})$ is degenerate. We focus on the case where $\beta_{0}$ is an isolated point in $\mathcal{B}$ since this is the setting of the finite parameter space in our gut microbiome
application. Asymptotic distributions of $a_n d\{\widehat\beta_n(\mu_{0}),\beta_0\}$ and $a_n\{q_{\mu_0}(x,\widehat{\beta}_{n}(\mu_{0}))
           -q_{\mu_0}(x,\beta_0)\}$ when $\beta_{0}$ is not isolated are left for future work.

Although $\widehat{\beta}_{n}(\mu_{0})$ does not have a nondegenerate asymptotic distribution when $\beta_{0}$ is an isolated point in $\mathcal{B}$, the estimators of true cumulative baseline hazard function, true conditional cumulative hazard function and true conditional survival function given $X=x$ still have nondegenerate asymptotic distributions, as shown in the following Theorem \ref{thm:curves}. Recall $f_{0}(x)$ and $A_{0}(t)$ defined in (\ref{eq:variance-time}).
\begin{theorem}\label{thm:curves}
Suppose Conditions~\ref{cond:identification}--\ref{cond:compact} hold and $\beta_{0}$ is an isolated point in $\mathcal{B}$. Then, for each fixed
$x\in\mathcal M$,
\[
\Vert\widehat H_{0,n}(\cdot;\mu_{0})-H_0(\cdot)\Vert_\infty
+\Vert\widehat H_n(\cdot\mid x;\mu_{0})-H_{0}(\cdot\mid x)\Vert_\infty
+\Vert\widehat S_n(\cdot\mid x;\mu_{0})-S_{0}(\cdot\mid x)\Vert_\infty
\xrightarrow{p}0.
\]
Moreover,
\begin{equation}
n^{1/2}
\begin{pmatrix}
\widehat H_{0,n}(t;\mu_{0})-H_0(t)\\
\widehat H_n(t\mid x;\mu_{0})-H_{0}(t\mid x)\\
\widehat S_n(t\mid x;\mu_{0})-S_{0}(t\mid x)
\end{pmatrix}
 \xrightarrow{d} v_x(t)W(t),\qquad 0\leq t\leq\tau
\label{eq:joint-process-limit}
\end{equation}
in $D([0,\tau],\mathbb R^3)$ equipped with the Skorokhod
$J_1$ topology, with a limit $v_{x}(t)W(t)$ having continuous sample paths. Here, $W(t)=B\{A_{0}(t)\}$ for a standard Brownian motion $B$, $v_x(t)=(1,e^{f_0(x)},-S_{0}(t\mid x)e^{f_0(x)})^{\top}$, and
\begin{equation}
K_x(s,t)=A_{0}(s\wedge t)v_x(s)v_x(t)^\top
\label{eq:limiting-covariance}
\end{equation}
is the covariance matrix function of  $v_{x}(t)W(t)$. Specifically, at any fixed time with $A_{0}(t)>0$, the asymptotic variances
of $\widehat H_{0,n}(t;\mu_{0})$, $\widehat H_n(t\mid x;\mu_{0})$, and
$\widehat S_n(t\mid x;\mu_{0})$ are, respectively,
$A_{0}(t)/n$, $e^{2f_0(x)}A_{0}(t)/n$, and
$S_{0}(t\mid x)^2e^{2f_0(x)}A_{0}(t)/n$.
\end{theorem}

In practice, $\mu_0$ is unknown. We estimate $\mu_0$ by
\begin{equation}
\widehat\mu_n\in\mathop{\arg\min}_{a\in\mathcal M}F_n(a),
\qquad
F_n(a)=\frac1n\sum_{i=1}^n d^2(X_i,a).
\label{eq:estimated-anchor}
\end{equation}
And we replace $\mu_{0}$ in \eqref{eq:beta-estimator}--\eqref{eq:fitted-survival} by $\widehat\mu_n$, resulting in $\widehat{\beta}_{n}(\widehat{\mu}_{n})$, $\widehat{H}_{0,n}(t;\widehat{\mu}_{n})$, $\widehat{H}_{n}(t\mid X;\widehat{\mu}_{n})$ and $\widehat{S}_{n}(t\mid X;\widehat{\mu}_{n})$ as estimators of $\beta_{0}$, $H_{0}(t)$, $H_{0}(t\mid X)$ and $S_{0}(t\mid X)$ in real applications.
The following Theorem \ref{thm:estimated-anchor} justifies this substitution when $\mathcal{M}$ is a finite
metric space.

\begin{theorem}[Estimated Fr\'echet anchor]\label{thm:estimated-anchor}
Let $(\mathcal M,d)$ be a finite metric space and
$\mathcal B\subseteq\mathcal M$ a nonempty parameter space.
Suppose $F(a)=E\{d^2(X,a)\}$ has the unique minimizer $\mu_0$, 
Conditions~\ref{cond:identification}--\ref{cond:compact} hold and $\beta_{0}$ is an isolated point in $\mathcal{B}$. Then
\begin{equation*}
\operatorname{pr}\{\widehat\mu_n=\mu_0,
       \widehat\beta_n(\widehat\mu_n)=\beta_0\}\longrightarrow1.
\end{equation*}
Specifically, both estimators $\widehat\mu_n$ and $\widehat\beta_n(\widehat\mu_n)$ are consistent, $d\{\widehat\beta_n(\widehat\mu_n),\beta_{0}\}\xrightarrow{p}0$, and the conclusions of
Corollary~\ref{cor:recovery} and 
Theorem~\ref{thm:curves} hold after replacing $\mu_{0}$ by $\widehat{\mu}_{n}$.
\end{theorem}

In our gut microbiome application, the above theorem implies that the
exact combination of species constituting the high-risk reference object
can be recovered with probability \mbox{tending to one.}

\subsection{Inference}
\label{subsec:inference}
Under Conditions of Corollary \ref{cor:recovery} and Theorem \ref{thm:estimated-anchor}, the asymptotic distribution of $\widehat{\beta}_{n}(\widehat{\mu}_{n})$ is degenerate when $\beta_{0}$ is an isolated point in $\mathcal{B}$, as considered in our gut microbiome application. Therefore, we focus on making statistical inference for true cumulative baseline hazard function $H_{0}(t)$, true conditional cumulative hazard function $H_{0}(t\mid x)$ and true conditional survival function $S_{0}(t\mid x)$ given $X=x$, as their estimators have nondegenerate asymptotic distributions, as shown in Theorem \ref{thm:curves}.  

To construct pointwise confidence intervals and simultaneous confidence
bands, we first estimate $A_0(t)$ in \eqref{eq:variance-time} by
\begin{equation}
\widehat A_n(t)
=\int_{(0,t]}\frac{d\widehat H_{0,n}(u;\widehat{\mu}_{n})}
                      {R_n\{u;\widehat\beta_n(\widehat{\mu}_{n}),\widehat{\mu}_{n}\}}
=\frac1n\sum_{i=1}^{n}
       \frac{\delta_{i}\mathbf1\{U_{i}\leq t\}}{R_n\{U_i;\widehat\beta_n(\widehat{\mu}_{n}),\widehat{\mu}_{n}\}^2}.
\label{eq:variance-estimator}
\end{equation}
Define $\widehat f_n(x)=q_{\widehat{\mu}_{n}}\{x,\widehat\beta_n(\widehat{\mu}_{n})\}$, $\widehat v_{x,n}(t)=(1,e^{\widehat f_n(x)},-\widehat S_n(t\mid x;\widehat\mu_n)e^{\widehat f_n(x)})^{\top}$ and $\widehat{K}_{x,n}(s,t)
=\widehat A_n(s\wedge t)\widehat v_{x,n}(s)\widehat v_{x,n}(t)^\top$.

\begin{theorem}\label{thm:covariance}
Under the conditions of Theorem~\ref{thm:estimated-anchor},
\[
\Vert\widehat A_n(\cdot)-A_{0}(\cdot)\Vert_\infty\xrightarrow{p}0,
\qquad
\sup_{s,t\in[0,\tau]}
\Vert\widehat K_{x,n}(s,t)-K_x(s,t)\Vert\xrightarrow{p}0
\]
for every $x\in\mathcal M$.
\end{theorem}
Thus, $\widehat K_{x,n}/n$ estimates the asymptotic covariance
function of the three estimators in
\eqref{eq:breslow}--\eqref{eq:fitted-survival}. To construct confidence intervals for $H_0(t)$,
$H_0(t\mid x)$ and $S_0(t\mid x)$ at a specific time $t$, let
$z_{1-\alpha/2}$ be the $(1-\alpha/2)$ quantile of the standard
normal distribution and define $c_{n,t}=z_{1-\alpha/2}\{\widehat A_n(t)/n\}^{1/2}$. We then construct
\begin{align}
[L_{0,n}(t),U_{0,n}(t)]&=[\max\{0,\widehat H_{0,n}(t;\widehat{\mu}_{n})-c_{n,t}\},\widehat H_{0,n}(t;\widehat{\mu}_{n})+c_{n,t}],
\label{eq:baseline-ci}\\
[L_{H,n}(t\mid x),U_{H,n}(t\mid x)]
&=e^{\widehat f_n(x)}[L_{0,n}(t),U_{0,n}(t)],
\label{eq:hazard-ci}\\
[L_{S,n}(t\mid x),U_{S,n}(t\mid x)]
&=[e^{-U_{H,n}(t\mid x)},e^{-L_{H,n}(t\mid x)}],
\label{eq:survival-ci}
\end{align}
as confidence intervals of $H_{0}(t)$, $H_{0}(t\mid x)$ and $S_{0}(t\mid x)$ for every $x\in\mathcal{M}$, respectively.
The exponential transformation in (\ref{eq:survival-ci}) ensures the confidence interval of the survival function $S_{0}(t\mid x)$ is a subset of $[0,1]$.

\begin{theorem}\label{thm:pointwise}
Under the conditions of Theorem~\ref{thm:estimated-anchor}, for any
$x\in\mathcal M$, $t\in(0,\tau]$ with $A_{0}(t)>0$, and
$0<\alpha<1$, each of the three intervals in
\eqref{eq:baseline-ci}--\eqref{eq:survival-ci} has asymptotic
coverage probability $1-\alpha$ for $H_{0}(t)$, $H_{0}(t\mid x)$, and $S_{0}(t\mid x)$, respectively. Furthermore,
\[
\operatorname{pr}\left\{
\begin{array}{l}
H_0(t)\in[L_{0,n}(t),U_{0,n}(t)],\\
H_{0}(t\mid x)\in[L_{H,n}(t\mid x),U_{H,n}(t\mid x)],\\
S_{0}(t\mid x)\in[L_{S,n}(t\mid x),U_{S,n}(t\mid x)]
\end{array}\right\}\longrightarrow1-\alpha.
\]
\end{theorem}

To construct simultaneous confidence bands for $H_0(t)$,
$H_0(t\mid x)$ and $S_0(t\mid x)$ over $[0,\tau]$, let $\rho_{n,\alpha}=c_{1-\alpha}\{\widehat A_n(\tau)/n\}^{1/2}$, where $c_{1-\alpha}=\inf\left\{c\geq0:
 \operatorname{pr}\left(\sup_{0\leq u\leq1}|B(u)|\leq c\right)\geq1-\alpha\right\}$.
Note that this critical value $c_{1-\alpha}$ depends only on $\alpha$ and is the quantile of
the supremum of the absolute value of a standard Brownian motion. It can be calculated using the R package \textit{cumulcalib} \citep{SadatsafaviPetkau2024}.
Define, for $0\leq t\leq\tau$,
\begin{align}
[\underline L_{0,n}(t),\overline U_{0,n}(t)]&=[\max\{0,\widehat H_{0,n}(t;\widehat{\mu}_{n})-\rho_{n,\alpha}\},\widehat H_{0,n}(t;\widehat{\mu}_{n})+\rho_{n,\alpha}],
\label{eq:baseline-band}\\
[\underline L_{H,n}(t\mid x),\overline U_{H,n}(t\mid x)]&=e^{\widehat f_n(x)}[\underline L_{0,n}(t), \overline U_{0,n}(t)],
\label{eq:hazard-band}\\
[\underline L_{S,n}(t\mid x),\overline U_{S,n}(t\mid x)]&=[e^{-\overline U_{H,n}(t\mid x)},e^{-\underline L_{H,n}(t\mid x)}].
\label{eq:survival-band}
\end{align}

\begin{theorem}\label{thm:bands}
Under the conditions of Theorem~\ref{thm:estimated-anchor}, for any
$x\in\mathcal M$ and $0<\alpha<1$, each of the three bands in
\eqref{eq:baseline-band}--\eqref{eq:survival-band} contains $H_{0}(t)$, $H_{0}(t\mid x)$ and $S_{0}(t\mid x)$ for all $t\in[0,\tau]$ with probability tending to
$1-\alpha$, respectively. Moreover,
\[
\operatorname{pr}\left\{
\begin{array}{l}
\underline L_{0,n}(t)\leq H_0(t)\leq\overline U_{0,n}(t),\\
\underline L_{H,n}(t\mid x)\leq H_{0}(t\mid x)\leq\overline U_{H,n}(t\mid x),\\
\underline L_{S,n}(t\mid x)\leq S_{0}(t\mid x)\leq\overline U_{S,n}(t\mid x)
\end{array}
\ \text{for all }t\in[0,\tau]\right\}\longrightarrow1-\alpha.
\]
\end{theorem}
\section{Simulation Studies}
\label{sec:simulation}
We consider four scenarios to evaluate parameter estimation,
survival probability prediction, and the coverage of confidence intervals and
simultaneous confidence bands. Scenario 1 assesses the estimation and inference procedure
when both the true anchor point $\mu_0$ and the true
regression parameter $\beta_0$ are unknown.
Scenario 2 examines the performance of the proposed method when
the population log partial likelihood in
\eqref{eq:population-criterion} takes similar values at the true
regression parameter and an alternative parameter value, to assess how difficulty in distinguishing these parameter
values affects exact parameter estimation and the coverage of
confidence intervals and simultaneous confidence bands. Scenario 3 examines the performance of the proposed method when
the population Fr\'echet objective function $E\{d^2(X,a)\}$ takes similar
values at the true anchor $a=\mu_0$ and an alternative anchor, to assess the additional effect of estimating the anchor
on parameter estimation and statistical inference for cumulative baseline hazard function $H_{0}(t)$, conditional cumulative hazard function $H_{0}(t\mid x)$ and
conditional survival function $S_0(t\mid x)$ given the covariate. Scenario 4 provides a further setting for
examining the effects of sample size and censoring proportion on parameter estimation and statistical inference.
In this section, we present results for Scenario~1 in detail
and summarize results for Scenarios~2--4, with their full results
provided in Sections~\ref{app:simulation-s2}--\ref{app:simulation-s4} of the Supplementary Material.

\subsection{Simulation Design}
\label{subsec:simulation-design}
Motivated by the gut microbiome application, we simulate covariates
$X$ taking values in a finite metric space whose elements are
subsets of a fixed set of species. Specifically, let $\mathcal U=\{1,\ldots,6\}$ index six species,
and let the covariate space $\mathcal M$ and the parameter space
$\mathcal B$ both be $2^{\mathcal U}$, equipped with the Jaccard
distance \citep{Kosub2019}. For any $A_1,A_2\in\mathcal M$ such that
$A_1\cup A_2\neq\varnothing$, the distance between
$A_1$ and $A_2$ is defined as
\begin{align}
    d_{J}(A_{1},A_{2})=1-\frac{|A_{1}\cap A_{2}|}{|A_{1}\cup A_{2}|},\label{eq:Jdistance}
\end{align}
with $d_J(\varnothing,\varnothing)=0$. This distance measures the proportion of species present in only one of two communities $A_{1}$ and $A_{2}$
relative to their union. The covariate $X_i$ in $\mathcal{M}$ for the $i$th subject is a subset of $\mathcal U$, generated by
including species independently with probabilities
$p=(p_1,\ldots,p_6)$. Thus, for $A\in\mathcal{M}$,
\[
\operatorname{pr}(X_i=A)=\prod_{j\in A}p_j\prod_{j\notin A}(1-p_j),
\qquad A\in\mathcal M.
\]
Table~\ref{tab:simulation-design} specifies $p$, the true anchor point $\mu_0$, and the true regression parameter $\beta_0$ for Scenarios 1-4.
Since the probability that the covariate $X_{i}$ takes the value at each of the 64 objects in $\mathcal{M}$ is positive,
$\mathcal B\subseteq\operatorname{supp}(P_X)=\mathcal{M}$.
\begin{table}[!htbp]
\centering
\caption{Covariate distributions, true anchor points and true regression parameters in the four
simulation scenarios. }
\label{tab:simulation-design}
\small
\begin{tabular}{@{}lccc@{}}
\toprule
Scenario & $p$ & $\mu_0$ & $\beta_0$ \\
\midrule
1 & $(0.8,0.2,0.2,0.2,0.2,0.2)$
   & $\{1\}$ & $\{2\}$ \\
2 & $(0.8,0.7,0.6,0.2,0.15,0.1)$
   & $\{1,2,3\}$ & $\{1,\ldots,6\}$ \\
3 & $(0.8,0.7,0.6,0.36,0.15,0.1)$
   & $\{1,2,3\}$ & $\{5,6\}$ \\
4 & $(0.8,0.7,0.6,0.2,0.15,0.1)$
   & $\{1,2,3\}$ & $\{5,6\}$ \\
\bottomrule
\end{tabular}
\end{table}

We generate event times from the MCox model (\ref{eq:metric-cox}) with $H_0(t)=\int_{0}^{t}h_{0}(s)ds=a t^{3/2}$.
Specifically, for independent $V_i$ uniformly distributed over $[0,1]$
and $E_i$ exponentially distributed with rate $0.5$, independent also of $X_i$, set
\[
T_i=\left\{
\frac{-\log V_i}{a\exp\{q_{\mu_0}(X_i,\beta_0)\}}
\right\}^{2/3},\qquad
C_i=\min(E_i,1).
\]
The administrative follow-up ends at $\tau=1$.
The observed data are
$\{(U_i,\delta_i,X_i)\}_{i=1}^n$, where
$U_i=\min(T_i,C_i)$ and $\delta_i=\mathbf1\{T_i\leq C_i\}$.
The parameter $a$ is used to calibrate the censoring rate in Scenarios 1-4. In Scenario 1, $a=0.798$ gives a 50\% censoring rate; we use $n=3{,}000$ as the sample size and generate 2,000 independent Monte Carlo replicates.
For Scenarios 2--4, we consider $n\in\{500,2{,}000,5{,}000\}$ with
20\%, 50\%, and 80\% censoring rates.
We additionally consider $n\in\{10{,}000,20{,}000,50{,}000\}$
with an 80\% censoring rate in Scenarios 2 and 3, and $n\in\{250,1{,}000\}$
with 50\% and 80\% censoring rates in Scenario 4.
Each of these configurations for Scenarios 2-4 uses 2,000 replicates.

We apply the proposed method in which $\mu_{0}$ and $\beta_{0}$ are unknown and need to be estimated to each replicate. This leads to results under the column "both estimated" in Tables \ref{tab:s1-inference} and \ref{tab:s1-bands}. We also consider the case in which $\mu_0$ is known and $\beta_0$
is estimated by maximizing the partial likelihood function,
and the case in which both $\mu_0$ and $\beta_0$ are known.
The results are reported in the columns ``$\mu_0$ known''
and ``$\mu_0,\beta_0$ known'', respectively, in
Tables~\ref{tab:s1-inference} and~\ref{tab:s1-bands}.
These comparisons distinguish the effects of estimating the
regression parameter and the anchor point from the estimation of the cumulative
baseline hazard function $H_{0}$.

To assess the performance of parameter estimation, we record the proportion of simulation
replicates in which $\widehat\beta_n(\widehat\mu_n)=\beta_0$ (as predicted by Corollary \ref{cor:recovery} and Theorem \ref{thm:estimated-anchor}),  together with the mean Jaccard distances between $\widehat\mu_n$
and $\mu_0$ and between $\widehat\beta_n(\widehat\mu_n)$ and $\beta_0$.
For $H_0(t)$, $H_0(t\mid x)$, and $S_0(t\mid x)$,
we record the bias and mean squared error of their estimators
at $t\in\{1/3,2/3,1\}$ and $x\in\{x_1,x_2,x_3\}$.
In Scenario~1, we use $x_1=\{1\}$, $x_2=\{1,3\}$, and $x_3=\varnothing$.
In Scenario~2, we use $x_1=\{1,2\}$, $x_2=\{1\}$, and $x_3=\varnothing$.
In Scenario~3, we use $x_1=\{1,2,3,4\}$, $x_2=\{1,2,4\}$, and $x_3=\{1,2,3,4,5\}$.
In Scenario~4, we use $x_1=\{1,2,3,4\}$, $x_2=\{1,2\}$, and $x_3=\{1\}$.
We compare mean
estimated standard errors with empirical standard deviations across
replicates. We also record coverage probabilities and average lengths
of nominal 95\% pointwise confidence intervals, together with
coverage probabilities and time-averaged widths of nominal 95\% simultaneous
confidence bands over $[0,\tau]$, where the time-averaged width of a confidence band $[L(t),U(t)]$ is defined as $\tau^{-1}\int_{0}^{\tau}\{U(t)-L(t)\}dt$.
Coverage probabilities are calculated over all replicates, including those with
incorrect parameter selections. 

To assess the performance of survival probability prediction, we compare the proposed estimator of $S_{0}(t\mid x)$ with
the Kaplan--Meier estimator \citep{KaplanMeier1958} and with KNN and Gaussian-kernel
survival estimators \citep{Chen2019} using the Jaccard distance.
Both local methods use weighted Kaplan--Meier estimation.
The neighborhood size for the KNN estimator and the bandwidth
for the Gaussian-kernel estimator are selected by three-fold
cross-validation within each replicate, minimizing the integrated
Brier score with inverse probability of censoring weighting
\citep{GrafEtAl1999}. We measure prediction accuracy by
\begin{equation}
\text{\textsc{ise}}
=\sum_{x\in\mathcal M}\operatorname{pr}(X=x)
\int_0^1\{\widehat S(t\mid x)-S_0(t\mid x)\}^2\,dt,
\label{eq:simulation-ise}
\end{equation}
where $\widehat S(t\mid x)$ denotes the estimator of $S_{0}(t\mid x)$ under comparison.
This quantity is a weighted average of the integrated squared prediction errors over the follow-up
period based on the covariate distribution. Weighting by the covariate distribution gives less influence to
potentially large errors at rarely observed covariate values,
where information is limited, and greater influence to errors
at more frequently observed values, thereby providing an overall
assessment of prediction performance.
\subsection{Results for Scenario 1}
\label{subsec:simulation-main}
\begin{figure}[!htbp]
\centering
\setlength{\figwidth}{0.80\textwidth}
\preprintfigure{width=0.80\textwidth}{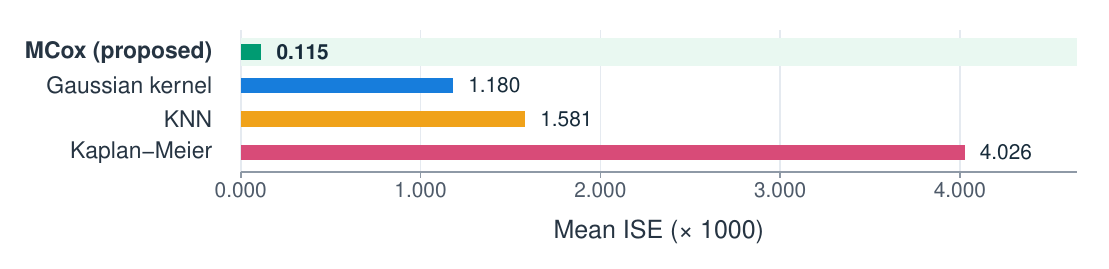}{Horizontal bars compare mean ISE multiplied by 1,000. Values are 0.115 for MCox, 1.180 for the Gaussian-kernel estimator, 1.581 for KNN and 4.026 for the Kaplan--Meier estimator.}
\caption[Mean integrated squared error in Scenario 1]{Mean ISE multiplied by $10^3$ in Scenario 1 for different methods, where ISE is defined in (\ref{eq:simulation-ise}).
The proposed method based on the MCox model (\ref{eq:metric-cox}) estimates both the anchor point $\mu_{0}$ and the regression parameter $\beta_{0}$.}
\label{fig:s1-prediction}
\end{figure}

Results for Scenario 1 are summarized in
Tables~\ref{tab:s1-parameters}--\ref{tab:s1-bands} and
Fig.~\ref{fig:s1-prediction}. Table~\ref{tab:s1-parameters} shows that the estimated
anchor point $\widehat{\mu}_{n}$ equals its true value $\mu_0=\{1\}$ in every replicate.
Consequently, $\widehat\beta_n(\widehat\mu_n)$ and
$\widehat\beta_n(\mu_0)$ coincide. Both estimators recover the true high-risk
reference object $\beta_0=\{2\}$ in 95.6\% of the replicates, with a mean
Jaccard distance of 0.024 from $\beta_0$. The results for Scenario~3 illustrate the performance of
$\widehat{\beta}_n(\mu_0)$ and
$\widehat{\beta}_n(\widehat{\mu}_n)$ when the proportion of
replicates in which $\widehat{\mu}_n=\mu_0$ is below $1.000$.
\begin{table}[!htbp]
\centering
\caption{Parameter estimation in Scenario 1.}
\label{tab:s1-parameters}
\small
\setlength{\tabcolsep}{6pt}
\begin{tabular}{@{}cccc@{}}
\toprule
Estimator & True value & Recovery frequency & Mean distance \\
\midrule
$\widehat\mu_n$ & $\{1\}$ & 1.000 & 0.000 \\
$\widehat\beta_n(\mu_0)$ & $\{2\}$ & 0.956 & 0.024 \\
$\widehat\beta_n(\widehat\mu_n)$ & $\{2\}$ & 0.956 & 0.024 \\
\bottomrule
\end{tabular}
\begin{tabnote}
\raggedright
Recovery Frequency denotes the proportions
of replicates in which the estimator equals its true value.
Mean distances are means of $d_J$ between the estimator
and its true value.
\end{tabnote}
\end{table}

Table~\ref{tab:s1-inference} shows that the mean estimates are close
to the true values for all three functions $H_{0}(t)$, $H_{0}(t\mid x)$ and $S_{0}(t\mid x)$ across the evaluated
times and covariate values. When both $\mu_0$ and $\beta_0$ are known,
the mean estimated standard errors closely match the empirical
standard deviations, and coverage probabilities range from 0.950
to 0.954. Estimating $\beta_0$ generally increases empirical
standard deviations, while the estimated standard errors and interval
lengths change little; the resulting coverage probabilities range
from 0.935 to 0.943, slightly below the nominal level.
Intervals for $H_{0}(t)$ and $H_{0}(t\mid x)$ become wider at
later times, whereas the lengths of confidence intervals for $S_0(t\mid x)$
vary with both time and the covariate value. The results are identical under
known and estimated anchor points, indicating no additional effect of anchor estimation on constructing confidence intervals for the three functions
 in this scenario.

\begin{table}[!htbp]
\centering
\caption{Confidence intervals in Scenario 1.}
\label{tab:s1-inference}
\fontsize{7.5}{10}\selectfont
\setlength{\tabcolsep}{0.9pt}
\renewcommand{\arraystretch}{1.08}
\begin{tabular}{@{}c@{\hspace{3pt}}ccc@{\hspace{4pt}}*{5}{c}@{\hspace{4pt}}*{5}{c}@{\hspace{4pt}}*{5}{c}@{}}
\toprule
 & & & & \multicolumn{5}{c}{$\mu_0,\beta_0$ known} & \multicolumn{5}{c}{$\mu_0$ known} & \multicolumn{5}{c}{Both estimated} \\
\cmidrule(lr){5-9}\cmidrule(lr){10-14}\cmidrule(l){15-19}
Function & $x$ & $t$ & True & Estimate & SD & SE & CP & Length & Estimate & SD & SE & CP & Length & Estimate & SD & SE & CP & Length \\
\midrule
$H_0(t)$ & --- & 0.333 & 0.154 & 0.154 & 0.007 & 0.007 & 0.950 & 0.027 & 0.153 & 0.007 & 0.007 & 0.941 & 0.027 & 0.153 & 0.007 & 0.007 & 0.941 & 0.027 \\
 &  & 0.667 & 0.435 & 0.434 & 0.014 & 0.014 & 0.954 & 0.054 & 0.434 & 0.015 & 0.014 & 0.943 & 0.053 & 0.434 & 0.015 & 0.014 & 0.943 & 0.053 \\
 &  & 1.000 & 0.798 & 0.798 & 0.023 & 0.023 & 0.954 & 0.089 & 0.797 & 0.025 & 0.023 & 0.938 & 0.089 & 0.797 & 0.025 & 0.023 & 0.938 & 0.089 \\
\midrule
$H_0(t\mid x)$ & $\{1\}$ & 0.333 & 0.154 & 0.154 & 0.007 & 0.007 & 0.950 & 0.027 & 0.153 & 0.007 & 0.007 & 0.941 & 0.027 & 0.153 & 0.007 & 0.007 & 0.941 & 0.027 \\
 &  & 0.667 & 0.435 & 0.434 & 0.014 & 0.014 & 0.954 & 0.054 & 0.434 & 0.015 & 0.014 & 0.943 & 0.053 & 0.434 & 0.015 & 0.014 & 0.943 & 0.053 \\
 &  & 1.000 & 0.798 & 0.798 & 0.023 & 0.023 & 0.954 & 0.089 & 0.797 & 0.025 & 0.023 & 0.938 & 0.089 & 0.797 & 0.025 & 0.023 & 0.938 & 0.089 \\
\addlinespace[3pt]
 & $\{1,3\}$ & 0.333 & 0.174 & 0.174 & 0.008 & 0.008 & 0.950 & 0.031 & 0.174 & 0.009 & 0.008 & 0.936 & 0.031 & 0.174 & 0.009 & 0.008 & 0.936 & 0.031 \\
 &  & 0.667 & 0.492 & 0.492 & 0.016 & 0.015 & 0.954 & 0.061 & 0.493 & 0.020 & 0.015 & 0.939 & 0.061 & 0.493 & 0.020 & 0.015 & 0.939 & 0.061 \\
 &  & 1.000 & 0.905 & 0.904 & 0.026 & 0.026 & 0.954 & 0.101 & 0.905 & 0.033 & 0.026 & 0.935 & 0.101 & 0.905 & 0.033 & 0.026 & 0.935 & 0.101 \\
\addlinespace[3pt]
 & $\varnothing$ & 0.333 & 0.253 & 0.253 & 0.011 & 0.011 & 0.950 & 0.045 & 0.253 & 0.012 & 0.011 & 0.938 & 0.044 & 0.253 & 0.012 & 0.011 & 0.938 & 0.044 \\
 &  & 0.667 & 0.716 & 0.716 & 0.023 & 0.023 & 0.954 & 0.088 & 0.714 & 0.025 & 0.022 & 0.941 & 0.088 & 0.714 & 0.025 & 0.022 & 0.941 & 0.088 \\
 &  & 1.000 & 1.316 & 1.316 & 0.037 & 0.037 & 0.954 & 0.147 & 1.312 & 0.043 & 0.037 & 0.936 & 0.146 & 1.312 & 0.043 & 0.037 & 0.936 & 0.146 \\
\midrule
$S_0(t\mid x)$ & $\{1\}$ & 0.333 & 0.858 & 0.858 & 0.006 & 0.006 & 0.950 & 0.023 & 0.858 & 0.006 & 0.006 & 0.941 & 0.023 & 0.858 & 0.006 & 0.006 & 0.941 & 0.023 \\
 &  & 0.667 & 0.648 & 0.648 & 0.009 & 0.009 & 0.954 & 0.035 & 0.648 & 0.010 & 0.009 & 0.943 & 0.035 & 0.648 & 0.010 & 0.009 & 0.943 & 0.035 \\
 &  & 1.000 & 0.450 & 0.450 & 0.010 & 0.010 & 0.954 & 0.040 & 0.451 & 0.011 & 0.010 & 0.938 & 0.040 & 0.451 & 0.011 & 0.010 & 0.938 & 0.040 \\
\addlinespace[3pt]
 & $\{1,3\}$ & 0.333 & 0.840 & 0.840 & 0.007 & 0.007 & 0.950 & 0.026 & 0.840 & 0.007 & 0.007 & 0.936 & 0.026 & 0.840 & 0.007 & 0.007 & 0.936 & 0.026 \\
 &  & 0.667 & 0.611 & 0.611 & 0.010 & 0.009 & 0.954 & 0.037 & 0.611 & 0.012 & 0.009 & 0.939 & 0.037 & 0.611 & 0.012 & 0.009 & 0.939 & 0.037 \\
 &  & 1.000 & 0.405 & 0.405 & 0.010 & 0.010 & 0.954 & 0.041 & 0.405 & 0.013 & 0.010 & 0.935 & 0.041 & 0.405 & 0.013 & 0.010 & 0.935 & 0.041 \\
\addlinespace[3pt]
 & $\varnothing$ & 0.333 & 0.776 & 0.776 & 0.009 & 0.009 & 0.950 & 0.035 & 0.777 & 0.009 & 0.009 & 0.938 & 0.035 & 0.777 & 0.009 & 0.009 & 0.938 & 0.035 \\
 &  & 0.667 & 0.489 & 0.489 & 0.011 & 0.011 & 0.954 & 0.043 & 0.490 & 0.013 & 0.011 & 0.941 & 0.043 & 0.490 & 0.013 & 0.011 & 0.941 & 0.043 \\
 &  & 1.000 & 0.268 & 0.268 & 0.010 & 0.010 & 0.954 & 0.039 & 0.269 & 0.012 & 0.010 & 0.936 & 0.039 & 0.269 & 0.012 & 0.010 & 0.936 & 0.039 \\
\bottomrule
\end{tabular}
\begin{tabnote}
\raggedright
CP denotes coverage probability, Estimate denotes the mean estimate, SD denotes the empirical standard deviation, SE denotes the mean estimated standard error, and Length is the mean
interval length, across replicates. The nominal level for all confidence intervals is 0.95.
\end{tabnote}
\end{table}

Table~\ref{tab:s1-bands} shows that, when both $\mu_0$ and $\beta_0$
are known, the simultaneous confidence bands have a coverage
probability of 0.952 for all evaluated functions, close to
the nominal level of 0.95. When $\beta_0$ is estimated by
$\widehat\beta_n(\widehat\mu_n)$ or $\widehat\beta_n(\mu_0)$,
coverage probability decreases to 0.931--0.936, while the mean
time-averaged band widths remain nearly unchanged. Simultaneous confidence bands of $H_{0}(t\mid x)$ and $S_{0}(t\mid x)$ have identical coverage probability at each
covariate value, although their widths differ. For both of these two functions,
the simultaneous confidence bands are widest at $x=\varnothing$ among the covariate values
considered. The results coincide under known and estimated anchor points,
indicating no additional effect of anchor estimation on constructing simultaneous confidence bands for the three functions in this scenario.

\begin{table}[!htbp]
\centering
\caption{Simultaneous confidence bands in Scenario 1.}
\label{tab:s1-bands}
\small
\setlength{\tabcolsep}{5pt}
\renewcommand{\arraystretch}{1.08}
\begin{tabular}{@{}cccccccc@{}}
\toprule
 &  & \multicolumn{2}{c}{$\mu_0,\beta_0$ known} & \multicolumn{2}{c}{$\mu_0$ known} & \multicolumn{2}{c}{Both estimated} \\
\cmidrule(lr){3-4}\cmidrule(lr){5-6}\cmidrule(l){7-8}
Function & $x$ & CP & Width & CP & Width & CP & Width \\
\midrule
$H_0(t)$ & --- & 0.952 & 0.097 & 0.936 & 0.097 & 0.936 & 0.097 \\
\midrule
$H_0(t\mid x)$ & $\{1\}$ & 0.952 & 0.097 & 0.936 & 0.097 & 0.936 & 0.097 \\
 & $\{1,3\}$ & 0.952 & 0.110 & 0.931 & 0.110 & 0.931 & 0.110 \\
 & $\varnothing$ & 0.952 & 0.160 & 0.933 & 0.159 & 0.933 & 0.159 \\
\midrule
$S_0(t\mid x)$ & $\{1\}$ & 0.952 & 0.071 & 0.936 & 0.071 & 0.936 & 0.071 \\
 & $\{1,3\}$ & 0.952 & 0.078 & 0.931 & 0.078 & 0.931 & 0.078 \\
 & $\varnothing$ & 0.952 & 0.099 & 0.933 & 0.098 & 0.933 & 0.098 \\
\bottomrule
\end{tabular}
\begin{tabnote}
\raggedright
CP denotes the coverage probability, and Width is the mean time-averaged width of a simultaneous confidence band across replicates, where the time-averaged width of a confidence band $[L(t),U(t)]$ is defined as $\tau^{-1}\int_{0}^{\tau}\{U(t)-L(t)\}dt$. All bands have nominal coverage 95\%.
\end{tabnote}
\end{table}

Figure~\ref{fig:s1-prediction} compares survival prediction accuracy for different methods.
The mean ISE values, multiplied by $10^3$, are
0.1146 for the estimator based on our proposed MCox model \eqref{eq:metric-cox},
4.0258 for the Kaplan--Meier estimator,
1.5813 for the KNN estimator, and 1.1805 for the Gaussian-kernel estimator.
The proposed estimator reduces mean ISE by 92.75\% relative to the KNN estimator and 90.29\%
relative to Gaussian-kernel estimation.
These results demonstrate a more accurate survival prediction under the
specified MCox model, using a regression parameter object in a finite metric space to relate
the covariates to survival.
As shown in Table~\ref{tab:s1-parameters},
$\widehat\mu_n=\mu_0$ and
$\widehat\beta_n(\widehat\mu_n)=\beta_0$
hold in 95.6\% of replicates. In these replicates, the proposed
estimator uses the correct $q_{\mu_0}(x,\beta_0)$ at every
covariate value, leaving only the cumulative baseline
hazard function to be estimated from the entire sample.
This may help explain why the proposed estimator has a smaller
mean ISE than the KNN and Gaussian-kernel estimators.

\subsection{Results for Scenarios 2--4}
\label{subsec:simulation-supplement}
In Scenario~2, similar values of the population log partial
likelihood in (\ref{eq:population-criterion}) at $\beta_0$ and alternative parameter values are
associated with low proportions of replicates in which
$\widehat\beta_n(\widehat\mu_n)=\beta_0$ and coverage probabilities
below the nominal level of 0.95 at smaller sample sizes.
In Scenario~3, estimating $\mu_0$ further reduces the proportion
of correct estimates of $\beta_0$ and the coverage probabilities
of confidence intervals and simultaneous confidence bands,
compared with using the known anchor point.
With 80\% censoring, increasing $n$ from 5,000 to 50,000
substantially improves parameter estimation in both scenarios
and brings coverage probabilities closer to 0.95.
In Scenario~4, larger sample sizes and lower censoring rates
improve parameter estimation; with $n=5{,}000$ and 20\% censoring,
coverage probabilities are close to 0.95.
Across all configurations in Scenarios~2--4, the proposed
estimator of $S_0(t\mid x)$ has lower mean ISE than the KNN
and Gaussian kernel estimators.
It also has lower mean ISE than the Kaplan--Meier estimator
except in four configurations in Scenario~2:
$n=500$ with 20\%, 50\%, or 80\% censoring, and
$n=2{,}000$ with 80\% censoring.
\section{Application to Gut Microbiome Data}
\label{sec:application}
We analyze the gut microbiome data of \citet{OdenwaldEtAl2023}
to identify microbial communities associated with a high probability
of death within 90 days among patients with liver disease.
The species abundance and clinical data are available from the
authors' public repository \citep{DFIBioinformatics2023Data}.
We use one microbiome sample per patient, identified as the
initial sample in the original data, for a total of 262 patients. During the 90-day follow-up, 44 patients
died and the remaining 218 were censored at day 90, giving a
censoring rate of 83.2\%. 

Let $\mathcal U=\{1,\ldots,884\}$ index the species detected in
the gut microbiome data. For the $i$th patient, the covariate is
\[
X_i=\{j\in\mathcal U:\text{species }j\text{ has positive reported abundance
in the $i$th patient}\}.
\]
The covariate space is $\mathcal M=2^{\mathcal U}$, equipped
with the Jaccard distance defined in (\ref{eq:Jdistance}). The data contain 260
distinct covariates, that is, 260 distinct microbial communities. The number of detected species per patient
ranges from 1 to 194, with a median of 69.5, and the median
Jaccard distance between covariates of different patients is 0.886.
Figure~\ref{fig:application-covariates} illustrates three observed
communities and their Jaccard distances. 

\subsection{Model and Parameter Estimation}
\label{subsec:application-estimation}

We fit the MCox model in \eqref{eq:metric-cox}, with $d=d_J$
and the microbial community as the covariate:
\[
h(t\mid X)
=h_0(t)\exp\left[\frac12\left\{
d_J^2(X,\mu)+d_J^2(\beta,\mu)-d_J^2(X,\beta)
\right\}\right],
\qquad 0\leq t\leq90.
\]
The parameter space $\mathcal B$ consists of the 260 distinct
observed microbial communities. Thus, the high-risk reference object $\beta$ is itself
a microbial community, and its estimation requires evaluating
the log partial likelihood at each of the covariate candidates and selecting a covariate that maximizes the log partial likelihood function.

We compute a numerical approximation to $\widehat\mu_n$
defined in \eqref{eq:estimated-anchor}. Starting from 310
initial values, we repeatedly add or delete one species
whenever this decreases $F_n(a)$. We then examine whether
replacing one species in the current set with one outside
the set further decreases $F_n(a)$. All 310 initial values
lead to the same set of 107 species, with $F_n(a)=0.565781$,
which we use as the estimated anchor. It contains
\textit{Enterococcus faecium}, \textit{Escherichia coli}, and
\textit{Lactococcus lactis}, among other species, and differs from
every observed community for patients.

Maximizing $\ell_n(\beta;\widehat\mu_n)$ in
\eqref{eq:normalized-likelihood} over $\mathcal B$ gives
\begin{align}
\widehat\beta_n(\widehat\mu_n)=\{
\textit{Enterococcus faecium},\ \textit{Escherichia coli},\textit{Lactococcus lactis}\}.\label{eq:three species}
\end{align}
The estimated high-risk reference object is the three-species
community observed for patient LD-155. Among communities at the
same Jaccard distance from $\widehat\mu_n$ as this community,
it has the highest estimated probability 29.6\% of death within 90 days. The inclusion of \textit{Enterococcus faecium} in the community is consistent with
\citet{SoleEtAl2021}, who reported an association between this
species and poor short-term survival. The cumulative baseline hazard function is
estimated using the Breslow estimator in \eqref{eq:breslow}. Interestingly, the 17 other observed communities containing all three
species in $\widehat{\beta}_{n}(\widehat{\mu}_{n})$ had estimated 90-day mortality
risks ranging from 14.3\% to 18.5\%.

\subsection{Mortality Risk and Survival Prediction}
\label{subsec:application-survival}
\begin{figure}[!htbp]
\centering
\setlength{\figwidth}{\textwidth}
\preprintfigure{width=0.85\textwidth}{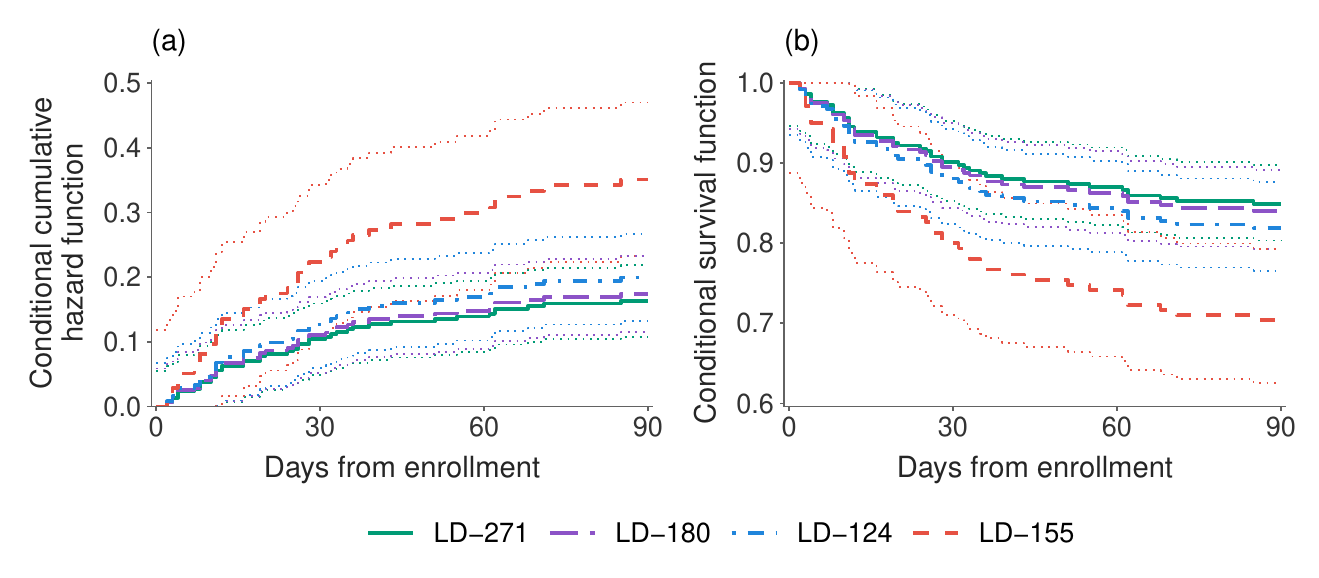}{Two panels show estimated conditional cumulative hazard functions and conditional survival functions, with nominal 95\% simultaneous confidence bands, over 90 days for LD-271, LD-180, LD-124 and LD-155. LD-155 has the highest estimated conditional cumulative hazard function and the lowest estimated conditional survival function.}
\caption{Estimated conditional cumulative hazard functions and
conditional survival functions for LD-271, LD-180, LD-124,
and LD-155 under the MCox model (\ref{eq:metric-cox}).
Thin dotted lines indicate the lower and upper bounds of the nominal 95\%
simultaneous confidence bands.}
\label{fig:application-curves}
\end{figure}

We estimate the conditional cumulative hazard function and
conditional survival function using
\eqref{eq:fitted-hazard} and \eqref{eq:fitted-survival}, with
$\mu_0$ replaced by $\widehat\mu_n$.
Table~\ref{tab:application-survival} reports estimates at
days 30, 60, and 90 for four observed communities.
The communities observed for patients LD-271, LD-180, and LD-124
have values of $\widehat f_n(x)$ closest to the first quartile,
median, and third quartile, respectively, of
$\{\widehat f_n(X_i)\}_{i=1}^{n}$. Patient LD-155 has the largest value of $\widehat f_n(x)$ and hence
the highest estimated mortality risk among the observed communities.
The nominal 95\% pointwise confidence intervals are calculated
from \eqref{eq:hazard-ci} and \eqref{eq:survival-ci}. The estimated 90-day mortality risk $1-\widehat{S}_{n}(90\mid x;\widehat{\mu}_{n})$ is 29.6\% for LD-155,
compared with 15.1\%, 16.0\%, and 18.1\% for LD-271, LD-180,
and LD-124, respectively.
The mean predicted 90-day survival probability across the
262 patients,
$n^{-1}\sum_{i=1}^{n}\widehat S_n(90\mid X_i;\widehat\mu_n)$,
is 0.831, close to the Kaplan--Meier
estimate of 0.832.
Figure~\ref{fig:application-curves} shows the estimated conditional
cumulative hazard function and conditional survival function, together with the
nominal 95\% simultaneous confidence bands in
\eqref{eq:hazard-band} and \eqref{eq:survival-band}.

\begin{table}[!htbp]
\centering
\caption{Conditional cumulative hazard function, conditional survival function and mortality risk for four observed microbial communities.}
\label{tab:application-survival}
\small
\setlength{\tabcolsep}{4pt}
\renewcommand{\arraystretch}{1.08}
\begin{tabular}{@{}ccccccc@{}}
\toprule
& & \multicolumn{2}{c}{conditional cumulative hazard function}
& \multicolumn{2}{c}{Conditional survival function} & \\
\cmidrule(lr){3-4}\cmidrule(lr){5-6}
Patient & Day & Estimate & 95\% CI
& Estimate & 95\% CI & Mortality risk \\
\midrule
LD-271 & 30 & 0.104 & [0.066, 0.142]
& 0.901 & [0.868, 0.936] & 0.099 \\
& 60 & 0.139 & [0.095, 0.184]
& 0.870 & [0.832, 0.909] & 0.130 \\
& 90 & 0.164 & [0.115, 0.212]
& 0.849 & [0.809, 0.891] & 0.151 \\
\addlinespace
LD-180 & 30 & 0.111 & [0.070, 0.151]
& 0.895 & [0.860, 0.932] & 0.105 \\
& 60 & 0.148 & [0.101, 0.195]
& 0.862 & [0.823, 0.904] & 0.138 \\
& 90 & 0.174 & [0.122, 0.225]
& 0.840 & [0.798, 0.885] & 0.160 \\
\addlinespace
LD-124 & 30 & 0.127 & [0.081, 0.173]
& 0.881 & [0.841, 0.923] & 0.119 \\
& 60 & 0.170 & [0.116, 0.224]
& 0.844 & [0.800, 0.891] & 0.156 \\
& 90 & 0.199 & [0.140, 0.258]
& 0.819 & [0.772, 0.869] & 0.181 \\
\addlinespace
LD-155 & 30 & 0.223 & [0.142, 0.305]
& 0.800 & [0.737, 0.868] & 0.200 \\
& 60 & 0.299 & [0.204, 0.394]
& 0.742 & [0.674, 0.816] & 0.258 \\
& 90 & 0.351 & [0.247, 0.455]
& 0.704 & [0.634, 0.781] & 0.296 \\
\bottomrule
\end{tabular}
\begin{tabnote}
\raggedright
Estimate reports
$\widehat H_n(t\mid x;\widehat\mu_n)$ and
$\widehat S_n(t\mid x;\widehat\mu_n)$, respectively.
Mortality risk is $1-\widehat S_n(t\mid x;\widehat\mu_n)$.
CI denotes a nominal 95\% pointwise confidence interval.
\end{tabnote}
\end{table}

\subsection{Comparison with Other Estimators for Conditional Survival Function}
\label{subsec:application-comparison}
\begin{figure}[!htbp]
\centering
\setlength{\figwidth}{\textwidth}
\preprintfigure{width=\textwidth}{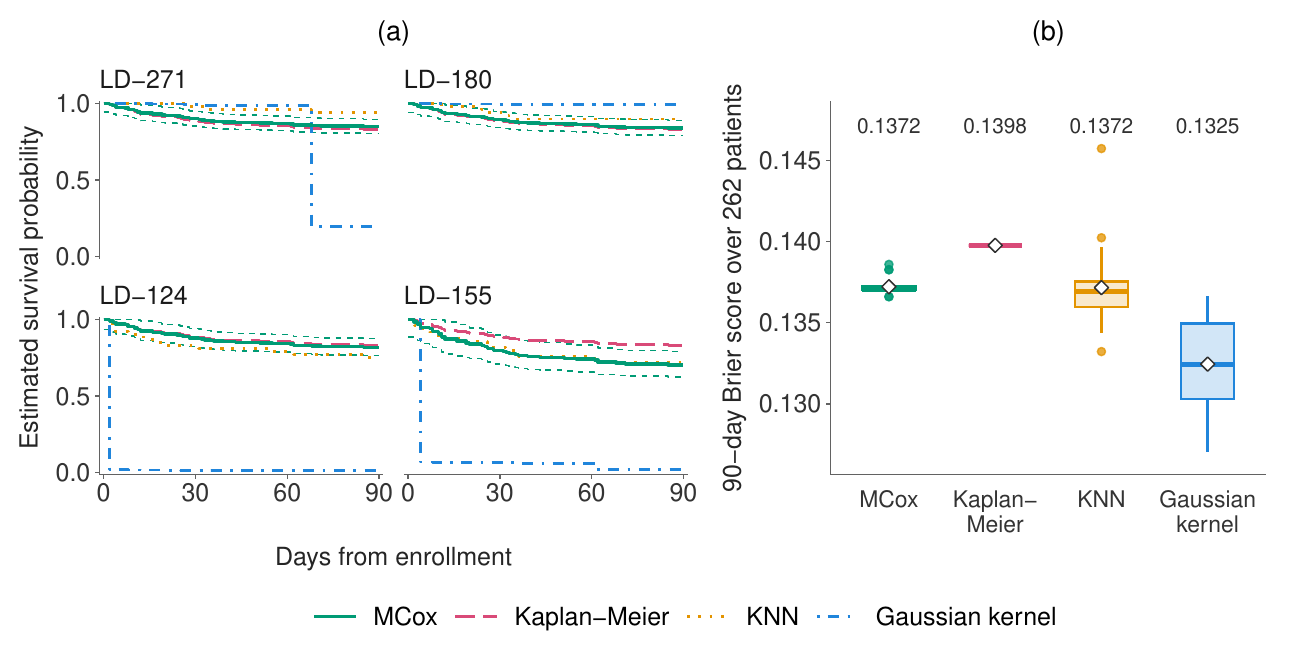}{Estimated conditional survival probabilities on the left; Box plots of 90-day Brier scores over 262 patients from 20 repetitions of five-fold cross-validation on the right.}
\caption{(a) Estimated conditional survival probability for four observed communities;
green dashed lines show nominal 95\% simultaneous confidence bands for the estimator based on the MCox model (\ref{eq:metric-cox}).
(b) Box plots of 90-day Brier scores over 262 patients from 20 repetitions of five-fold cross-validation.
Diamonds represent means.}
\label{fig:application-survival-comparison}
\end{figure}

We compare the estimated conditional survival probabilities under the MCox model
(\ref{eq:metric-cox}) with Kaplan--Meier \citep{KaplanMeier1958},
KNN and Gaussian-kernel estimation \citep{Chen2019}.
MCox, KNN and Gaussian-kernel estimation use the same Jaccard distance.
Figure~\ref{fig:application-survival-comparison}(a)
compares the estimates for four observed communities using the full
data, with a neighbourhood size of 50 for KNN and a Gaussian-kernel bandwidth of 0.2 selected by leave-one-patient-out cross-validation using the Brier score at day 90 \citep{GrafEtAl1999}. The Kaplan--Meier estimator is
the same for every patient since it does not rely on the covariate. The other methods use covariates
differently: KNN and Gaussian-kernel estimation depend on local
observations, whereas MCox relates covariates to survival through
a common regression parameter $\beta$.

To compare performance of survival prediction at day 90, we use five-fold cross-validation, repeated 20 times, with folds constructed to maintain approximately equal proportions of deaths within 90 days. Within each partition, four folds are used for training and the remaining fold for testing, with each fold serving as the test set once. Within each training set, we reestimate the anchor point,
the regression parameter and the cumulative baseline
hazard, with the parameter space for the regression parameter restricted to
communities observed in that training set. KNN neighbourhood
size and Gaussian-kernel bandwidth are selected by
leave-one-out cross-validation within the training
set, using the Brier score at day 90.
The Kaplan--Meier estimator also uses only training patients.

For each
repetition, we pool the held-out predictions from all five
folds to calculate the 90-day Brier score over the 262 patients \citep{MogensenEtAl2012}, with its explicit definition given in
Section~\ref{app:application-prediction-validation} of the
Supplementary Material.
\input{application-prediction-result}

\subsection{Parameter Estimation Robustness}
In Section~\ref{app:application-bootstrap} of the Supplementary Material, we use the bootstrap method to assess the
stability of parameter estimation, with 1000 resamples of the data.
The anchor $\widehat\mu_n$ and the parameter space $\mathcal B$
obtained from the original data are held fixed.
In each bootstrap resample, we reestimate the regression
parameter by maximizing the log partial likelihood over
$\mathcal B$.
The estimated three-species community $\widehat{\beta}_{n}(\widehat{\mu}_{n})$ in (\ref{eq:three species}) is selected in 20.1\%
of resamples of the data, compared with 19.0\% for the community containing
only \textit{Enterococcus faecium}. These results suggest that the available data provide limited
information for distinguishing among candidate communities
for the regression parameter. The estimated regression parameter varies across bootstrap resamples. Section~\ref{app:application-empty-anchor} of the Supplementary Material also reports estimation and inference 
results with $\varnothing$ as the anchor point. This anchor point choice
gives the same estimated regression parameter. For the community
observed for patient LD-155, the estimated 90-day mortality risk
changes from $1-\widehat S_n(90\mid x;\widehat\mu_n)=29.6\%$
to $1-\widehat S_n(90\mid x;\varnothing)=25.3\%$.
We recommend using $\widehat\mu_n$ as the anchor point for
the reasons given in Section~\ref{app:application-empty-anchor} of the Supplementary Material.
\section{Discussion}
The main contribution of this paper is the MCox model in
\eqref{eq:metric-cox}, which accommodates covariates in general
metric spaces by extending the Euclidean inner-product
predictor through a contrast of squared distances.
We define the regression coefficient $\beta$ in the same metric space
as the covariate and call it the \emph{high-risk reference object}.
Among covariate values at the same distance from the anchor $\mu$,
those closer to $\beta$ correspond to higher hazards.
Although we establish identifiability of the
regression parameter and consistency of its estimator in general
metric spaces under the stated conditions, our statistical
inference results rely on the assumption that $\beta_0$ is an
isolated point in $\mathcal B$. Developing statistical inference
when $\beta_0$ is a non-isolated point is an important direction
for future research. Another extension is to incorporate Euclidean
covariates into the proposed Cox model, allowing us to jointly
assess the associations of Euclidean and metric-space covariates
with survival.

In the microbiome application, we seek species combinations associated
with the highest 90-day mortality. An alternative way is to represent
each community by $X_i\in\{0,1\}^{884}$, where $X_{ij}=1$ if the $j$th species
 is detected in the $i$th patient and $X_{ij}=0$ otherwise, and fit
a classical Cox model with $\beta\in\mathbb R^{884}$.
A positive parameter $\beta_j$ indicates that detection of
the $j$th species is associated with higher mortality risk, with the
detection indicators for all other species held fixed, and the covariate $X$ enters the Cox model through $X^\top\beta$. Methods for testing whether the components of the regression parameter $\beta$ are positive and constructing their confidence intervals in
high-dimensional Cox models are available
\citep{FangNingLiu2017}. The MCox model (\ref{eq:metric-cox}), however, accommodates
covariates in general metric spaces. For example, the TRACERx
lung cancer study reconstructs tumour evolution as phylogenetic
trees, whose nodes represent tumour cell populations and whose
branches describe their ancestral relationships
\citep{FrankellEtAl2023}. A scientific question is how these
evolutionary structures relate to cancer recurrence or death.
MCox provides
a framework for investigating these associations through
distances between trees.
Here the high-risk reference object $\beta$ would itself be a phylogenetic
tree, and among trees equidistant from the anchor $\mu$, those closer
to $\beta$ would correspond to higher hazards of cancer recurrence or death.
Just as $X_i$ records which species are detected in patient $i$, a
vector of indicators could record which tumour cell populations are
present. A classical Cox model based on these indicators could not
distinguish trees with the same nodes but different branching structures.
\FloatBarrier

%% file: application-prediction-result.tex
Figure~\ref{fig:application-survival-comparison}(b) shows the
box plots for 20 repetitions of 90-day Brier scores over 262 patients for each method. Across 20 repetitions, the mean 90-day Brier scores are
0.1372 for MCox, 0.1398 for Kaplan--Meier, 0.1372 for KNN and
0.1325 for Gaussian-kernel estimation. The Kaplan--Meier Brier score is identical across repetitions because, with no censoring before day 90, it depends only on the numbers of deaths and survivors in each fold, which are fixed by our stratified partitioning. Gaussian-kernel estimation has the lowest mean 90-day Brier score among the four methods. MCox has a lower mean Brier score than Kaplan--Meier and a mean Brier score close to that of KNN, with less variation across fold assignments than either KNN or Gaussian-kernel estimation.
The better prediction performance of Gaussian-kernel estimation may reflect the way it weights training patients when estimating survival for a given microbial community: patients whose communities are closer to that community in Jaccard distance receive greater weight, and the weights decrease continuously as distance increases. This approach does not impose the common regression score or proportional hazards structure of MCox. In contrast, KNN assigns equal weights to the selected nearest neighbours and zero weight to all other training patients. However, unlike MCox, Gaussian-kernel estimation does not yield an interpretable regression parameter like the high-risk reference object in the space of microbial communities and therefore lacks this form of interpretability.

%% file: appendix-proofs.tex
\section{Proof of Lemma~\ref{lem:identification}}
\label{app:identification}

\ProofHeading
Suppose first that $\mathcal B\subseteq\operatorname{supp}(P_X)$ and
$q_{\mu_0}(x,\beta)-q_{\mu_0}(x,\beta_0)=c$ for $P_X$-almost every
$x$. The difference $q_{\mu_0}(x,\beta)-q_{\mu_0}(x,\beta_0)$
is continuous in $x$. If it differed
from $c$ at a point in $\operatorname{supp}(P_X)$, it would differ
from $c$ throughout some open ball of positive $P_X$ probability.
Consequently, the equality holds at every point in
$\operatorname{supp}(P_X)$, including $\beta$ and $\beta_0$. Substitution
of these two points into \eqref{eq:distance-contrast} gives
\begin{align*}
c&=\frac12\{d^2(\beta,\mu_0)-d^2(\beta_0,\mu_0)
                         +d^2(\beta,\beta_0)\},\\
c&=\frac12\{d^2(\beta,\mu_0)-d^2(\beta_0,\mu_0)
                         -d^2(\beta,\beta_0)\}.
\end{align*}
Subtracting the equalities gives $d^2(\beta,\beta_0)=0$, so
$\beta=\beta_0$. This proves Condition~\ref{cond:identification}.

We next establish identifiability from the distribution of
$(U,\delta,X)$.
The distribution $P_X$ determines the unique Fr\'echet mean $\mu_0$
in \eqref{eq:frechet-reference}.
Define
\[
\pi(t,x)=\operatorname{pr}(U\geq t\mid X=x),\qquad 0\leq t\leq\tau.
\]
Conditional independence of $T$ and $C$ given $X$ and the Cox model
\eqref{eq:metric-cox} give
\begin{align}
\pi(t,x)
&=\exp\{-H_0(t)e^{f_0(x)}\}\operatorname{pr}(C\geq t\mid X=x),\nonumber\\
\operatorname{pr}(U\in dt,\delta=1\mid X=x)
&=\pi(t,x)e^{f_0(x)}\,dH_0(t).
\label{eq:app-event-measure}
\end{align}
By Condition~\ref{cond:followup}, $\pi(t,x)>0$ for every
$t\in[0,\tau]$ and $P_X$-almost every $x$.

Suppose that another regression parameter $\beta\in\mathcal B$ and
cumulative baseline hazard function $\widetilde H_0$ give the same
distribution of $(U,\delta,X)$,
with conditionally independent censoring. Both $\pi(t,x)$ and the
expression $\operatorname{pr}(U\in dt,\delta=1\mid X=x)$ in
\eqref{eq:app-event-measure} are then
unchanged. Cancelling the positive factor $\pi(t,x)$ yields
\begin{equation}
e^{q_{\mu_0}(x,\beta)}\,d\widetilde H_0(t)
=e^{f_0(x)}\,dH_0(t)
\label{eq:app-alternative-parameter}
\end{equation}
as measures on $(0,\tau]$, for $P_X$-almost every $x$.
Integration over $(0,\tau]$ implies
$0<\widetilde H_0(\tau)<\infty$ and
\[
q_{\mu_0}(x,\beta)-q_{\mu_0}(x,\beta_0)
=\log\frac{H_0(\tau)}{\widetilde H_0(\tau)}
\quad\text{for }P_X\text{-almost every }x.
\]
Condition~\ref{cond:identification} therefore gives $\beta=\beta_0$.
Substituting $\beta=\beta_0$ into \eqref{eq:app-alternative-parameter} gives
$\widetilde H_0(t)=H_0(t)$ for every $t\in[0,\tau]$.
\hfill$\square$

\section{Proof of Theorem~\ref{thm:consistency}}
\label{app:consistency}

\ProofHeading
We first give bounds used throughout the proof. By
\eqref{eq:app-event-measure} and Condition~\ref{cond:followup},
\[
\operatorname{pr}(U\geq\tau)
=E\left[\exp\{-H_0(\tau)e^{f_0(X)}\}
              \operatorname{pr}(C\geq\tau\mid X)\right]>0.
\]
Condition~\ref{cond:bounded} consequently gives
\begin{equation}
0<c_*:=e^{-K}\operatorname{pr}(U\geq\tau)
\leq s_\beta(t)\leq e^K,
\qquad \beta\in\mathcal B,\quad 0\leq t\leq\tau.
\label{eq:app-risk-lower}
\end{equation}
Compactness of $\mathcal B$ implies
$D_{\mathcal B}:=\sup_{\beta\in\mathcal B}d(\beta,\mu_0)<\infty$.
The triangle inequality gives, for $x\in\mathcal M$ and
$\beta,\beta'\in\mathcal B$,
\begin{align}
|q_{\mu_0}(x,\beta)-q_{\mu_0}(x,\beta')|
&\leq\frac12d(\beta,\beta')
 \{d(\beta,\mu_0)+d(\beta',\mu_0)+d(x,\beta)+d(x,\beta')\}\nonumber\\
&\leq\{d(x,\mu_0)+2D_{\mathcal B}\}d(\beta,\beta').
\label{eq:app-distance-bound}
\end{align}
For $r>0$, define
\[
g_r(x)=\min\{2K,\ r[d(x,\mu_0)+2D_{\mathcal B}]\}.
\]
On the common set in Condition~\ref{cond:bounded}, whenever
$d(\beta,\beta')\leq r$,
\begin{align}
|q_{\mu_0}(x,\beta)-q_{\mu_0}(x,\beta')|&\leq g_r(x),\nonumber\\
|e^{q_{\mu_0}(x,\beta)}-e^{q_{\mu_0}(x,\beta')}|
&\leq e^K g_r(x).
\label{eq:app-truncated-bound}
\end{align}
Since $0\leq g_r(X)\leq2K$ and $g_r(X)\to0$ as $r\downarrow0$,
dominated convergence gives $E\{g_r(X)\}\to0$.
In particular, \eqref{eq:app-risk-lower} and
\eqref{eq:app-truncated-bound} imply
\begin{equation}
\sup_{0\leq t\leq\tau}
|\log s_\beta(t)-\log s_{\beta'}(t)|
\leq \frac{e^K}{c_*}E\{g_r(X)\},
\qquad d(\beta,\beta')\leq r.
\label{eq:app-population-log-bound}
\end{equation}
Taking expectations in \eqref{eq:population-criterion} therefore gives
\[
|\mathcal L(\beta)-\mathcal L(\beta')|
\leq\left(1+\frac{e^K}{c_*}\right)E\{g_r(X)\},
\qquad d(\beta,\beta')\leq r,
\]
which proves continuity of the population log partial likelihood
$\mathcal L(\beta)$ in \eqref{eq:population-criterion}.

To identify the maximizer of the population log partial likelihood
$\mathcal L(\beta)$, define
\[
Q_t(dx)=\frac{\pi(t,x)e^{f_0(x)}}{s_{\beta_0}(t)}\,P_X(dx),
\qquad 0\leq t\leq\tau.
\]
We have $Q_t(\mathcal M)=1$, and $\pi(t,x)>0$ implies
$Q_t(A)=0$ if and only if $P_X(A)=0$ for every Borel set $A$.
Moreover,
\[
\frac{s_\beta(t)}{s_{\beta_0}(t)}
=\int_{\mathcal M}e^{q_{\mu_0}(x,\beta)-f_0(x)}\,Q_t(dx).
\]
Using \eqref{eq:app-event-measure} to evaluate
\eqref{eq:population-criterion} gives
\begin{align*}
\mathcal L(\beta)-\mathcal L(\beta_0)
={}&\int_0^\tau s_{\beta_0}(t)
\left[
\int_{\mathcal M}\{q_{\mu_0}(x,\beta)-f_0(x)\}\,Q_t(dx)
\right.\\[-2pt]
&\hspace{42mm}\left.
-\log\int_{\mathcal M}
 e^{q_{\mu_0}(x,\beta)-f_0(x)}\,Q_t(dx)
\right]dH_0(t)
\leq0.
\end{align*}
All integrands are bounded by Conditions~\ref{cond:bounded} and
\eqref{eq:app-risk-lower}, so the displayed integrals are finite.
The inequality follows from Jensen's inequality. Equality in
Jensen's inequality holds only if
$q_{\mu_0}(x,\beta)-f_0(x)$ is constant $Q_t$-almost surely.
If $\mathcal L(\beta)=\mathcal L(\beta_0)$, equality in
Jensen's inequality holds for
$dH_0$-almost every $t$. Since $H_0(\tau)>0$, it holds for at least
one such $t$. Equivalence of $Q_t$ and $P_X$ and
Condition~\ref{cond:identification} then give $\beta=\beta_0$.
Thus $\beta_0$ uniquely maximizes the population log partial
likelihood $\mathcal L(\beta)$.

We next prove
$\sup_{\beta\in\mathcal B,\,0\leq t\leq\tau}
|R_n(t;\beta,\mu_0)-s_\beta(t)|\xrightarrow{a.s}0$, where
$R_n(t;\beta,\mu_0)$ and $s_\beta(t)$ are defined in
\eqref{eq:risk-average} and \eqref{eq:population-risk}.
For a fixed $\beta$, define
\[
\nu_\beta(A)=E\left[e^{q_{\mu_0}(X,\beta)}
                         \mathbf1\{U\in A\}\right],
\qquad A\subseteq[0,\tau]\ \text{Borel}.
\]
For any $\eta>0$, a finite partition
$0=t_0<t_1<\cdots<t_m=\tau$ can be chosen so that
$\nu_\beta((t_{j-1},t_j))\leq\eta$ for every $j$.
Since $\nu_\beta([0,\tau])\leq e^K<\infty$, such a partition
can be obtained from quantiles of $\nu_\beta$, including every
$u$ with $\nu_\beta(\{u\})>\eta$ among $t_0,\ldots,t_m$.
At each $t_j$ the strong law applies to the
bounded variables
$e^{q_{\mu_0}(X_i,\beta)}\mathbf1\{U_i\geq t_j\}$ and
$e^{q_{\mu_0}(X_i,\beta)}\mathbf1\{U_i>t_j\}$.
For $t_{j-1}<t<t_j$,
\begin{align*}
R_n(t_j;\beta,\mu_0)
&\leq R_n(t;\beta,\mu_0)
\leq\frac1n\sum_{i=1}^n
e^{q_{\mu_0}(X_i,\beta)}\mathbf1\{U_i>t_{j-1}\},\\
s_\beta(t_j)&\leq s_\beta(t)
\leq E[e^{q_{\mu_0}(X,\beta)}\mathbf1\{U>t_{j-1}\}].
\end{align*}
Moreover,
\[
E[e^{q_{\mu_0}(X,\beta)}\mathbf1\{U>t_{j-1}\}]
-s_\beta(t_j)=\nu_\beta((t_{j-1},t_j))\leq\eta.
\]
The strong law at $t_0,\ldots,t_m$ gives
\[
\limsup_{n\to\infty}
\sup_{0\leq t\leq\tau}|R_n(t;\beta,\mu_0)-s_\beta(t)|
\leq\eta
\quad\text{almost surely}.
\]
Taking $\eta=1/k$ for positive integers $k$ proves convergence to
zero almost surely for each fixed $\beta$.

For a fixed $r>0$, compactness provides
$\beta_1,\ldots,\beta_m\in\mathcal B$ such that every
$\beta\in\mathcal B$ satisfies $d(\beta,\beta_j)\leq r$ for some $j$.
By \eqref{eq:app-truncated-bound},
\begin{align*}
&\sup_{\substack{\beta\in\mathcal B\\0\leq t\leq\tau}}
|R_n(t;\beta,\mu_0)-s_\beta(t)|\\
&\quad\leq
\max_{1\leq j\leq m}\sup_{0\leq t\leq\tau}
|R_n(t;\beta_j,\mu_0)-s_{\beta_j}(t)|
+e^K\left[\frac1n\sum_{i=1}^n g_r(X_i)+E\{g_r(X)\}\right].
\end{align*}
For the finitely many $\beta_j$,
\[
\max_{1\leq j\leq m}\sup_{0\leq t\leq\tau}
|R_n(t;\beta_j,\mu_0)-s_{\beta_j}(t)|\xrightarrow{a.s}0.
\]
The strong law also gives
$n^{-1}\sum_{i=1}^n g_r(X_i)\xrightarrow{a.s}E\{g_r(X)\}$.
Taking $r=1/k$ and then $k\to\infty$ yields
\begin{equation}
\sup_{\substack{\beta\in\mathcal B\\0\leq t\leq\tau}}
|R_n(t;\beta,\mu_0)-s_\beta(t)|\xrightarrow{a.s}0.
\label{eq:app-risk-convergence}
\end{equation}
It follows from \eqref{eq:app-risk-lower} that, almost surely,
$R_n(t;\beta,\mu_0)\geq c_*/2$ for all $t$ and $\beta$ once $n$
is sufficiently large. Hence
\begin{align}
&\sup_{\substack{\beta\in\mathcal B\\0\leq t\leq\tau}}
|\log R_n(t;\beta,\mu_0)-\log s_\beta(t)|\nonumber\\
&\qquad\leq
\frac{2}{c_*}
\sup_{\substack{\beta\in\mathcal B\\0\leq t\leq\tau}}
|R_n(t;\beta,\mu_0)-s_\beta(t)|
\xrightarrow{a.s}0.
\label{eq:app-log-risk-convergence}
\end{align}

For each of the finitely many points $\beta_j$, the strong law also
gives
\[
\frac1n\sum_{i=1}^n\delta_i
\{q_{\mu_0}(X_i,\beta_j)-\log s_{\beta_j}(U_i)\}
-\mathcal L(\beta_j)\xrightarrow{a.s}0.
\]
Since $\delta_i=1$ implies $0<U_i\leq\tau$ almost surely,
$\mathbf1\{0<U_i\leq\tau\}$ in \eqref{eq:population-criterion}
can be omitted from the sample expression.
By \eqref{eq:app-risk-lower} and Condition~\ref{cond:bounded},
\[
|\delta_i\{q_{\mu_0}(X_i,\beta_j)-\log s_{\beta_j}(U_i)\}|
\leq K+\max\{|\log c_*|,K\}.
\]
Applying
\eqref{eq:app-truncated-bound} and
\eqref{eq:app-population-log-bound} whenever
$d(\beta,\beta_j)\leq r$ gives
\begin{align}
&\sup_{\beta\in\mathcal B}
\left|\frac1n\sum_{i=1}^n\delta_i
\{q_{\mu_0}(X_i,\beta)-\log s_\beta(U_i)\}
-\mathcal L(\beta)\right|\nonumber\\
&\quad\leq
\max_{1\leq j\leq m}
\left|\frac1n\sum_{i=1}^n\delta_i
\{q_{\mu_0}(X_i,\beta_j)-\log s_{\beta_j}(U_i)\}
-\mathcal L(\beta_j)\right|\nonumber\\
&\qquad+
\frac1n\sum_{i=1}^n g_r(X_i)
+\left(1+\frac{2e^K}{c_*}\right)E\{g_r(X)\}.
\label{eq:app-empirical-mean-bound}
\end{align}
Taking the almost sure limit superior in $n$, and then letting
$r\downarrow0$ through $r=1/k$, gives
\[
\sup_{\beta\in\mathcal B}
\left|\frac1n\sum_{i=1}^n\delta_i
\{q_{\mu_0}(X_i,\beta)-\log s_\beta(U_i)\}
-\mathcal L(\beta)\right|\xrightarrow{a.s}0.
\]
Combining this convergence with
\eqref{eq:app-log-risk-convergence} proves
\begin{equation}
\sup_{\beta\in\mathcal B}
|\ell_n(\beta;\mu_0)-\mathcal L(\beta)|\xrightarrow{a.s}0.
\label{eq:app-likelihood-convergence}
\end{equation}
The suprema in \eqref{eq:app-risk-convergence},
\eqref{eq:app-log-risk-convergence},
\eqref{eq:app-empirical-mean-bound} and
\eqref{eq:app-likelihood-convergence} are measurable:
continuity in $\beta$
allows restriction to a countable dense subset of $\mathcal B$,
and left continuity in $t>0$ allows restriction to a countable
dense time set together with the endpoints.

For any $\varepsilon>0$ such that
$\{\beta\in\mathcal B:d(\beta,\beta_0)\geq\varepsilon\}$ is nonempty,
compactness of $\mathcal B$ and continuity of the population log partial likelihood
$\mathcal L(\beta)$, together with its unique maximizer $\beta_0$, give
\[
\sup_{\substack{\beta\in\mathcal B\\d(\beta,\beta_0)\geq\varepsilon}}
\mathcal L(\beta)<\mathcal L(\beta_0).
\]
Since the regression parameter estimator $\widehat\beta_n(\mu_0)$
in \eqref{eq:beta-estimator} maximizes the log partial likelihood
function $\ell_n(\beta;\mu_0)$,
\[
0\leq\mathcal L(\beta_0)-\mathcal L\{\widehat\beta_n(\mu_0)\}
\leq 2\sup_{\beta\in\mathcal B}
|\ell_n(\beta;\mu_0)-\mathcal L(\beta)|
\xrightarrow{a.s}0.
\]
Therefore $d\{\widehat\beta_n(\mu_0),\beta_0\}<\varepsilon$
eventually almost surely. Taking $\varepsilon=1/k$ gives
$d\{\widehat\beta_n(\mu_0),\beta_0\}\xrightarrow{a.s}0$.
If $\mathcal B$ is finite with more than one point, then
\[
\min_{\beta\in\mathcal B\setminus\{\beta_0\}}
\{\mathcal L(\beta_0)-\mathcal L(\beta)\}>0.
\]
Together with \eqref{eq:app-likelihood-convergence}, this implies
$\ell_n(\beta_0;\mu_0)>\ell_n(\beta;\mu_0)$ for every
$\beta\neq\beta_0$ eventually almost surely. Thus
$\widehat\beta_n(\mu_0)$ is eventually the unique maximizer of
the log partial likelihood function $\ell_n(\beta;\mu_0)$
when $\mathcal B$ is finite.

Finally, we verify that the log partial likelihood function
$\ell_n(\beta;\mu_0)$ in \eqref{eq:normalized-likelihood} is
Lipschitz in $\beta$, as asserted in Section~\ref{subsec:estimation}.
For every $i$ and $\beta\in\mathcal B$,
$R_n(U_i;\beta,\mu_0)\geq n^{-1}e^{q_{\mu_0}(X_i,\beta)}>0$.
The definition in \eqref{eq:risk-average} gives
\begin{align*}
\min_{j:U_j\geq U_i}
e^{q_{\mu_0}(X_j,\beta)-q_{\mu_0}(X_j,\beta')}
&\leq\frac{R_n(U_i;\beta,\mu_0)}{R_n(U_i;\beta',\mu_0)}\\
&\leq\max_{j:U_j\geq U_i}
e^{q_{\mu_0}(X_j,\beta)-q_{\mu_0}(X_j,\beta')}.
\end{align*}
Taking logarithms and using \eqref{eq:app-distance-bound} gives
\[
|\log R_n(U_i;\beta,\mu_0)-\log R_n(U_i;\beta',\mu_0)|
\leq
\left\{\max_{1\leq j\leq n}d(X_j,\mu_0)+2D_{\mathcal B}\right\}
d(\beta,\beta').
\]
Substitution into \eqref{eq:normalized-likelihood} gives
\begin{equation}
|\ell_n(\beta;\mu_0)-\ell_n(\beta';\mu_0)|
\leq
2\left\{\max_{1\leq i\leq n}d(X_i,\mu_0)+2D_{\mathcal B}\right\}
d(\beta,\beta').
\label{eq:app-sample-lipschitz}
\end{equation}
\hfill$\square$

\section{Proof of Corollary~\ref{cor:recovery}}
\label{app:recovery}

\ProofHeading
Since $\beta_0$ is isolated in $\mathcal B$, some $\rho>0$ satisfies
$d(\beta,\beta_0)\geq\rho$ for every
$\beta\in\mathcal B\setminus\{\beta_0\}$. Theorem~\ref{thm:consistency}
implies $d\{\widehat\beta_n(\mu_0),\beta_0\}<\rho$ eventually almost
surely, and therefore
$\widehat\beta_n(\mu_0)=\beta_0$ eventually almost surely.
In particular, $\operatorname{pr}\{\widehat\beta_n(\mu_0)=\beta_0\}\to1$.

For every $\varepsilon>0$, fixed $x\in\mathcal M$, and deterministic
real sequence $\{a_j\}_{j=1}^\infty$,
\begin{align*}
\operatorname{pr}\left(|a_n|d\{\widehat\beta_n(\mu_0),\beta_0\}>\varepsilon\right)
&\leq\operatorname{pr}\{\widehat\beta_n(\mu_0)\neq\beta_0\}\to0,\\
\operatorname{pr}\left(\left|a_n\{q_{\mu_0}(x,\widehat\beta_n(\mu_0))
                  -q_{\mu_0}(x,\beta_0)\}\right|>\varepsilon\right)
&\leq\operatorname{pr}\{\widehat\beta_n(\mu_0)\neq\beta_0\}\to0.
\end{align*}
These inequalities prove both convergence assertions.
\hfill$\square$

\section{Proof of Theorem~\ref{thm:curves}}
\label{app:curves}

\ProofHeading
For $0\leq t\leq\tau$, define
\[
Y_i(t)=\mathbf1\{U_i\geq t\},\qquad
N_i(t)=\delta_i\mathbf1\{U_i\leq t\},\qquad
M_i(t)=N_i(t)-\int_0^tY_i(u)e^{f_0(X_i)}\,dH_0(u).
\]
For $0\leq t\leq\tau$, define
\[
\mathcal F_{n,t}
=\bigcap_{v>t}
\overline{\sigma\left\{
X_i,N_i(u),(1-\delta_i)\mathbf1\{U_i\leq u\}:
1\leq i\leq n,\ 0\leq u\leq v\wedge\tau
\right\}},
\]
where the overline denotes completion under the distribution of
the observed sample.
Conditional independence of $T$ and $C$ given $X$ and
\eqref{eq:app-event-measure} give, for $0\leq s\leq t\leq\tau$,
\begin{align*}
E\{M_i(t)\mid\mathcal F_{n,s}\}&=M_i(s),\\
E\{M_i(t)^2\}&\leq\{1+e^KH_0(\tau)\}^2<\infty.
\end{align*}
Define
\[
\langle M_i\rangle(t)
=\int_0^tY_i(u)e^{f_0(X_i)}\,dH_0(u).
\]
Then \citep{FlemingHarrington2013}
\[
E\{M_i(t)^2-\langle M_i\rangle(t)\mid\mathcal F_{n,s}\}
=M_i(s)^2-\langle M_i\rangle(s).
\]
Since $T_1,\ldots,T_n$ are independent and continuous,
$N_i$ and $N_j$ have no simultaneous jumps almost surely for $i\neq j$.
Consequently, $\langle M_i,M_j\rangle=0$ for $i\neq j$.

With $c_*$ from \eqref{eq:app-risk-lower}, define
\[
b_n(u)=
\begin{cases}
\{R_n(u;\beta_0,\mu_0)\}^{-1},
   &R_n(u;\beta_0,\mu_0)\geq c_*/2,\\
0,&R_n(u;\beta_0,\mu_0)<c_*/2,
\end{cases}
\]
and
\[
Z_n(t)=\frac1{n^{1/2}}\sum_{i=1}^n\int_0^t b_n(u)\,dM_i(u).
\]
Since $R_n(u;\beta_0,\mu_0)$ is adapted to $\mathcal F_{n,u}$
and left-continuous, $b_n$ is predictable with respect to
$\{\mathcal F_{n,u}\}_{0\leq u\leq\tau}$.
Moreover, $|b_n(u)|\leq2/c_*$, so
\[
E\{Z_n(t)\mid\mathcal F_{n,s}\}=Z_n(s),\qquad
E\{Z_n(t)^2\}<\infty,\qquad 0\leq s\leq t\leq\tau.
\]
Using $\langle M_i,M_j\rangle=0$ for $i\neq j$ gives
\begin{equation*}
\langle Z_n\rangle(t)
=\int_0^t b_n(u)^2R_n(u;\beta_0,\mu_0)\,dH_0(u).
\end{equation*}
Let
\[
G_n=\left\{\inf_{0\leq u\leq\tau}
                    R_n(u;\beta_0,\mu_0)\geq c_*/2\right\}.
\]
Equations~\eqref{eq:app-risk-lower} and
\eqref{eq:app-risk-convergence} imply that $G_n$ holds eventually
almost surely. On $G_n$,
\begin{align*}
\sup_{0\leq t\leq\tau}|\langle Z_n\rangle(t)-A_0(t)|
&\leq H_0(\tau)\sup_{0\leq u\leq\tau}
\left|\frac1{R_n(u;\beta_0,\mu_0)}
             -\frac1{s_{\beta_0}(u)}\right|\\
&\leq \frac{2H_0(\tau)}{c_*^2}
\sup_{0\leq u\leq\tau}
|R_n(u;\beta_0,\mu_0)-s_{\beta_0}(u)|.
\end{align*}
By \eqref{eq:app-risk-convergence},
$\sup_{0\leq t\leq\tau}|\langle Z_n\rangle(t)-A_0(t)|
\xrightarrow{a.s}0$.
The function $A_0(t)$ in \eqref{eq:variance-time} is continuous
because the true cumulative baseline hazard function $H_0(t)$
is absolutely continuous and
$s_{\beta_0}(t)\geq c_*$. Moreover,
\[
\sup_{0<t\leq\tau}|Z_n(t)-Z_n(t-)|
\leq\frac{2}{c_*n^{1/2}}\longrightarrow0.
\]
For every $\varepsilon>0$,
$|Z_n(t)-Z_n(t-)|\leq\varepsilon$ for all $t\in(0,\tau]$
once $n$ is sufficiently large. This verifies the martingale
Lindeberg condition. The martingale functional central limit theorem
\citep{Rebolledo1980} now gives
\begin{equation}
Z_n\xrightarrow{d}W,\qquad W(t)=B\{A_0(t)\},
\label{eq:app-martingale-limit}
\end{equation}
in $D([0,\tau],\mathbb R)$ with the $J_1$ topology.

On $G_n\cap\{\widehat\beta_n(\mu_0)=\beta_0\}$, the definition of
$M_i$ and \eqref{eq:breslow} give, simultaneously for all $t$,
\begin{align}
Z_n(t)
&=\frac1{n^{1/2}}\sum_{i=1}^n
       \int_0^t\frac{dN_i(u)}{R_n(u;\beta_0,\mu_0)}
 -n^{1/2}\int_0^t
       \frac{R_n(u;\beta_0,\mu_0)}{R_n(u;\beta_0,\mu_0)}\,dH_0(u)
\nonumber\\
&=n^{1/2}\{\widehat H_{0,n}(t;\mu_0)-H_0(t)\}.
\label{eq:app-breslow-martingale}
\end{align}
By Corollary~\ref{cor:recovery} and $\operatorname{pr}(G_n)\to1$,
$\operatorname{pr}\{G_n\cap\{\widehat\beta_n(\mu_0)=\beta_0\}\}\to1$.
Hence \eqref{eq:app-martingale-limit} and
\eqref{eq:app-breslow-martingale} imply
\[
n^{1/2}\{\widehat H_{0,n}(\cdot;\mu_0)-H_0(\cdot)\}
\xrightarrow{d}W
\quad\text{in }D([0,\tau],\mathbb R).
\]
Since $W(t)=B\{A_0(t)\}$ has continuous paths, applying the
continuous mapping theorem to $\Vert\cdot\Vert_\infty$ gives
\[
\Vert\widehat H_{0,n}(\cdot;\mu_0)-H_0\Vert_\infty
=O_p(n^{-1/2}).
\]

Fix $x\in\mathcal M$. On $\{\widehat\beta_n(\mu_0)=\beta_0\}$,
\begin{equation}
\widehat H_n(t\mid x;\mu_0)-H_0(t\mid x)
=e^{f_0(x)}\{\widehat H_{0,n}(t;\mu_0)-H_0(t)\}
\quad\text{for all }t.
\label{eq:app-conditional-difference}
\end{equation}
It follows that
$\Vert\widehat H_n(\cdot\mid x;\mu_0)-H_0(\cdot\mid x)\Vert_\infty
=O_p(n^{-1/2})$. For nonnegative $u$ and $v$, Taylor's theorem
gives
$|e^{-u}-e^{-v}+e^{-v}(u-v)|\leq(u-v)^2/2$.
Applying this inequality at
$u=\widehat H_n(t\mid x;\mu_0)$ and $v=H_0(t\mid x)$ yields
\begin{align}
&\sup_{0\leq t\leq\tau}
\left|n^{1/2}\{\widehat S_n(t\mid x;\mu_0)-S_0(t\mid x)\}
+S_0(t\mid x)n^{1/2}\{\widehat H_n(t\mid x;\mu_0)-H_0(t\mid x)\}
\right|\nonumber\\*
&\qquad\leq\frac{n^{1/2}}{2}
\Vert\widehat H_n(\cdot\mid x;\mu_0)-H_0(\cdot\mid x)\Vert_\infty^2
=o_p(1).
\label{eq:app-survival-expansion}
\end{align}
Also, $|e^{-u}-e^{-v}|\leq|u-v|$ for $u,v\geq0$ gives
\[
\Vert\widehat S_n(\cdot\mid x;\mu_0)-S_0(\cdot\mid x)\Vert_\infty
\leq
\Vert\widehat H_n(\cdot\mid x;\mu_0)-H_0(\cdot\mid x)\Vert_\infty
\xrightarrow{p}0.
\]
Combining \eqref{eq:app-martingale-limit},
\eqref{eq:app-breslow-martingale},
\eqref{eq:app-conditional-difference} and
\eqref{eq:app-survival-expansion} proves
\eqref{eq:joint-process-limit}. Multiplication by the true conditional
survival function $S_0(t\mid x)$, which is deterministic and continuous,
is continuous at a continuous
limit in the $J_1$ topology, which gives the claimed joint
convergence in $D([0,\tau],\mathbb R^3)$.

Finally, since $A_0$ is nondecreasing,
\[
\operatorname{cov}\{W(s),W(t)\}
=\min\{A_0(s),A_0(t)\}=A_0(s\wedge t).
\]
Multiplying by $v_x(s)$ and $v_x(t)^\top$ gives the covariance
matrix function $K_x(s,t)$ in \eqref{eq:limiting-covariance}.
The diagonal entries of $K_x(t,t)/n$ give the asymptotic variances
of $\widehat H_{0,n}(t;\mu_0)$, $\widehat H_n(t\mid x;\mu_0)$
and $\widehat S_n(t\mid x;\mu_0)$.
\hfill$\square$

\section{Proof of Theorem~\ref{thm:estimated-anchor}}
\label{app:estimated-anchor}

\ProofHeading
Since $\mathcal M$ is finite,
$\max_{x,a\in\mathcal M}d^2(x,a)<\infty$.
The strong law applied to
$F_n(a)=n^{-1}\sum_{i=1}^n d^2(X_i,a)$ in
\eqref{eq:estimated-anchor} gives
\begin{equation*}
\max_{a\in\mathcal M}|F_n(a)-F(a)|\xrightarrow{a.s}0.
\end{equation*}
If $\mathcal M\setminus\{\mu_0\}$ is nonempty,
$\arg\min_{a\in\mathcal M}F(a)=\{\mu_0\}$ and finiteness
of $\mathcal M$ imply
\[
\min_{a\in\mathcal M\setminus\{\mu_0\}}\{F(a)-F(\mu_0)\}>0.
\]
Since $F_n(\widehat\mu_n)\leq F_n(\mu_0)$,
\[
0\leq F(\widehat\mu_n)-F(\mu_0)
\leq2\max_{a\in\mathcal M}|F_n(a)-F(a)|\xrightarrow{a.s}0.
\]
Since
$\min_{a\in\mathcal M\setminus\{\mu_0\}}\{F(a)-F(\mu_0)\}>0$,
we obtain $\widehat\mu_n=\mu_0$ eventually almost surely. If
$\mathcal M=\{\mu_0\}$, this equality holds for every $n$.

On $\{\widehat\mu_n=\mu_0\}$, the log partial likelihood function
in \eqref{eq:normalized-likelihood} satisfies
$\ell_n(\beta;\widehat\mu_n)=\ell_n(\beta;\mu_0)$ for
every $\beta\in\mathcal B$. Since $\mathcal B$ is finite,
the last part of the proof of Theorem~\ref{thm:consistency} shows
that $\beta_0$ is the unique maximizer of both
$\ell_n(\beta;\widehat\mu_n)$ and $\ell_n(\beta;\mu_0)$
eventually almost surely.
When $\mathcal B=\{\beta_0\}$, this statement holds for every $n$.
Define
\begin{equation}
\mathcal E_n=
\{\widehat\mu_n=\mu_0,\ 
  \widehat\beta_n(\widehat\mu_n)=\beta_0\}
\label{eq:app-joint-event}
\end{equation}
$\mathcal E_n$ holds eventually almost surely, and
$\operatorname{pr}(\mathcal E_n)\to1$.
In particular,
\begin{align*}
\operatorname{pr}\{d(\widehat\mu_n,\mu_0)>\varepsilon\}
&\leq\operatorname{pr}(\mathcal E_n^c)\to0,\\
\operatorname{pr}\{d(\widehat\beta_n(\widehat\mu_n),\beta_0)>\varepsilon\}
&\leq\operatorname{pr}(\mathcal E_n^c)\to0
\end{align*}
for every $\varepsilon>0$.

On $\mathcal E_n$, both
$d\{\widehat\beta_n(\widehat\mu_n),\beta_0\}$ and
$q_{\widehat\mu_n}\{x,\widehat\beta_n(\widehat\mu_n)\}
 -q_{\mu_0}(x,\beta_0)$ equal zero. For every deterministic
$a_n$ and $\varepsilon>0$,
\begin{align*}
\operatorname{pr}\left\{|a_n|d\{\widehat\beta_n(\widehat\mu_n),\beta_0\}
                         >\varepsilon\right\}
&\leq\operatorname{pr}(\mathcal E_n^c)\to0,\\
\operatorname{pr}\left[\left|a_n\left\{
q_{\widehat\mu_n}(x,\widehat\beta_n(\widehat\mu_n))
             -q_{\mu_0}(x,\beta_0)\right\}\right|>\varepsilon\right]
&\leq\operatorname{pr}(\mathcal E_n^c)\to0.
\end{align*}
This proves the conclusions of Corollary~\ref{cor:recovery}
with $\mu_0$ replaced by $\widehat\mu_n$.

Furthermore, on
$\mathcal E_n\cap\{\widehat\beta_n(\mu_0)=\beta_0\}$,
\begin{align*}
\widehat H_{0,n}(t;\widehat\mu_n)&=\widehat H_{0,n}(t;\mu_0),\\
\widehat H_n(t\mid x;\widehat\mu_n)&=\widehat H_n(t\mid x;\mu_0),\\
\widehat S_n(t\mid x;\widehat\mu_n)&=\widehat S_n(t\mid x;\mu_0)
\end{align*}
for every $t\in[0,\tau]$. By \eqref{eq:app-joint-event} and
Corollary~\ref{cor:recovery},
$\operatorname{pr}\{\mathcal E_n\cap\{\widehat\beta_n(\mu_0)=\beta_0\}\}\to1$.
Consequently,
\begin{align*}
n^{1/2}\big[&
\Vert\widehat H_{0,n}(\cdot;\widehat\mu_n)
              -\widehat H_{0,n}(\cdot;\mu_0)\Vert_\infty\\
&+\Vert\widehat H_n(\cdot\mid x;\widehat\mu_n)
              -\widehat H_n(\cdot\mid x;\mu_0)\Vert_\infty\\
&+\Vert\widehat S_n(\cdot\mid x;\widehat\mu_n)
              -\widehat S_n(\cdot\mid x;\mu_0)\Vert_\infty
\big]\xrightarrow{p}0.
\end{align*}
Therefore the conclusions of Theorem~\ref{thm:curves} hold
with $\mu_0$ replaced by $\widehat\mu_n$ and with the same
covariance matrix function $K_x(s,t)$ in
\eqref{eq:limiting-covariance}.
\hfill$\square$

\section{Proof of Theorem~\ref{thm:covariance}}
\label{app:covariance}

\ProofHeading
Retain $N_i,M_i,b_n,Z_n,G_n$ and $\mathcal F_{n,t}$ from the proof of
Theorem~\ref{thm:curves}. Since $N_i$ and $N_j$ have no
simultaneous jumps for $i\neq j$, define
\[
[Z_n](t):=\sum_{0<u\leq t}\{Z_n(u)-Z_n(u-)\}^2
=\frac1n\sum_{i=1}^n\int_0^t b_n(u)^2\,dN_i(u).
\]
On $G_n\cap\mathcal E_n$, $\widehat A_n(t)$ in
\eqref{eq:variance-estimator} gives
$\widehat A_n(t)=[Z_n](t)$ for every $t$.
To bound $[Z_n](t)-\langle Z_n\rangle(t)$, define
\[
V_n(t)=\frac1n\sum_{i=1}^n\int_0^t b_n(u)^2\,dM_i(u)
      =[Z_n](t)-\langle Z_n\rangle(t).
\]
Since $E\{M_i(t)\mid\mathcal F_{n,s}\}=M_i(s)$,
$E\{M_i(t)^2\}<\infty$ and $|b_n(u)|\leq2/c_*$,
\[
E\{V_n(t)\mid\mathcal F_{n,s}\}=V_n(s),\qquad
E\{V_n(t)^2\}<\infty,\qquad 0\leq s\leq t\leq\tau.
\]
Using $\langle M_i,M_j\rangle=0$ for $i\neq j$ gives
\begin{align*}
\langle V_n\rangle(\tau)
&=\frac1n\int_0^\tau
     b_n(u)^4R_n(u;\beta_0,\mu_0)\,dH_0(u)\\*
&\leq\frac{8H_0(\tau)}{nc_*^3}.
\end{align*}
Indeed,
\[
b_n(u)^4R_n(u;\beta_0,\mu_0)=
\begin{cases}
\{R_n(u;\beta_0,\mu_0)\}^{-3},
  &R_n(u;\beta_0,\mu_0)\geq c_*/2,\\
0,&R_n(u;\beta_0,\mu_0)<c_*/2
\end{cases}
\ \leq\frac{8}{c_*^3}.
\]
Applying Doob's inequality to $V_n$ gives
\[
E\left\{\sup_{0\leq t\leq\tau}|V_n(t)|^2\right\}
\leq4E\{\langle V_n\rangle(\tau)\}
\leq\frac{32H_0(\tau)}{nc_*^3}\longrightarrow0.
\]
The proof of Theorem~\ref{thm:curves} showed
$\sup_t|\langle Z_n\rangle(t)-A_0(t)|\to0$ almost surely.
Hence
\[
\Vert[Z_n]-A_0\Vert_\infty
\leq\Vert V_n\Vert_\infty+
       \Vert\langle Z_n\rangle-A_0\Vert_\infty
\xrightarrow{p}0.
\]
Since $\operatorname{pr}(G_n\cap\mathcal E_n)\to1$ and
$\widehat A_n(t)=[Z_n](t)$ for all $t$ on $G_n\cap\mathcal E_n$,
it follows that
$\Vert\widehat A_n-A_0\Vert_\infty\xrightarrow{p}0$.

Fix $x\in\mathcal M$. On $\mathcal E_n$,
$\widehat f_n(x)=f_0(x)$, so
$e^{\widehat f_n(x)}\xrightarrow{p}e^{f_0(x)}$.
Theorems~\ref{thm:curves} and \ref{thm:estimated-anchor} give
\[
\Vert\widehat S_n(\cdot\mid x;\widehat\mu_n)
                     -S_0(\cdot\mid x)\Vert_\infty\xrightarrow{p}0.
\]
Therefore,
\begin{align*}
&\sup_{0\leq t\leq\tau}
\left|\widehat S_n(t\mid x;\widehat\mu_n)e^{\widehat f_n(x)}
             -S_0(t\mid x)e^{f_0(x)}\right|\\
&\qquad\leq
e^{\widehat f_n(x)}
\Vert\widehat S_n(\cdot\mid x;\widehat\mu_n)-S_0(\cdot\mid x)
   \Vert_\infty
+|e^{\widehat f_n(x)}-e^{f_0(x)}|
\xrightarrow{p}0.
\end{align*}
Thus $\sup_t\Vert\widehat v_{x,n}(t)-v_x(t)\Vert\to0$ in
probability and $\sup_t\Vert\widehat v_{x,n}(t)\Vert=O_p(1)$.
The identity
\begin{align*}
&\widehat v_{x,n}(s)\widehat v_{x,n}(t)^\top-v_x(s)v_x(t)^\top\\
&\quad=
\{\widehat v_{x,n}(s)-v_x(s)\}\widehat v_{x,n}(t)^\top
+v_x(s)\{\widehat v_{x,n}(t)-v_x(t)\}^\top
\end{align*}
and the $L_2$ operator norm $\Vert\cdot\Vert$ for matrices give
\begin{align*}
&\sup_{s,t\in[0,\tau]}
\Vert\widehat K_{x,n}(s,t)-K_x(s,t)\Vert\\
&\quad\leq
\Vert\widehat A_n-A_0\Vert_\infty
      \left\{\sup_{0\leq t\leq\tau}\Vert\widehat v_{x,n}(t)\Vert\right\}^2\\
&\qquad+
A_0(\tau)
\sup_{0\leq t\leq\tau}\Vert\widehat v_{x,n}(t)-v_x(t)\Vert
\left\{\sup_{0\leq t\leq\tau}\Vert\widehat v_{x,n}(t)\Vert
      +\sup_{0\leq t\leq\tau}\Vert v_x(t)\Vert\right\}
\xrightarrow{p}0.
\end{align*}
This proves both conclusions.
\hfill$\square$

\section{Proof of Theorem~\ref{thm:pointwise}}
\label{app:pointwise}

\ProofHeading
Fix $x\in\mathcal M$ and $t\in(0,\tau]$ with $A_0(t)>0$.
Theorems~\ref{thm:curves}, \ref{thm:estimated-anchor} and
\ref{thm:covariance} give
\[
n^{1/2}\{\widehat H_{0,n}(t;\widehat\mu_n)-H_0(t)\}
\xrightarrow{d}N\{0,A_0(t)\},
\qquad
\widehat A_n(t)\xrightarrow{p}A_0(t)>0.
\]
Consequently $\operatorname{pr}\{\widehat A_n(t)=0\}\to0$, and Slutsky's
theorem yields
\begin{equation}
\frac{n^{1/2}\{\widehat H_{0,n}(t;\widehat\mu_n)-H_0(t)\}}
     {\{\widehat A_n(t)\}^{1/2}}
\xrightarrow{d}N(0,1),
\label{eq:app-pointwise-normal}
\end{equation}
where the fraction is defined to be zero if $\widehat A_n(t)=0$.

For the confidence intervals in \eqref{eq:baseline-ci}--%
\eqref{eq:survival-ci}, define
\begin{align*}
E_{0,n}(t)&=\{H_0(t)\in[L_{0,n}(t),U_{0,n}(t)]\},\\
E_{H,n}(t,x)&=\{H_0(t\mid x)
                  \in[L_{H,n}(t\mid x),U_{H,n}(t\mid x)]\},\\
E_{S,n}(t,x)&=\{S_0(t\mid x)
                  \in[L_{S,n}(t\mid x),U_{S,n}(t\mid x)]\}.
\end{align*}
Since $H_0(t)\geq0$,
\[
E_{0,n}(t)
=\{|\widehat H_{0,n}(t;\widehat\mu_n)-H_0(t)|\leq c_{n,t}\}.
\]
On $\{\widehat A_n(t)>0\}$,
\[
E_{0,n}(t)=
\left\{\frac{n^{1/2}|\widehat H_{0,n}(t;\widehat\mu_n)-H_0(t)|}
                  {\{\widehat A_n(t)\}^{1/2}}\leq z_{1-\alpha/2}\right\}.
\]
The standard normal distribution is continuous at
$\pm z_{1-\alpha/2}$, and $\operatorname{pr}\{\widehat A_n(t)=0\}\to0$.
Equation~\eqref{eq:app-pointwise-normal} therefore gives
$\operatorname{pr}\{E_{0,n}(t)\}\to1-\alpha$.

On $\mathcal E_n$ from \eqref{eq:app-joint-event},
$\widehat f_n(x)=f_0(x)$, and
\begin{align*}
\mathcal E_n\cap E_{H,n}(t,x)
&=\mathcal E_n\cap
\{e^{f_0(x)}H_0(t)
       \in e^{f_0(x)}[L_{0,n}(t),U_{0,n}(t)]\}\\
&=\mathcal E_n\cap E_{0,n}(t).
\end{align*}
Moreover, strict monotonicity of $u\mapsto e^{-u}$ gives
$E_{S,n}(t,x)=E_{H,n}(t,x)$ for every sample. Thus
\begin{align*}
|\operatorname{pr}\{E_{H,n}(t,x)\}-\operatorname{pr}\{E_{0,n}(t)\}|
&\leq\operatorname{pr}(\mathcal E_n^c)\to0,\\
|\operatorname{pr}\{E_{0,n}(t)\cap E_{H,n}(t,x)\cap E_{S,n}(t,x)\}
           -\operatorname{pr}\{E_{0,n}(t)\}|
&\leq\operatorname{pr}(\mathcal E_n^c)\to0.
\end{align*}
Together with $\operatorname{pr}\{E_{0,n}(t)\}\to1-\alpha$ and
$E_{S,n}(t,x)=E_{H,n}(t,x)$, these bounds prove
Theorem~\ref{thm:pointwise}.
\hfill$\square$

\section{Proof of Theorem~\ref{thm:bands}}
\label{app:bands}

\ProofHeading
By \eqref{eq:app-risk-lower} and Condition~\ref{cond:followup},
\[
0<e^{-K}H_0(\tau)\leq A_0(\tau)
\leq c_*^{-1}H_0(\tau)<\infty.
\]
The function $A_0(t)$ in \eqref{eq:variance-time} is continuous
and nondecreasing, with
$A_0(0)=0$, so $A_0([0,\tau])=[0,A_0(\tau)]$.
Theorems~\ref{thm:curves} and \ref{thm:estimated-anchor}, followed by
the continuous mapping theorem for $\Vert\cdot\Vert_\infty$ and
Theorem~\ref{thm:covariance}, imply
\begin{align}
\frac{n^{1/2}\Vert\widehat H_{0,n}(\cdot;\widehat\mu_n)-H_0
                         \Vert_\infty}
     {\{\widehat A_n(\tau)\}^{1/2}}
&\xrightarrow{d}
\frac{\sup_{0\leq t\leq\tau}|B\{A_0(t)\}|}{\{A_0(\tau)\}^{1/2}}\nonumber\\
&=\frac{\sup_{0\leq u\leq A_0(\tau)}|B(u)|}{\{A_0(\tau)\}^{1/2}}
\ \stackrel{d}{=}\ \sup_{0\leq u\leq1}|B(u)|.
\label{eq:app-supremum-limit}
\end{align}
The fraction on the left-hand side of
\eqref{eq:app-supremum-limit} is defined to be zero if
$\widehat A_n(\tau)=0$, and $\operatorname{pr}\{\widehat A_n(\tau)=0\}\to0$.
The equality of the two suprema uses
$A_0([0,\tau])=[0,A_0(\tau)]$,
and the equality in distribution follows from Brownian scaling.

For $c>0$, the distribution function of
$\sup_{0\leq u\leq1}|B(u)|$ is
\begin{equation}
\operatorname{pr}\left\{\sup_{0\leq u\leq1}|B(u)|\leq c\right\}
=\frac4\pi\sum_{k=0}^\infty\frac{(-1)^k}{2k+1}
 \exp\left\{-\frac{(2k+1)^2\pi^2}{8c^2}\right\};
\label{eq:app-brownian-distribution}
\end{equation}
see \citet{SadatsafaviPetkau2024}. The series in
\eqref{eq:app-brownian-distribution} converges uniformly
on compact subintervals of $(0,\infty)$, so
$c\mapsto\operatorname{pr}\{\sup_{0\leq u\leq1}|B(u)|\leq c\}$ is continuous
there, with limits zero as $c\downarrow0$ and one as $c\to\infty$.
Hence
\[
\operatorname{pr}\left\{\sup_{0\leq u\leq1}|B(u)|\leq c_{1-\alpha}\right\}
=1-\alpha.
\]
Applying \eqref{eq:app-supremum-limit} at $c_{1-\alpha}$ gives
\[
\operatorname{pr}\left\{
\Vert\widehat H_{0,n}(\cdot;\widehat\mu_n)-H_0\Vert_\infty
\leq\rho_{n,\alpha}\right\}\longrightarrow1-\alpha.
\]
For the simultaneous confidence bands in
\eqref{eq:baseline-band}--\eqref{eq:survival-band}, define
\begin{align*}
E_{0,n}^{*}
&=\bigcap_{t\in[0,\tau]}
\{\underline L_{0,n}(t)\leq H_0(t)\leq\overline U_{0,n}(t)\},\\
E_{H,n}^{*}(x)
&=\bigcap_{t\in[0,\tau]}
\{\underline L_{H,n}(t\mid x)\leq H_0(t\mid x)
                                      \leq\overline U_{H,n}(t\mid x)\},\\
E_{S,n}^{*}(x)
&=\bigcap_{t\in[0,\tau]}
\{\underline L_{S,n}(t\mid x)\leq S_0(t\mid x)
                                      \leq\overline U_{S,n}(t\mid x)\}.
\end{align*}
Since $H_0(t)\geq0$ for every $t$,
\[
E_{0,n}^{*}
=\{\Vert\widehat H_{0,n}(\cdot;\widehat\mu_n)-H_0\Vert_\infty
                           \leq\rho_{n,\alpha}\}.
\]
Thus $\operatorname{pr}(E_{0,n}^{*})\to1-\alpha$.

On $\mathcal E_n$, $\widehat f_n(x)=f_0(x)$, and multiplication
by the positive number $e^{f_0(x)}$ shows that, for every $t$,
\begin{align*}
&\underline L_{H,n}(t\mid x)\leq H_0(t\mid x)
                                      \leq\overline U_{H,n}(t\mid x)\\
&\qquad\Longleftrightarrow\
\underline L_{0,n}(t)\leq H_0(t)\leq\overline U_{0,n}(t).
\end{align*}
For every sample, the decreasing transformation $u\mapsto e^{-u}$
also gives
\begin{align*}
&\underline L_{S,n}(t\mid x)\leq S_0(t\mid x)
                                      \leq\overline U_{S,n}(t\mid x)\\
&\qquad\Longleftrightarrow\
\underline L_{H,n}(t\mid x)\leq H_0(t\mid x)
                                      \leq\overline U_{H,n}(t\mid x).
\end{align*}
It follows that
\[
\mathcal E_n\cap E_{H,n}^{*}(x)=\mathcal E_n\cap E_{0,n}^{*},
\qquad E_{S,n}^{*}(x)=E_{H,n}^{*}(x).
\]
Consequently,
\begin{align*}
\left|\operatorname{pr}\{E_{H,n}^{*}(x)\}-\operatorname{pr}(E_{0,n}^{*})\right|
&\leq\operatorname{pr}(\mathcal E_n^c)\to0,\\
\left|\operatorname{pr}\{E_{0,n}^{*}\cap E_{H,n}^{*}(x)\cap E_{S,n}^{*}(x)\}
        -\operatorname{pr}(E_{0,n}^{*})\right|
&\leq\operatorname{pr}(\mathcal E_n^c)\to0.
\end{align*}
Together with $\operatorname{pr}(E_{0,n}^{*})\to1-\alpha$ and
$E_{S,n}^{*}(x)=E_{H,n}^{*}(x)$, these bounds prove
Theorem~\ref{thm:bands}.
\hfill$\square$

\section{Computation by the Generalized LIPO Algorithm}
\label{app:lipo}

Throughout this subsection, we hold the observed data fixed and
assume Condition~\ref{cond:compact}. We first verify that the log
partial likelihood function $\ell_n(\beta;\mu_0)$ in
\eqref{eq:normalized-likelihood} is Lipschitz with respect to
$\beta$. Recall that
\[
D_{\mathcal B}
=\sup_{\beta\in\mathcal B}d(\beta,\mu_0)<\infty.
\]
For any $\beta,\beta'\in\mathcal B$, the triangle inequality gives
\begin{align*}
|q_{\mu_0}(X_i,\beta)-q_{\mu_0}(X_i,\beta')|
&\leq \frac12 d(\beta,\beta')
\{d(\beta,\mu_0)+d(\beta',\mu_0)
  +d(X_i,\beta)+d(X_i,\beta')\}\\
&\leq \{d(X_i,\mu_0)+2D_{\mathcal B}\}
d(\beta,\beta').
\end{align*}
Note that $R_n(U_i;\beta,\mu_0)$ is strictly positive. Moreover,
\eqref{eq:risk-average} implies
\begin{align*}
\min_{j:U_j\geq U_i}
\{q_{\mu_0}(X_j,\beta)-q_{\mu_0}(X_j,\beta')\}
&\leq
\log\frac{R_n(U_i;\beta,\mu_0)}
          {R_n(U_i;\beta',\mu_0)}\\
&\leq
\max_{j:U_j\geq U_i}
\{q_{\mu_0}(X_j,\beta)-q_{\mu_0}(X_j,\beta')\}.
\end{align*}
Consequently,
\[
\left|
\log\frac{R_n(U_i;\beta,\mu_0)}
          {R_n(U_i;\beta',\mu_0)}
\right|
\leq
\left\{\max_{1\leq j\leq n}d(X_j,\mu_0)+2D_{\mathcal B}\right\}
d(\beta,\beta').
\]
Substituting these inequalities into
\eqref{eq:normalized-likelihood} yields
\begin{align*}
|\ell_n(\beta;\mu_0)-\ell_n(\beta';\mu_0)|
&\leq \frac1n\sum_{i=1}^n\delta_i
\left[
|q_{\mu_0}(X_i,\beta)-q_{\mu_0}(X_i,\beta')|
+
\left|
\log\frac{R_n(U_i;\beta,\mu_0)}
          {R_n(U_i;\beta',\mu_0)}
\right|
\right]\\
&\leq
2\left\{\max_{1\leq i\leq n}d(X_i,\mu_0)
       +2D_{\mathcal B}\right\}d(\beta,\beta'),
\end{align*}
which proves the required Lipschitz continuity.

The same calculation applies when $\mu_0$ is replaced by
$\widehat\mu_n$, provided that $\widehat\mu_n$ exists and is held fixed
throughout the optimization. Choose a known finite number
$r_{\mathcal B}$ satisfying
\[
\sup_{\beta\in\mathcal B}d(\beta,\widehat\mu_n)
\leq r_{\mathcal B},
\]
and set
\[
\Lambda_n
=2\left\{\max_{1\leq i\leq n}d(X_i,\widehat\mu_n)
         +2r_{\mathcal B}\right\}.
\]
Then
\begin{equation}
|\ell_n(\beta;\widehat\mu_n)
 -\ell_n(\beta';\widehat\mu_n)|
\leq \Lambda_n d(\beta,\beta'),
\qquad \beta,\beta'\in\mathcal B.
\label{eq:lipo-estimated-anchor-bound}
\end{equation}
For example, if
$\mathcal B\subseteq\{\beta:d(\beta,b)\leq r\}$
for a specified $b\in\mathcal B$ and a known finite $r\geq0$,
we may take $r_{\mathcal B}=r+d(b,\widehat\mu_n)$.
For finite $\mathcal B$, we may instead calculate
$r_{\mathcal B}=\max_{\beta\in\mathcal B}d(\beta,\widehat\mu_n)$.

We apply the generalized LIPO algorithm of \citet{LinLin2025}
using \eqref{eq:lipo-estimated-anchor-bound}. Let $Q_{\mathcal B}$
be a probability distribution with support $\mathcal B$; we will discuss how to specify $Q$ later. For an integer $N\geq1$,
the computation proceeds as follows.

\begin{enumerate}
\item
Draw $\beta_{(1)}$ from $Q_{\mathcal B}$, evaluate
$\ell_n(\beta_{(1)};\widehat\mu_n)$, and set $m=1$.

\item
For $k=1,\ldots,N$, draw a candidate $\beta$ independently
from $Q_{\mathcal B}$. If
\begin{equation}
\min_{1\leq j\leq m}
\left\{
\ell_n(\beta_{(j)};\widehat\mu_n)
+\Lambda_n d(\beta,\beta_{(j)})
\right\}
\geq
\max_{1\leq j\leq m}
\ell_n(\beta_{(j)};\widehat\mu_n),
\label{eq:lipo-selection}
\end{equation}
evaluate $\ell_n(\beta;\widehat\mu_n)$, set
$\beta_{(m+1)}=\beta$, and increase $m$ by one.
Otherwise, proceed to the next draw without evaluating
$\ell_n(\beta;\widehat\mu_n)$.

\item
After the $N$ candidate draws, return
\[
\widetilde\beta_{n,N}(\widehat\mu_n)
\in
\mathop{\arg\max}_{\beta\in\{\beta_{(1)},\ldots,\beta_{(m)}\}}
\ell_n(\beta;\widehat\mu_n).
\]
For finite $\mathcal B$, if there are multiple parameter values in $\mathop{\arg\max}_{\beta\in\{\beta_{(1)},\ldots,\beta_{(m)}\}}
\ell_n(\beta;\widehat\mu_n)$, we choose the first one in a prespecified ordering of the elements in $\mathcal{B}$.
\end{enumerate}

If
$\ell_n(\beta;\widehat\mu_n)>
\max_{1\leq j\leq m}\ell_n(\beta_{(j)};\widehat\mu_n)$,
then $\beta$ satisfies \eqref{eq:lipo-selection}, and
$\ell_n(\beta;\widehat\mu_n)$ is evaluated. Indeed,
\eqref{eq:lipo-estimated-anchor-bound} implies
\[
\ell_n(\beta;\widehat\mu_n)
\leq
\min_{1\leq j\leq m}
\left\{
\ell_n(\beta_{(j)};\widehat\mu_n)
+\Lambda_n d(\beta,\beta_{(j)})
\right\}.
\]
Thus, whenever \eqref{eq:lipo-selection} fails,
$\ell_n(\beta;\widehat\mu_n)$ is strictly smaller than
$\max_{1\leq j\leq m}\ell_n(\beta_{(j)};\widehat\mu_n)$.

We now specify $Q_{\mathcal B}$. For each integer $k\geq1$,
compactness of $\mathcal B$ allows us to choose finitely many
points $b_{k,1},\ldots,b_{k,m_k}\in\mathcal B$ such that
\[
\sup_{\beta\in\mathcal B}
\min_{1\leq j\leq m_k}d(\beta,b_{k,j})<2^{-k}.
\]
Given these collections of points, define, for every Borel
set $A\subseteq\mathcal B$,
\begin{equation}
Q_{\mathcal B}(A)
=
\sum_{k=1}^{\infty}\frac{2^{-k}}{m_k}
\sum_{j=1}^{m_k}\mathbf1\{b_{k,j}\in A\}.
\label{eq:lipo-candidate-distribution}
\end{equation}
Note that the weights satisfy
\[
\sum_{k=1}^{\infty}\sum_{j=1}^{m_k}\frac{2^{-k}}{m_k}
=\sum_{k=1}^{\infty}2^{-k}
=1,
\]
implying $Q_{\mathcal{B}}$ is a probability distribution. For any $\beta\in\mathcal B$ and
$\varepsilon>0$, choose $k$ with $2^{-k}<\varepsilon$.
At least one $b_{k,j}$ then satisfies
$d(\beta,b_{k,j})<\varepsilon$, and hence
\[
Q_{\mathcal B}
\bigl(\{b\in\mathcal B:d(b,\beta)<\varepsilon\}\bigr)
\geq \frac{2^{-k}}{m_k}>0.
\]
Since $\mathcal B$ is closed, this proves
$\operatorname{supp}(Q_{\mathcal B})=\mathcal B$.
To sample from $Q_{\mathcal{B}}$ in \eqref{eq:lipo-candidate-distribution},
draw $k$ with probability $2^{-k}$, draw $j$ uniformly from
$\{1,\ldots,m_k\}$, and return $b_{k,j}$.

For finite $\mathcal B$, the simpler choice
\[
Q_{\mathcal B}(A)
=\frac{|A\cap\mathcal B|}{|\mathcal B|}
\]
also has support $\mathcal B$. 

Finally, the full-support property ensures that increasing
$N$ approximates the maximum of the log partial likelihood.
For $\varepsilon>0$, define
\[
A_\varepsilon
=
\left\{
\beta\in\mathcal B:
\ell_n(\beta;\widehat\mu_n)>
\max_{b\in\mathcal B}\ell_n(b;\widehat\mu_n)-\varepsilon
\right\}.
\]
Continuity and compactness imply that $A_\varepsilon$ is a
nonempty relatively open subset of $\mathcal B$, so
$Q_{\mathcal B}(A_\varepsilon)>0$.
If
$\max_{1\leq j\leq m}\ell_n(\beta_{(j)};\widehat\mu_n)
\leq \max_{b\in\mathcal B}\ell_n(b;\widehat\mu_n)-\varepsilon$,
then any $\beta\in A_\varepsilon$ drawn from $Q_{\mathcal B}$
satisfies \eqref{eq:lipo-selection}, and
$\ell_n(\beta;\widehat\mu_n)$ is evaluated.
Therefore, with probability taken over the independent
draws from $Q_{\mathcal B}$ and the observed data held fixed,
\[
\operatorname{pr}\left\{
\max_{\beta\in\mathcal B}\ell_n(\beta;\widehat\mu_n)
-
\ell_n\bigl(
\widetilde\beta_{n,N}(\widehat\mu_n);\widehat\mu_n
\bigr)
\geq\varepsilon
\right\}
\leq
\{1-Q_{\mathcal B}(A_\varepsilon)\}^{N}.
\]
As the algorithm proceeds from iteration $N$ to iteration $N+1$,
it retains all parameter values at which
$\ell_n(\beta;\widehat\mu_n)$ has already been evaluated. Specifically, Let $\beta$ be the candidate drawn at iteration $N+1$.
If $\beta$ satisfies \eqref{eq:lipo-selection}, then
\[
\ell_n\bigl(\widetilde\beta_{n,N+1}(\widehat\mu_n);\widehat\mu_n\bigr)
=
\max\left\{
\ell_n\bigl(\widetilde\beta_{n,N}(\widehat\mu_n);\widehat\mu_n\bigr),
\ell_n(\beta;\widehat\mu_n)
\right\}.
\]
Otherwise,
$\widetilde\beta_{n,N+1}(\widehat\mu_n)
=\widetilde\beta_{n,N}(\widehat\mu_n)$.
Consequently,
\[
\max_{\beta\in\mathcal B}\ell_n(\beta;\widehat\mu_n)
-
\ell_n\bigl(
\widetilde\beta_{n,N}(\widehat\mu_n);\widehat\mu_n
\bigr)
\]
is nonnegative and nonincreasing in $N$. And we conclude that
\[
\max_{\beta\in\mathcal B}\ell_n(\beta;\widehat\mu_n)
-
\ell_n\bigl(
\widetilde\beta_{n,N}(\widehat\mu_n);\widehat\mu_n
\bigr)
\longrightarrow0
\qquad\text{almost surely as }N\to\infty.
\]
Consequently, the log partial likelihood evaluated at
$\widetilde\beta_{n,N}(\widehat\mu_n)$ converges almost surely to its
global maximum over $\mathcal B$ as $N\to\infty$.
\clearpage
\section{Simulation Results for Scenario 2}
\label{app:simulation-s2}

Results for Scenario 2 are summarized in
Tables~\ref{tab:s2-parameters-c20}--\ref{tab:s2-bands-c80-large}
and Figs.~\ref{fig:s2-prediction-c20}--\ref{fig:s2-prediction-c80}.
Each configuration uses 2,000 replicates, as described in
Section~\ref{subsec:simulation-design}.
Scenario 2 examines the difficulty in estimating $\beta_0$ when
the population log partial likelihood in
\eqref{eq:population-criterion} takes similar values at $\beta_0$
and an alternative parameter value, making these parameter values difficult to distinguish.

Tables~\ref{tab:s2-parameters-c20}--\ref{tab:s2-parameters-c80}
show that the estimated anchor point $\widehat\mu_n$ equals its
true value $\mu_0=\{1,2,3\}$ in every replicate.
Consequently, $\widehat\beta_n(\widehat\mu_n)$ and
$\widehat\beta_n(\mu_0)$ coincide.
The proportions of replicates in which both estimators equal
$\beta_0=\{1,\ldots,6\}$ range from 0.009 to 0.962,
with mean Jaccard distances from $\beta_0$ ranging from
0.006 to 0.542 across configurations.
Larger sample sizes and lower censoring rates improve parameter
estimation. With 80\% censoring, increasing $n$ from 5,000
to 50,000 increases the proportion of correct estimates of
$\beta_0$ from 0.192 to 0.962 and decreases the mean Jaccard
distance from 0.236 to 0.006.

\input{s2-parameters}

Tables~\ref{tab:s2-inference-c20-n500}--\ref{tab:s2-inference-c80-n50000}
show the results for all three functions $H_0(t)$,
$H_0(t\mid x)$ and $S_0(t\mid x)$ across the evaluated times
and covariate values.
When both $\mu_0$ and $\beta_0$ are known, the mean estimates
are close to the true values, the mean estimated standard
errors closely match the empirical standard deviations,
and coverage probabilities range from 0.936 to 0.958.
When $\beta_0$ is estimated, the mean estimated standard
errors are smaller than the empirical standard deviations,
and coverage probabilities range from 0.643 to 0.951.
With 80\% censoring, increasing $n$ from 5,000 to 50,000
changes the coverage probabilities from 0.657--0.892
to 0.921--0.951, bringing them closer to the nominal level.
Intervals for $H_0(t)$ and $H_0(t\mid x)$ become wider at
later times, whereas the lengths of confidence intervals
for $S_0(t\mid x)$ vary with both time and the covariate value.
The results are identical under known and estimated anchor
points, indicating no additional effect of anchor estimation
on constructing confidence intervals for the three functions
in this scenario.

\begin{widepages}
\input{s2-inference}

Tables~\ref{tab:s2-bands-c20}--\ref{tab:s2-bands-c80-large}
show that, when both $\mu_0$ and $\beta_0$ are known,
the simultaneous confidence bands have coverage probabilities
of 0.944--0.957 across configurations, close to the nominal
level of 0.95.
When $\beta_0$ is estimated by
$\widehat\beta_n(\widehat\mu_n)$ or $\widehat\beta_n(\mu_0)$,
coverage probabilities range from 0.629 to 0.951.
With 80\% censoring, increasing $n$ from 5,000 to 50,000
changes the coverage probabilities from 0.666--0.789
to 0.925--0.951.
Simultaneous confidence bands of $H_0(t\mid x)$ and
$S_0(t\mid x)$ have identical coverage probabilities at each
covariate value, although their widths differ.
The results coincide under known and estimated anchor
points, indicating no additional effect of anchor estimation
on constructing simultaneous confidence bands for the
three functions in this scenario.

\newpage
\input{s2-bands}
\end{widepages}

Figures~\ref{fig:s2-prediction-c20}--\ref{fig:s2-prediction-c80}
compare survival prediction accuracy for different methods.
Across all configurations, the estimator based on our proposed
MCox model \eqref{eq:metric-cox} has smaller mean ISE than
the KNN and Gaussian-kernel estimators.
It also has smaller mean ISE than the Kaplan--Meier estimator
except when $n=500$ with 20\%, 50\%, or 80\% censoring,
and when $n=2{,}000$ with 80\% censoring.
With $n=50{,}000$ and 80\% censoring, the mean ISE values,
multiplied by $10^3$, are 0.0035 for the proposed estimator,
0.1388 for the Kaplan--Meier estimator, 0.0570 for the KNN
estimator, and 0.0581 for the Gaussian-kernel estimator.
The proposed estimator reduces mean ISE by 93.82\% relative
to the KNN estimator and 93.93\% relative to Gaussian-kernel
estimation in this configuration.
As shown in Table~\ref{tab:s2-parameters-c80},
$\widehat\mu_n=\mu_0$ and
$\widehat\beta_n(\widehat\mu_n)=\beta_0$
hold in 96.2\% of replicates in this configuration.
In these replicates, the proposed estimator uses the correct
$q_{\mu_0}(x,\beta_0)$ at every covariate value, leaving only
the cumulative baseline hazard function to be estimated
from the entire sample.
This may help explain why the proposed estimator has a smaller
mean ISE than the KNN and Gaussian-kernel estimators.

\par\addvspace{5pt}
\noindent\begin{minipage}[t]{\linewidth}
\centering
\setlength{\figwidth}{0.97\textwidth}
\includegraphics[width=0.97\textwidth]{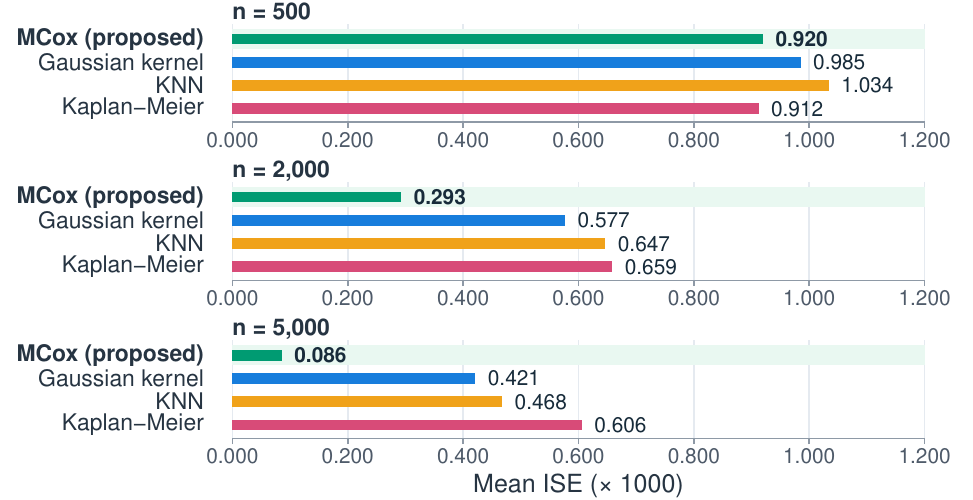}
\captionof{figure}[Mean integrated squared error in Scenario 2 with 20\% censoring]{Mean ISE multiplied by $10^3$ in Scenario 2 with 20\%
censoring for different methods, where ISE is defined in
\eqref{eq:simulation-ise}. The proposed method based on the MCox
model \eqref{eq:metric-cox} estimates both the anchor point
$\mu_0$ and the regression parameter $\beta_0$.}
\label{fig:s2-prediction-c20}
\end{minipage}
\par

\newpage
\noindent\begin{minipage}[t]{\linewidth}
\centering
\setlength{\figwidth}{0.97\textwidth}
\includegraphics[width=0.97\textwidth]{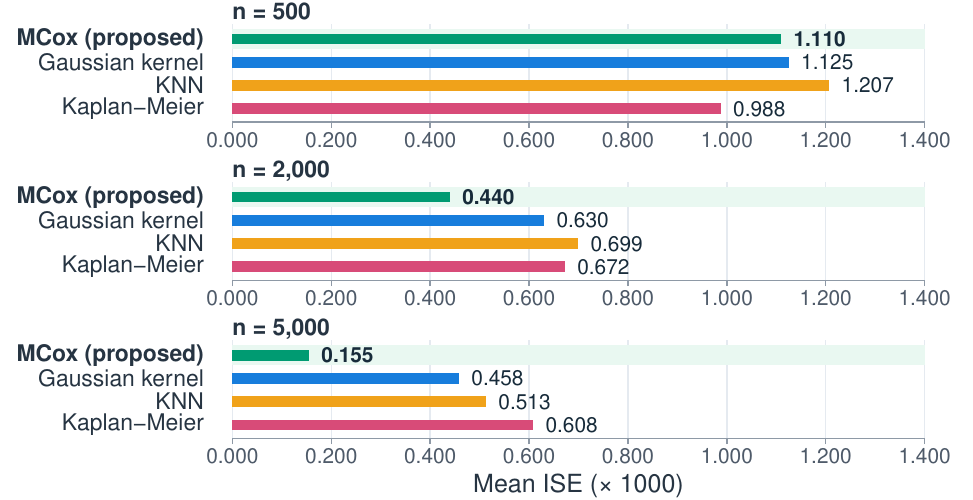}
\captionof{figure}[Mean integrated squared error in Scenario 2 with 50\% censoring]{Mean ISE multiplied by $10^3$ in Scenario 2 with 50\%
censoring for different methods, where ISE is defined in
\eqref{eq:simulation-ise}. The proposed method based on the MCox
model \eqref{eq:metric-cox} estimates both the anchor point
$\mu_0$ and the regression parameter $\beta_0$.}
\label{fig:s2-prediction-c50}
\par\vspace{6pt}
\centering
\setlength{\figwidth}{0.97\textwidth}
\includegraphics[width=0.97\textwidth]{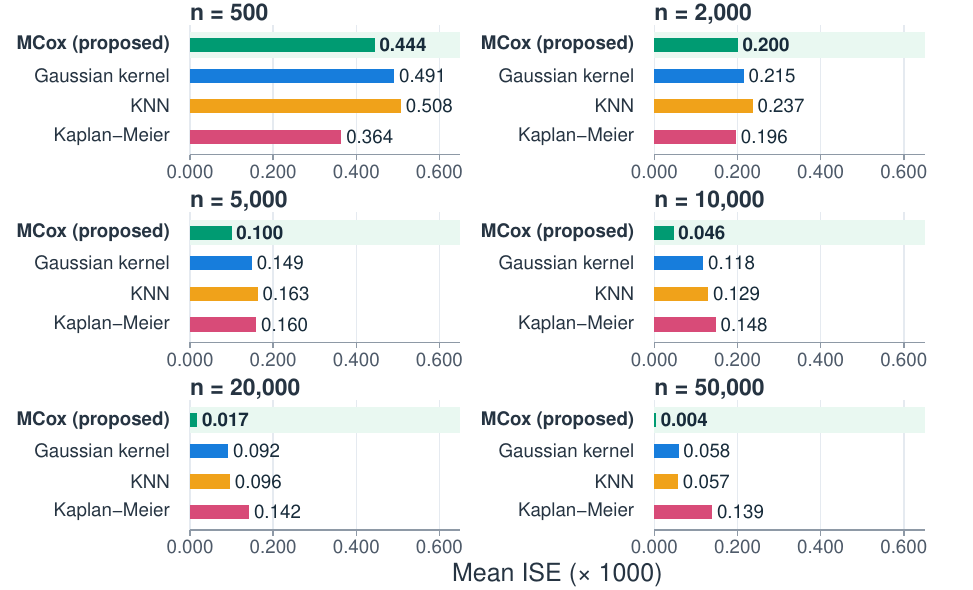}
\captionof{figure}[Mean integrated squared error in Scenario 2 with 80\% censoring]{Mean ISE multiplied by $10^3$ in Scenario 2 with 80\%
censoring for different methods, where ISE is defined in
\eqref{eq:simulation-ise}. The proposed method based on the MCox
model \eqref{eq:metric-cox} estimates both the anchor point
$\mu_0$ and the regression parameter $\beta_0$.}
\label{fig:s2-prediction-c80}
\end{minipage}
\par

\input{appendix-scenario3}

\input{appendix-scenario4}

\input{appendix-application}

%% file: s2-parameters.tex
\noindent
\begin{minipage}[t]{0.485\textwidth}
\centering
\fontsize{9}{10.5}\selectfont
\setlength{\tabcolsep}{4pt}
\renewcommand{\arraystretch}{1.10}
\captionof{table}{Parameter estimation in Scenario 2 with 20\% censoring.}
\label{tab:s2-parameters-c20}
\begin{tabular}{@{}cccc@{}}
\toprule
Estimator & True value & \shortstack{Recovery\\frequency} & \shortstack{Mean\\distance} \\
\midrule
\multicolumn{4}{c}{$n=500$} \\
$\widehat\mu_n$ & $\{1,2,3\}$ & 1.000 & 0.000 \\
$\widehat\beta_n(\mu_0)$ & $\{1,\ldots,6\}$ & 0.052 & 0.401 \\
$\widehat\beta_n(\widehat\mu_n)$ & $\{1,\ldots,6\}$ & 0.052 & 0.401 \\
\midrule
\multicolumn{4}{c}{$n=2{,}000$} \\
$\widehat\mu_n$ & $\{1,2,3\}$ & 1.000 & 0.000 \\
$\widehat\beta_n(\mu_0)$ & $\{1,\ldots,6\}$ & 0.355 & 0.161 \\
$\widehat\beta_n(\widehat\mu_n)$ & $\{1,\ldots,6\}$ & 0.355 & 0.161 \\
\midrule
\multicolumn{4}{c}{$n=5{,}000$} \\
$\widehat\mu_n$ & $\{1,2,3\}$ & 1.000 & 0.000 \\
$\widehat\beta_n(\mu_0)$ & $\{1,\ldots,6\}$ & 0.735 & 0.049 \\
$\widehat\beta_n(\widehat\mu_n)$ & $\{1,\ldots,6\}$ & 0.735 & 0.049 \\
\bottomrule
\end{tabular}
\begin{tabnote}
\raggedright
Recovery Frequency denotes the proportions of replicates in which the estimator equals its true value. Mean distances are means of $d_J$ between the estimator and its true value.
\end{tabnote}
\end{minipage}\hfill
\begin{minipage}[t]{0.485\textwidth}
\centering
\fontsize{9}{10.5}\selectfont
\setlength{\tabcolsep}{4pt}
\renewcommand{\arraystretch}{1.10}
\captionof{table}{Parameter estimation in Scenario 2 with 50\% censoring.}
\label{tab:s2-parameters-c50}
\begin{tabular}{@{}cccc@{}}
\toprule
Estimator & True value & \shortstack{Recovery\\frequency} & \shortstack{Mean\\distance} \\
\midrule
\multicolumn{4}{c}{$n=500$} \\
$\widehat\mu_n$ & $\{1,2,3\}$ & 1.000 & 0.000 \\
$\widehat\beta_n(\mu_0)$ & $\{1,\ldots,6\}$ & 0.030 & 0.458 \\
$\widehat\beta_n(\widehat\mu_n)$ & $\{1,\ldots,6\}$ & 0.030 & 0.458 \\
\midrule
\multicolumn{4}{c}{$n=2{,}000$} \\
$\widehat\mu_n$ & $\{1,2,3\}$ & 1.000 & 0.000 \\
$\widehat\beta_n(\mu_0)$ & $\{1,\ldots,6\}$ & 0.190 & 0.248 \\
$\widehat\beta_n(\widehat\mu_n)$ & $\{1,\ldots,6\}$ & 0.190 & 0.248 \\
\midrule
\multicolumn{4}{c}{$n=5{,}000$} \\
$\widehat\mu_n$ & $\{1,2,3\}$ & 1.000 & 0.000 \\
$\widehat\beta_n(\mu_0)$ & $\{1,\ldots,6\}$ & 0.522 & 0.097 \\
$\widehat\beta_n(\widehat\mu_n)$ & $\{1,\ldots,6\}$ & 0.522 & 0.097 \\
\bottomrule
\end{tabular}
\begin{tabnote}
\raggedright
Recovery Frequency denotes the proportions of replicates in which the estimator equals its true value. Mean distances are means of $d_J$ between the estimator and its true value.
\end{tabnote}
\end{minipage}
\par\addvspace{9pt}
\noindent\begin{minipage}[t]{\linewidth}
\centering
\fontsize{9}{10.5}\selectfont
\setlength{\tabcolsep}{6pt}
\renewcommand{\arraystretch}{1.18}
\captionof{table}{Parameter estimation in Scenario 2 with 80\% censoring.}
\label{tab:s2-parameters-c80}
\begin{tabular}{@{}cccc@{}}
\toprule
Estimator & True value & Recovery frequency & Mean distance \\
\midrule
\multicolumn{4}{c}{$n=500$} \\
$\widehat\mu_n$ & $\{1,2,3\}$ & 1.000 & 0.000 \\
$\widehat\beta_n(\mu_0)$ & $\{1,\ldots,6\}$ & 0.009 & 0.542 \\
$\widehat\beta_n(\widehat\mu_n)$ & $\{1,\ldots,6\}$ & 0.009 & 0.542 \\
\midrule
\multicolumn{4}{c}{$n=2{,}000$} \\
$\widehat\mu_n$ & $\{1,2,3\}$ & 1.000 & 0.000 \\
$\widehat\beta_n(\mu_0)$ & $\{1,\ldots,6\}$ & 0.051 & 0.387 \\
$\widehat\beta_n(\widehat\mu_n)$ & $\{1,\ldots,6\}$ & 0.051 & 0.387 \\
\midrule
\multicolumn{4}{c}{$n=5{,}000$} \\
$\widehat\mu_n$ & $\{1,2,3\}$ & 1.000 & 0.000 \\
$\widehat\beta_n(\mu_0)$ & $\{1,\ldots,6\}$ & 0.192 & 0.236 \\
$\widehat\beta_n(\widehat\mu_n)$ & $\{1,\ldots,6\}$ & 0.192 & 0.236 \\
\midrule
\multicolumn{4}{c}{$n=10{,}000$} \\
$\widehat\mu_n$ & $\{1,2,3\}$ & 1.000 & 0.000 \\
$\widehat\beta_n(\mu_0)$ & $\{1,\ldots,6\}$ & 0.462 & 0.119 \\
$\widehat\beta_n(\widehat\mu_n)$ & $\{1,\ldots,6\}$ & 0.462 & 0.119 \\
\midrule
\multicolumn{4}{c}{$n=20{,}000$} \\
$\widehat\mu_n$ & $\{1,2,3\}$ & 1.000 & 0.000 \\
$\widehat\beta_n(\mu_0)$ & $\{1,\ldots,6\}$ & 0.756 & 0.045 \\
$\widehat\beta_n(\widehat\mu_n)$ & $\{1,\ldots,6\}$ & 0.756 & 0.045 \\
\midrule
\multicolumn{4}{c}{$n=50{,}000$} \\
$\widehat\mu_n$ & $\{1,2,3\}$ & 1.000 & 0.000 \\
$\widehat\beta_n(\mu_0)$ & $\{1,\ldots,6\}$ & 0.962 & 0.006 \\
$\widehat\beta_n(\widehat\mu_n)$ & $\{1,\ldots,6\}$ & 0.962 & 0.006 \\
\bottomrule
\end{tabular}
\begin{tabnote}
\raggedright
Recovery Frequency denotes the proportions of replicates in which the estimator equals its true value. Mean distances are means of $d_J$ between the estimator and its true value.
\end{tabnote}
\end{minipage}
\par

\par\addvspace{6pt}

%% file: s2-inference.tex
\noindent\begin{minipage}[t]{\linewidth}
\centering
\fontsize{9.6}{10.9}\selectfont
\setlength{\tabcolsep}{2.7pt}
\renewcommand{\arraystretch}{1.10}
\captionof{table}{Confidence intervals in Scenario 2 with $n=500$ and 20\% censoring.}
\label{tab:s2-inference-c20-n500}
\begin{tabular}{@{}*{19}{c}@{}}
\toprule
 & & & & \multicolumn{5}{c}{$\mu_0,\beta_0$ known} & \multicolumn{5}{c}{$\mu_0$ known} & \multicolumn{5}{c}{Both estimated} \\
\cmidrule(lr){5-9}\cmidrule(lr){10-14}\cmidrule(l){15-19}
Function & $x$ & $t$ & True & Estimate & SD & SE & CP & Length & Estimate & SD & SE & CP & Length & Estimate & SD & SE & CP & Length \\
\midrule
$H_0(t)$ & --- & 0.333 & 0.598 & 0.599 & 0.042 & 0.042 & 0.949 & 0.165 & 0.589 & 0.051 & 0.041 & 0.871 & 0.162 & 0.589 & 0.051 & 0.041 & 0.871 & 0.162 \\
 &  & 0.667 & 1.692 & 1.691 & 0.109 & 0.107 & 0.946 & 0.419 & 1.670 & 0.135 & 0.106 & 0.859 & 0.415 & 1.670 & 0.135 & 0.106 & 0.859 & 0.415 \\
 &  & 1.000 & 3.108 & 3.108 & 0.271 & 0.264 & 0.945 & 1.035 & 3.084 & 0.307 & 0.263 & 0.902 & 1.033 & 3.084 & 0.307 & 0.263 & 0.902 & 1.033 \\
\midrule
$H_0(t\mid x)$ & $\{1,2\}$ & 0.333 & 0.574 & 0.575 & 0.041 & 0.040 & 0.949 & 0.158 & 0.582 & 0.060 & 0.041 & 0.813 & 0.160 & 0.582 & 0.060 & 0.041 & 0.813 & 0.160 \\
 &  & 0.667 & 1.623 & 1.622 & 0.105 & 0.103 & 0.946 & 0.402 & 1.650 & 0.161 & 0.105 & 0.814 & 0.410 & 1.650 & 0.161 & 0.105 & 0.814 & 0.410 \\
 &  & 1.000 & 2.981 & 2.981 & 0.260 & 0.253 & 0.945 & 0.993 & 3.048 & 0.348 & 0.260 & 0.881 & 1.021 & 3.048 & 0.348 & 0.260 & 0.881 & 1.021 \\
\addlinespace[3pt]
 & $\{1\}$ & 0.333 & 0.598 & 0.599 & 0.042 & 0.042 & 0.949 & 0.165 & 0.628 & 0.076 & 0.044 & 0.756 & 0.173 & 0.628 & 0.076 & 0.044 & 0.756 & 0.173 \\
 &  & 0.667 & 1.692 & 1.691 & 0.109 & 0.107 & 0.946 & 0.419 & 1.780 & 0.206 & 0.113 & 0.734 & 0.442 & 1.780 & 0.206 & 0.113 & 0.734 & 0.442 \\
 &  & 1.000 & 3.108 & 3.108 & 0.271 & 0.264 & 0.945 & 1.035 & 3.289 & 0.435 & 0.281 & 0.822 & 1.102 & 3.289 & 0.435 & 0.281 & 0.822 & 1.102 \\
\addlinespace[3pt]
 & $\varnothing$ & 0.333 & 0.678 & 0.679 & 0.048 & 0.048 & 0.949 & 0.187 & 0.741 & 0.133 & 0.052 & 0.736 & 0.204 & 0.741 & 0.133 & 0.052 & 0.736 & 0.204 \\
 &  & 0.667 & 1.917 & 1.916 & 0.124 & 0.121 & 0.946 & 0.475 & 2.102 & 0.381 & 0.133 & 0.698 & 0.522 & 2.102 & 0.381 & 0.133 & 0.698 & 0.522 \\
 &  & 1.000 & 3.521 & 3.522 & 0.307 & 0.299 & 0.945 & 1.173 & 3.882 & 0.737 & 0.332 & 0.769 & 1.301 & 3.882 & 0.737 & 0.332 & 0.769 & 1.301 \\
\midrule
$S_0(t\mid x)$ & $\{1,2\}$ & 0.333 & 0.563 & 0.563 & 0.023 & 0.023 & 0.949 & 0.089 & 0.560 & 0.033 & 0.023 & 0.813 & 0.089 & 0.560 & 0.033 & 0.023 & 0.813 & 0.089 \\
 &  & 0.667 & 0.197 & 0.199 & 0.021 & 0.020 & 0.946 & 0.080 & 0.194 & 0.031 & 0.020 & 0.814 & 0.079 & 0.194 & 0.031 & 0.020 & 0.814 & 0.079 \\
 &  & 1.000 & 0.051 & 0.052 & 0.013 & 0.013 & 0.945 & 0.052 & 0.050 & 0.017 & 0.012 & 0.881 & 0.051 & 0.050 & 0.017 & 0.012 & 0.881 & 0.051 \\
\addlinespace[3pt]
 & $\{1\}$ & 0.333 & 0.550 & 0.550 & 0.023 & 0.023 & 0.949 & 0.091 & 0.535 & 0.040 & 0.023 & 0.756 & 0.092 & 0.535 & 0.040 & 0.023 & 0.756 & 0.092 \\
 &  & 0.667 & 0.184 & 0.185 & 0.020 & 0.020 & 0.946 & 0.078 & 0.172 & 0.034 & 0.019 & 0.734 & 0.075 & 0.172 & 0.034 & 0.019 & 0.734 & 0.075 \\
 &  & 1.000 & 0.045 & 0.046 & 0.012 & 0.012 & 0.945 & 0.048 & 0.041 & 0.016 & 0.011 & 0.822 & 0.044 & 0.041 & 0.016 & 0.011 & 0.822 & 0.044 \\
\addlinespace[3pt]
 & $\varnothing$ & 0.333 & 0.508 & 0.508 & 0.024 & 0.024 & 0.949 & 0.095 & 0.480 & 0.053 & 0.025 & 0.736 & 0.096 & 0.480 & 0.053 & 0.025 & 0.736 & 0.096 \\
 &  & 0.667 & 0.147 & 0.148 & 0.018 & 0.018 & 0.946 & 0.070 & 0.129 & 0.033 & 0.016 & 0.698 & 0.065 & 0.129 & 0.033 & 0.016 & 0.698 & 0.065 \\
 &  & 1.000 & 0.030 & 0.031 & 0.009 & 0.009 & 0.945 & 0.037 & 0.024 & 0.011 & 0.007 & 0.769 & 0.031 & 0.024 & 0.011 & 0.007 & 0.769 & 0.031 \\
\bottomrule
\end{tabular}
\begin{tabnote}
\raggedright
CP denotes coverage probability, Estimate denotes the mean estimate, SD denotes the empirical standard deviation, SE denotes the mean estimated standard error, and Length is the mean interval length, across replicates. The nominal level for all confidence intervals is 0.95.
\end{tabnote}
\end{minipage}
\par
\newpage
\noindent\begin{minipage}[t]{\linewidth}
\centering
\fontsize{9.6}{10.9}\selectfont
\setlength{\tabcolsep}{2.7pt}
\renewcommand{\arraystretch}{1.10}
\captionof{table}{Confidence intervals in Scenario 2 with $n=2{,}000$ and 20\% censoring.}
\label{tab:s2-inference-c20-n2000}
\begin{tabular}{@{}*{19}{c}@{}}
\toprule
 & & & & \multicolumn{5}{c}{$\mu_0,\beta_0$ known} & \multicolumn{5}{c}{$\mu_0$ known} & \multicolumn{5}{c}{Both estimated} \\
\cmidrule(lr){5-9}\cmidrule(lr){10-14}\cmidrule(l){15-19}
Function & $x$ & $t$ & True & Estimate & SD & SE & CP & Length & Estimate & SD & SE & CP & Length & Estimate & SD & SE & CP & Length \\
\midrule
$H_0(t)$ & --- & 0.333 & 0.598 & 0.598 & 0.021 & 0.021 & 0.948 & 0.082 & 0.597 & 0.028 & 0.021 & 0.861 & 0.082 & 0.597 & 0.028 & 0.021 & 0.861 & 0.082 \\
 &  & 0.667 & 1.692 & 1.690 & 0.054 & 0.053 & 0.946 & 0.209 & 1.689 & 0.075 & 0.053 & 0.839 & 0.209 & 1.689 & 0.075 & 0.053 & 0.839 & 0.209 \\
 &  & 1.000 & 3.108 & 3.101 & 0.130 & 0.130 & 0.948 & 0.512 & 3.103 & 0.159 & 0.131 & 0.894 & 0.512 & 3.103 & 0.159 & 0.131 & 0.894 & 0.512 \\
\midrule
$H_0(t\mid x)$ & $\{1,2\}$ & 0.333 & 0.574 & 0.573 & 0.021 & 0.020 & 0.948 & 0.079 & 0.577 & 0.033 & 0.020 & 0.797 & 0.079 & 0.577 & 0.033 & 0.020 & 0.797 & 0.079 \\
 &  & 0.667 & 1.623 & 1.621 & 0.051 & 0.051 & 0.946 & 0.201 & 1.632 & 0.088 & 0.052 & 0.778 & 0.202 & 1.632 & 0.088 & 0.052 & 0.778 & 0.202 \\
 &  & 1.000 & 2.981 & 2.975 & 0.125 & 0.125 & 0.948 & 0.491 & 2.997 & 0.177 & 0.126 & 0.849 & 0.495 & 2.997 & 0.177 & 0.126 & 0.849 & 0.495 \\
\addlinespace[3pt]
 & $\{1\}$ & 0.333 & 0.598 & 0.598 & 0.021 & 0.021 & 0.948 & 0.082 & 0.605 & 0.038 & 0.021 & 0.753 & 0.083 & 0.605 & 0.038 & 0.021 & 0.753 & 0.083 \\
 &  & 0.667 & 1.692 & 1.690 & 0.054 & 0.053 & 0.946 & 0.209 & 1.712 & 0.105 & 0.054 & 0.746 & 0.212 & 1.712 & 0.105 & 0.054 & 0.746 & 0.212 \\
 &  & 1.000 & 3.108 & 3.101 & 0.130 & 0.130 & 0.948 & 0.512 & 3.144 & 0.211 & 0.132 & 0.807 & 0.519 & 3.144 & 0.211 & 0.132 & 0.807 & 0.519 \\
\addlinespace[3pt]
 & $\varnothing$ & 0.333 & 0.678 & 0.677 & 0.024 & 0.024 & 0.948 & 0.093 & 0.690 & 0.057 & 0.024 & 0.788 & 0.095 & 0.690 & 0.057 & 0.024 & 0.788 & 0.095 \\
 &  & 0.667 & 1.917 & 1.915 & 0.061 & 0.060 & 0.946 & 0.237 & 1.953 & 0.158 & 0.062 & 0.758 & 0.242 & 1.953 & 0.158 & 0.062 & 0.758 & 0.242 \\
 &  & 1.000 & 3.521 & 3.514 & 0.147 & 0.148 & 0.948 & 0.580 & 3.588 & 0.313 & 0.151 & 0.813 & 0.593 & 3.588 & 0.313 & 0.151 & 0.813 & 0.593 \\
\midrule
$S_0(t\mid x)$ & $\{1,2\}$ & 0.333 & 0.563 & 0.564 & 0.012 & 0.011 & 0.948 & 0.045 & 0.562 & 0.018 & 0.011 & 0.797 & 0.045 & 0.562 & 0.018 & 0.011 & 0.797 & 0.045 \\
 &  & 0.667 & 0.197 & 0.198 & 0.010 & 0.010 & 0.946 & 0.040 & 0.196 & 0.017 & 0.010 & 0.778 & 0.040 & 0.196 & 0.017 & 0.010 & 0.778 & 0.040 \\
 &  & 1.000 & 0.051 & 0.051 & 0.006 & 0.006 & 0.948 & 0.025 & 0.051 & 0.009 & 0.006 & 0.849 & 0.025 & 0.051 & 0.009 & 0.006 & 0.849 & 0.025 \\
\addlinespace[3pt]
 & $\{1\}$ & 0.333 & 0.550 & 0.550 & 0.012 & 0.012 & 0.948 & 0.045 & 0.547 & 0.021 & 0.012 & 0.753 & 0.045 & 0.547 & 0.021 & 0.012 & 0.753 & 0.045 \\
 &  & 0.667 & 0.184 & 0.185 & 0.010 & 0.010 & 0.946 & 0.039 & 0.182 & 0.018 & 0.010 & 0.746 & 0.038 & 0.182 & 0.018 & 0.010 & 0.746 & 0.038 \\
 &  & 1.000 & 0.045 & 0.045 & 0.006 & 0.006 & 0.948 & 0.023 & 0.044 & 0.009 & 0.006 & 0.807 & 0.023 & 0.044 & 0.009 & 0.006 & 0.807 & 0.023 \\
\addlinespace[3pt]
 & $\varnothing$ & 0.333 & 0.508 & 0.508 & 0.012 & 0.012 & 0.948 & 0.047 & 0.502 & 0.025 & 0.012 & 0.788 & 0.048 & 0.502 & 0.025 & 0.012 & 0.788 & 0.048 \\
 &  & 0.667 & 0.147 & 0.148 & 0.009 & 0.009 & 0.946 & 0.035 & 0.143 & 0.017 & 0.009 & 0.758 & 0.034 & 0.143 & 0.017 & 0.009 & 0.758 & 0.034 \\
 &  & 1.000 & 0.030 & 0.030 & 0.004 & 0.004 & 0.948 & 0.017 & 0.029 & 0.007 & 0.004 & 0.813 & 0.017 & 0.029 & 0.007 & 0.004 & 0.813 & 0.017 \\
\bottomrule
\end{tabular}
\begin{tabnote}
\raggedright
CP denotes coverage probability, Estimate denotes the mean estimate, SD denotes the empirical standard deviation, SE denotes the mean estimated standard error, and Length is the mean interval length, across replicates. The nominal level for all confidence intervals is 0.95.
\end{tabnote}
\end{minipage}
\par
\newpage
\noindent\begin{minipage}[t]{\linewidth}
\centering
\fontsize{9.6}{10.9}\selectfont
\setlength{\tabcolsep}{2.7pt}
\renewcommand{\arraystretch}{1.10}
\captionof{table}{Confidence intervals in Scenario 2 with $n=5{,}000$ and 20\% censoring.}
\label{tab:s2-inference-c20-n5000}
\begin{tabular}{@{}*{19}{c}@{}}
\toprule
 & & & & \multicolumn{5}{c}{$\mu_0,\beta_0$ known} & \multicolumn{5}{c}{$\mu_0$ known} & \multicolumn{5}{c}{Both estimated} \\
\cmidrule(lr){5-9}\cmidrule(lr){10-14}\cmidrule(l){15-19}
Function & $x$ & $t$ & True & Estimate & SD & SE & CP & Length & Estimate & SD & SE & CP & Length & Estimate & SD & SE & CP & Length \\
\midrule
$H_0(t)$ & --- & 0.333 & 0.598 & 0.598 & 0.013 & 0.013 & 0.948 & 0.052 & 0.600 & 0.016 & 0.013 & 0.890 & 0.052 & 0.600 & 0.016 & 0.013 & 0.890 & 0.052 \\
 &  & 0.667 & 1.692 & 1.692 & 0.034 & 0.034 & 0.953 & 0.132 & 1.696 & 0.043 & 0.034 & 0.892 & 0.133 & 1.696 & 0.043 & 0.034 & 0.892 & 0.133 \\
 &  & 1.000 & 3.108 & 3.107 & 0.081 & 0.083 & 0.950 & 0.324 & 3.116 & 0.092 & 0.083 & 0.925 & 0.325 & 3.116 & 0.092 & 0.083 & 0.925 & 0.325 \\
\midrule
$H_0(t\mid x)$ & $\{1,2\}$ & 0.333 & 0.574 & 0.574 & 0.013 & 0.013 & 0.948 & 0.050 & 0.576 & 0.018 & 0.013 & 0.863 & 0.050 & 0.576 & 0.018 & 0.013 & 0.863 & 0.050 \\
 &  & 0.667 & 1.623 & 1.623 & 0.033 & 0.032 & 0.953 & 0.127 & 1.628 & 0.046 & 0.033 & 0.870 & 0.127 & 1.628 & 0.046 & 0.033 & 0.870 & 0.127 \\
 &  & 1.000 & 2.981 & 2.981 & 0.078 & 0.079 & 0.950 & 0.311 & 2.991 & 0.100 & 0.080 & 0.900 & 0.312 & 2.991 & 0.100 & 0.080 & 0.900 & 0.312 \\
\addlinespace[3pt]
 & $\{1\}$ & 0.333 & 0.598 & 0.598 & 0.013 & 0.013 & 0.948 & 0.052 & 0.599 & 0.019 & 0.013 & 0.879 & 0.052 & 0.599 & 0.019 & 0.013 & 0.879 & 0.052 \\
 &  & 0.667 & 1.692 & 1.692 & 0.034 & 0.034 & 0.953 & 0.132 & 1.694 & 0.050 & 0.034 & 0.886 & 0.133 & 1.694 & 0.050 & 0.034 & 0.886 & 0.133 \\
 &  & 1.000 & 3.108 & 3.107 & 0.081 & 0.083 & 0.950 & 0.324 & 3.111 & 0.107 & 0.083 & 0.897 & 0.324 & 3.111 & 0.107 & 0.083 & 0.897 & 0.324 \\
\addlinespace[3pt]
 & $\varnothing$ & 0.333 & 0.678 & 0.678 & 0.015 & 0.015 & 0.948 & 0.059 & 0.678 & 0.021 & 0.015 & 0.868 & 0.059 & 0.678 & 0.021 & 0.015 & 0.868 & 0.059 \\
 &  & 0.667 & 1.917 & 1.917 & 0.038 & 0.038 & 0.953 & 0.150 & 1.918 & 0.059 & 0.038 & 0.864 & 0.150 & 1.918 & 0.059 & 0.038 & 0.864 & 0.150 \\
 &  & 1.000 & 3.521 & 3.521 & 0.092 & 0.094 & 0.950 & 0.367 & 3.523 & 0.126 & 0.094 & 0.879 & 0.367 & 3.523 & 0.126 & 0.094 & 0.879 & 0.367 \\
\midrule
$S_0(t\mid x)$ & $\{1,2\}$ & 0.333 & 0.563 & 0.563 & 0.007 & 0.007 & 0.948 & 0.028 & 0.562 & 0.010 & 0.007 & 0.863 & 0.028 & 0.562 & 0.010 & 0.007 & 0.863 & 0.028 \\
 &  & 0.667 & 0.197 & 0.197 & 0.006 & 0.006 & 0.953 & 0.025 & 0.196 & 0.009 & 0.006 & 0.870 & 0.025 & 0.196 & 0.009 & 0.006 & 0.870 & 0.025 \\
 &  & 1.000 & 0.051 & 0.051 & 0.004 & 0.004 & 0.950 & 0.016 & 0.050 & 0.005 & 0.004 & 0.900 & 0.016 & 0.050 & 0.005 & 0.004 & 0.900 & 0.016 \\
\addlinespace[3pt]
 & $\{1\}$ & 0.333 & 0.550 & 0.550 & 0.007 & 0.007 & 0.948 & 0.029 & 0.549 & 0.010 & 0.007 & 0.879 & 0.029 & 0.549 & 0.010 & 0.007 & 0.879 & 0.029 \\
 &  & 0.667 & 0.184 & 0.184 & 0.006 & 0.006 & 0.953 & 0.024 & 0.184 & 0.009 & 0.006 & 0.886 & 0.024 & 0.184 & 0.009 & 0.006 & 0.886 & 0.024 \\
 &  & 1.000 & 0.045 & 0.045 & 0.004 & 0.004 & 0.950 & 0.015 & 0.045 & 0.005 & 0.004 & 0.897 & 0.015 & 0.045 & 0.005 & 0.004 & 0.897 & 0.015 \\
\addlinespace[3pt]
 & $\varnothing$ & 0.333 & 0.508 & 0.508 & 0.008 & 0.008 & 0.948 & 0.030 & 0.508 & 0.011 & 0.008 & 0.868 & 0.030 & 0.508 & 0.011 & 0.008 & 0.868 & 0.030 \\
 &  & 0.667 & 0.147 & 0.147 & 0.006 & 0.006 & 0.953 & 0.022 & 0.147 & 0.008 & 0.006 & 0.864 & 0.022 & 0.147 & 0.008 & 0.006 & 0.864 & 0.022 \\
 &  & 1.000 & 0.030 & 0.030 & 0.003 & 0.003 & 0.950 & 0.011 & 0.030 & 0.004 & 0.003 & 0.879 & 0.011 & 0.030 & 0.004 & 0.003 & 0.879 & 0.011 \\
\bottomrule
\end{tabular}
\begin{tabnote}
\raggedright
CP denotes coverage probability, Estimate denotes the mean estimate, SD denotes the empirical standard deviation, SE denotes the mean estimated standard error, and Length is the mean interval length, across replicates. The nominal level for all confidence intervals is 0.95.
\end{tabnote}
\end{minipage}
\par
\newpage
\noindent\begin{minipage}[t]{\linewidth}
\centering
\fontsize{9.6}{10.9}\selectfont
\setlength{\tabcolsep}{2.7pt}
\renewcommand{\arraystretch}{1.10}
\captionof{table}{Confidence intervals in Scenario 2 with $n=500$ and 50\% censoring.}
\label{tab:s2-inference-c50-n500}
\begin{tabular}{@{}*{19}{c}@{}}
\toprule
 & & & & \multicolumn{5}{c}{$\mu_0,\beta_0$ known} & \multicolumn{5}{c}{$\mu_0$ known} & \multicolumn{5}{c}{Both estimated} \\
\cmidrule(lr){5-9}\cmidrule(lr){10-14}\cmidrule(l){15-19}
Function & $x$ & $t$ & True & Estimate & SD & SE & CP & Length & Estimate & SD & SE & CP & Length & Estimate & SD & SE & CP & Length \\
\midrule
$H_0(t)$ & --- & 0.333 & 0.189 & 0.188 & 0.021 & 0.021 & 0.947 & 0.082 & 0.184 & 0.023 & 0.020 & 0.911 & 0.080 & 0.184 & 0.023 & 0.020 & 0.911 & 0.080 \\
 &  & 0.667 & 0.535 & 0.534 & 0.041 & 0.041 & 0.954 & 0.161 & 0.524 & 0.049 & 0.040 & 0.872 & 0.158 & 0.524 & 0.049 & 0.040 & 0.872 & 0.158 \\
 &  & 1.000 & 0.983 & 0.982 & 0.067 & 0.068 & 0.958 & 0.267 & 0.965 & 0.083 & 0.067 & 0.869 & 0.262 & 0.965 & 0.083 & 0.067 & 0.869 & 0.262 \\
\midrule
$H_0(t\mid x)$ & $\{1,2\}$ & 0.333 & 0.181 & 0.181 & 0.020 & 0.020 & 0.947 & 0.079 & 0.183 & 0.025 & 0.020 & 0.879 & 0.080 & 0.183 & 0.025 & 0.020 & 0.879 & 0.080 \\
 &  & 0.667 & 0.513 & 0.513 & 0.039 & 0.039 & 0.954 & 0.155 & 0.521 & 0.057 & 0.040 & 0.836 & 0.157 & 0.521 & 0.057 & 0.040 & 0.836 & 0.157 \\
 &  & 1.000 & 0.943 & 0.941 & 0.065 & 0.065 & 0.958 & 0.256 & 0.960 & 0.100 & 0.067 & 0.811 & 0.261 & 0.960 & 0.100 & 0.067 & 0.811 & 0.261 \\
\addlinespace[3pt]
 & $\{1\}$ & 0.333 & 0.189 & 0.188 & 0.021 & 0.021 & 0.947 & 0.082 & 0.199 & 0.031 & 0.022 & 0.844 & 0.087 & 0.199 & 0.031 & 0.022 & 0.844 & 0.087 \\
 &  & 0.667 & 0.535 & 0.534 & 0.041 & 0.041 & 0.954 & 0.161 & 0.567 & 0.075 & 0.044 & 0.741 & 0.171 & 0.567 & 0.075 & 0.044 & 0.741 & 0.171 \\
 &  & 1.000 & 0.983 & 0.982 & 0.067 & 0.068 & 0.958 & 0.267 & 1.044 & 0.135 & 0.072 & 0.707 & 0.284 & 1.044 & 0.135 & 0.072 & 0.707 & 0.284 \\
\addlinespace[3pt]
 & $\varnothing$ & 0.333 & 0.214 & 0.214 & 0.024 & 0.024 & 0.947 & 0.093 & 0.236 & 0.048 & 0.026 & 0.843 & 0.103 & 0.236 & 0.048 & 0.026 & 0.843 & 0.103 \\
 &  & 0.667 & 0.606 & 0.606 & 0.046 & 0.047 & 0.954 & 0.183 & 0.670 & 0.128 & 0.052 & 0.765 & 0.202 & 0.670 & 0.128 & 0.052 & 0.765 & 0.202 \\
 &  & 1.000 & 1.114 & 1.112 & 0.076 & 0.077 & 0.958 & 0.302 & 1.234 & 0.231 & 0.086 & 0.711 & 0.336 & 1.234 & 0.231 & 0.086 & 0.711 & 0.336 \\
\midrule
$S_0(t\mid x)$ & $\{1,2\}$ & 0.333 & 0.834 & 0.835 & 0.017 & 0.017 & 0.947 & 0.066 & 0.833 & 0.021 & 0.017 & 0.879 & 0.066 & 0.833 & 0.021 & 0.017 & 0.879 & 0.066 \\
 &  & 0.667 & 0.599 & 0.599 & 0.023 & 0.024 & 0.954 & 0.093 & 0.595 & 0.034 & 0.024 & 0.836 & 0.093 & 0.595 & 0.034 & 0.024 & 0.836 & 0.093 \\
 &  & 1.000 & 0.390 & 0.391 & 0.025 & 0.025 & 0.958 & 0.100 & 0.385 & 0.038 & 0.025 & 0.811 & 0.100 & 0.385 & 0.038 & 0.025 & 0.811 & 0.100 \\
\addlinespace[3pt]
 & $\{1\}$ & 0.333 & 0.828 & 0.828 & 0.017 & 0.017 & 0.947 & 0.068 & 0.820 & 0.025 & 0.018 & 0.844 & 0.071 & 0.820 & 0.025 & 0.018 & 0.844 & 0.071 \\
 &  & 0.667 & 0.586 & 0.586 & 0.024 & 0.024 & 0.954 & 0.095 & 0.569 & 0.042 & 0.025 & 0.741 & 0.097 & 0.569 & 0.042 & 0.025 & 0.741 & 0.097 \\
 &  & 1.000 & 0.374 & 0.376 & 0.025 & 0.025 & 0.958 & 0.100 & 0.355 & 0.046 & 0.025 & 0.707 & 0.100 & 0.355 & 0.046 & 0.025 & 0.707 & 0.100 \\
\addlinespace[3pt]
 & $\varnothing$ & 0.333 & 0.807 & 0.808 & 0.019 & 0.019 & 0.947 & 0.075 & 0.791 & 0.036 & 0.021 & 0.843 & 0.081 & 0.791 & 0.036 & 0.021 & 0.843 & 0.081 \\
 &  & 0.667 & 0.545 & 0.546 & 0.025 & 0.025 & 0.954 & 0.100 & 0.515 & 0.054 & 0.026 & 0.765 & 0.103 & 0.515 & 0.054 & 0.026 & 0.765 & 0.103 \\
 &  & 1.000 & 0.328 & 0.330 & 0.025 & 0.025 & 0.958 & 0.100 & 0.297 & 0.051 & 0.025 & 0.711 & 0.097 & 0.297 & 0.051 & 0.025 & 0.711 & 0.097 \\
\bottomrule
\end{tabular}
\begin{tabnote}
\raggedright
CP denotes coverage probability, Estimate denotes the mean estimate, SD denotes the empirical standard deviation, SE denotes the mean estimated standard error, and Length is the mean interval length, across replicates. The nominal level for all confidence intervals is 0.95.
\end{tabnote}
\end{minipage}
\par
\newpage
\noindent\begin{minipage}[t]{\linewidth}
\centering
\fontsize{9.6}{10.9}\selectfont
\setlength{\tabcolsep}{2.7pt}
\renewcommand{\arraystretch}{1.10}
\captionof{table}{Confidence intervals in Scenario 2 with $n=2{,}000$ and 50\% censoring.}
\label{tab:s2-inference-c50-n2000}
\begin{tabular}{@{}*{19}{c}@{}}
\toprule
 & & & & \multicolumn{5}{c}{$\mu_0,\beta_0$ known} & \multicolumn{5}{c}{$\mu_0$ known} & \multicolumn{5}{c}{Both estimated} \\
\cmidrule(lr){5-9}\cmidrule(lr){10-14}\cmidrule(l){15-19}
Function & $x$ & $t$ & True & Estimate & SD & SE & CP & Length & Estimate & SD & SE & CP & Length & Estimate & SD & SE & CP & Length \\
\midrule
$H_0(t)$ & --- & 0.333 & 0.189 & 0.189 & 0.010 & 0.010 & 0.951 & 0.041 & 0.187 & 0.013 & 0.010 & 0.874 & 0.041 & 0.187 & 0.013 & 0.010 & 0.874 & 0.041 \\
 &  & 0.667 & 0.535 & 0.535 & 0.021 & 0.021 & 0.947 & 0.081 & 0.531 & 0.030 & 0.020 & 0.821 & 0.080 & 0.531 & 0.030 & 0.020 & 0.821 & 0.080 \\
 &  & 1.000 & 0.983 & 0.982 & 0.034 & 0.034 & 0.952 & 0.133 & 0.976 & 0.052 & 0.034 & 0.801 & 0.133 & 0.976 & 0.052 & 0.034 & 0.801 & 0.133 \\
\midrule
$H_0(t\mid x)$ & $\{1,2\}$ & 0.333 & 0.181 & 0.181 & 0.010 & 0.010 & 0.951 & 0.039 & 0.182 & 0.014 & 0.010 & 0.844 & 0.040 & 0.182 & 0.014 & 0.010 & 0.844 & 0.040 \\
 &  & 0.667 & 0.513 & 0.513 & 0.020 & 0.020 & 0.947 & 0.077 & 0.516 & 0.035 & 0.020 & 0.748 & 0.078 & 0.516 & 0.035 & 0.020 & 0.748 & 0.078 \\
 &  & 1.000 & 0.943 & 0.942 & 0.032 & 0.033 & 0.952 & 0.128 & 0.948 & 0.062 & 0.033 & 0.726 & 0.129 & 0.948 & 0.062 & 0.033 & 0.726 & 0.129 \\
\addlinespace[3pt]
 & $\{1\}$ & 0.333 & 0.189 & 0.189 & 0.010 & 0.010 & 0.951 & 0.041 & 0.193 & 0.017 & 0.011 & 0.782 & 0.042 & 0.193 & 0.017 & 0.011 & 0.782 & 0.042 \\
 &  & 0.667 & 0.535 & 0.535 & 0.021 & 0.021 & 0.947 & 0.081 & 0.548 & 0.045 & 0.021 & 0.668 & 0.083 & 0.548 & 0.045 & 0.021 & 0.668 & 0.083 \\
 &  & 1.000 & 0.983 & 0.982 & 0.034 & 0.034 & 0.952 & 0.133 & 1.007 & 0.080 & 0.035 & 0.643 & 0.137 & 1.007 & 0.080 & 0.035 & 0.643 & 0.137 \\
\addlinespace[3pt]
 & $\varnothing$ & 0.333 & 0.214 & 0.214 & 0.012 & 0.012 & 0.951 & 0.047 & 0.223 & 0.026 & 0.012 & 0.805 & 0.049 & 0.223 & 0.026 & 0.012 & 0.805 & 0.049 \\
 &  & 0.667 & 0.606 & 0.606 & 0.023 & 0.023 & 0.947 & 0.092 & 0.632 & 0.071 & 0.024 & 0.737 & 0.095 & 0.632 & 0.071 & 0.024 & 0.737 & 0.095 \\
 &  & 1.000 & 1.114 & 1.113 & 0.038 & 0.039 & 0.952 & 0.151 & 1.161 & 0.130 & 0.040 & 0.695 & 0.158 & 1.161 & 0.130 & 0.040 & 0.695 & 0.158 \\
\midrule
$S_0(t\mid x)$ & $\{1,2\}$ & 0.333 & 0.834 & 0.834 & 0.008 & 0.008 & 0.951 & 0.033 & 0.834 & 0.012 & 0.008 & 0.844 & 0.033 & 0.834 & 0.012 & 0.008 & 0.844 & 0.033 \\
 &  & 0.667 & 0.599 & 0.599 & 0.012 & 0.012 & 0.947 & 0.046 & 0.598 & 0.021 & 0.012 & 0.748 & 0.046 & 0.598 & 0.021 & 0.012 & 0.748 & 0.046 \\
 &  & 1.000 & 0.390 & 0.390 & 0.013 & 0.013 & 0.952 & 0.050 & 0.388 & 0.024 & 0.013 & 0.726 & 0.050 & 0.388 & 0.024 & 0.013 & 0.726 & 0.050 \\
\addlinespace[3pt]
 & $\{1\}$ & 0.333 & 0.828 & 0.828 & 0.009 & 0.009 & 0.951 & 0.034 & 0.824 & 0.014 & 0.009 & 0.782 & 0.035 & 0.824 & 0.014 & 0.009 & 0.782 & 0.035 \\
 &  & 0.667 & 0.586 & 0.586 & 0.012 & 0.012 & 0.947 & 0.047 & 0.579 & 0.026 & 0.012 & 0.668 & 0.048 & 0.579 & 0.026 & 0.012 & 0.668 & 0.048 \\
 &  & 1.000 & 0.374 & 0.375 & 0.013 & 0.013 & 0.952 & 0.050 & 0.366 & 0.028 & 0.013 & 0.643 & 0.050 & 0.366 & 0.028 & 0.013 & 0.643 & 0.050 \\
\addlinespace[3pt]
 & $\varnothing$ & 0.333 & 0.807 & 0.807 & 0.010 & 0.010 & 0.951 & 0.038 & 0.800 & 0.020 & 0.010 & 0.805 & 0.039 & 0.800 & 0.020 & 0.010 & 0.805 & 0.039 \\
 &  & 0.667 & 0.545 & 0.546 & 0.013 & 0.013 & 0.947 & 0.050 & 0.533 & 0.032 & 0.013 & 0.737 & 0.051 & 0.533 & 0.032 & 0.013 & 0.737 & 0.051 \\
 &  & 1.000 & 0.328 & 0.329 & 0.013 & 0.013 & 0.952 & 0.050 & 0.315 & 0.032 & 0.013 & 0.695 & 0.049 & 0.315 & 0.032 & 0.013 & 0.695 & 0.049 \\
\bottomrule
\end{tabular}
\begin{tabnote}
\raggedright
CP denotes coverage probability, Estimate denotes the mean estimate, SD denotes the empirical standard deviation, SE denotes the mean estimated standard error, and Length is the mean interval length, across replicates. The nominal level for all confidence intervals is 0.95.
\end{tabnote}
\end{minipage}
\par
\newpage
\noindent\begin{minipage}[t]{\linewidth}
\centering
\fontsize{9.6}{10.9}\selectfont
\setlength{\tabcolsep}{2.7pt}
\renewcommand{\arraystretch}{1.10}
\captionof{table}{Confidence intervals in Scenario 2 with $n=5{,}000$ and 50\% censoring.}
\label{tab:s2-inference-c50-n5000}
\begin{tabular}{@{}*{19}{c}@{}}
\toprule
 & & & & \multicolumn{5}{c}{$\mu_0,\beta_0$ known} & \multicolumn{5}{c}{$\mu_0$ known} & \multicolumn{5}{c}{Both estimated} \\
\cmidrule(lr){5-9}\cmidrule(lr){10-14}\cmidrule(l){15-19}
Function & $x$ & $t$ & True & Estimate & SD & SE & CP & Length & Estimate & SD & SE & CP & Length & Estimate & SD & SE & CP & Length \\
\midrule
$H_0(t)$ & --- & 0.333 & 0.189 & 0.189 & 0.007 & 0.007 & 0.952 & 0.026 & 0.190 & 0.008 & 0.007 & 0.899 & 0.026 & 0.190 & 0.008 & 0.007 & 0.899 & 0.026 \\
 &  & 0.667 & 0.535 & 0.535 & 0.013 & 0.013 & 0.951 & 0.051 & 0.536 & 0.018 & 0.013 & 0.853 & 0.051 & 0.536 & 0.018 & 0.013 & 0.853 & 0.051 \\
 &  & 1.000 & 0.983 & 0.983 & 0.022 & 0.022 & 0.953 & 0.084 & 0.985 & 0.032 & 0.022 & 0.839 & 0.085 & 0.985 & 0.032 & 0.022 & 0.839 & 0.085 \\
\midrule
$H_0(t\mid x)$ & $\{1,2\}$ & 0.333 & 0.181 & 0.182 & 0.006 & 0.006 & 0.952 & 0.025 & 0.182 & 0.009 & 0.006 & 0.858 & 0.025 & 0.182 & 0.009 & 0.006 & 0.858 & 0.025 \\
 &  & 0.667 & 0.513 & 0.513 & 0.012 & 0.013 & 0.951 & 0.049 & 0.516 & 0.021 & 0.013 & 0.801 & 0.049 & 0.516 & 0.021 & 0.013 & 0.801 & 0.049 \\
 &  & 1.000 & 0.943 & 0.943 & 0.021 & 0.021 & 0.953 & 0.081 & 0.948 & 0.038 & 0.021 & 0.784 & 0.081 & 0.948 & 0.038 & 0.021 & 0.784 & 0.081 \\
\addlinespace[3pt]
 & $\{1\}$ & 0.333 & 0.189 & 0.189 & 0.007 & 0.007 & 0.952 & 0.026 & 0.191 & 0.010 & 0.007 & 0.854 & 0.026 & 0.191 & 0.010 & 0.007 & 0.854 & 0.026 \\
 &  & 0.667 & 0.535 & 0.535 & 0.013 & 0.013 & 0.951 & 0.051 & 0.539 & 0.024 & 0.013 & 0.801 & 0.051 & 0.539 & 0.024 & 0.013 & 0.801 & 0.051 \\
 &  & 1.000 & 0.983 & 0.983 & 0.022 & 0.022 & 0.953 & 0.084 & 0.990 & 0.044 & 0.022 & 0.797 & 0.085 & 0.990 & 0.044 & 0.022 & 0.797 & 0.085 \\
\addlinespace[3pt]
 & $\varnothing$ & 0.333 & 0.214 & 0.214 & 0.007 & 0.008 & 0.952 & 0.029 & 0.216 & 0.011 & 0.008 & 0.867 & 0.030 & 0.216 & 0.011 & 0.008 & 0.867 & 0.030 \\
 &  & 0.667 & 0.606 & 0.606 & 0.015 & 0.015 & 0.951 & 0.058 & 0.610 & 0.026 & 0.015 & 0.808 & 0.058 & 0.610 & 0.026 & 0.015 & 0.808 & 0.058 \\
 &  & 1.000 & 1.114 & 1.114 & 0.025 & 0.024 & 0.953 & 0.096 & 1.120 & 0.047 & 0.025 & 0.795 & 0.096 & 1.120 & 0.047 & 0.025 & 0.795 & 0.096 \\
\midrule
$S_0(t\mid x)$ & $\{1,2\}$ & 0.333 & 0.834 & 0.834 & 0.005 & 0.005 & 0.952 & 0.021 & 0.833 & 0.007 & 0.005 & 0.858 & 0.021 & 0.833 & 0.007 & 0.005 & 0.858 & 0.021 \\
 &  & 0.667 & 0.599 & 0.599 & 0.007 & 0.007 & 0.951 & 0.029 & 0.597 & 0.013 & 0.007 & 0.801 & 0.029 & 0.597 & 0.013 & 0.007 & 0.801 & 0.029 \\
 &  & 1.000 & 0.390 & 0.390 & 0.008 & 0.008 & 0.953 & 0.032 & 0.388 & 0.015 & 0.008 & 0.784 & 0.032 & 0.388 & 0.015 & 0.008 & 0.784 & 0.032 \\
\addlinespace[3pt]
 & $\{1\}$ & 0.333 & 0.828 & 0.828 & 0.005 & 0.005 & 0.952 & 0.022 & 0.827 & 0.008 & 0.006 & 0.854 & 0.022 & 0.827 & 0.008 & 0.006 & 0.854 & 0.022 \\
 &  & 0.667 & 0.586 & 0.586 & 0.008 & 0.008 & 0.951 & 0.030 & 0.584 & 0.014 & 0.008 & 0.801 & 0.030 & 0.584 & 0.014 & 0.008 & 0.801 & 0.030 \\
 &  & 1.000 & 0.374 & 0.374 & 0.008 & 0.008 & 0.953 & 0.032 & 0.372 & 0.016 & 0.008 & 0.797 & 0.032 & 0.372 & 0.016 & 0.008 & 0.797 & 0.032 \\
\addlinespace[3pt]
 & $\varnothing$ & 0.333 & 0.807 & 0.807 & 0.006 & 0.006 & 0.952 & 0.024 & 0.806 & 0.009 & 0.006 & 0.867 & 0.024 & 0.806 & 0.009 & 0.006 & 0.867 & 0.024 \\
 &  & 0.667 & 0.545 & 0.545 & 0.008 & 0.008 & 0.951 & 0.032 & 0.544 & 0.014 & 0.008 & 0.808 & 0.032 & 0.544 & 0.014 & 0.008 & 0.808 & 0.032 \\
 &  & 1.000 & 0.328 & 0.328 & 0.008 & 0.008 & 0.953 & 0.031 & 0.327 & 0.015 & 0.008 & 0.795 & 0.031 & 0.327 & 0.015 & 0.008 & 0.795 & 0.031 \\
\bottomrule
\end{tabular}
\begin{tabnote}
\raggedright
CP denotes coverage probability, Estimate denotes the mean estimate, SD denotes the empirical standard deviation, SE denotes the mean estimated standard error, and Length is the mean interval length, across replicates. The nominal level for all confidence intervals is 0.95.
\end{tabnote}
\end{minipage}
\par
\newpage
\noindent\begin{minipage}[t]{\linewidth}
\centering
\fontsize{9.6}{10.9}\selectfont
\setlength{\tabcolsep}{2.7pt}
\renewcommand{\arraystretch}{1.10}
\captionof{table}{Confidence intervals in Scenario 2 with $n=500$ and 80\% censoring.}
\label{tab:s2-inference-c80-n500}
\begin{tabular}{@{}*{19}{c}@{}}
\toprule
 & & & & \multicolumn{5}{c}{$\mu_0,\beta_0$ known} & \multicolumn{5}{c}{$\mu_0$ known} & \multicolumn{5}{c}{Both estimated} \\
\cmidrule(lr){5-9}\cmidrule(lr){10-14}\cmidrule(l){15-19}
Function & $x$ & $t$ & True & Estimate & SD & SE & CP & Length & Estimate & SD & SE & CP & Length & Estimate & SD & SE & CP & Length \\
\midrule
$H_0(t)$ & --- & 0.333 & 0.056 & 0.056 & 0.011 & 0.011 & 0.936 & 0.043 & 0.055 & 0.011 & 0.011 & 0.915 & 0.042 & 0.055 & 0.011 & 0.011 & 0.915 & 0.042 \\
 &  & 0.667 & 0.159 & 0.159 & 0.020 & 0.020 & 0.954 & 0.079 & 0.155 & 0.021 & 0.020 & 0.916 & 0.077 & 0.155 & 0.021 & 0.020 & 0.916 & 0.077 \\
 &  & 1.000 & 0.292 & 0.292 & 0.030 & 0.030 & 0.949 & 0.117 & 0.286 & 0.034 & 0.029 & 0.895 & 0.115 & 0.286 & 0.034 & 0.029 & 0.895 & 0.115 \\
\midrule
$H_0(t\mid x)$ & $\{1,2\}$ & 0.333 & 0.054 & 0.054 & 0.011 & 0.010 & 0.936 & 0.041 & 0.055 & 0.012 & 0.011 & 0.916 & 0.042 & 0.055 & 0.012 & 0.011 & 0.916 & 0.042 \\
 &  & 0.667 & 0.152 & 0.153 & 0.019 & 0.019 & 0.954 & 0.076 & 0.156 & 0.024 & 0.020 & 0.895 & 0.077 & 0.156 & 0.024 & 0.020 & 0.895 & 0.077 \\
 &  & 1.000 & 0.280 & 0.280 & 0.029 & 0.029 & 0.949 & 0.112 & 0.286 & 0.039 & 0.029 & 0.862 & 0.115 & 0.286 & 0.039 & 0.029 & 0.862 & 0.115 \\
\addlinespace[3pt]
 & $\{1\}$ & 0.333 & 0.056 & 0.056 & 0.011 & 0.011 & 0.936 & 0.043 & 0.060 & 0.014 & 0.012 & 0.904 & 0.046 & 0.060 & 0.014 & 0.012 & 0.904 & 0.046 \\
 &  & 0.667 & 0.159 & 0.159 & 0.020 & 0.020 & 0.954 & 0.079 & 0.171 & 0.030 & 0.022 & 0.844 & 0.084 & 0.171 & 0.030 & 0.022 & 0.844 & 0.084 \\
 &  & 1.000 & 0.292 & 0.292 & 0.030 & 0.030 & 0.949 & 0.117 & 0.314 & 0.050 & 0.032 & 0.796 & 0.126 & 0.314 & 0.050 & 0.032 & 0.796 & 0.126 \\
\addlinespace[3pt]
 & $\varnothing$ & 0.333 & 0.064 & 0.063 & 0.013 & 0.012 & 0.936 & 0.049 & 0.072 & 0.021 & 0.014 & 0.907 & 0.055 & 0.072 & 0.021 & 0.014 & 0.907 & 0.055 \\
 &  & 0.667 & 0.180 & 0.180 & 0.022 & 0.023 & 0.954 & 0.089 & 0.204 & 0.048 & 0.026 & 0.850 & 0.101 & 0.204 & 0.048 & 0.026 & 0.850 & 0.101 \\
 &  & 1.000 & 0.331 & 0.331 & 0.034 & 0.034 & 0.949 & 0.133 & 0.375 & 0.083 & 0.038 & 0.797 & 0.150 & 0.375 & 0.083 & 0.038 & 0.797 & 0.150 \\
\midrule
$S_0(t\mid x)$ & $\{1,2\}$ & 0.333 & 0.948 & 0.948 & 0.010 & 0.010 & 0.936 & 0.039 & 0.947 & 0.011 & 0.010 & 0.916 & 0.040 & 0.947 & 0.011 & 0.010 & 0.916 & 0.040 \\
 &  & 0.667 & 0.859 & 0.859 & 0.016 & 0.017 & 0.954 & 0.065 & 0.856 & 0.020 & 0.017 & 0.895 & 0.066 & 0.856 & 0.020 & 0.017 & 0.895 & 0.066 \\
 &  & 1.000 & 0.756 & 0.756 & 0.022 & 0.022 & 0.949 & 0.085 & 0.752 & 0.029 & 0.022 & 0.862 & 0.086 & 0.752 & 0.029 & 0.022 & 0.862 & 0.086 \\
\addlinespace[3pt]
 & $\{1\}$ & 0.333 & 0.945 & 0.946 & 0.010 & 0.010 & 0.936 & 0.041 & 0.942 & 0.013 & 0.011 & 0.904 & 0.043 & 0.942 & 0.013 & 0.011 & 0.904 & 0.043 \\
 &  & 0.667 & 0.853 & 0.853 & 0.017 & 0.017 & 0.954 & 0.067 & 0.843 & 0.025 & 0.018 & 0.844 & 0.071 & 0.843 & 0.025 & 0.018 & 0.844 & 0.071 \\
 &  & 1.000 & 0.747 & 0.747 & 0.022 & 0.022 & 0.949 & 0.087 & 0.732 & 0.036 & 0.023 & 0.796 & 0.091 & 0.732 & 0.036 & 0.023 & 0.796 & 0.091 \\
\addlinespace[3pt]
 & $\varnothing$ & 0.333 & 0.938 & 0.939 & 0.012 & 0.012 & 0.936 & 0.046 & 0.931 & 0.019 & 0.013 & 0.907 & 0.051 & 0.931 & 0.019 & 0.013 & 0.907 & 0.051 \\
 &  & 0.667 & 0.835 & 0.835 & 0.018 & 0.019 & 0.954 & 0.074 & 0.816 & 0.037 & 0.021 & 0.850 & 0.082 & 0.816 & 0.037 & 0.021 & 0.850 & 0.082 \\
 &  & 1.000 & 0.718 & 0.719 & 0.024 & 0.024 & 0.949 & 0.095 & 0.689 & 0.051 & 0.026 & 0.797 & 0.102 & 0.689 & 0.051 & 0.026 & 0.797 & 0.102 \\
\bottomrule
\end{tabular}
\begin{tabnote}
\raggedright
CP denotes coverage probability, Estimate denotes the mean estimate, SD denotes the empirical standard deviation, SE denotes the mean estimated standard error, and Length is the mean interval length, across replicates. The nominal level for all confidence intervals is 0.95.
\end{tabnote}
\end{minipage}
\par
\newpage
\noindent\begin{minipage}[t]{\linewidth}
\centering
\fontsize{9.6}{10.9}\selectfont
\setlength{\tabcolsep}{2.7pt}
\renewcommand{\arraystretch}{1.10}
\captionof{table}{Confidence intervals in Scenario 2 with $n=2{,}000$ and 80\% censoring.}
\label{tab:s2-inference-c80-n2000}
\begin{tabular}{@{}*{19}{c}@{}}
\toprule
 & & & & \multicolumn{5}{c}{$\mu_0,\beta_0$ known} & \multicolumn{5}{c}{$\mu_0$ known} & \multicolumn{5}{c}{Both estimated} \\
\cmidrule(lr){5-9}\cmidrule(lr){10-14}\cmidrule(l){15-19}
Function & $x$ & $t$ & True & Estimate & SD & SE & CP & Length & Estimate & SD & SE & CP & Length & Estimate & SD & SE & CP & Length \\
\midrule
$H_0(t)$ & --- & 0.333 & 0.056 & 0.056 & 0.005 & 0.006 & 0.953 & 0.022 & 0.055 & 0.006 & 0.005 & 0.907 & 0.021 & 0.055 & 0.006 & 0.005 & 0.907 & 0.021 \\
 &  & 0.667 & 0.159 & 0.159 & 0.010 & 0.010 & 0.946 & 0.039 & 0.157 & 0.013 & 0.010 & 0.860 & 0.039 & 0.157 & 0.013 & 0.010 & 0.860 & 0.039 \\
 &  & 1.000 & 0.292 & 0.292 & 0.016 & 0.015 & 0.946 & 0.059 & 0.288 & 0.021 & 0.015 & 0.813 & 0.058 & 0.288 & 0.021 & 0.015 & 0.813 & 0.058 \\
\midrule
$H_0(t\mid x)$ & $\{1,2\}$ & 0.333 & 0.054 & 0.054 & 0.005 & 0.005 & 0.953 & 0.021 & 0.054 & 0.007 & 0.005 & 0.892 & 0.021 & 0.054 & 0.007 & 0.005 & 0.892 & 0.021 \\
 &  & 0.667 & 0.152 & 0.152 & 0.010 & 0.010 & 0.946 & 0.038 & 0.154 & 0.015 & 0.010 & 0.806 & 0.038 & 0.154 & 0.015 & 0.010 & 0.806 & 0.038 \\
 &  & 1.000 & 0.280 & 0.280 & 0.015 & 0.014 & 0.946 & 0.056 & 0.283 & 0.025 & 0.015 & 0.737 & 0.057 & 0.283 & 0.025 & 0.015 & 0.737 & 0.057 \\
\addlinespace[3pt]
 & $\{1\}$ & 0.333 & 0.056 & 0.056 & 0.005 & 0.006 & 0.953 & 0.022 & 0.058 & 0.008 & 0.006 & 0.854 & 0.022 & 0.058 & 0.008 & 0.006 & 0.854 & 0.022 \\
 &  & 0.667 & 0.159 & 0.159 & 0.010 & 0.010 & 0.946 & 0.039 & 0.166 & 0.019 & 0.010 & 0.729 & 0.041 & 0.166 & 0.019 & 0.010 & 0.729 & 0.041 \\
 &  & 1.000 & 0.292 & 0.292 & 0.016 & 0.015 & 0.946 & 0.059 & 0.304 & 0.033 & 0.016 & 0.647 & 0.061 & 0.304 & 0.033 & 0.016 & 0.647 & 0.061 \\
\addlinespace[3pt]
 & $\varnothing$ & 0.333 & 0.064 & 0.064 & 0.006 & 0.006 & 0.953 & 0.024 & 0.068 & 0.011 & 0.007 & 0.848 & 0.026 & 0.068 & 0.011 & 0.007 & 0.848 & 0.026 \\
 &  & 0.667 & 0.180 & 0.180 & 0.012 & 0.011 & 0.946 & 0.045 & 0.193 & 0.028 & 0.012 & 0.749 & 0.048 & 0.193 & 0.028 & 0.012 & 0.749 & 0.048 \\
 &  & 1.000 & 0.331 & 0.331 & 0.018 & 0.017 & 0.946 & 0.066 & 0.355 & 0.050 & 0.018 & 0.681 & 0.071 & 0.355 & 0.050 & 0.018 & 0.681 & 0.071 \\
\midrule
$S_0(t\mid x)$ & $\{1,2\}$ & 0.333 & 0.948 & 0.948 & 0.005 & 0.005 & 0.953 & 0.020 & 0.947 & 0.006 & 0.005 & 0.892 & 0.020 & 0.947 & 0.006 & 0.005 & 0.892 & 0.020 \\
 &  & 0.667 & 0.859 & 0.859 & 0.008 & 0.008 & 0.946 & 0.032 & 0.857 & 0.013 & 0.008 & 0.806 & 0.033 & 0.857 & 0.013 & 0.008 & 0.806 & 0.033 \\
 &  & 1.000 & 0.756 & 0.756 & 0.011 & 0.011 & 0.946 & 0.042 & 0.754 & 0.019 & 0.011 & 0.737 & 0.043 & 0.754 & 0.019 & 0.011 & 0.737 & 0.043 \\
\addlinespace[3pt]
 & $\{1\}$ & 0.333 & 0.945 & 0.945 & 0.005 & 0.005 & 0.953 & 0.020 & 0.943 & 0.008 & 0.005 & 0.854 & 0.021 & 0.943 & 0.008 & 0.005 & 0.854 & 0.021 \\
 &  & 0.667 & 0.853 & 0.853 & 0.009 & 0.009 & 0.946 & 0.034 & 0.847 & 0.016 & 0.009 & 0.729 & 0.035 & 0.847 & 0.016 & 0.009 & 0.729 & 0.035 \\
 &  & 1.000 & 0.747 & 0.747 & 0.012 & 0.011 & 0.946 & 0.044 & 0.738 & 0.024 & 0.011 & 0.647 & 0.045 & 0.738 & 0.024 & 0.011 & 0.647 & 0.045 \\
\addlinespace[3pt]
 & $\varnothing$ & 0.333 & 0.938 & 0.938 & 0.006 & 0.006 & 0.953 & 0.023 & 0.934 & 0.010 & 0.006 & 0.848 & 0.024 & 0.934 & 0.010 & 0.006 & 0.848 & 0.024 \\
 &  & 0.667 & 0.835 & 0.835 & 0.010 & 0.010 & 0.946 & 0.037 & 0.825 & 0.022 & 0.010 & 0.749 & 0.039 & 0.825 & 0.022 & 0.010 & 0.749 & 0.039 \\
 &  & 1.000 & 0.718 & 0.718 & 0.013 & 0.012 & 0.946 & 0.048 & 0.702 & 0.032 & 0.013 & 0.681 & 0.050 & 0.702 & 0.032 & 0.013 & 0.681 & 0.050 \\
\bottomrule
\end{tabular}
\begin{tabnote}
\raggedright
CP denotes coverage probability, Estimate denotes the mean estimate, SD denotes the empirical standard deviation, SE denotes the mean estimated standard error, and Length is the mean interval length, across replicates. The nominal level for all confidence intervals is 0.95.
\end{tabnote}
\end{minipage}
\par
\newpage
\noindent\begin{minipage}[t]{\linewidth}
\centering
\fontsize{9.6}{10.9}\selectfont
\setlength{\tabcolsep}{2.7pt}
\renewcommand{\arraystretch}{1.10}
\captionof{table}{Confidence intervals in Scenario 2 with $n=5{,}000$ and 80\% censoring.}
\label{tab:s2-inference-c80-n5000}
\begin{tabular}{@{}*{19}{c}@{}}
\toprule
 & & & & \multicolumn{5}{c}{$\mu_0,\beta_0$ known} & \multicolumn{5}{c}{$\mu_0$ known} & \multicolumn{5}{c}{Both estimated} \\
\cmidrule(lr){5-9}\cmidrule(lr){10-14}\cmidrule(l){15-19}
Function & $x$ & $t$ & True & Estimate & SD & SE & CP & Length & Estimate & SD & SE & CP & Length & Estimate & SD & SE & CP & Length \\
\midrule
$H_0(t)$ & --- & 0.333 & 0.056 & 0.056 & 0.003 & 0.003 & 0.941 & 0.014 & 0.056 & 0.004 & 0.003 & 0.892 & 0.014 & 0.056 & 0.004 & 0.003 & 0.892 & 0.014 \\
 &  & 0.667 & 0.159 & 0.159 & 0.006 & 0.006 & 0.952 & 0.025 & 0.158 & 0.009 & 0.006 & 0.841 & 0.025 & 0.158 & 0.009 & 0.006 & 0.841 & 0.025 \\
 &  & 1.000 & 0.292 & 0.291 & 0.009 & 0.009 & 0.950 & 0.037 & 0.290 & 0.015 & 0.009 & 0.783 & 0.037 & 0.290 & 0.015 & 0.009 & 0.783 & 0.037 \\
\midrule
$H_0(t\mid x)$ & $\{1,2\}$ & 0.333 & 0.054 & 0.054 & 0.003 & 0.003 & 0.941 & 0.013 & 0.054 & 0.005 & 0.003 & 0.849 & 0.013 & 0.054 & 0.005 & 0.003 & 0.849 & 0.013 \\
 &  & 0.667 & 0.152 & 0.152 & 0.006 & 0.006 & 0.952 & 0.024 & 0.154 & 0.011 & 0.006 & 0.754 & 0.024 & 0.154 & 0.011 & 0.006 & 0.754 & 0.024 \\
 &  & 1.000 & 0.280 & 0.279 & 0.009 & 0.009 & 0.950 & 0.036 & 0.283 & 0.019 & 0.009 & 0.691 & 0.036 & 0.283 & 0.019 & 0.009 & 0.691 & 0.036 \\
\addlinespace[3pt]
 & $\{1\}$ & 0.333 & 0.056 & 0.056 & 0.003 & 0.003 & 0.941 & 0.014 & 0.057 & 0.005 & 0.004 & 0.832 & 0.014 & 0.057 & 0.005 & 0.004 & 0.832 & 0.014 \\
 &  & 0.667 & 0.159 & 0.159 & 0.006 & 0.006 & 0.952 & 0.025 & 0.162 & 0.013 & 0.006 & 0.721 & 0.025 & 0.162 & 0.013 & 0.006 & 0.721 & 0.025 \\
 &  & 1.000 & 0.292 & 0.291 & 0.009 & 0.009 & 0.950 & 0.037 & 0.298 & 0.022 & 0.010 & 0.657 & 0.038 & 0.298 & 0.022 & 0.010 & 0.657 & 0.038 \\
\addlinespace[3pt]
 & $\varnothing$ & 0.333 & 0.064 & 0.064 & 0.004 & 0.004 & 0.941 & 0.015 & 0.065 & 0.007 & 0.004 & 0.847 & 0.016 & 0.065 & 0.007 & 0.004 & 0.847 & 0.016 \\
 &  & 0.667 & 0.180 & 0.180 & 0.007 & 0.007 & 0.952 & 0.028 & 0.185 & 0.016 & 0.007 & 0.780 & 0.029 & 0.185 & 0.016 & 0.007 & 0.780 & 0.029 \\
 &  & 1.000 & 0.331 & 0.330 & 0.011 & 0.011 & 0.950 & 0.042 & 0.340 & 0.029 & 0.011 & 0.721 & 0.043 & 0.340 & 0.029 & 0.011 & 0.721 & 0.043 \\
\midrule
$S_0(t\mid x)$ & $\{1,2\}$ & 0.333 & 0.948 & 0.948 & 0.003 & 0.003 & 0.941 & 0.012 & 0.947 & 0.004 & 0.003 & 0.849 & 0.013 & 0.947 & 0.004 & 0.003 & 0.849 & 0.013 \\
 &  & 0.667 & 0.859 & 0.859 & 0.005 & 0.005 & 0.952 & 0.021 & 0.857 & 0.009 & 0.005 & 0.754 & 0.021 & 0.857 & 0.009 & 0.005 & 0.754 & 0.021 \\
 &  & 1.000 & 0.756 & 0.756 & 0.007 & 0.007 & 0.950 & 0.027 & 0.754 & 0.014 & 0.007 & 0.691 & 0.027 & 0.754 & 0.014 & 0.007 & 0.691 & 0.027 \\
\addlinespace[3pt]
 & $\{1\}$ & 0.333 & 0.945 & 0.945 & 0.003 & 0.003 & 0.941 & 0.013 & 0.944 & 0.005 & 0.003 & 0.832 & 0.013 & 0.944 & 0.005 & 0.003 & 0.832 & 0.013 \\
 &  & 0.667 & 0.853 & 0.853 & 0.005 & 0.005 & 0.952 & 0.021 & 0.850 & 0.011 & 0.006 & 0.721 & 0.022 & 0.850 & 0.011 & 0.006 & 0.721 & 0.022 \\
 &  & 1.000 & 0.747 & 0.747 & 0.007 & 0.007 & 0.950 & 0.028 & 0.743 & 0.016 & 0.007 & 0.657 & 0.028 & 0.743 & 0.016 & 0.007 & 0.657 & 0.028 \\
\addlinespace[3pt]
 & $\varnothing$ & 0.333 & 0.938 & 0.938 & 0.004 & 0.004 & 0.941 & 0.015 & 0.937 & 0.006 & 0.004 & 0.847 & 0.015 & 0.937 & 0.006 & 0.004 & 0.847 & 0.015 \\
 &  & 0.667 & 0.835 & 0.836 & 0.006 & 0.006 & 0.952 & 0.024 & 0.831 & 0.013 & 0.006 & 0.780 & 0.024 & 0.831 & 0.013 & 0.006 & 0.780 & 0.024 \\
 &  & 1.000 & 0.718 & 0.719 & 0.008 & 0.008 & 0.950 & 0.030 & 0.712 & 0.020 & 0.008 & 0.721 & 0.031 & 0.712 & 0.020 & 0.008 & 0.721 & 0.031 \\
\bottomrule
\end{tabular}
\begin{tabnote}
\raggedright
CP denotes coverage probability, Estimate denotes the mean estimate, SD denotes the empirical standard deviation, SE denotes the mean estimated standard error, and Length is the mean interval length, across replicates. The nominal level for all confidence intervals is 0.95.
\end{tabnote}
\end{minipage}
\par
\newpage
\noindent\begin{minipage}[t]{\linewidth}
\centering
\fontsize{9.6}{10.9}\selectfont
\setlength{\tabcolsep}{2.7pt}
\renewcommand{\arraystretch}{1.10}
\captionof{table}{Confidence intervals in Scenario 2 with $n=10{,}000$ and 80\% censoring.}
\label{tab:s2-inference-c80-n10000}
\begin{tabular}{@{}*{19}{c}@{}}
\toprule
 & & & & \multicolumn{5}{c}{$\mu_0,\beta_0$ known} & \multicolumn{5}{c}{$\mu_0$ known} & \multicolumn{5}{c}{Both estimated} \\
\cmidrule(lr){5-9}\cmidrule(lr){10-14}\cmidrule(l){15-19}
Function & $x$ & $t$ & True & Estimate & SD & SE & CP & Length & Estimate & SD & SE & CP & Length & Estimate & SD & SE & CP & Length \\
\midrule
$H_0(t)$ & --- & 0.333 & 0.056 & 0.056 & 0.002 & 0.002 & 0.956 & 0.010 & 0.056 & 0.003 & 0.002 & 0.903 & 0.010 & 0.056 & 0.003 & 0.002 & 0.903 & 0.010 \\
 &  & 0.667 & 0.159 & 0.159 & 0.004 & 0.004 & 0.951 & 0.018 & 0.159 & 0.006 & 0.004 & 0.858 & 0.018 & 0.159 & 0.006 & 0.004 & 0.858 & 0.018 \\
 &  & 1.000 & 0.292 & 0.292 & 0.007 & 0.007 & 0.949 & 0.026 & 0.292 & 0.010 & 0.007 & 0.814 & 0.026 & 0.292 & 0.010 & 0.007 & 0.814 & 0.026 \\
\midrule
$H_0(t\mid x)$ & $\{1,2\}$ & 0.333 & 0.054 & 0.054 & 0.002 & 0.002 & 0.956 & 0.009 & 0.054 & 0.003 & 0.002 & 0.877 & 0.009 & 0.054 & 0.003 & 0.002 & 0.877 & 0.009 \\
 &  & 0.667 & 0.152 & 0.152 & 0.004 & 0.004 & 0.951 & 0.017 & 0.153 & 0.007 & 0.004 & 0.794 & 0.017 & 0.153 & 0.007 & 0.004 & 0.794 & 0.017 \\
 &  & 1.000 & 0.280 & 0.280 & 0.006 & 0.006 & 0.949 & 0.025 & 0.281 & 0.012 & 0.006 & 0.747 & 0.025 & 0.281 & 0.012 & 0.006 & 0.747 & 0.025 \\
\addlinespace[3pt]
 & $\{1\}$ & 0.333 & 0.056 & 0.056 & 0.002 & 0.002 & 0.956 & 0.010 & 0.057 & 0.003 & 0.002 & 0.852 & 0.010 & 0.057 & 0.003 & 0.002 & 0.852 & 0.010 \\
 &  & 0.667 & 0.159 & 0.159 & 0.004 & 0.004 & 0.951 & 0.018 & 0.160 & 0.008 & 0.005 & 0.779 & 0.018 & 0.160 & 0.008 & 0.005 & 0.779 & 0.018 \\
 &  & 1.000 & 0.292 & 0.292 & 0.007 & 0.007 & 0.949 & 0.026 & 0.294 & 0.015 & 0.007 & 0.747 & 0.026 & 0.294 & 0.015 & 0.007 & 0.747 & 0.026 \\
\addlinespace[3pt]
 & $\varnothing$ & 0.333 & 0.064 & 0.064 & 0.003 & 0.003 & 0.956 & 0.011 & 0.064 & 0.004 & 0.003 & 0.872 & 0.011 & 0.064 & 0.004 & 0.003 & 0.872 & 0.011 \\
 &  & 0.667 & 0.180 & 0.180 & 0.005 & 0.005 & 0.951 & 0.020 & 0.182 & 0.009 & 0.005 & 0.811 & 0.020 & 0.182 & 0.009 & 0.005 & 0.811 & 0.020 \\
 &  & 1.000 & 0.331 & 0.331 & 0.008 & 0.008 & 0.949 & 0.030 & 0.334 & 0.016 & 0.008 & 0.777 & 0.030 & 0.334 & 0.016 & 0.008 & 0.777 & 0.030 \\
\midrule
$S_0(t\mid x)$ & $\{1,2\}$ & 0.333 & 0.948 & 0.948 & 0.002 & 0.002 & 0.956 & 0.009 & 0.947 & 0.003 & 0.002 & 0.877 & 0.009 & 0.947 & 0.003 & 0.002 & 0.877 & 0.009 \\
 &  & 0.667 & 0.859 & 0.859 & 0.004 & 0.004 & 0.951 & 0.015 & 0.858 & 0.006 & 0.004 & 0.794 & 0.015 & 0.858 & 0.006 & 0.004 & 0.794 & 0.015 \\
 &  & 1.000 & 0.756 & 0.756 & 0.005 & 0.005 & 0.949 & 0.019 & 0.755 & 0.009 & 0.005 & 0.747 & 0.019 & 0.755 & 0.009 & 0.005 & 0.747 & 0.019 \\
\addlinespace[3pt]
 & $\{1\}$ & 0.333 & 0.945 & 0.945 & 0.002 & 0.002 & 0.956 & 0.009 & 0.945 & 0.003 & 0.002 & 0.852 & 0.009 & 0.945 & 0.003 & 0.002 & 0.852 & 0.009 \\
 &  & 0.667 & 0.853 & 0.853 & 0.004 & 0.004 & 0.951 & 0.015 & 0.852 & 0.007 & 0.004 & 0.779 & 0.015 & 0.852 & 0.007 & 0.004 & 0.779 & 0.015 \\
 &  & 1.000 & 0.747 & 0.747 & 0.005 & 0.005 & 0.949 & 0.020 & 0.745 & 0.011 & 0.005 & 0.747 & 0.020 & 0.745 & 0.011 & 0.005 & 0.747 & 0.020 \\
\addlinespace[3pt]
 & $\varnothing$ & 0.333 & 0.938 & 0.938 & 0.003 & 0.003 & 0.956 & 0.010 & 0.938 & 0.004 & 0.003 & 0.872 & 0.010 & 0.938 & 0.004 & 0.003 & 0.872 & 0.010 \\
 &  & 0.667 & 0.835 & 0.835 & 0.004 & 0.004 & 0.951 & 0.017 & 0.834 & 0.007 & 0.004 & 0.811 & 0.017 & 0.834 & 0.007 & 0.004 & 0.811 & 0.017 \\
 &  & 1.000 & 0.718 & 0.719 & 0.005 & 0.005 & 0.949 & 0.021 & 0.716 & 0.011 & 0.005 & 0.777 & 0.021 & 0.716 & 0.011 & 0.005 & 0.777 & 0.021 \\
\bottomrule
\end{tabular}
\begin{tabnote}
\raggedright
CP denotes coverage probability, Estimate denotes the mean estimate, SD denotes the empirical standard deviation, SE denotes the mean estimated standard error, and Length is the mean interval length, across replicates. The nominal level for all confidence intervals is 0.95.
\end{tabnote}
\end{minipage}
\par
\newpage
\noindent\begin{minipage}[t]{\linewidth}
\centering
\fontsize{9.6}{10.9}\selectfont
\setlength{\tabcolsep}{2.7pt}
\renewcommand{\arraystretch}{1.10}
\captionof{table}{Confidence intervals in Scenario 2 with $n=20{,}000$ and 80\% censoring.}
\label{tab:s2-inference-c80-n20000}
\begin{tabular}{@{}*{19}{c}@{}}
\toprule
 & & & & \multicolumn{5}{c}{$\mu_0,\beta_0$ known} & \multicolumn{5}{c}{$\mu_0$ known} & \multicolumn{5}{c}{Both estimated} \\
\cmidrule(lr){5-9}\cmidrule(lr){10-14}\cmidrule(l){15-19}
Function & $x$ & $t$ & True & Estimate & SD & SE & CP & Length & Estimate & SD & SE & CP & Length & Estimate & SD & SE & CP & Length \\
\midrule
$H_0(t)$ & --- & 0.333 & 0.056 & 0.056 & 0.002 & 0.002 & 0.953 & 0.007 & 0.056 & 0.002 & 0.002 & 0.924 & 0.007 & 0.056 & 0.002 & 0.002 & 0.924 & 0.007 \\
 &  & 0.667 & 0.159 & 0.159 & 0.003 & 0.003 & 0.948 & 0.012 & 0.159 & 0.004 & 0.003 & 0.893 & 0.012 & 0.159 & 0.004 & 0.003 & 0.893 & 0.012 \\
 &  & 1.000 & 0.292 & 0.292 & 0.005 & 0.005 & 0.951 & 0.019 & 0.293 & 0.006 & 0.005 & 0.871 & 0.019 & 0.293 & 0.006 & 0.005 & 0.871 & 0.019 \\
\midrule
$H_0(t\mid x)$ & $\{1,2\}$ & 0.333 & 0.054 & 0.054 & 0.002 & 0.002 & 0.953 & 0.007 & 0.054 & 0.002 & 0.002 & 0.909 & 0.007 & 0.054 & 0.002 & 0.002 & 0.909 & 0.007 \\
 &  & 0.667 & 0.152 & 0.152 & 0.003 & 0.003 & 0.948 & 0.012 & 0.153 & 0.004 & 0.003 & 0.880 & 0.012 & 0.153 & 0.004 & 0.003 & 0.880 & 0.012 \\
 &  & 1.000 & 0.280 & 0.280 & 0.005 & 0.005 & 0.951 & 0.018 & 0.281 & 0.007 & 0.005 & 0.859 & 0.018 & 0.281 & 0.007 & 0.005 & 0.859 & 0.018 \\
\addlinespace[3pt]
 & $\{1\}$ & 0.333 & 0.056 & 0.056 & 0.002 & 0.002 & 0.953 & 0.007 & 0.056 & 0.002 & 0.002 & 0.910 & 0.007 & 0.056 & 0.002 & 0.002 & 0.910 & 0.007 \\
 &  & 0.667 & 0.159 & 0.159 & 0.003 & 0.003 & 0.948 & 0.012 & 0.159 & 0.005 & 0.003 & 0.893 & 0.012 & 0.159 & 0.005 & 0.003 & 0.893 & 0.012 \\
 &  & 1.000 & 0.292 & 0.292 & 0.005 & 0.005 & 0.951 & 0.019 & 0.292 & 0.007 & 0.005 & 0.890 & 0.019 & 0.292 & 0.007 & 0.005 & 0.890 & 0.019 \\
\addlinespace[3pt]
 & $\varnothing$ & 0.333 & 0.064 & 0.064 & 0.002 & 0.002 & 0.953 & 0.008 & 0.064 & 0.002 & 0.002 & 0.913 & 0.008 & 0.064 & 0.002 & 0.002 & 0.913 & 0.008 \\
 &  & 0.667 & 0.180 & 0.180 & 0.004 & 0.004 & 0.948 & 0.014 & 0.180 & 0.005 & 0.004 & 0.871 & 0.014 & 0.180 & 0.005 & 0.004 & 0.871 & 0.014 \\
 &  & 1.000 & 0.331 & 0.331 & 0.005 & 0.005 & 0.951 & 0.021 & 0.331 & 0.009 & 0.005 & 0.853 & 0.021 & 0.331 & 0.009 & 0.005 & 0.853 & 0.021 \\
\midrule
$S_0(t\mid x)$ & $\{1,2\}$ & 0.333 & 0.948 & 0.948 & 0.002 & 0.002 & 0.953 & 0.006 & 0.947 & 0.002 & 0.002 & 0.909 & 0.006 & 0.947 & 0.002 & 0.002 & 0.909 & 0.006 \\
 &  & 0.667 & 0.859 & 0.859 & 0.003 & 0.003 & 0.948 & 0.010 & 0.858 & 0.004 & 0.003 & 0.880 & 0.010 & 0.858 & 0.004 & 0.003 & 0.880 & 0.010 \\
 &  & 1.000 & 0.756 & 0.756 & 0.003 & 0.003 & 0.951 & 0.013 & 0.755 & 0.005 & 0.003 & 0.859 & 0.013 & 0.755 & 0.005 & 0.003 & 0.859 & 0.013 \\
\addlinespace[3pt]
 & $\{1\}$ & 0.333 & 0.945 & 0.945 & 0.002 & 0.002 & 0.953 & 0.006 & 0.945 & 0.002 & 0.002 & 0.910 & 0.006 & 0.945 & 0.002 & 0.002 & 0.910 & 0.006 \\
 &  & 0.667 & 0.853 & 0.853 & 0.003 & 0.003 & 0.948 & 0.011 & 0.853 & 0.004 & 0.003 & 0.893 & 0.011 & 0.853 & 0.004 & 0.003 & 0.893 & 0.011 \\
 &  & 1.000 & 0.747 & 0.747 & 0.004 & 0.004 & 0.951 & 0.014 & 0.746 & 0.006 & 0.004 & 0.890 & 0.014 & 0.746 & 0.006 & 0.004 & 0.890 & 0.014 \\
\addlinespace[3pt]
 & $\varnothing$ & 0.333 & 0.938 & 0.938 & 0.002 & 0.002 & 0.953 & 0.007 & 0.938 & 0.002 & 0.002 & 0.913 & 0.007 & 0.938 & 0.002 & 0.002 & 0.913 & 0.007 \\
 &  & 0.667 & 0.835 & 0.835 & 0.003 & 0.003 & 0.948 & 0.012 & 0.835 & 0.004 & 0.003 & 0.871 & 0.012 & 0.835 & 0.004 & 0.003 & 0.871 & 0.012 \\
 &  & 1.000 & 0.718 & 0.718 & 0.004 & 0.004 & 0.951 & 0.015 & 0.718 & 0.006 & 0.004 & 0.853 & 0.015 & 0.718 & 0.006 & 0.004 & 0.853 & 0.015 \\
\bottomrule
\end{tabular}
\begin{tabnote}
\raggedright
CP denotes coverage probability, Estimate denotes the mean estimate, SD denotes the empirical standard deviation, SE denotes the mean estimated standard error, and Length is the mean interval length, across replicates. The nominal level for all confidence intervals is 0.95.
\end{tabnote}
\end{minipage}
\par
\newpage
\noindent\begin{minipage}[t]{\linewidth}
\centering
\fontsize{9.6}{10.9}\selectfont
\setlength{\tabcolsep}{2.7pt}
\renewcommand{\arraystretch}{1.00}
\captionof{table}{Confidence intervals in Scenario 2 with $n=50{,}000$ and 80\% censoring.}
\label{tab:s2-inference-c80-n50000}
\begin{tabular}{@{}*{19}{c}@{}}
\toprule
 & & & & \multicolumn{5}{c}{$\mu_0,\beta_0$ known} & \multicolumn{5}{c}{$\mu_0$ known} & \multicolumn{5}{c}{Both estimated} \\
\cmidrule(lr){5-9}\cmidrule(lr){10-14}\cmidrule(l){15-19}
Function & $x$ & $t$ & True & Estimate & SD & SE & CP & Length & Estimate & SD & SE & CP & Length & Estimate & SD & SE & CP & Length \\
\midrule
$H_0(t)$ & --- & 0.333 & 0.056 & 0.056 & 0.001 & 0.001 & 0.950 & 0.004 & 0.056 & 0.001 & 0.001 & 0.948 & 0.004 & 0.056 & 0.001 & 0.001 & 0.948 & 0.004 \\
 &  & 0.667 & 0.159 & 0.159 & 0.002 & 0.002 & 0.941 & 0.008 & 0.159 & 0.002 & 0.002 & 0.931 & 0.008 & 0.159 & 0.002 & 0.002 & 0.931 & 0.008 \\
 &  & 1.000 & 0.292 & 0.292 & 0.003 & 0.003 & 0.953 & 0.012 & 0.292 & 0.003 & 0.003 & 0.937 & 0.012 & 0.292 & 0.003 & 0.003 & 0.937 & 0.012 \\
\midrule
$H_0(t\mid x)$ & $\{1,2\}$ & 0.333 & 0.054 & 0.054 & 0.001 & 0.001 & 0.950 & 0.004 & 0.054 & 0.001 & 0.001 & 0.948 & 0.004 & 0.054 & 0.001 & 0.001 & 0.948 & 0.004 \\
 &  & 0.667 & 0.152 & 0.152 & 0.002 & 0.002 & 0.941 & 0.008 & 0.153 & 0.002 & 0.002 & 0.933 & 0.008 & 0.153 & 0.002 & 0.002 & 0.933 & 0.008 \\
 &  & 1.000 & 0.280 & 0.280 & 0.003 & 0.003 & 0.953 & 0.011 & 0.280 & 0.003 & 0.003 & 0.942 & 0.011 & 0.280 & 0.003 & 0.003 & 0.942 & 0.011 \\
\addlinespace[3pt]
 & $\{1\}$ & 0.333 & 0.056 & 0.056 & 0.001 & 0.001 & 0.950 & 0.004 & 0.056 & 0.001 & 0.001 & 0.949 & 0.004 & 0.056 & 0.001 & 0.001 & 0.949 & 0.004 \\
 &  & 0.667 & 0.159 & 0.159 & 0.002 & 0.002 & 0.941 & 0.008 & 0.159 & 0.002 & 0.002 & 0.940 & 0.008 & 0.159 & 0.002 & 0.002 & 0.940 & 0.008 \\
 &  & 1.000 & 0.292 & 0.292 & 0.003 & 0.003 & 0.953 & 0.012 & 0.292 & 0.003 & 0.003 & 0.951 & 0.012 & 0.292 & 0.003 & 0.003 & 0.951 & 0.012 \\
\addlinespace[3pt]
 & $\varnothing$ & 0.333 & 0.064 & 0.064 & 0.001 & 0.001 & 0.950 & 0.005 & 0.064 & 0.001 & 0.001 & 0.943 & 0.005 & 0.064 & 0.001 & 0.001 & 0.943 & 0.005 \\
 &  & 0.667 & 0.180 & 0.180 & 0.002 & 0.002 & 0.941 & 0.009 & 0.180 & 0.002 & 0.002 & 0.921 & 0.009 & 0.180 & 0.002 & 0.002 & 0.921 & 0.009 \\
 &  & 1.000 & 0.331 & 0.331 & 0.003 & 0.003 & 0.953 & 0.013 & 0.331 & 0.004 & 0.003 & 0.925 & 0.013 & 0.331 & 0.004 & 0.003 & 0.925 & 0.013 \\
\midrule
$S_0(t\mid x)$ & $\{1,2\}$ & 0.333 & 0.948 & 0.948 & 0.001 & 0.001 & 0.950 & 0.004 & 0.947 & 0.001 & 0.001 & 0.948 & 0.004 & 0.947 & 0.001 & 0.001 & 0.948 & 0.004 \\
 &  & 0.667 & 0.859 & 0.859 & 0.002 & 0.002 & 0.941 & 0.006 & 0.859 & 0.002 & 0.002 & 0.933 & 0.006 & 0.859 & 0.002 & 0.002 & 0.933 & 0.006 \\
 &  & 1.000 & 0.756 & 0.756 & 0.002 & 0.002 & 0.953 & 0.008 & 0.756 & 0.002 & 0.002 & 0.942 & 0.009 & 0.756 & 0.002 & 0.002 & 0.942 & 0.009 \\
\addlinespace[3pt]
 & $\{1\}$ & 0.333 & 0.945 & 0.945 & 0.001 & 0.001 & 0.950 & 0.004 & 0.945 & 0.001 & 0.001 & 0.949 & 0.004 & 0.945 & 0.001 & 0.001 & 0.949 & 0.004 \\
 &  & 0.667 & 0.853 & 0.853 & 0.002 & 0.002 & 0.941 & 0.007 & 0.853 & 0.002 & 0.002 & 0.940 & 0.007 & 0.853 & 0.002 & 0.002 & 0.940 & 0.007 \\
 &  & 1.000 & 0.747 & 0.747 & 0.002 & 0.002 & 0.953 & 0.009 & 0.747 & 0.002 & 0.002 & 0.951 & 0.009 & 0.747 & 0.002 & 0.002 & 0.951 & 0.009 \\
\addlinespace[3pt]
 & $\varnothing$ & 0.333 & 0.938 & 0.938 & 0.001 & 0.001 & 0.950 & 0.005 & 0.938 & 0.001 & 0.001 & 0.943 & 0.005 & 0.938 & 0.001 & 0.001 & 0.943 & 0.005 \\
 &  & 0.667 & 0.835 & 0.835 & 0.002 & 0.002 & 0.941 & 0.007 & 0.835 & 0.002 & 0.002 & 0.921 & 0.007 & 0.835 & 0.002 & 0.002 & 0.921 & 0.007 \\
 &  & 1.000 & 0.718 & 0.718 & 0.002 & 0.002 & 0.953 & 0.010 & 0.719 & 0.003 & 0.002 & 0.925 & 0.010 & 0.719 & 0.003 & 0.002 & 0.925 & 0.010 \\
\bottomrule
\end{tabular}
\begin{tabnote}
\raggedright
CP denotes coverage probability, Estimate denotes the mean estimate, SD denotes the empirical standard deviation, SE denotes the mean estimated standard error, and Length is the mean interval length, across replicates. The nominal level for all confidence intervals is 0.95.
\end{tabnote}
\end{minipage}
\par
\par\addvspace{6pt}

%% file: s2-bands.tex
\noindent
\begin{minipage}[t]{0.485\linewidth}
\centering
\fontsize{9}{10.5}\selectfont
\setlength{\tabcolsep}{3pt}
\renewcommand{\arraystretch}{1.00}
\captionof{table}{Simultaneous confidence bands in Scenario 2 with 20\% censoring and $n\in\{500,2{,}000,5{,}000\}$.}
\label{tab:s2-bands-c20}
\begin{tabular}{@{}cccccccc@{}}
\toprule
 &  & \multicolumn{2}{c}{$\mu_0,\beta_0$ known} & \multicolumn{2}{c}{$\mu_0$ known} & \multicolumn{2}{c}{Both estimated} \\
\cmidrule(lr){3-4}\cmidrule(lr){5-6}\cmidrule(l){7-8}
Function & $x$ & CP & Width & CP & Width & CP & Width \\
\midrule
\multicolumn{8}{c}{$n=500$} \\
$H_0(t)$ & --- & 0.956 & 1.064 & 0.901 & 1.061 & 0.901 & 1.061 \\
\addlinespace[2pt]
$H_0(t\mid x)$ & $\{1,2\}$ & 0.956 & 1.021 & 0.865 & 1.049 & 0.865 & 1.049 \\
 & $\{1\}$ & 0.956 & 1.064 & 0.807 & 1.131 & 0.807 & 1.131 \\
 & $\varnothing$ & 0.956 & 1.206 & 0.764 & 1.336 & 0.764 & 1.336 \\
\addlinespace[2pt]
$S_0(t\mid x)$ & $\{1,2\}$ & 0.956 & 0.367 & 0.865 & 0.371 & 0.865 & 0.371 \\
 & $\{1\}$ & 0.956 & 0.370 & 0.807 & 0.377 & 0.807 & 0.377 \\
 & $\varnothing$ & 0.956 & 0.380 & 0.764 & 0.388 & 0.764 & 0.388 \\
\midrule
\multicolumn{8}{c}{$n=2{,}000$} \\
$H_0(t)$ & --- & 0.951 & 0.549 & 0.888 & 0.549 & 0.888 & 0.549 \\
\addlinespace[2pt]
$H_0(t\mid x)$ & $\{1,2\}$ & 0.951 & 0.526 & 0.843 & 0.531 & 0.843 & 0.531 \\
 & $\{1\}$ & 0.951 & 0.549 & 0.787 & 0.557 & 0.787 & 0.557 \\
 & $\varnothing$ & 0.951 & 0.622 & 0.797 & 0.635 & 0.797 & 0.635 \\
\addlinespace[2pt]
$S_0(t\mid x)$ & $\{1,2\}$ & 0.951 & 0.203 & 0.843 & 0.204 & 0.843 & 0.204 \\
 & $\{1\}$ & 0.951 & 0.206 & 0.787 & 0.207 & 0.787 & 0.207 \\
 & $\varnothing$ & 0.951 & 0.213 & 0.797 & 0.214 & 0.797 & 0.214 \\
\midrule
\multicolumn{8}{c}{$n=5{,}000$} \\
$H_0(t)$ & --- & 0.954 & 0.353 & 0.920 & 0.354 & 0.920 & 0.354 \\
\addlinespace[2pt]
$H_0(t\mid x)$ & $\{1,2\}$ & 0.954 & 0.339 & 0.900 & 0.340 & 0.900 & 0.340 \\
 & $\{1\}$ & 0.954 & 0.353 & 0.895 & 0.354 & 0.895 & 0.354 \\
 & $\varnothing$ & 0.954 & 0.400 & 0.879 & 0.401 & 0.879 & 0.401 \\
\addlinespace[2pt]
$S_0(t\mid x)$ & $\{1,2\}$ & 0.954 & 0.134 & 0.900 & 0.135 & 0.900 & 0.135 \\
 & $\{1\}$ & 0.954 & 0.136 & 0.895 & 0.136 & 0.895 & 0.136 \\
 & $\varnothing$ & 0.954 & 0.142 & 0.879 & 0.142 & 0.879 & 0.142 \\
\bottomrule
\end{tabular}
\begin{tabnote}
\raggedright
CP denotes the coverage probability, and Width is the mean time-averaged width of a simultaneous confidence band across replicates, where the time-averaged width of a confidence band $[L(t),U(t)]$ is defined as $\tau^{-1}\int_{0}^{\tau}\{U(t)-L(t)\}dt$. All bands have nominal coverage 95\%.
\end{tabnote}
\end{minipage}
\hfill
\begin{minipage}[t]{0.485\linewidth}
\centering
\fontsize{9}{10.5}\selectfont
\setlength{\tabcolsep}{3pt}
\renewcommand{\arraystretch}{1.00}
\captionof{table}{Simultaneous confidence bands in Scenario 2 with 50\% censoring and $n\in\{500,2{,}000,5{,}000\}$.}
\label{tab:s2-bands-c50}
\begin{tabular}{@{}cccccccc@{}}
\toprule
 &  & \multicolumn{2}{c}{$\mu_0,\beta_0$ known} & \multicolumn{2}{c}{$\mu_0$ known} & \multicolumn{2}{c}{Both estimated} \\
\cmidrule(lr){3-4}\cmidrule(lr){5-6}\cmidrule(l){7-8}
Function & $x$ & CP & Width & CP & Width & CP & Width \\
\midrule
\multicolumn{8}{c}{$n=500$} \\
$H_0(t)$ & --- & 0.957 & 0.278 & 0.871 & 0.274 & 0.871 & 0.274 \\
\addlinespace[2pt]
$H_0(t\mid x)$ & $\{1,2\}$ & 0.957 & 0.267 & 0.812 & 0.272 & 0.812 & 0.272 \\
 & $\{1\}$ & 0.957 & 0.278 & 0.698 & 0.296 & 0.698 & 0.296 \\
 & $\varnothing$ & 0.957 & 0.315 & 0.714 & 0.350 & 0.714 & 0.350 \\
\addlinespace[2pt]
$S_0(t\mid x)$ & $\{1,2\}$ & 0.957 & 0.182 & 0.812 & 0.184 & 0.812 & 0.184 \\
 & $\{1\}$ & 0.957 & 0.187 & 0.698 & 0.194 & 0.698 & 0.194 \\
 & $\varnothing$ & 0.957 & 0.202 & 0.714 & 0.214 & 0.714 & 0.214 \\
\midrule
\multicolumn{8}{c}{$n=2{,}000$} \\
$H_0(t)$ & --- & 0.944 & 0.144 & 0.793 & 0.143 & 0.793 & 0.143 \\
\addlinespace[2pt]
$H_0(t\mid x)$ & $\{1,2\}$ & 0.944 & 0.138 & 0.720 & 0.139 & 0.720 & 0.139 \\
 & $\{1\}$ & 0.944 & 0.144 & 0.629 & 0.148 & 0.629 & 0.148 \\
 & $\varnothing$ & 0.944 & 0.163 & 0.692 & 0.170 & 0.692 & 0.170 \\
\addlinespace[2pt]
$S_0(t\mid x)$ & $\{1,2\}$ & 0.944 & 0.096 & 0.720 & 0.096 & 0.720 & 0.096 \\
 & $\{1\}$ & 0.944 & 0.099 & 0.629 & 0.100 & 0.629 & 0.100 \\
 & $\varnothing$ & 0.944 & 0.107 & 0.692 & 0.110 & 0.692 & 0.110 \\
\midrule
\multicolumn{8}{c}{$n=5{,}000$} \\
$H_0(t)$ & --- & 0.952 & 0.093 & 0.834 & 0.093 & 0.834 & 0.093 \\
\addlinespace[2pt]
$H_0(t\mid x)$ & $\{1,2\}$ & 0.952 & 0.089 & 0.784 & 0.089 & 0.784 & 0.089 \\
 & $\{1\}$ & 0.952 & 0.093 & 0.790 & 0.093 & 0.790 & 0.093 \\
 & $\varnothing$ & 0.952 & 0.105 & 0.789 & 0.106 & 0.789 & 0.106 \\
\addlinespace[2pt]
$S_0(t\mid x)$ & $\{1,2\}$ & 0.952 & 0.062 & 0.784 & 0.062 & 0.784 & 0.062 \\
 & $\{1\}$ & 0.952 & 0.064 & 0.790 & 0.064 & 0.790 & 0.064 \\
 & $\varnothing$ & 0.952 & 0.069 & 0.789 & 0.070 & 0.789 & 0.070 \\
\bottomrule
\end{tabular}
\begin{tabnote}
\raggedright
CP denotes the coverage probability, and Width is the mean time-averaged width of a simultaneous confidence band across replicates, where the time-averaged width of a confidence band $[L(t),U(t)]$ is defined as $\tau^{-1}\int_{0}^{\tau}\{U(t)-L(t)\}dt$. All bands have nominal coverage 95\%.
\end{tabnote}
\end{minipage}
\par
\newpage
\noindent
\begin{minipage}[t]{0.485\linewidth}
\centering
\fontsize{9}{10.5}\selectfont
\setlength{\tabcolsep}{3pt}
\renewcommand{\arraystretch}{1.00}
\captionof{table}{Simultaneous confidence bands in Scenario 2 with 80\% censoring and $n\in\{500,2{,}000,5{,}000\}$.}
\label{tab:s2-bands-c80-small}
\par\vspace{12pt}
\begin{tabular}{@{}cccccccc@{}}
\toprule
 &  & \multicolumn{2}{c}{$\mu_0,\beta_0$ known} & \multicolumn{2}{c}{$\mu_0$ known} & \multicolumn{2}{c}{Both estimated} \\
\cmidrule(lr){3-4}\cmidrule(lr){5-6}\cmidrule(l){7-8}
Function & $x$ & CP & Width & CP & Width & CP & Width \\
\midrule
\multicolumn{8}{c}{$n=500$} \\
$H_0(t)$ & --- & 0.953 & 0.119 & 0.902 & 0.116 & 0.902 & 0.116 \\
\addlinespace[2pt]
$H_0(t\mid x)$ & $\{1,2\}$ & 0.953 & 0.114 & 0.865 & 0.116 & 0.865 & 0.116 \\
 & $\{1\}$ & 0.953 & 0.119 & 0.802 & 0.127 & 0.802 & 0.127 \\
 & $\varnothing$ & 0.953 & 0.134 & 0.809 & 0.152 & 0.809 & 0.152 \\
\addlinespace[2pt]
$S_0(t\mid x)$ & $\{1,2\}$ & 0.953 & 0.100 & 0.865 & 0.102 & 0.865 & 0.102 \\
 & $\{1\}$ & 0.953 & 0.104 & 0.802 & 0.110 & 0.802 & 0.110 \\
 & $\varnothing$ & 0.953 & 0.116 & 0.809 & 0.128 & 0.809 & 0.128 \\
\midrule
\multicolumn{8}{c}{$n=2{,}000$} \\
$H_0(t)$ & --- & 0.944 & 0.062 & 0.813 & 0.061 & 0.813 & 0.061 \\
\addlinespace[2pt]
$H_0(t\mid x)$ & $\{1,2\}$ & 0.944 & 0.060 & 0.739 & 0.060 & 0.739 & 0.060 \\
 & $\{1\}$ & 0.944 & 0.062 & 0.651 & 0.065 & 0.651 & 0.065 \\
 & $\varnothing$ & 0.944 & 0.070 & 0.688 & 0.076 & 0.688 & 0.076 \\
\addlinespace[2pt]
$S_0(t\mid x)$ & $\{1,2\}$ & 0.944 & 0.053 & 0.739 & 0.054 & 0.739 & 0.054 \\
 & $\{1\}$ & 0.944 & 0.055 & 0.651 & 0.057 & 0.651 & 0.057 \\
 & $\varnothing$ & 0.944 & 0.061 & 0.688 & 0.065 & 0.688 & 0.065 \\
\midrule
\multicolumn{8}{c}{$n=5{,}000$} \\
$H_0(t)$ & --- & 0.950 & 0.040 & 0.789 & 0.040 & 0.789 & 0.040 \\
\addlinespace[2pt]
$H_0(t\mid x)$ & $\{1,2\}$ & 0.950 & 0.038 & 0.693 & 0.039 & 0.693 & 0.039 \\
 & $\{1\}$ & 0.950 & 0.040 & 0.666 & 0.041 & 0.666 & 0.041 \\
 & $\varnothing$ & 0.950 & 0.045 & 0.728 & 0.047 & 0.728 & 0.047 \\
\addlinespace[2pt]
$S_0(t\mid x)$ & $\{1,2\}$ & 0.950 & 0.034 & 0.693 & 0.035 & 0.693 & 0.035 \\
 & $\{1\}$ & 0.950 & 0.036 & 0.666 & 0.036 & 0.666 & 0.036 \\
 & $\varnothing$ & 0.950 & 0.040 & 0.728 & 0.041 & 0.728 & 0.041 \\
\bottomrule
\end{tabular}
\begin{tabnote}
\raggedright
CP denotes the coverage probability, and Width is the mean time-averaged width of a simultaneous confidence band across replicates, where the time-averaged width of a confidence band $[L(t),U(t)]$ is defined as $\tau^{-1}\int_{0}^{\tau}\{U(t)-L(t)\}dt$. All bands have nominal coverage 95\%.
\end{tabnote}
\end{minipage}
\hfill
\begin{minipage}[t]{0.485\linewidth}
\centering
\fontsize{9}{10.5}\selectfont
\setlength{\tabcolsep}{3pt}
\renewcommand{\arraystretch}{1.00}
\captionof{table}{Simultaneous confidence bands in Scenario 2 with 80\% censoring and $n\in\{10{,}000,20{,}000,50{,}000\}$.}
\label{tab:s2-bands-c80-large}
\begin{tabular}{@{}cccccccc@{}}
\toprule
 &  & \multicolumn{2}{c}{$\mu_0,\beta_0$ known} & \multicolumn{2}{c}{$\mu_0$ known} & \multicolumn{2}{c}{Both estimated} \\
\cmidrule(lr){3-4}\cmidrule(lr){5-6}\cmidrule(l){7-8}
Function & $x$ & CP & Width & CP & Width & CP & Width \\
\midrule
\multicolumn{8}{c}{$n=10{,}000$} \\
$H_0(t)$ & --- & 0.950 & 0.029 & 0.809 & 0.029 & 0.809 & 0.029 \\
\addlinespace[2pt]
$H_0(t\mid x)$ & $\{1,2\}$ & 0.950 & 0.028 & 0.743 & 0.028 & 0.743 & 0.028 \\
 & $\{1\}$ & 0.950 & 0.029 & 0.749 & 0.029 & 0.749 & 0.029 \\
 & $\varnothing$ & 0.950 & 0.033 & 0.783 & 0.033 & 0.783 & 0.033 \\
\addlinespace[2pt]
$S_0(t\mid x)$ & $\{1,2\}$ & 0.950 & 0.025 & 0.743 & 0.025 & 0.743 & 0.025 \\
 & $\{1\}$ & 0.950 & 0.026 & 0.749 & 0.026 & 0.749 & 0.026 \\
 & $\varnothing$ & 0.950 & 0.028 & 0.783 & 0.029 & 0.783 & 0.029 \\
\midrule
\multicolumn{8}{c}{$n=20{,}000$} \\
$H_0(t)$ & --- & 0.955 & 0.020 & 0.872 & 0.021 & 0.872 & 0.021 \\
\addlinespace[2pt]
$H_0(t\mid x)$ & $\{1,2\}$ & 0.955 & 0.020 & 0.863 & 0.020 & 0.863 & 0.020 \\
 & $\{1\}$ & 0.955 & 0.020 & 0.893 & 0.021 & 0.893 & 0.021 \\
 & $\varnothing$ & 0.955 & 0.023 & 0.856 & 0.023 & 0.856 & 0.023 \\
\addlinespace[2pt]
$S_0(t\mid x)$ & $\{1,2\}$ & 0.955 & 0.018 & 0.863 & 0.018 & 0.863 & 0.018 \\
 & $\{1\}$ & 0.955 & 0.018 & 0.893 & 0.018 & 0.893 & 0.018 \\
 & $\varnothing$ & 0.955 & 0.020 & 0.856 & 0.020 & 0.856 & 0.020 \\
\midrule
\multicolumn{8}{c}{$n=50{,}000$} \\
$H_0(t)$ & --- & 0.951 & 0.013 & 0.938 & 0.013 & 0.938 & 0.013 \\
\addlinespace[2pt]
$H_0(t\mid x)$ & $\{1,2\}$ & 0.951 & 0.013 & 0.942 & 0.013 & 0.942 & 0.013 \\
 & $\{1\}$ & 0.951 & 0.013 & 0.951 & 0.013 & 0.951 & 0.013 \\
 & $\varnothing$ & 0.951 & 0.015 & 0.925 & 0.015 & 0.925 & 0.015 \\
\addlinespace[2pt]
$S_0(t\mid x)$ & $\{1,2\}$ & 0.951 & 0.011 & 0.942 & 0.011 & 0.942 & 0.011 \\
 & $\{1\}$ & 0.951 & 0.012 & 0.951 & 0.012 & 0.951 & 0.012 \\
 & $\varnothing$ & 0.951 & 0.013 & 0.925 & 0.013 & 0.925 & 0.013 \\
\bottomrule
\end{tabular}
\begin{tabnote}
\raggedright
CP denotes the coverage probability, and Width is the mean time-averaged width of a simultaneous confidence band across replicates, where the time-averaged width of a confidence band $[L(t),U(t)]$ is defined as $\tau^{-1}\int_{0}^{\tau}\{U(t)-L(t)\}dt$. All bands have nominal coverage 95\%.
\end{tabnote}
\end{minipage}
\par

%% file: appendix-scenario3.tex
\clearpage
\section{Simulation Results for Scenario 3}
\label{app:simulation-s3}

Results for Scenario 3 are summarized in
Tables~\ref{tab:s3-parameters-c20}--\ref{tab:s3-bands-c80-large}
and Figs.~\ref{fig:s3-prediction-c20}--\ref{fig:s3-prediction-c80}.
Each configuration uses 2,000 replicates, as described in
Section~\ref{subsec:simulation-design}.

Scenario 3 extends the investigation in Scenario 2 to settings
where the true anchor point $\mu_0$ is also difficult to estimate.
Specifically, the population Fr\'echet objective function
$E\{d^2(X,a)\}$ takes similar values at $a=\mu_0$ and an alternative
anchor, making these anchor points difficult to distinguish.

Tables~\ref{tab:s3-parameters-c20}--\ref{tab:s3-parameters-c80}
show that the proportions of replicates in which the estimated
anchor point $\widehat\mu_n$ equals its true value
$\mu_0=\{1,2,3\}$ range from 0.612 to 0.998,
with mean Jaccard distances from $\mu_0$ ranging from 0.001
to 0.097.
In the remaining replicates, $\widehat\mu_n=\{1,2,3,4\}$.
In every configuration, $\widehat\beta_n(\mu_0)$ equals
$\beta_0=\{5,6\}$ more frequently than
$\widehat\beta_n(\widehat\mu_n)$ and has a smaller mean
Jaccard distance from $\beta_0$.
With 80\% censoring, increasing $n$ from 5,000 to 50,000
increases the proportion of replicates in which
$\widehat\mu_n=\mu_0$ from 0.809 to 0.998 and that in which
$\widehat\beta_n(\widehat\mu_n)=\beta_0$ from 0.497 to 0.998.
The mean Jaccard distance between
$\widehat\beta_n(\widehat\mu_n)$ and $\beta_0$ decreases
from 0.226 to 0.001.
At $n=50{,}000$ with 80\% censoring,
$\widehat\beta_n(\mu_0)=\beta_0$ in every replicate.

\input{s3-parameters}

Tables~\ref{tab:s3-inference-c20-n500}--\ref{tab:s3-inference-c80-n50000}
show the results for all three functions $H_0(t)$,
$H_0(t\mid x)$ and $S_0(t\mid x)$ across the evaluated times
and covariate values.
When both $\mu_0$ and $\beta_0$ are known, the mean estimates
are close to the true values, the mean estimated standard
errors closely match the empirical standard deviations,
and coverage probabilities range from 0.933 to 0.958.
When $\mu_0$ is known and $\beta_0$ is estimated,
coverage probabilities range from 0.775 to 0.958.
Estimating $\mu_0$ generally increases the empirical standard
deviations, while the mean estimated standard errors and
interval lengths change little; the resulting coverage
probabilities range from 0.701 to 0.958.
With 80\% censoring, increasing $n$ from 5,000 to 50,000
changes the coverage probabilities with both parameters
estimated from 0.722--0.892 to 0.947--0.958,
bringing them closer to the nominal level.
Intervals for $H_0(t)$ and $H_0(t\mid x)$ become wider at
later times, whereas the lengths of confidence intervals
for $S_0(t\mid x)$ vary with both time and the covariate value.

\begin{widepages}
\input{s3-inference}

Tables~\ref{tab:s3-bands-c20}--\ref{tab:s3-bands-c80-large}
show that, when both $\mu_0$ and $\beta_0$ are known,
the simultaneous confidence bands have coverage probabilities
of 0.935--0.959 across configurations, close to the nominal
level of 0.95.
When $\beta_0$ is estimated by $\widehat\beta_n(\mu_0)$,
coverage probabilities range from 0.775 to 0.955,
compared with 0.696--0.955 when both $\mu_0$ and $\beta_0$
are estimated.
Estimating the anchor point generally lowers coverage
probabilities, while the band widths change little.
With 80\% censoring, increasing $n$ from 5,000 to 50,000
changes the coverage probabilities with both parameters
estimated from 0.730--0.787 to 0.953--0.955.
Simultaneous confidence bands of $H_0(t\mid x)$ and
$S_0(t\mid x)$ have identical coverage probabilities at
each covariate value, although their widths differ.

\newpage
\input{s3-bands}
\end{widepages}

Figures~\ref{fig:s3-prediction-c20}--\ref{fig:s3-prediction-c80}
compare survival prediction accuracy for different methods.
Across all configurations, the estimator based on our proposed
MCox model \eqref{eq:metric-cox} has smaller mean ISE than
the Kaplan--Meier, KNN and Gaussian-kernel estimators.
With $n=50{,}000$ and 80\% censoring, the mean ISE values,
multiplied by $10^3$, are 0.0023 for the proposed estimator,
0.4840 for the Kaplan--Meier estimator, 0.1259 for the KNN
estimator, and 0.1034 for the Gaussian-kernel estimator.
The proposed estimator reduces mean ISE by 98.17\% relative
to the KNN estimator and 97.77\% relative to Gaussian-kernel
estimation in this configuration.
In 99.75\% of replicates under this configuration,
$\widehat\mu_n=\mu_0$ and
$\widehat\beta_n(\widehat\mu_n)=\beta_0$.
In these replicates, the proposed estimator uses the correct
$q_{\mu_0}(x,\beta_0)$ at every covariate value, leaving only
the cumulative baseline hazard function to be estimated
from the entire sample.
This may help explain why the proposed estimator has a smaller
mean ISE than the KNN and Gaussian-kernel estimators.

\par\addvspace{5pt}
\noindent\begin{minipage}[t]{\linewidth}
\centering
\setlength{\figwidth}{0.97\textwidth}
\includegraphics[width=0.97\textwidth]{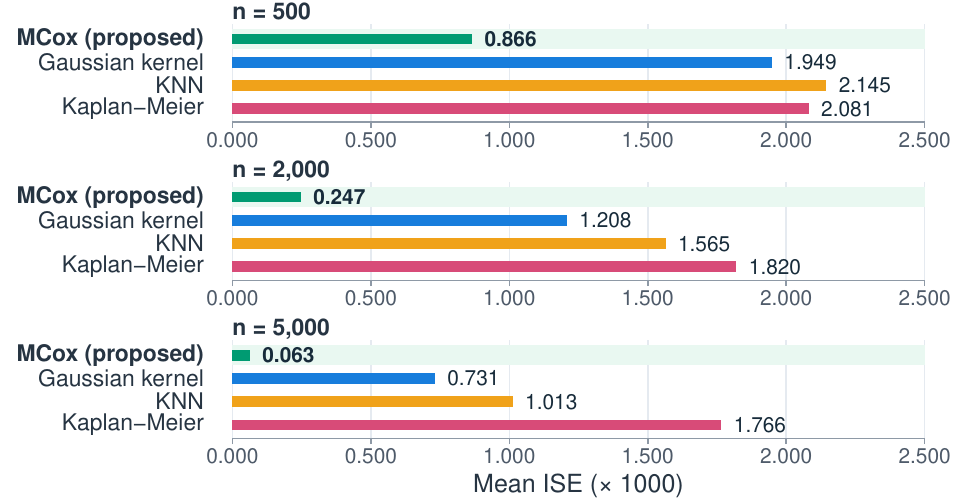}
\captionof{figure}[Mean integrated squared error in Scenario 3 with 20\% censoring]{Mean ISE multiplied by $10^3$ in Scenario 3
with 20\% censoring for different methods, where ISE is defined
in \eqref{eq:simulation-ise}. The proposed method based on the
MCox model \eqref{eq:metric-cox} estimates both the anchor point
$\mu_0$ and the regression parameter $\beta_0$.}
\label{fig:s3-prediction-c20}
\end{minipage}
\par

\newpage
\noindent\begin{minipage}[t]{\linewidth}
\centering
\setlength{\figwidth}{0.97\textwidth}
\includegraphics[width=0.97\textwidth]{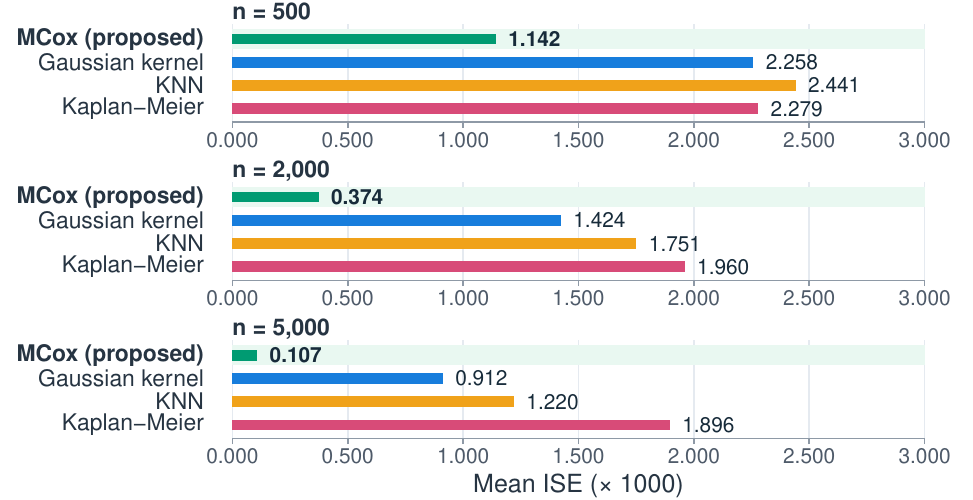}
\captionof{figure}[Mean integrated squared error in Scenario 3 with 50\% censoring]{Mean ISE multiplied by $10^3$ in Scenario 3
with 50\% censoring for different methods, where ISE is defined
in \eqref{eq:simulation-ise}. The proposed method based on the
MCox model \eqref{eq:metric-cox} estimates both the anchor point
$\mu_0$ and the regression parameter $\beta_0$.}
\label{fig:s3-prediction-c50}
\par\vspace{6pt}
\setlength{\figwidth}{0.97\textwidth}
\includegraphics[width=0.97\textwidth]{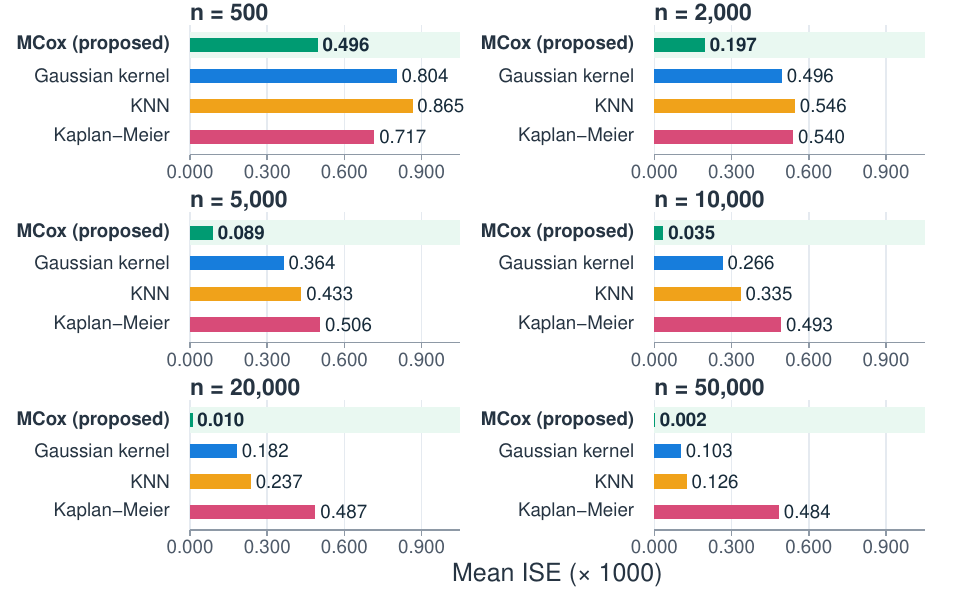}
\captionof{figure}[Mean integrated squared error in Scenario 3 with 80\% censoring]{Mean ISE multiplied by $10^3$ in Scenario 3
with 80\% censoring for different methods, where ISE is defined
in \eqref{eq:simulation-ise}. The proposed method based on the
MCox model \eqref{eq:metric-cox} estimates both the anchor point
$\mu_0$ and the regression parameter $\beta_0$.}
\label{fig:s3-prediction-c80}
\end{minipage}
\par

%% file: s3-parameters.tex
\noindent
\begin{minipage}[t]{0.485\textwidth}
\centering
\fontsize{9}{10.5}\selectfont
\setlength{\tabcolsep}{4pt}
\renewcommand{\arraystretch}{1.10}
\captionof{table}{Parameter estimation in Scenario 3 with 20\% censoring.}
\label{tab:s3-parameters-c20}
\begin{tabular}{@{}cccc@{}}
\toprule
Estimator & True value & \shortstack{Recovery\\frequency} & \shortstack{Mean\\distance} \\
\midrule
\multicolumn{4}{c}{$n=500$} \\
$\widehat\mu_n$ & $\{1,2,3\}$ & 0.625 & 0.094 \\
$\widehat\beta_n(\mu_0)$ & $\{5,6\}$ & 0.260 & 0.386 \\
$\widehat\beta_n(\widehat\mu_n)$ & $\{5,6\}$ & 0.206 & 0.417 \\
\midrule
\multicolumn{4}{c}{$n=2{,}000$} \\
$\widehat\mu_n$ & $\{1,2,3\}$ & 0.710 & 0.073 \\
$\widehat\beta_n(\mu_0)$ & $\{5,6\}$ & 0.719 & 0.128 \\
$\widehat\beta_n(\widehat\mu_n)$ & $\{5,6\}$ & 0.554 & 0.186 \\
\midrule
\multicolumn{4}{c}{$n=5{,}000$} \\
$\widehat\mu_n$ & $\{1,2,3\}$ & 0.815 & 0.046 \\
$\widehat\beta_n(\mu_0)$ & $\{5,6\}$ & 0.967 & 0.015 \\
$\widehat\beta_n(\widehat\mu_n)$ & $\{5,6\}$ & 0.802 & 0.070 \\
\bottomrule
\end{tabular}
\begin{tabnote}
\raggedright
Recovery Frequency denotes the proportions of replicates in which the estimator equals its true value. Mean distances are means of $d_J$ between the estimator and its true value.
\end{tabnote}
\end{minipage}\hfill
\begin{minipage}[t]{0.485\textwidth}
\centering
\fontsize{9}{10.5}\selectfont
\setlength{\tabcolsep}{4pt}
\renewcommand{\arraystretch}{1.10}
\captionof{table}{Parameter estimation in Scenario 3 with 50\% censoring.}
\label{tab:s3-parameters-c50}
\begin{tabular}{@{}cccc@{}}
\toprule
Estimator & True value & \shortstack{Recovery\\frequency} & \shortstack{Mean\\distance} \\
\midrule
\multicolumn{4}{c}{$n=500$} \\
$\widehat\mu_n$ & $\{1,2,3\}$ & 0.617 & 0.096 \\
$\widehat\beta_n(\mu_0)$ & $\{5,6\}$ & 0.170 & 0.470 \\
$\widehat\beta_n(\widehat\mu_n)$ & $\{5,6\}$ & 0.146 & 0.486 \\
\midrule
\multicolumn{4}{c}{$n=2{,}000$} \\
$\widehat\mu_n$ & $\{1,2,3\}$ & 0.716 & 0.071 \\
$\widehat\beta_n(\mu_0)$ & $\{5,6\}$ & 0.560 & 0.209 \\
$\widehat\beta_n(\widehat\mu_n)$ & $\{5,6\}$ & 0.434 & 0.253 \\
\midrule
\multicolumn{4}{c}{$n=5{,}000$} \\
$\widehat\mu_n$ & $\{1,2,3\}$ & 0.823 & 0.044 \\
$\widehat\beta_n(\mu_0)$ & $\{5,6\}$ & 0.894 & 0.049 \\
$\widehat\beta_n(\widehat\mu_n)$ & $\{5,6\}$ & 0.758 & 0.094 \\
\bottomrule
\end{tabular}
\begin{tabnote}
\raggedright
Recovery Frequency denotes the proportions of replicates in which the estimator equals its true value. Mean distances are means of $d_J$ between the estimator and its true value.
\end{tabnote}
\end{minipage}
\par\addvspace{9pt}
\noindent\begin{minipage}[t]{\linewidth}
\centering
\fontsize{9}{10.5}\selectfont
\setlength{\tabcolsep}{6pt}
\renewcommand{\arraystretch}{1.18}
\captionof{table}{Parameter estimation in Scenario 3 with 80\% censoring.}
\label{tab:s3-parameters-c80}
\begin{tabular}{@{}cccc@{}}
\toprule
Estimator & True value & Recovery frequency & Mean distance \\
\midrule
\multicolumn{4}{c}{$n=500$} \\
$\widehat\mu_n$ & $\{1,2,3\}$ & 0.612 & 0.097 \\
$\widehat\beta_n(\mu_0)$ & $\{5,6\}$ & 0.094 & 0.594 \\
$\widehat\beta_n(\widehat\mu_n)$ & $\{5,6\}$ & 0.084 & 0.604 \\
\midrule
\multicolumn{4}{c}{$n=2{,}000$} \\
$\widehat\mu_n$ & $\{1,2,3\}$ & 0.721 & 0.070 \\
$\widehat\beta_n(\mu_0)$ & $\{5,6\}$ & 0.283 & 0.377 \\
$\widehat\beta_n(\widehat\mu_n)$ & $\{5,6\}$ & 0.246 & 0.399 \\
\midrule
\multicolumn{4}{c}{$n=5{,}000$} \\
$\widehat\mu_n$ & $\{1,2,3\}$ & 0.809 & 0.048 \\
$\widehat\beta_n(\mu_0)$ & $\{5,6\}$ & 0.579 & 0.197 \\
$\widehat\beta_n(\widehat\mu_n)$ & $\{5,6\}$ & 0.497 & 0.226 \\
\midrule
\multicolumn{4}{c}{$n=10{,}000$} \\
$\widehat\mu_n$ & $\{1,2,3\}$ & 0.896 & 0.026 \\
$\widehat\beta_n(\mu_0)$ & $\{5,6\}$ & 0.837 & 0.073 \\
$\widehat\beta_n(\widehat\mu_n)$ & $\{5,6\}$ & 0.765 & 0.097 \\
\midrule
\multicolumn{4}{c}{$n=20{,}000$} \\
$\widehat\mu_n$ & $\{1,2,3\}$ & 0.965 & 0.009 \\
$\widehat\beta_n(\mu_0)$ & $\{5,6\}$ & 0.972 & 0.013 \\
$\widehat\beta_n(\widehat\mu_n)$ & $\{5,6\}$ & 0.941 & 0.023 \\
\midrule
\multicolumn{4}{c}{$n=50{,}000$} \\
$\widehat\mu_n$ & $\{1,2,3\}$ & 0.998 & 0.001 \\
$\widehat\beta_n(\mu_0)$ & $\{5,6\}$ & 1.000 & 0.000 \\
$\widehat\beta_n(\widehat\mu_n)$ & $\{5,6\}$ & 0.998 & 0.001 \\
\bottomrule
\end{tabular}
\begin{tabnote}
\raggedright
Recovery Frequency denotes the proportions of replicates in which the estimator equals its true value. Mean distances are means of $d_J$ between the estimator and its true value.
\end{tabnote}
\end{minipage}
\par

\par\addvspace{6pt}

%% file: s3-inference.tex
\noindent\begin{minipage}[t]{\linewidth}
\centering
\fontsize{9.6}{10.9}\selectfont
\setlength{\tabcolsep}{1.3pt}
\renewcommand{\arraystretch}{1.10}
\captionof{table}{Confidence intervals in Scenario 3 with $n=500$ and 20\% censoring.}
\label{tab:s3-inference-c20-n500}
\begin{tabular}{@{}*{19}{c}@{}}
\toprule
 & & & & \multicolumn{5}{c}{$\mu_0,\beta_0$ known} & \multicolumn{5}{c}{$\mu_0$ known} & \multicolumn{5}{c}{Both estimated} \\
\cmidrule(lr){5-9}\cmidrule(lr){10-14}\cmidrule(l){15-19}
Function & $x$ & $t$ & True & Estimate & SD & SE & CP & Length & Estimate & SD & SE & CP & Length & Estimate & SD & SE & CP & Length \\
\midrule
$H_0(t)$ & --- & 0.333 & 0.539 & 0.541 & 0.038 & 0.038 & 0.945 & 0.148 & 0.558 & 0.048 & 0.039 & 0.880 & 0.153 & 0.573 & 0.053 & 0.040 & 0.809 & 0.157 \\
 &  & 0.667 & 1.525 & 1.528 & 0.097 & 0.097 & 0.957 & 0.380 & 1.577 & 0.126 & 0.100 & 0.878 & 0.393 & 1.617 & 0.140 & 0.103 & 0.798 & 0.403 \\
 &  & 1.000 & 2.802 & 2.806 & 0.242 & 0.239 & 0.950 & 0.939 & 2.897 & 0.287 & 0.247 & 0.925 & 0.969 & 2.968 & 0.310 & 0.253 & 0.891 & 0.992 \\
\midrule
$H_0(t\mid x)$ & $\{1,2,3,4\}$ & 0.333 & 0.556 & 0.558 & 0.040 & 0.039 & 0.945 & 0.153 & 0.587 & 0.052 & 0.041 & 0.845 & 0.161 & 0.590 & 0.053 & 0.041 & 0.824 & 0.162 \\
 &  & 0.667 & 1.574 & 1.576 & 0.100 & 0.100 & 0.957 & 0.393 & 1.657 & 0.140 & 0.105 & 0.834 & 0.413 & 1.666 & 0.141 & 0.106 & 0.809 & 0.415 \\
 &  & 1.000 & 2.891 & 2.895 & 0.249 & 0.247 & 0.950 & 0.968 & 3.044 & 0.311 & 0.260 & 0.907 & 1.019 & 3.059 & 0.311 & 0.261 & 0.904 & 1.023 \\
\addlinespace[3pt]
 & $\{1,2,4\}$ & 0.333 & 0.611 & 0.613 & 0.044 & 0.043 & 0.945 & 0.168 & 0.637 & 0.063 & 0.045 & 0.826 & 0.175 & 0.631 & 0.063 & 0.044 & 0.819 & 0.173 \\
 &  & 0.667 & 1.729 & 1.731 & 0.110 & 0.110 & 0.957 & 0.431 & 1.799 & 0.172 & 0.114 & 0.803 & 0.448 & 1.780 & 0.173 & 0.113 & 0.794 & 0.443 \\
 &  & 1.000 & 3.176 & 3.180 & 0.274 & 0.271 & 0.950 & 1.064 & 3.306 & 0.370 & 0.282 & 0.874 & 1.106 & 3.268 & 0.367 & 0.279 & 0.876 & 1.093 \\
\addlinespace[3pt]
 & $\{1,2,3,4,5\}$ & 0.333 & 0.681 & 0.683 & 0.049 & 0.048 & 0.945 & 0.187 & 0.686 & 0.062 & 0.048 & 0.868 & 0.188 & 0.681 & 0.063 & 0.048 & 0.861 & 0.187 \\
 &  & 0.667 & 1.925 & 1.928 & 0.123 & 0.122 & 0.957 & 0.480 & 1.939 & 0.168 & 0.123 & 0.849 & 0.483 & 1.921 & 0.167 & 0.122 & 0.841 & 0.478 \\
 &  & 1.000 & 3.537 & 3.542 & 0.305 & 0.302 & 0.950 & 1.185 & 3.562 & 0.372 & 0.304 & 0.891 & 1.192 & 3.527 & 0.369 & 0.301 & 0.883 & 1.179 \\
\midrule
$S_0(t\mid x)$ & $\{1,2,3,4\}$ & 0.333 & 0.573 & 0.573 & 0.023 & 0.022 & 0.945 & 0.088 & 0.557 & 0.029 & 0.023 & 0.845 & 0.089 & 0.555 & 0.029 & 0.023 & 0.824 & 0.090 \\
 &  & 0.667 & 0.207 & 0.208 & 0.021 & 0.021 & 0.957 & 0.082 & 0.193 & 0.026 & 0.020 & 0.834 & 0.079 & 0.191 & 0.026 & 0.020 & 0.809 & 0.079 \\
 &  & 1.000 & 0.056 & 0.057 & 0.013 & 0.014 & 0.950 & 0.055 & 0.050 & 0.014 & 0.012 & 0.907 & 0.051 & 0.049 & 0.015 & 0.012 & 0.904 & 0.050 \\
\addlinespace[3pt]
 & $\{1,2,4\}$ & 0.333 & 0.543 & 0.542 & 0.024 & 0.023 & 0.945 & 0.091 & 0.530 & 0.033 & 0.023 & 0.826 & 0.092 & 0.533 & 0.034 & 0.023 & 0.819 & 0.092 \\
 &  & 0.667 & 0.178 & 0.178 & 0.019 & 0.019 & 0.957 & 0.077 & 0.168 & 0.028 & 0.019 & 0.803 & 0.075 & 0.171 & 0.029 & 0.019 & 0.794 & 0.075 \\
 &  & 1.000 & 0.042 & 0.043 & 0.011 & 0.011 & 0.950 & 0.046 & 0.039 & 0.013 & 0.010 & 0.874 & 0.043 & 0.041 & 0.014 & 0.011 & 0.876 & 0.044 \\
\addlinespace[3pt]
 & $\{1,2,3,4,5\}$ & 0.333 & 0.506 & 0.506 & 0.024 & 0.024 & 0.945 & 0.095 & 0.504 & 0.031 & 0.024 & 0.868 & 0.095 & 0.507 & 0.032 & 0.024 & 0.861 & 0.094 \\
 &  & 0.667 & 0.146 & 0.147 & 0.018 & 0.018 & 0.957 & 0.070 & 0.146 & 0.025 & 0.018 & 0.849 & 0.070 & 0.149 & 0.025 & 0.018 & 0.841 & 0.071 \\
 &  & 1.000 & 0.029 & 0.030 & 0.009 & 0.009 & 0.950 & 0.036 & 0.030 & 0.011 & 0.009 & 0.891 & 0.036 & 0.031 & 0.011 & 0.009 & 0.883 & 0.037 \\
\bottomrule
\end{tabular}
\begin{tabnote}
\raggedright
CP denotes coverage probability, Estimate denotes the mean estimate, SD denotes the empirical standard deviation, SE denotes the mean estimated standard error, and Length is the mean interval length, across replicates. The nominal level for all confidence intervals is 0.95.
\end{tabnote}
\end{minipage}
\par
\newpage
\noindent\begin{minipage}[t]{\linewidth}
\centering
\fontsize{9.6}{10.9}\selectfont
\setlength{\tabcolsep}{1.3pt}
\renewcommand{\arraystretch}{1.10}
\captionof{table}{Confidence intervals in Scenario 3 with $n=2{,}000$ and 20\% censoring.}
\label{tab:s3-inference-c20-n2000}
\begin{tabular}{@{}*{19}{c}@{}}
\toprule
 & & & & \multicolumn{5}{c}{$\mu_0,\beta_0$ known} & \multicolumn{5}{c}{$\mu_0$ known} & \multicolumn{5}{c}{Both estimated} \\
\cmidrule(lr){5-9}\cmidrule(lr){10-14}\cmidrule(l){15-19}
Function & $x$ & $t$ & True & Estimate & SD & SE & CP & Length & Estimate & SD & SE & CP & Length & Estimate & SD & SE & CP & Length \\
\midrule
$H_0(t)$ & --- & 0.333 & 0.539 & 0.540 & 0.019 & 0.019 & 0.946 & 0.074 & 0.545 & 0.025 & 0.019 & 0.886 & 0.075 & 0.558 & 0.034 & 0.020 & 0.727 & 0.077 \\
 &  & 0.667 & 1.525 & 1.525 & 0.049 & 0.048 & 0.949 & 0.190 & 1.539 & 0.064 & 0.049 & 0.879 & 0.191 & 1.574 & 0.091 & 0.050 & 0.708 & 0.196 \\
 &  & 1.000 & 2.802 & 2.797 & 0.118 & 0.118 & 0.947 & 0.463 & 2.821 & 0.139 & 0.119 & 0.913 & 0.467 & 2.885 & 0.181 & 0.122 & 0.792 & 0.477 \\
\midrule
$H_0(t\mid x)$ & $\{1,2,3,4\}$ & 0.333 & 0.556 & 0.557 & 0.020 & 0.020 & 0.946 & 0.076 & 0.564 & 0.026 & 0.020 & 0.889 & 0.077 & 0.572 & 0.030 & 0.020 & 0.789 & 0.078 \\
 &  & 0.667 & 1.574 & 1.574 & 0.051 & 0.050 & 0.949 & 0.196 & 1.593 & 0.069 & 0.051 & 0.878 & 0.198 & 1.614 & 0.080 & 0.051 & 0.771 & 0.201 \\
 &  & 1.000 & 2.891 & 2.886 & 0.122 & 0.122 & 0.947 & 0.478 & 2.921 & 0.147 & 0.123 & 0.908 & 0.483 & 2.957 & 0.165 & 0.125 & 0.855 & 0.489 \\
\addlinespace[3pt]
 & $\{1,2,4\}$ & 0.333 & 0.611 & 0.612 & 0.022 & 0.021 & 0.946 & 0.084 & 0.618 & 0.031 & 0.022 & 0.864 & 0.085 & 0.619 & 0.033 & 0.022 & 0.821 & 0.085 \\
 &  & 0.667 & 1.729 & 1.728 & 0.056 & 0.055 & 0.949 & 0.215 & 1.746 & 0.084 & 0.055 & 0.856 & 0.217 & 1.748 & 0.091 & 0.055 & 0.806 & 0.217 \\
 &  & 1.000 & 3.176 & 3.169 & 0.134 & 0.134 & 0.947 & 0.524 & 3.201 & 0.175 & 0.135 & 0.889 & 0.530 & 3.203 & 0.186 & 0.135 & 0.869 & 0.530 \\
\addlinespace[3pt]
 & $\{1,2,3,4,5\}$ & 0.333 & 0.681 & 0.681 & 0.024 & 0.024 & 0.946 & 0.094 & 0.682 & 0.033 & 0.024 & 0.864 & 0.094 & 0.681 & 0.033 & 0.024 & 0.867 & 0.094 \\
 &  & 0.667 & 1.925 & 1.925 & 0.062 & 0.061 & 0.949 & 0.239 & 1.926 & 0.090 & 0.061 & 0.860 & 0.239 & 1.924 & 0.089 & 0.061 & 0.855 & 0.239 \\
 &  & 1.000 & 3.537 & 3.530 & 0.149 & 0.149 & 0.947 & 0.584 & 3.530 & 0.190 & 0.149 & 0.889 & 0.584 & 3.526 & 0.190 & 0.149 & 0.890 & 0.583 \\
\midrule
$S_0(t\mid x)$ & $\{1,2,3,4\}$ & 0.333 & 0.573 & 0.573 & 0.011 & 0.011 & 0.946 & 0.044 & 0.569 & 0.015 & 0.011 & 0.889 & 0.044 & 0.565 & 0.017 & 0.011 & 0.789 & 0.044 \\
 &  & 0.667 & 0.207 & 0.208 & 0.011 & 0.010 & 0.949 & 0.041 & 0.204 & 0.014 & 0.010 & 0.878 & 0.040 & 0.200 & 0.016 & 0.010 & 0.771 & 0.040 \\
 &  & 1.000 & 0.056 & 0.056 & 0.007 & 0.007 & 0.947 & 0.027 & 0.054 & 0.008 & 0.007 & 0.908 & 0.026 & 0.053 & 0.008 & 0.006 & 0.855 & 0.026 \\
\addlinespace[3pt]
 & $\{1,2,4\}$ & 0.333 & 0.543 & 0.543 & 0.012 & 0.012 & 0.946 & 0.046 & 0.539 & 0.017 & 0.012 & 0.864 & 0.046 & 0.539 & 0.018 & 0.012 & 0.821 & 0.046 \\
 &  & 0.667 & 0.178 & 0.178 & 0.010 & 0.010 & 0.949 & 0.038 & 0.175 & 0.014 & 0.010 & 0.856 & 0.038 & 0.175 & 0.016 & 0.010 & 0.806 & 0.038 \\
 &  & 1.000 & 0.042 & 0.042 & 0.006 & 0.006 & 0.947 & 0.022 & 0.041 & 0.007 & 0.006 & 0.889 & 0.022 & 0.041 & 0.008 & 0.006 & 0.869 & 0.022 \\
\addlinespace[3pt]
 & $\{1,2,3,4,5\}$ & 0.333 & 0.506 & 0.506 & 0.012 & 0.012 & 0.946 & 0.047 & 0.506 & 0.017 & 0.012 & 0.864 & 0.047 & 0.506 & 0.017 & 0.012 & 0.867 & 0.047 \\
 &  & 0.667 & 0.146 & 0.146 & 0.009 & 0.009 & 0.949 & 0.035 & 0.146 & 0.014 & 0.009 & 0.860 & 0.035 & 0.147 & 0.014 & 0.009 & 0.855 & 0.035 \\
 &  & 1.000 & 0.029 & 0.030 & 0.004 & 0.004 & 0.947 & 0.017 & 0.030 & 0.006 & 0.004 & 0.889 & 0.017 & 0.030 & 0.006 & 0.004 & 0.890 & 0.017 \\
\bottomrule
\end{tabular}
\begin{tabnote}
\raggedright
CP denotes coverage probability, Estimate denotes the mean estimate, SD denotes the empirical standard deviation, SE denotes the mean estimated standard error, and Length is the mean interval length, across replicates. The nominal level for all confidence intervals is 0.95.
\end{tabnote}
\end{minipage}
\par
\newpage
\noindent\begin{minipage}[t]{\linewidth}
\centering
\fontsize{9.6}{10.9}\selectfont
\setlength{\tabcolsep}{1.3pt}
\renewcommand{\arraystretch}{1.10}
\captionof{table}{Confidence intervals in Scenario 3 with $n=5{,}000$ and 20\% censoring.}
\label{tab:s3-inference-c20-n5000}
\begin{tabular}{@{}*{19}{c}@{}}
\toprule
 & & & & \multicolumn{5}{c}{$\mu_0,\beta_0$ known} & \multicolumn{5}{c}{$\mu_0$ known} & \multicolumn{5}{c}{Both estimated} \\
\cmidrule(lr){5-9}\cmidrule(lr){10-14}\cmidrule(l){15-19}
Function & $x$ & $t$ & True & Estimate & SD & SE & CP & Length & Estimate & SD & SE & CP & Length & Estimate & SD & SE & CP & Length \\
\midrule
$H_0(t)$ & --- & 0.333 & 0.539 & 0.539 & 0.012 & 0.012 & 0.949 & 0.047 & 0.540 & 0.013 & 0.012 & 0.940 & 0.047 & 0.549 & 0.025 & 0.012 & 0.779 & 0.048 \\
 &  & 0.667 & 1.525 & 1.526 & 0.030 & 0.031 & 0.953 & 0.120 & 1.527 & 0.032 & 0.031 & 0.943 & 0.120 & 1.553 & 0.067 & 0.031 & 0.780 & 0.122 \\
 &  & 1.000 & 2.802 & 2.802 & 0.073 & 0.075 & 0.957 & 0.293 & 2.804 & 0.076 & 0.075 & 0.951 & 0.294 & 2.851 & 0.130 & 0.076 & 0.795 & 0.298 \\
\midrule
$H_0(t\mid x)$ & $\{1,2,3,4\}$ & 0.333 & 0.556 & 0.556 & 0.013 & 0.012 & 0.949 & 0.048 & 0.557 & 0.013 & 0.012 & 0.940 & 0.048 & 0.563 & 0.020 & 0.012 & 0.801 & 0.049 \\
 &  & 0.667 & 1.574 & 1.575 & 0.031 & 0.032 & 0.953 & 0.124 & 1.576 & 0.033 & 0.032 & 0.945 & 0.124 & 1.593 & 0.052 & 0.032 & 0.793 & 0.125 \\
 &  & 1.000 & 2.891 & 2.891 & 0.075 & 0.077 & 0.957 & 0.303 & 2.894 & 0.078 & 0.077 & 0.950 & 0.303 & 2.925 & 0.106 & 0.078 & 0.842 & 0.306 \\
\addlinespace[3pt]
 & $\{1,2,4\}$ & 0.333 & 0.611 & 0.611 & 0.014 & 0.014 & 0.949 & 0.053 & 0.612 & 0.015 & 0.014 & 0.939 & 0.053 & 0.614 & 0.018 & 0.014 & 0.881 & 0.053 \\
 &  & 0.667 & 1.729 & 1.729 & 0.034 & 0.035 & 0.953 & 0.136 & 1.731 & 0.038 & 0.035 & 0.942 & 0.136 & 1.738 & 0.046 & 0.035 & 0.881 & 0.137 \\
 &  & 1.000 & 3.176 & 3.175 & 0.083 & 0.085 & 0.957 & 0.332 & 3.178 & 0.087 & 0.085 & 0.950 & 0.333 & 3.189 & 0.098 & 0.085 & 0.920 & 0.334 \\
\addlinespace[3pt]
 & $\{1,2,3,4,5\}$ & 0.333 & 0.681 & 0.681 & 0.015 & 0.015 & 0.949 & 0.059 & 0.681 & 0.018 & 0.015 & 0.932 & 0.059 & 0.681 & 0.018 & 0.015 & 0.921 & 0.059 \\
 &  & 0.667 & 1.925 & 1.926 & 0.038 & 0.039 & 0.953 & 0.152 & 1.926 & 0.046 & 0.039 & 0.933 & 0.151 & 1.927 & 0.046 & 0.039 & 0.924 & 0.152 \\
 &  & 1.000 & 3.537 & 3.537 & 0.092 & 0.094 & 0.957 & 0.370 & 3.536 & 0.102 & 0.094 & 0.944 & 0.370 & 3.538 & 0.104 & 0.094 & 0.940 & 0.370 \\
\midrule
$S_0(t\mid x)$ & $\{1,2,3,4\}$ & 0.333 & 0.573 & 0.573 & 0.007 & 0.007 & 0.949 & 0.028 & 0.573 & 0.008 & 0.007 & 0.940 & 0.028 & 0.569 & 0.011 & 0.007 & 0.801 & 0.028 \\
 &  & 0.667 & 0.207 & 0.207 & 0.006 & 0.007 & 0.953 & 0.026 & 0.207 & 0.007 & 0.007 & 0.945 & 0.026 & 0.204 & 0.010 & 0.006 & 0.793 & 0.025 \\
 &  & 1.000 & 0.056 & 0.056 & 0.004 & 0.004 & 0.957 & 0.017 & 0.056 & 0.004 & 0.004 & 0.950 & 0.017 & 0.054 & 0.006 & 0.004 & 0.842 & 0.016 \\
\addlinespace[3pt]
 & $\{1,2,4\}$ & 0.333 & 0.543 & 0.543 & 0.007 & 0.007 & 0.949 & 0.029 & 0.542 & 0.008 & 0.007 & 0.939 & 0.029 & 0.541 & 0.010 & 0.007 & 0.881 & 0.029 \\
 &  & 0.667 & 0.178 & 0.178 & 0.006 & 0.006 & 0.953 & 0.024 & 0.177 & 0.007 & 0.006 & 0.942 & 0.024 & 0.176 & 0.008 & 0.006 & 0.881 & 0.024 \\
 &  & 1.000 & 0.042 & 0.042 & 0.003 & 0.004 & 0.957 & 0.014 & 0.042 & 0.004 & 0.004 & 0.950 & 0.014 & 0.041 & 0.004 & 0.004 & 0.920 & 0.014 \\
\addlinespace[3pt]
 & $\{1,2,3,4,5\}$ & 0.333 & 0.506 & 0.506 & 0.008 & 0.008 & 0.949 & 0.030 & 0.506 & 0.009 & 0.008 & 0.932 & 0.030 & 0.506 & 0.009 & 0.008 & 0.921 & 0.030 \\
 &  & 0.667 & 0.146 & 0.146 & 0.006 & 0.006 & 0.953 & 0.022 & 0.146 & 0.007 & 0.006 & 0.933 & 0.022 & 0.146 & 0.007 & 0.006 & 0.924 & 0.022 \\
 &  & 1.000 & 0.029 & 0.029 & 0.003 & 0.003 & 0.957 & 0.011 & 0.029 & 0.003 & 0.003 & 0.944 & 0.011 & 0.029 & 0.003 & 0.003 & 0.940 & 0.011 \\
\bottomrule
\end{tabular}
\begin{tabnote}
\raggedright
CP denotes coverage probability, Estimate denotes the mean estimate, SD denotes the empirical standard deviation, SE denotes the mean estimated standard error, and Length is the mean interval length, across replicates. The nominal level for all confidence intervals is 0.95.
\end{tabnote}
\end{minipage}
\par
\newpage
\noindent\begin{minipage}[t]{\linewidth}
\centering
\fontsize{9.6}{10.9}\selectfont
\setlength{\tabcolsep}{1.3pt}
\renewcommand{\arraystretch}{1.10}
\captionof{table}{Confidence intervals in Scenario 3 with $n=500$ and 50\% censoring.}
\label{tab:s3-inference-c50-n500}
\begin{tabular}{@{}*{19}{c}@{}}
\toprule
 & & & & \multicolumn{5}{c}{$\mu_0,\beta_0$ known} & \multicolumn{5}{c}{$\mu_0$ known} & \multicolumn{5}{c}{Both estimated} \\
\cmidrule(lr){5-9}\cmidrule(lr){10-14}\cmidrule(l){15-19}
Function & $x$ & $t$ & True & Estimate & SD & SE & CP & Length & Estimate & SD & SE & CP & Length & Estimate & SD & SE & CP & Length \\
\midrule
$H_0(t)$ & --- & 0.333 & 0.169 & 0.169 & 0.019 & 0.019 & 0.955 & 0.073 & 0.176 & 0.022 & 0.019 & 0.924 & 0.076 & 0.180 & 0.023 & 0.020 & 0.902 & 0.078 \\
 &  & 0.667 & 0.478 & 0.478 & 0.037 & 0.037 & 0.948 & 0.144 & 0.498 & 0.047 & 0.038 & 0.871 & 0.150 & 0.509 & 0.050 & 0.039 & 0.834 & 0.153 \\
 &  & 1.000 & 0.878 & 0.878 & 0.061 & 0.061 & 0.947 & 0.239 & 0.917 & 0.082 & 0.064 & 0.852 & 0.250 & 0.936 & 0.086 & 0.065 & 0.796 & 0.255 \\
\midrule
$H_0(t\mid x)$ & $\{1,2,3,4\}$ & 0.333 & 0.174 & 0.174 & 0.019 & 0.019 & 0.955 & 0.075 & 0.185 & 0.023 & 0.020 & 0.916 & 0.080 & 0.185 & 0.023 & 0.020 & 0.918 & 0.080 \\
 &  & 0.667 & 0.493 & 0.493 & 0.038 & 0.038 & 0.948 & 0.149 & 0.523 & 0.049 & 0.040 & 0.848 & 0.158 & 0.524 & 0.050 & 0.040 & 0.840 & 0.158 \\
 &  & 1.000 & 0.906 & 0.906 & 0.063 & 0.063 & 0.947 & 0.247 & 0.962 & 0.084 & 0.067 & 0.840 & 0.262 & 0.964 & 0.085 & 0.067 & 0.829 & 0.262 \\
\addlinespace[3pt]
 & $\{1,2,4\}$ & 0.333 & 0.191 & 0.192 & 0.021 & 0.021 & 0.955 & 0.083 & 0.200 & 0.027 & 0.022 & 0.904 & 0.087 & 0.197 & 0.027 & 0.022 & 0.897 & 0.085 \\
 &  & 0.667 & 0.541 & 0.541 & 0.042 & 0.042 & 0.948 & 0.163 & 0.565 & 0.062 & 0.044 & 0.826 & 0.171 & 0.557 & 0.062 & 0.043 & 0.821 & 0.168 \\
 &  & 1.000 & 0.995 & 0.995 & 0.069 & 0.069 & 0.947 & 0.271 & 1.040 & 0.107 & 0.072 & 0.799 & 0.283 & 1.024 & 0.109 & 0.071 & 0.797 & 0.279 \\
\addlinespace[3pt]
 & $\{1,2,3,4,5\}$ & 0.333 & 0.213 & 0.213 & 0.024 & 0.024 & 0.955 & 0.092 & 0.213 & 0.028 & 0.024 & 0.899 & 0.092 & 0.211 & 0.027 & 0.023 & 0.887 & 0.091 \\
 &  & 0.667 & 0.603 & 0.603 & 0.047 & 0.046 & 0.948 & 0.182 & 0.602 & 0.062 & 0.046 & 0.855 & 0.182 & 0.595 & 0.061 & 0.046 & 0.842 & 0.180 \\
 &  & 1.000 & 1.108 & 1.109 & 0.077 & 0.077 & 0.947 & 0.302 & 1.108 & 0.106 & 0.077 & 0.836 & 0.302 & 1.095 & 0.106 & 0.076 & 0.827 & 0.298 \\
\midrule
$S_0(t\mid x)$ & $\{1,2,3,4\}$ & 0.333 & 0.840 & 0.840 & 0.016 & 0.016 & 0.955 & 0.063 & 0.831 & 0.019 & 0.017 & 0.916 & 0.066 & 0.831 & 0.019 & 0.017 & 0.918 & 0.067 \\
 &  & 0.667 & 0.611 & 0.611 & 0.023 & 0.023 & 0.948 & 0.091 & 0.593 & 0.029 & 0.024 & 0.848 & 0.093 & 0.593 & 0.029 & 0.024 & 0.840 & 0.093 \\
 &  & 1.000 & 0.404 & 0.405 & 0.025 & 0.025 & 0.947 & 0.100 & 0.383 & 0.032 & 0.025 & 0.840 & 0.100 & 0.383 & 0.032 & 0.025 & 0.829 & 0.100 \\
\addlinespace[3pt]
 & $\{1,2,4\}$ & 0.333 & 0.826 & 0.826 & 0.017 & 0.017 & 0.955 & 0.068 & 0.819 & 0.022 & 0.018 & 0.904 & 0.071 & 0.821 & 0.022 & 0.018 & 0.897 & 0.070 \\
 &  & 0.667 & 0.582 & 0.582 & 0.024 & 0.024 & 0.948 & 0.095 & 0.569 & 0.035 & 0.025 & 0.826 & 0.097 & 0.574 & 0.035 & 0.024 & 0.821 & 0.096 \\
 &  & 1.000 & 0.370 & 0.370 & 0.025 & 0.025 & 0.947 & 0.100 & 0.355 & 0.037 & 0.025 & 0.799 & 0.100 & 0.361 & 0.039 & 0.025 & 0.797 & 0.100 \\
\addlinespace[3pt]
 & $\{1,2,3,4,5\}$ & 0.333 & 0.808 & 0.808 & 0.019 & 0.019 & 0.955 & 0.075 & 0.808 & 0.022 & 0.019 & 0.899 & 0.074 & 0.810 & 0.022 & 0.019 & 0.887 & 0.074 \\
 &  & 0.667 & 0.547 & 0.548 & 0.026 & 0.025 & 0.948 & 0.100 & 0.549 & 0.034 & 0.025 & 0.855 & 0.099 & 0.552 & 0.034 & 0.025 & 0.842 & 0.099 \\
 &  & 1.000 & 0.330 & 0.331 & 0.025 & 0.025 & 0.947 & 0.100 & 0.332 & 0.035 & 0.025 & 0.836 & 0.100 & 0.337 & 0.036 & 0.025 & 0.827 & 0.100 \\
\bottomrule
\end{tabular}
\begin{tabnote}
\raggedright
CP denotes coverage probability, Estimate denotes the mean estimate, SD denotes the empirical standard deviation, SE denotes the mean estimated standard error, and Length is the mean interval length, across replicates. The nominal level for all confidence intervals is 0.95.
\end{tabnote}
\end{minipage}
\par
\newpage
\noindent\begin{minipage}[t]{\linewidth}
\centering
\fontsize{9.6}{10.9}\selectfont
\setlength{\tabcolsep}{1.3pt}
\renewcommand{\arraystretch}{1.10}
\captionof{table}{Confidence intervals in Scenario 3 with $n=2{,}000$ and 50\% censoring.}
\label{tab:s3-inference-c50-n2000}
\begin{tabular}{@{}*{19}{c}@{}}
\toprule
 & & & & \multicolumn{5}{c}{$\mu_0,\beta_0$ known} & \multicolumn{5}{c}{$\mu_0$ known} & \multicolumn{5}{c}{Both estimated} \\
\cmidrule(lr){5-9}\cmidrule(lr){10-14}\cmidrule(l){15-19}
Function & $x$ & $t$ & True & Estimate & SD & SE & CP & Length & Estimate & SD & SE & CP & Length & Estimate & SD & SE & CP & Length \\
\midrule
$H_0(t)$ & --- & 0.333 & 0.169 & 0.169 & 0.010 & 0.009 & 0.944 & 0.037 & 0.172 & 0.012 & 0.009 & 0.893 & 0.037 & 0.175 & 0.013 & 0.010 & 0.824 & 0.038 \\
 &  & 0.667 & 0.478 & 0.478 & 0.018 & 0.018 & 0.949 & 0.072 & 0.486 & 0.026 & 0.019 & 0.860 & 0.073 & 0.496 & 0.032 & 0.019 & 0.727 & 0.075 \\
 &  & 1.000 & 0.878 & 0.878 & 0.031 & 0.030 & 0.947 & 0.119 & 0.892 & 0.045 & 0.031 & 0.847 & 0.121 & 0.911 & 0.056 & 0.032 & 0.701 & 0.124 \\
\midrule
$H_0(t\mid x)$ & $\{1,2,3,4\}$ & 0.333 & 0.174 & 0.174 & 0.010 & 0.010 & 0.944 & 0.038 & 0.178 & 0.012 & 0.010 & 0.885 & 0.039 & 0.180 & 0.013 & 0.010 & 0.855 & 0.039 \\
 &  & 0.667 & 0.493 & 0.493 & 0.019 & 0.019 & 0.949 & 0.074 & 0.504 & 0.028 & 0.019 & 0.838 & 0.076 & 0.510 & 0.030 & 0.020 & 0.776 & 0.077 \\
 &  & 1.000 & 0.906 & 0.906 & 0.032 & 0.031 & 0.947 & 0.123 & 0.926 & 0.048 & 0.032 & 0.829 & 0.126 & 0.936 & 0.052 & 0.032 & 0.745 & 0.127 \\
\addlinespace[3pt]
 & $\{1,2,4\}$ & 0.333 & 0.191 & 0.191 & 0.011 & 0.011 & 0.944 & 0.041 & 0.195 & 0.014 & 0.011 & 0.875 & 0.042 & 0.195 & 0.015 & 0.011 & 0.863 & 0.042 \\
 &  & 0.667 & 0.541 & 0.541 & 0.021 & 0.021 & 0.949 & 0.082 & 0.551 & 0.033 & 0.021 & 0.832 & 0.083 & 0.551 & 0.035 & 0.021 & 0.794 & 0.083 \\
 &  & 1.000 & 0.995 & 0.995 & 0.035 & 0.035 & 0.947 & 0.135 & 1.012 & 0.059 & 0.035 & 0.811 & 0.138 & 1.011 & 0.062 & 0.035 & 0.766 & 0.138 \\
\addlinespace[3pt]
 & $\{1,2,3,4,5\}$ & 0.333 & 0.213 & 0.213 & 0.012 & 0.012 & 0.944 & 0.046 & 0.213 & 0.015 & 0.012 & 0.875 & 0.046 & 0.213 & 0.015 & 0.012 & 0.869 & 0.046 \\
 &  & 0.667 & 0.603 & 0.603 & 0.023 & 0.023 & 0.949 & 0.091 & 0.603 & 0.035 & 0.023 & 0.823 & 0.091 & 0.602 & 0.035 & 0.023 & 0.825 & 0.091 \\
 &  & 1.000 & 1.108 & 1.108 & 0.039 & 0.038 & 0.947 & 0.151 & 1.108 & 0.062 & 0.038 & 0.808 & 0.151 & 1.106 & 0.062 & 0.038 & 0.805 & 0.150 \\
\midrule
$S_0(t\mid x)$ & $\{1,2,3,4\}$ & 0.333 & 0.840 & 0.840 & 0.008 & 0.008 & 0.944 & 0.032 & 0.837 & 0.010 & 0.008 & 0.885 & 0.032 & 0.835 & 0.011 & 0.008 & 0.855 & 0.033 \\
 &  & 0.667 & 0.611 & 0.611 & 0.012 & 0.012 & 0.949 & 0.045 & 0.604 & 0.017 & 0.012 & 0.838 & 0.046 & 0.601 & 0.018 & 0.012 & 0.776 & 0.046 \\
 &  & 1.000 & 0.404 & 0.404 & 0.013 & 0.013 & 0.947 & 0.050 & 0.396 & 0.019 & 0.013 & 0.829 & 0.050 & 0.393 & 0.020 & 0.013 & 0.745 & 0.050 \\
\addlinespace[3pt]
 & $\{1,2,4\}$ & 0.333 & 0.826 & 0.826 & 0.009 & 0.009 & 0.944 & 0.034 & 0.823 & 0.012 & 0.009 & 0.875 & 0.035 & 0.823 & 0.012 & 0.009 & 0.863 & 0.035 \\
 &  & 0.667 & 0.582 & 0.582 & 0.012 & 0.012 & 0.949 & 0.048 & 0.577 & 0.019 & 0.012 & 0.832 & 0.048 & 0.577 & 0.020 & 0.012 & 0.794 & 0.048 \\
 &  & 1.000 & 0.370 & 0.370 & 0.013 & 0.013 & 0.947 & 0.050 & 0.364 & 0.021 & 0.013 & 0.811 & 0.050 & 0.364 & 0.023 & 0.013 & 0.766 & 0.050 \\
\addlinespace[3pt]
 & $\{1,2,3,4,5\}$ & 0.333 & 0.808 & 0.808 & 0.010 & 0.010 & 0.944 & 0.037 & 0.808 & 0.012 & 0.010 & 0.875 & 0.037 & 0.808 & 0.012 & 0.010 & 0.869 & 0.037 \\
 &  & 0.667 & 0.547 & 0.547 & 0.013 & 0.013 & 0.949 & 0.050 & 0.547 & 0.019 & 0.013 & 0.823 & 0.050 & 0.548 & 0.019 & 0.013 & 0.825 & 0.050 \\
 &  & 1.000 & 0.330 & 0.331 & 0.013 & 0.013 & 0.947 & 0.050 & 0.331 & 0.021 & 0.013 & 0.808 & 0.050 & 0.331 & 0.021 & 0.013 & 0.805 & 0.050 \\
\bottomrule
\end{tabular}
\begin{tabnote}
\raggedright
CP denotes coverage probability, Estimate denotes the mean estimate, SD denotes the empirical standard deviation, SE denotes the mean estimated standard error, and Length is the mean interval length, across replicates. The nominal level for all confidence intervals is 0.95.
\end{tabnote}
\end{minipage}
\par
\newpage
\noindent\begin{minipage}[t]{\linewidth}
\centering
\fontsize{9.6}{10.9}\selectfont
\setlength{\tabcolsep}{1.3pt}
\renewcommand{\arraystretch}{1.10}
\captionof{table}{Confidence intervals in Scenario 3 with $n=5{,}000$ and 50\% censoring.}
\label{tab:s3-inference-c50-n5000}
\begin{tabular}{@{}*{19}{c}@{}}
\toprule
 & & & & \multicolumn{5}{c}{$\mu_0,\beta_0$ known} & \multicolumn{5}{c}{$\mu_0$ known} & \multicolumn{5}{c}{Both estimated} \\
\cmidrule(lr){5-9}\cmidrule(lr){10-14}\cmidrule(l){15-19}
Function & $x$ & $t$ & True & Estimate & SD & SE & CP & Length & Estimate & SD & SE & CP & Length & Estimate & SD & SE & CP & Length \\
\midrule
$H_0(t)$ & --- & 0.333 & 0.169 & 0.169 & 0.006 & 0.006 & 0.933 & 0.023 & 0.169 & 0.007 & 0.006 & 0.920 & 0.023 & 0.172 & 0.009 & 0.006 & 0.812 & 0.024 \\
 &  & 0.667 & 0.478 & 0.478 & 0.012 & 0.012 & 0.942 & 0.046 & 0.479 & 0.014 & 0.012 & 0.917 & 0.046 & 0.487 & 0.022 & 0.012 & 0.776 & 0.046 \\
 &  & 1.000 & 0.878 & 0.878 & 0.019 & 0.019 & 0.949 & 0.076 & 0.880 & 0.023 & 0.019 & 0.921 & 0.076 & 0.894 & 0.039 & 0.020 & 0.780 & 0.077 \\
\midrule
$H_0(t\mid x)$ & $\{1,2,3,4\}$ & 0.333 & 0.174 & 0.174 & 0.006 & 0.006 & 0.933 & 0.024 & 0.175 & 0.007 & 0.006 & 0.918 & 0.024 & 0.177 & 0.008 & 0.006 & 0.847 & 0.024 \\
 &  & 0.667 & 0.493 & 0.493 & 0.012 & 0.012 & 0.942 & 0.047 & 0.495 & 0.014 & 0.012 & 0.920 & 0.047 & 0.500 & 0.019 & 0.012 & 0.809 & 0.048 \\
 &  & 1.000 & 0.906 & 0.906 & 0.020 & 0.020 & 0.949 & 0.078 & 0.909 & 0.024 & 0.020 & 0.925 & 0.078 & 0.918 & 0.033 & 0.020 & 0.799 & 0.079 \\
\addlinespace[3pt]
 & $\{1,2,4\}$ & 0.333 & 0.191 & 0.191 & 0.007 & 0.007 & 0.933 & 0.026 & 0.192 & 0.008 & 0.007 & 0.918 & 0.026 & 0.193 & 0.008 & 0.007 & 0.886 & 0.026 \\
 &  & 0.667 & 0.541 & 0.542 & 0.014 & 0.013 & 0.942 & 0.052 & 0.543 & 0.016 & 0.013 & 0.917 & 0.052 & 0.545 & 0.018 & 0.013 & 0.869 & 0.052 \\
 &  & 1.000 & 0.995 & 0.995 & 0.022 & 0.022 & 0.949 & 0.086 & 0.998 & 0.027 & 0.022 & 0.919 & 0.086 & 1.001 & 0.032 & 0.022 & 0.864 & 0.086 \\
\addlinespace[3pt]
 & $\{1,2,3,4,5\}$ & 0.333 & 0.213 & 0.213 & 0.008 & 0.007 & 0.933 & 0.029 & 0.213 & 0.009 & 0.007 & 0.901 & 0.029 & 0.213 & 0.009 & 0.007 & 0.891 & 0.029 \\
 &  & 0.667 & 0.603 & 0.603 & 0.015 & 0.015 & 0.942 & 0.058 & 0.603 & 0.020 & 0.015 & 0.900 & 0.058 & 0.603 & 0.020 & 0.015 & 0.888 & 0.058 \\
 &  & 1.000 & 1.108 & 1.108 & 0.025 & 0.024 & 0.949 & 0.095 & 1.108 & 0.034 & 0.024 & 0.900 & 0.095 & 1.109 & 0.035 & 0.024 & 0.887 & 0.095 \\
\midrule
$S_0(t\mid x)$ & $\{1,2,3,4\}$ & 0.333 & 0.840 & 0.840 & 0.005 & 0.005 & 0.933 & 0.020 & 0.840 & 0.006 & 0.005 & 0.918 & 0.020 & 0.838 & 0.007 & 0.005 & 0.847 & 0.020 \\
 &  & 0.667 & 0.611 & 0.611 & 0.008 & 0.007 & 0.942 & 0.029 & 0.610 & 0.009 & 0.007 & 0.920 & 0.029 & 0.607 & 0.011 & 0.007 & 0.809 & 0.029 \\
 &  & 1.000 & 0.404 & 0.404 & 0.008 & 0.008 & 0.949 & 0.032 & 0.403 & 0.010 & 0.008 & 0.925 & 0.032 & 0.400 & 0.013 & 0.008 & 0.799 & 0.032 \\
\addlinespace[3pt]
 & $\{1,2,4\}$ & 0.333 & 0.826 & 0.826 & 0.006 & 0.006 & 0.933 & 0.022 & 0.825 & 0.006 & 0.006 & 0.918 & 0.022 & 0.825 & 0.007 & 0.006 & 0.886 & 0.022 \\
 &  & 0.667 & 0.582 & 0.582 & 0.008 & 0.008 & 0.942 & 0.030 & 0.581 & 0.009 & 0.008 & 0.917 & 0.030 & 0.580 & 0.011 & 0.008 & 0.869 & 0.030 \\
 &  & 1.000 & 0.370 & 0.370 & 0.008 & 0.008 & 0.949 & 0.032 & 0.369 & 0.010 & 0.008 & 0.919 & 0.032 & 0.368 & 0.012 & 0.008 & 0.864 & 0.032 \\
\addlinespace[3pt]
 & $\{1,2,3,4,5\}$ & 0.333 & 0.808 & 0.808 & 0.006 & 0.006 & 0.933 & 0.024 & 0.808 & 0.007 & 0.006 & 0.901 & 0.024 & 0.808 & 0.008 & 0.006 & 0.891 & 0.024 \\
 &  & 0.667 & 0.547 & 0.547 & 0.008 & 0.008 & 0.942 & 0.031 & 0.547 & 0.011 & 0.008 & 0.900 & 0.031 & 0.547 & 0.011 & 0.008 & 0.888 & 0.031 \\
 &  & 1.000 & 0.330 & 0.330 & 0.008 & 0.008 & 0.949 & 0.031 & 0.330 & 0.012 & 0.008 & 0.900 & 0.031 & 0.330 & 0.012 & 0.008 & 0.887 & 0.031 \\
\bottomrule
\end{tabular}
\begin{tabnote}
\raggedright
CP denotes coverage probability, Estimate denotes the mean estimate, SD denotes the empirical standard deviation, SE denotes the mean estimated standard error, and Length is the mean interval length, across replicates. The nominal level for all confidence intervals is 0.95.
\end{tabnote}
\end{minipage}
\par
\newpage
\noindent\begin{minipage}[t]{\linewidth}
\centering
\fontsize{9.6}{10.9}\selectfont
\setlength{\tabcolsep}{1.3pt}
\renewcommand{\arraystretch}{1.10}
\captionof{table}{Confidence intervals in Scenario 3 with $n=500$ and 80\% censoring.}
\label{tab:s3-inference-c80-n500}
\begin{tabular}{@{}*{19}{c}@{}}
\toprule
 & & & & \multicolumn{5}{c}{$\mu_0,\beta_0$ known} & \multicolumn{5}{c}{$\mu_0$ known} & \multicolumn{5}{c}{Both estimated} \\
\cmidrule(lr){5-9}\cmidrule(lr){10-14}\cmidrule(l){15-19}
Function & $x$ & $t$ & True & Estimate & SD & SE & CP & Length & Estimate & SD & SE & CP & Length & Estimate & SD & SE & CP & Length \\
\midrule
$H_0(t)$ & --- & 0.333 & 0.050 & 0.050 & 0.010 & 0.010 & 0.939 & 0.038 & 0.052 & 0.010 & 0.010 & 0.945 & 0.040 & 0.053 & 0.011 & 0.010 & 0.945 & 0.041 \\
 &  & 0.667 & 0.141 & 0.141 & 0.018 & 0.018 & 0.942 & 0.070 & 0.149 & 0.021 & 0.019 & 0.916 & 0.074 & 0.152 & 0.022 & 0.019 & 0.894 & 0.075 \\
 &  & 1.000 & 0.259 & 0.260 & 0.027 & 0.027 & 0.947 & 0.104 & 0.274 & 0.033 & 0.028 & 0.902 & 0.110 & 0.280 & 0.034 & 0.029 & 0.874 & 0.112 \\
\midrule
$H_0(t\mid x)$ & $\{1,2,3,4\}$ & 0.333 & 0.051 & 0.051 & 0.010 & 0.010 & 0.939 & 0.039 & 0.055 & 0.011 & 0.011 & 0.942 & 0.042 & 0.055 & 0.011 & 0.011 & 0.944 & 0.042 \\
 &  & 0.667 & 0.145 & 0.146 & 0.019 & 0.018 & 0.942 & 0.072 & 0.157 & 0.022 & 0.020 & 0.904 & 0.078 & 0.157 & 0.022 & 0.020 & 0.902 & 0.078 \\
 &  & 1.000 & 0.267 & 0.268 & 0.028 & 0.027 & 0.947 & 0.107 & 0.289 & 0.033 & 0.030 & 0.879 & 0.116 & 0.289 & 0.034 & 0.030 & 0.881 & 0.116 \\
\addlinespace[3pt]
 & $\{1,2,4\}$ & 0.333 & 0.056 & 0.056 & 0.011 & 0.011 & 0.939 & 0.043 & 0.060 & 0.013 & 0.012 & 0.927 & 0.046 & 0.058 & 0.013 & 0.011 & 0.923 & 0.045 \\
 &  & 0.667 & 0.160 & 0.160 & 0.020 & 0.020 & 0.942 & 0.079 & 0.169 & 0.026 & 0.021 & 0.889 & 0.084 & 0.166 & 0.026 & 0.021 & 0.882 & 0.082 \\
 &  & 1.000 & 0.293 & 0.294 & 0.030 & 0.030 & 0.947 & 0.118 & 0.312 & 0.042 & 0.032 & 0.854 & 0.125 & 0.306 & 0.042 & 0.031 & 0.858 & 0.122 \\
\addlinespace[3pt]
 & $\{1,2,3,4,5\}$ & 0.333 & 0.063 & 0.063 & 0.012 & 0.012 & 0.939 & 0.048 & 0.062 & 0.013 & 0.012 & 0.924 & 0.048 & 0.061 & 0.013 & 0.012 & 0.915 & 0.047 \\
 &  & 0.667 & 0.178 & 0.178 & 0.023 & 0.022 & 0.942 & 0.088 & 0.177 & 0.026 & 0.022 & 0.911 & 0.087 & 0.174 & 0.025 & 0.022 & 0.899 & 0.086 \\
 &  & 1.000 & 0.327 & 0.328 & 0.034 & 0.033 & 0.947 & 0.131 & 0.326 & 0.040 & 0.033 & 0.895 & 0.131 & 0.321 & 0.040 & 0.033 & 0.881 & 0.129 \\
\midrule
$S_0(t\mid x)$ & $\{1,2,3,4\}$ & 0.333 & 0.950 & 0.950 & 0.009 & 0.009 & 0.939 & 0.037 & 0.946 & 0.011 & 0.010 & 0.942 & 0.040 & 0.946 & 0.010 & 0.010 & 0.944 & 0.040 \\
 &  & 0.667 & 0.865 & 0.865 & 0.016 & 0.016 & 0.942 & 0.062 & 0.855 & 0.019 & 0.017 & 0.904 & 0.066 & 0.855 & 0.019 & 0.017 & 0.902 & 0.066 \\
 &  & 1.000 & 0.766 & 0.765 & 0.021 & 0.021 & 0.947 & 0.082 & 0.749 & 0.025 & 0.022 & 0.879 & 0.087 & 0.750 & 0.025 & 0.022 & 0.881 & 0.087 \\
\addlinespace[3pt]
 & $\{1,2,4\}$ & 0.333 & 0.945 & 0.945 & 0.010 & 0.010 & 0.939 & 0.041 & 0.942 & 0.012 & 0.011 & 0.927 & 0.043 & 0.943 & 0.012 & 0.011 & 0.923 & 0.042 \\
 &  & 0.667 & 0.852 & 0.852 & 0.017 & 0.017 & 0.942 & 0.067 & 0.845 & 0.022 & 0.018 & 0.889 & 0.071 & 0.847 & 0.022 & 0.018 & 0.882 & 0.069 \\
 &  & 1.000 & 0.746 & 0.745 & 0.023 & 0.022 & 0.947 & 0.088 & 0.733 & 0.030 & 0.023 & 0.854 & 0.091 & 0.737 & 0.031 & 0.023 & 0.858 & 0.090 \\
\addlinespace[3pt]
 & $\{1,2,3,4,5\}$ & 0.333 & 0.939 & 0.939 & 0.011 & 0.011 & 0.939 & 0.045 & 0.940 & 0.012 & 0.011 & 0.924 & 0.045 & 0.941 & 0.012 & 0.011 & 0.915 & 0.044 \\
 &  & 0.667 & 0.837 & 0.837 & 0.019 & 0.019 & 0.942 & 0.074 & 0.838 & 0.021 & 0.019 & 0.911 & 0.073 & 0.840 & 0.021 & 0.018 & 0.899 & 0.072 \\
 &  & 1.000 & 0.721 & 0.721 & 0.024 & 0.024 & 0.947 & 0.095 & 0.723 & 0.029 & 0.024 & 0.895 & 0.094 & 0.726 & 0.029 & 0.024 & 0.881 & 0.093 \\
\bottomrule
\end{tabular}
\begin{tabnote}
\raggedright
CP denotes coverage probability, Estimate denotes the mean estimate, SD denotes the empirical standard deviation, SE denotes the mean estimated standard error, and Length is the mean interval length, across replicates. The nominal level for all confidence intervals is 0.95.
\end{tabnote}
\end{minipage}
\par
\newpage
\noindent\begin{minipage}[t]{\linewidth}
\centering
\fontsize{9.6}{10.9}\selectfont
\setlength{\tabcolsep}{1.3pt}
\renewcommand{\arraystretch}{1.10}
\captionof{table}{Confidence intervals in Scenario 3 with $n=2{,}000$ and 80\% censoring.}
\label{tab:s3-inference-c80-n2000}
\begin{tabular}{@{}*{19}{c}@{}}
\toprule
 & & & & \multicolumn{5}{c}{$\mu_0,\beta_0$ known} & \multicolumn{5}{c}{$\mu_0$ known} & \multicolumn{5}{c}{Both estimated} \\
\cmidrule(lr){5-9}\cmidrule(lr){10-14}\cmidrule(l){15-19}
Function & $x$ & $t$ & True & Estimate & SD & SE & CP & Length & Estimate & SD & SE & CP & Length & Estimate & SD & SE & CP & Length \\
\midrule
$H_0(t)$ & --- & 0.333 & 0.050 & 0.050 & 0.005 & 0.005 & 0.950 & 0.019 & 0.051 & 0.006 & 0.005 & 0.912 & 0.020 & 0.052 & 0.006 & 0.005 & 0.896 & 0.020 \\
 &  & 0.667 & 0.141 & 0.141 & 0.009 & 0.009 & 0.948 & 0.035 & 0.145 & 0.012 & 0.009 & 0.867 & 0.036 & 0.148 & 0.013 & 0.009 & 0.815 & 0.037 \\
 &  & 1.000 & 0.259 & 0.259 & 0.013 & 0.013 & 0.949 & 0.052 & 0.267 & 0.019 & 0.014 & 0.826 & 0.054 & 0.272 & 0.021 & 0.014 & 0.755 & 0.055 \\
\midrule
$H_0(t\mid x)$ & $\{1,2,3,4\}$ & 0.333 & 0.051 & 0.051 & 0.005 & 0.005 & 0.950 & 0.020 & 0.054 & 0.006 & 0.005 & 0.904 & 0.021 & 0.054 & 0.006 & 0.005 & 0.902 & 0.021 \\
 &  & 0.667 & 0.145 & 0.145 & 0.009 & 0.009 & 0.948 & 0.036 & 0.152 & 0.012 & 0.010 & 0.846 & 0.038 & 0.153 & 0.013 & 0.010 & 0.835 & 0.038 \\
 &  & 1.000 & 0.267 & 0.267 & 0.014 & 0.014 & 0.949 & 0.054 & 0.280 & 0.020 & 0.014 & 0.800 & 0.056 & 0.281 & 0.021 & 0.014 & 0.777 & 0.056 \\
\addlinespace[3pt]
 & $\{1,2,4\}$ & 0.333 & 0.056 & 0.056 & 0.006 & 0.006 & 0.950 & 0.022 & 0.058 & 0.007 & 0.006 & 0.900 & 0.022 & 0.058 & 0.007 & 0.006 & 0.897 & 0.022 \\
 &  & 0.667 & 0.160 & 0.159 & 0.010 & 0.010 & 0.948 & 0.040 & 0.165 & 0.015 & 0.010 & 0.832 & 0.041 & 0.163 & 0.015 & 0.010 & 0.824 & 0.041 \\
 &  & 1.000 & 0.293 & 0.293 & 0.015 & 0.015 & 0.949 & 0.059 & 0.303 & 0.025 & 0.016 & 0.775 & 0.061 & 0.301 & 0.026 & 0.015 & 0.756 & 0.060 \\
\addlinespace[3pt]
 & $\{1,2,3,4,5\}$ & 0.333 & 0.063 & 0.063 & 0.006 & 0.006 & 0.950 & 0.024 & 0.063 & 0.007 & 0.006 & 0.901 & 0.024 & 0.062 & 0.007 & 0.006 & 0.892 & 0.024 \\
 &  & 0.667 & 0.178 & 0.178 & 0.011 & 0.011 & 0.948 & 0.044 & 0.178 & 0.015 & 0.011 & 0.858 & 0.044 & 0.177 & 0.015 & 0.011 & 0.856 & 0.044 \\
 &  & 1.000 & 0.327 & 0.327 & 0.017 & 0.017 & 0.949 & 0.066 & 0.327 & 0.025 & 0.017 & 0.827 & 0.066 & 0.325 & 0.025 & 0.017 & 0.816 & 0.065 \\
\midrule
$S_0(t\mid x)$ & $\{1,2,3,4\}$ & 0.333 & 0.950 & 0.950 & 0.005 & 0.005 & 0.950 & 0.019 & 0.948 & 0.006 & 0.005 & 0.904 & 0.020 & 0.948 & 0.006 & 0.005 & 0.902 & 0.020 \\
 &  & 0.667 & 0.865 & 0.865 & 0.008 & 0.008 & 0.948 & 0.031 & 0.859 & 0.011 & 0.008 & 0.846 & 0.032 & 0.859 & 0.011 & 0.008 & 0.835 & 0.032 \\
 &  & 1.000 & 0.766 & 0.766 & 0.010 & 0.010 & 0.949 & 0.041 & 0.756 & 0.015 & 0.011 & 0.800 & 0.042 & 0.756 & 0.015 & 0.011 & 0.777 & 0.043 \\
\addlinespace[3pt]
 & $\{1,2,4\}$ & 0.333 & 0.945 & 0.945 & 0.005 & 0.005 & 0.950 & 0.020 & 0.943 & 0.006 & 0.005 & 0.900 & 0.021 & 0.944 & 0.007 & 0.005 & 0.897 & 0.021 \\
 &  & 0.667 & 0.852 & 0.853 & 0.009 & 0.009 & 0.948 & 0.034 & 0.848 & 0.013 & 0.009 & 0.832 & 0.035 & 0.849 & 0.013 & 0.009 & 0.824 & 0.034 \\
 &  & 1.000 & 0.746 & 0.746 & 0.011 & 0.011 & 0.949 & 0.044 & 0.739 & 0.019 & 0.011 & 0.775 & 0.045 & 0.741 & 0.019 & 0.011 & 0.756 & 0.045 \\
\addlinespace[3pt]
 & $\{1,2,3,4,5\}$ & 0.333 & 0.939 & 0.939 & 0.006 & 0.006 & 0.950 & 0.023 & 0.939 & 0.007 & 0.006 & 0.901 & 0.023 & 0.939 & 0.007 & 0.006 & 0.892 & 0.023 \\
 &  & 0.667 & 0.837 & 0.837 & 0.010 & 0.009 & 0.948 & 0.037 & 0.837 & 0.013 & 0.009 & 0.858 & 0.037 & 0.838 & 0.013 & 0.009 & 0.856 & 0.037 \\
 &  & 1.000 & 0.721 & 0.722 & 0.012 & 0.012 & 0.949 & 0.047 & 0.721 & 0.018 & 0.012 & 0.827 & 0.047 & 0.723 & 0.018 & 0.012 & 0.816 & 0.047 \\
\bottomrule
\end{tabular}
\begin{tabnote}
\raggedright
CP denotes coverage probability, Estimate denotes the mean estimate, SD denotes the empirical standard deviation, SE denotes the mean estimated standard error, and Length is the mean interval length, across replicates. The nominal level for all confidence intervals is 0.95.
\end{tabnote}
\end{minipage}
\par
\newpage
\noindent\begin{minipage}[t]{\linewidth}
\centering
\fontsize{9.6}{10.9}\selectfont
\setlength{\tabcolsep}{1.3pt}
\renewcommand{\arraystretch}{1.10}
\captionof{table}{Confidence intervals in Scenario 3 with $n=5{,}000$ and 80\% censoring.}
\label{tab:s3-inference-c80-n5000}
\begin{tabular}{@{}*{19}{c}@{}}
\toprule
 & & & & \multicolumn{5}{c}{$\mu_0,\beta_0$ known} & \multicolumn{5}{c}{$\mu_0$ known} & \multicolumn{5}{c}{Both estimated} \\
\cmidrule(lr){5-9}\cmidrule(lr){10-14}\cmidrule(l){15-19}
Function & $x$ & $t$ & True & Estimate & SD & SE & CP & Length & Estimate & SD & SE & CP & Length & Estimate & SD & SE & CP & Length \\
\midrule
$H_0(t)$ & --- & 0.333 & 0.050 & 0.050 & 0.003 & 0.003 & 0.953 & 0.012 & 0.050 & 0.004 & 0.003 & 0.919 & 0.012 & 0.051 & 0.004 & 0.003 & 0.882 & 0.012 \\
 &  & 0.667 & 0.141 & 0.141 & 0.006 & 0.006 & 0.940 & 0.022 & 0.143 & 0.008 & 0.006 & 0.859 & 0.022 & 0.145 & 0.009 & 0.006 & 0.774 & 0.023 \\
 &  & 1.000 & 0.259 & 0.259 & 0.009 & 0.008 & 0.938 & 0.033 & 0.263 & 0.012 & 0.009 & 0.824 & 0.033 & 0.267 & 0.015 & 0.009 & 0.722 & 0.034 \\
\midrule
$H_0(t\mid x)$ & $\{1,2,3,4\}$ & 0.333 & 0.051 & 0.051 & 0.003 & 0.003 & 0.953 & 0.012 & 0.052 & 0.004 & 0.003 & 0.909 & 0.013 & 0.053 & 0.004 & 0.003 & 0.892 & 0.013 \\
 &  & 0.667 & 0.145 & 0.145 & 0.006 & 0.006 & 0.940 & 0.023 & 0.149 & 0.009 & 0.006 & 0.837 & 0.023 & 0.150 & 0.009 & 0.006 & 0.793 & 0.023 \\
 &  & 1.000 & 0.267 & 0.267 & 0.009 & 0.009 & 0.938 & 0.034 & 0.273 & 0.014 & 0.009 & 0.817 & 0.035 & 0.275 & 0.015 & 0.009 & 0.755 & 0.035 \\
\addlinespace[3pt]
 & $\{1,2,4\}$ & 0.333 & 0.056 & 0.056 & 0.003 & 0.003 & 0.953 & 0.014 & 0.057 & 0.004 & 0.004 & 0.893 & 0.014 & 0.057 & 0.004 & 0.004 & 0.883 & 0.014 \\
 &  & 0.667 & 0.160 & 0.160 & 0.007 & 0.006 & 0.940 & 0.025 & 0.162 & 0.010 & 0.006 & 0.820 & 0.025 & 0.162 & 0.011 & 0.006 & 0.786 & 0.025 \\
 &  & 1.000 & 0.293 & 0.293 & 0.010 & 0.010 & 0.938 & 0.037 & 0.298 & 0.017 & 0.010 & 0.792 & 0.038 & 0.298 & 0.018 & 0.010 & 0.755 & 0.038 \\
\addlinespace[3pt]
 & $\{1,2,3,4,5\}$ & 0.333 & 0.063 & 0.063 & 0.004 & 0.004 & 0.953 & 0.015 & 0.063 & 0.005 & 0.004 & 0.883 & 0.015 & 0.063 & 0.005 & 0.004 & 0.881 & 0.015 \\
 &  & 0.667 & 0.178 & 0.178 & 0.007 & 0.007 & 0.940 & 0.028 & 0.178 & 0.011 & 0.007 & 0.819 & 0.028 & 0.178 & 0.011 & 0.007 & 0.814 & 0.028 \\
 &  & 1.000 & 0.327 & 0.327 & 0.011 & 0.011 & 0.938 & 0.042 & 0.328 & 0.018 & 0.011 & 0.797 & 0.042 & 0.327 & 0.018 & 0.011 & 0.789 & 0.042 \\
\midrule
$S_0(t\mid x)$ & $\{1,2,3,4\}$ & 0.333 & 0.950 & 0.950 & 0.003 & 0.003 & 0.953 & 0.012 & 0.949 & 0.004 & 0.003 & 0.909 & 0.012 & 0.949 & 0.004 & 0.003 & 0.892 & 0.012 \\
 &  & 0.667 & 0.865 & 0.865 & 0.005 & 0.005 & 0.940 & 0.020 & 0.862 & 0.007 & 0.005 & 0.837 & 0.020 & 0.861 & 0.008 & 0.005 & 0.793 & 0.020 \\
 &  & 1.000 & 0.766 & 0.766 & 0.007 & 0.007 & 0.938 & 0.026 & 0.761 & 0.010 & 0.007 & 0.817 & 0.026 & 0.760 & 0.011 & 0.007 & 0.755 & 0.027 \\
\addlinespace[3pt]
 & $\{1,2,4\}$ & 0.333 & 0.945 & 0.945 & 0.003 & 0.003 & 0.953 & 0.013 & 0.944 & 0.004 & 0.003 & 0.893 & 0.013 & 0.944 & 0.004 & 0.003 & 0.883 & 0.013 \\
 &  & 0.667 & 0.852 & 0.852 & 0.006 & 0.005 & 0.940 & 0.021 & 0.850 & 0.009 & 0.006 & 0.820 & 0.022 & 0.850 & 0.009 & 0.006 & 0.786 & 0.022 \\
 &  & 1.000 & 0.746 & 0.746 & 0.007 & 0.007 & 0.938 & 0.028 & 0.742 & 0.013 & 0.007 & 0.792 & 0.028 & 0.743 & 0.013 & 0.007 & 0.755 & 0.028 \\
\addlinespace[3pt]
 & $\{1,2,3,4,5\}$ & 0.333 & 0.939 & 0.939 & 0.004 & 0.004 & 0.953 & 0.014 & 0.939 & 0.005 & 0.004 & 0.883 & 0.014 & 0.939 & 0.005 & 0.004 & 0.881 & 0.014 \\
 &  & 0.667 & 0.837 & 0.837 & 0.006 & 0.006 & 0.940 & 0.023 & 0.837 & 0.009 & 0.006 & 0.819 & 0.023 & 0.837 & 0.009 & 0.006 & 0.814 & 0.023 \\
 &  & 1.000 & 0.721 & 0.721 & 0.008 & 0.008 & 0.938 & 0.030 & 0.721 & 0.013 & 0.008 & 0.797 & 0.030 & 0.721 & 0.013 & 0.008 & 0.789 & 0.030 \\
\bottomrule
\end{tabular}
\begin{tabnote}
\raggedright
CP denotes coverage probability, Estimate denotes the mean estimate, SD denotes the empirical standard deviation, SE denotes the mean estimated standard error, and Length is the mean interval length, across replicates. The nominal level for all confidence intervals is 0.95.
\end{tabnote}
\end{minipage}
\par
\newpage
\noindent\begin{minipage}[t]{\linewidth}
\centering
\fontsize{9.6}{10.9}\selectfont
\setlength{\tabcolsep}{1.3pt}
\renewcommand{\arraystretch}{1.10}
\captionof{table}{Confidence intervals in Scenario 3 with $n=10{,}000$ and 80\% censoring.}
\label{tab:s3-inference-c80-n10000}
\begin{tabular}{@{}*{19}{c}@{}}
\toprule
 & & & & \multicolumn{5}{c}{$\mu_0,\beta_0$ known} & \multicolumn{5}{c}{$\mu_0$ known} & \multicolumn{5}{c}{Both estimated} \\
\cmidrule(lr){5-9}\cmidrule(lr){10-14}\cmidrule(l){15-19}
Function & $x$ & $t$ & True & Estimate & SD & SE & CP & Length & Estimate & SD & SE & CP & Length & Estimate & SD & SE & CP & Length \\
\midrule
$H_0(t)$ & --- & 0.333 & 0.050 & 0.050 & 0.002 & 0.002 & 0.938 & 0.009 & 0.050 & 0.002 & 0.002 & 0.917 & 0.009 & 0.050 & 0.003 & 0.002 & 0.870 & 0.009 \\
 &  & 0.667 & 0.141 & 0.141 & 0.004 & 0.004 & 0.956 & 0.016 & 0.141 & 0.005 & 0.004 & 0.922 & 0.016 & 0.143 & 0.006 & 0.004 & 0.843 & 0.016 \\
 &  & 1.000 & 0.259 & 0.259 & 0.006 & 0.006 & 0.956 & 0.023 & 0.260 & 0.008 & 0.006 & 0.907 & 0.023 & 0.262 & 0.011 & 0.006 & 0.827 & 0.024 \\
\midrule
$H_0(t\mid x)$ & $\{1,2,3,4\}$ & 0.333 & 0.051 & 0.051 & 0.002 & 0.002 & 0.938 & 0.009 & 0.052 & 0.003 & 0.002 & 0.917 & 0.009 & 0.052 & 0.003 & 0.002 & 0.890 & 0.009 \\
 &  & 0.667 & 0.145 & 0.145 & 0.004 & 0.004 & 0.956 & 0.016 & 0.146 & 0.005 & 0.004 & 0.920 & 0.016 & 0.147 & 0.006 & 0.004 & 0.863 & 0.016 \\
 &  & 1.000 & 0.267 & 0.267 & 0.006 & 0.006 & 0.956 & 0.024 & 0.269 & 0.009 & 0.006 & 0.905 & 0.024 & 0.270 & 0.010 & 0.006 & 0.832 & 0.024 \\
\addlinespace[3pt]
 & $\{1,2,4\}$ & 0.333 & 0.056 & 0.056 & 0.003 & 0.002 & 0.938 & 0.010 & 0.057 & 0.003 & 0.002 & 0.906 & 0.010 & 0.057 & 0.003 & 0.002 & 0.894 & 0.010 \\
 &  & 0.667 & 0.160 & 0.159 & 0.004 & 0.005 & 0.956 & 0.018 & 0.160 & 0.006 & 0.005 & 0.908 & 0.018 & 0.161 & 0.007 & 0.005 & 0.881 & 0.018 \\
 &  & 1.000 & 0.293 & 0.293 & 0.007 & 0.007 & 0.956 & 0.026 & 0.295 & 0.011 & 0.007 & 0.896 & 0.026 & 0.295 & 0.012 & 0.007 & 0.860 & 0.027 \\
\addlinespace[3pt]
 & $\{1,2,3,4,5\}$ & 0.333 & 0.063 & 0.063 & 0.003 & 0.003 & 0.938 & 0.011 & 0.063 & 0.003 & 0.003 & 0.902 & 0.011 & 0.063 & 0.003 & 0.003 & 0.901 & 0.011 \\
 &  & 0.667 & 0.178 & 0.177 & 0.005 & 0.005 & 0.956 & 0.020 & 0.178 & 0.007 & 0.005 & 0.900 & 0.020 & 0.178 & 0.007 & 0.005 & 0.894 & 0.020 \\
 &  & 1.000 & 0.327 & 0.326 & 0.007 & 0.007 & 0.956 & 0.029 & 0.326 & 0.011 & 0.007 & 0.883 & 0.029 & 0.326 & 0.011 & 0.007 & 0.875 & 0.029 \\
\midrule
$S_0(t\mid x)$ & $\{1,2,3,4\}$ & 0.333 & 0.950 & 0.950 & 0.002 & 0.002 & 0.938 & 0.008 & 0.950 & 0.002 & 0.002 & 0.917 & 0.008 & 0.949 & 0.003 & 0.002 & 0.890 & 0.008 \\
 &  & 0.667 & 0.865 & 0.865 & 0.003 & 0.004 & 0.956 & 0.014 & 0.864 & 0.005 & 0.004 & 0.920 & 0.014 & 0.863 & 0.005 & 0.004 & 0.863 & 0.014 \\
 &  & 1.000 & 0.766 & 0.766 & 0.005 & 0.005 & 0.956 & 0.018 & 0.764 & 0.007 & 0.005 & 0.905 & 0.018 & 0.763 & 0.008 & 0.005 & 0.832 & 0.019 \\
\addlinespace[3pt]
 & $\{1,2,4\}$ & 0.333 & 0.945 & 0.945 & 0.002 & 0.002 & 0.938 & 0.009 & 0.945 & 0.003 & 0.002 & 0.906 & 0.009 & 0.945 & 0.003 & 0.002 & 0.894 & 0.009 \\
 &  & 0.667 & 0.852 & 0.853 & 0.004 & 0.004 & 0.956 & 0.015 & 0.852 & 0.005 & 0.004 & 0.908 & 0.015 & 0.852 & 0.006 & 0.004 & 0.881 & 0.015 \\
 &  & 1.000 & 0.746 & 0.746 & 0.005 & 0.005 & 0.956 & 0.020 & 0.745 & 0.008 & 0.005 & 0.896 & 0.020 & 0.744 & 0.009 & 0.005 & 0.860 & 0.020 \\
\addlinespace[3pt]
 & $\{1,2,3,4,5\}$ & 0.333 & 0.939 & 0.939 & 0.003 & 0.003 & 0.938 & 0.010 & 0.939 & 0.003 & 0.003 & 0.902 & 0.010 & 0.939 & 0.003 & 0.003 & 0.901 & 0.010 \\
 &  & 0.667 & 0.837 & 0.837 & 0.004 & 0.004 & 0.956 & 0.016 & 0.837 & 0.006 & 0.004 & 0.900 & 0.016 & 0.837 & 0.006 & 0.004 & 0.894 & 0.017 \\
 &  & 1.000 & 0.721 & 0.722 & 0.005 & 0.005 & 0.956 & 0.021 & 0.722 & 0.008 & 0.005 & 0.883 & 0.021 & 0.721 & 0.008 & 0.005 & 0.875 & 0.021 \\
\bottomrule
\end{tabular}
\begin{tabnote}
\raggedright
CP denotes coverage probability, Estimate denotes the mean estimate, SD denotes the empirical standard deviation, SE denotes the mean estimated standard error, and Length is the mean interval length, across replicates. The nominal level for all confidence intervals is 0.95.
\end{tabnote}
\end{minipage}
\par
\newpage
\noindent\begin{minipage}[t]{\linewidth}
\centering
\fontsize{9.6}{10.9}\selectfont
\setlength{\tabcolsep}{1.3pt}
\renewcommand{\arraystretch}{1.10}
\captionof{table}{Confidence intervals in Scenario 3 with $n=20{,}000$ and 80\% censoring.}
\label{tab:s3-inference-c80-n20000}
\begin{tabular}{@{}*{19}{c}@{}}
\toprule
 & & & & \multicolumn{5}{c}{$\mu_0,\beta_0$ known} & \multicolumn{5}{c}{$\mu_0$ known} & \multicolumn{5}{c}{Both estimated} \\
\cmidrule(lr){5-9}\cmidrule(lr){10-14}\cmidrule(l){15-19}
Function & $x$ & $t$ & True & Estimate & SD & SE & CP & Length & Estimate & SD & SE & CP & Length & Estimate & SD & SE & CP & Length \\
\midrule
$H_0(t)$ & --- & 0.333 & 0.050 & 0.050 & 0.002 & 0.002 & 0.948 & 0.006 & 0.050 & 0.002 & 0.002 & 0.945 & 0.006 & 0.050 & 0.002 & 0.002 & 0.917 & 0.006 \\
 &  & 0.667 & 0.141 & 0.141 & 0.003 & 0.003 & 0.957 & 0.011 & 0.141 & 0.003 & 0.003 & 0.951 & 0.011 & 0.141 & 0.004 & 0.003 & 0.921 & 0.011 \\
 &  & 1.000 & 0.259 & 0.259 & 0.004 & 0.004 & 0.949 & 0.016 & 0.259 & 0.004 & 0.004 & 0.938 & 0.016 & 0.260 & 0.007 & 0.004 & 0.909 & 0.017 \\
\midrule
$H_0(t\mid x)$ & $\{1,2,3,4\}$ & 0.333 & 0.051 & 0.051 & 0.002 & 0.002 & 0.948 & 0.006 & 0.051 & 0.002 & 0.002 & 0.945 & 0.006 & 0.052 & 0.002 & 0.002 & 0.926 & 0.006 \\
 &  & 0.667 & 0.145 & 0.145 & 0.003 & 0.003 & 0.957 & 0.011 & 0.146 & 0.003 & 0.003 & 0.952 & 0.011 & 0.146 & 0.004 & 0.003 & 0.923 & 0.011 \\
 &  & 1.000 & 0.267 & 0.267 & 0.004 & 0.004 & 0.949 & 0.017 & 0.267 & 0.005 & 0.004 & 0.939 & 0.017 & 0.268 & 0.006 & 0.004 & 0.908 & 0.017 \\
\addlinespace[3pt]
 & $\{1,2,4\}$ & 0.333 & 0.056 & 0.056 & 0.002 & 0.002 & 0.948 & 0.007 & 0.057 & 0.002 & 0.002 & 0.944 & 0.007 & 0.057 & 0.002 & 0.002 & 0.938 & 0.007 \\
 &  & 0.667 & 0.160 & 0.160 & 0.003 & 0.003 & 0.957 & 0.013 & 0.160 & 0.004 & 0.003 & 0.950 & 0.013 & 0.160 & 0.004 & 0.003 & 0.936 & 0.013 \\
 &  & 1.000 & 0.293 & 0.293 & 0.005 & 0.005 & 0.949 & 0.019 & 0.294 & 0.006 & 0.005 & 0.937 & 0.019 & 0.294 & 0.006 & 0.005 & 0.918 & 0.019 \\
\addlinespace[3pt]
 & $\{1,2,3,4,5\}$ & 0.333 & 0.063 & 0.063 & 0.002 & 0.002 & 0.948 & 0.008 & 0.063 & 0.002 & 0.002 & 0.940 & 0.008 & 0.063 & 0.002 & 0.002 & 0.938 & 0.008 \\
 &  & 0.667 & 0.178 & 0.178 & 0.003 & 0.004 & 0.957 & 0.014 & 0.178 & 0.004 & 0.004 & 0.942 & 0.014 & 0.178 & 0.004 & 0.004 & 0.939 & 0.014 \\
 &  & 1.000 & 0.327 & 0.327 & 0.005 & 0.005 & 0.949 & 0.021 & 0.327 & 0.006 & 0.005 & 0.930 & 0.021 & 0.327 & 0.007 & 0.005 & 0.924 & 0.021 \\
\midrule
$S_0(t\mid x)$ & $\{1,2,3,4\}$ & 0.333 & 0.950 & 0.950 & 0.002 & 0.002 & 0.948 & 0.006 & 0.950 & 0.002 & 0.002 & 0.945 & 0.006 & 0.950 & 0.002 & 0.002 & 0.926 & 0.006 \\
 &  & 0.667 & 0.865 & 0.865 & 0.002 & 0.003 & 0.957 & 0.010 & 0.865 & 0.003 & 0.003 & 0.952 & 0.010 & 0.864 & 0.003 & 0.003 & 0.923 & 0.010 \\
 &  & 1.000 & 0.766 & 0.766 & 0.003 & 0.003 & 0.949 & 0.013 & 0.765 & 0.004 & 0.003 & 0.939 & 0.013 & 0.765 & 0.004 & 0.003 & 0.908 & 0.013 \\
\addlinespace[3pt]
 & $\{1,2,4\}$ & 0.333 & 0.945 & 0.945 & 0.002 & 0.002 & 0.948 & 0.006 & 0.945 & 0.002 & 0.002 & 0.944 & 0.006 & 0.945 & 0.002 & 0.002 & 0.938 & 0.006 \\
 &  & 0.667 & 0.852 & 0.852 & 0.003 & 0.003 & 0.957 & 0.011 & 0.852 & 0.003 & 0.003 & 0.950 & 0.011 & 0.852 & 0.003 & 0.003 & 0.936 & 0.011 \\
 &  & 1.000 & 0.746 & 0.746 & 0.004 & 0.004 & 0.949 & 0.014 & 0.745 & 0.004 & 0.004 & 0.937 & 0.014 & 0.745 & 0.005 & 0.004 & 0.918 & 0.014 \\
\addlinespace[3pt]
 & $\{1,2,3,4,5\}$ & 0.333 & 0.939 & 0.939 & 0.002 & 0.002 & 0.948 & 0.007 & 0.939 & 0.002 & 0.002 & 0.940 & 0.007 & 0.939 & 0.002 & 0.002 & 0.938 & 0.007 \\
 &  & 0.667 & 0.837 & 0.837 & 0.003 & 0.003 & 0.957 & 0.012 & 0.837 & 0.003 & 0.003 & 0.942 & 0.012 & 0.837 & 0.003 & 0.003 & 0.939 & 0.012 \\
 &  & 1.000 & 0.721 & 0.721 & 0.004 & 0.004 & 0.949 & 0.015 & 0.721 & 0.005 & 0.004 & 0.930 & 0.015 & 0.721 & 0.005 & 0.004 & 0.924 & 0.015 \\
\bottomrule
\end{tabular}
\begin{tabnote}
\raggedright
CP denotes coverage probability, Estimate denotes the mean estimate, SD denotes the empirical standard deviation, SE denotes the mean estimated standard error, and Length is the mean interval length, across replicates. The nominal level for all confidence intervals is 0.95.
\end{tabnote}
\end{minipage}
\par
\newpage
\noindent\begin{minipage}[t]{\linewidth}
\centering
\fontsize{9.6}{10.9}\selectfont
\setlength{\tabcolsep}{1.3pt}
\renewcommand{\arraystretch}{1.00}
\captionof{table}{Confidence intervals in Scenario 3 with $n=50{,}000$ and 80\% censoring.}
\label{tab:s3-inference-c80-n50000}
\begin{tabular}{@{}*{19}{c}@{}}
\toprule
 & & & & \multicolumn{5}{c}{$\mu_0,\beta_0$ known} & \multicolumn{5}{c}{$\mu_0$ known} & \multicolumn{5}{c}{Both estimated} \\
\cmidrule(lr){5-9}\cmidrule(lr){10-14}\cmidrule(l){15-19}
Function & $x$ & $t$ & True & Estimate & SD & SE & CP & Length & Estimate & SD & SE & CP & Length & Estimate & SD & SE & CP & Length \\
\midrule
$H_0(t)$ & --- & 0.333 & 0.050 & 0.050 & 0.001 & 0.001 & 0.949 & 0.004 & 0.050 & 0.001 & 0.001 & 0.949 & 0.004 & 0.050 & 0.001 & 0.001 & 0.947 & 0.004 \\
 &  & 0.667 & 0.141 & 0.141 & 0.002 & 0.002 & 0.956 & 0.007 & 0.141 & 0.002 & 0.002 & 0.956 & 0.007 & 0.141 & 0.002 & 0.002 & 0.953 & 0.007 \\
 &  & 1.000 & 0.259 & 0.259 & 0.003 & 0.003 & 0.958 & 0.010 & 0.259 & 0.003 & 0.003 & 0.958 & 0.010 & 0.259 & 0.003 & 0.003 & 0.956 & 0.010 \\
\midrule
$H_0(t\mid x)$ & $\{1,2,3,4\}$ & 0.333 & 0.051 & 0.051 & 0.001 & 0.001 & 0.949 & 0.004 & 0.051 & 0.001 & 0.001 & 0.949 & 0.004 & 0.051 & 0.001 & 0.001 & 0.947 & 0.004 \\
 &  & 0.667 & 0.145 & 0.145 & 0.002 & 0.002 & 0.956 & 0.007 & 0.145 & 0.002 & 0.002 & 0.956 & 0.007 & 0.145 & 0.002 & 0.002 & 0.953 & 0.007 \\
 &  & 1.000 & 0.267 & 0.267 & 0.003 & 0.003 & 0.958 & 0.011 & 0.267 & 0.003 & 0.003 & 0.958 & 0.011 & 0.267 & 0.003 & 0.003 & 0.956 & 0.011 \\
\addlinespace[3pt]
 & $\{1,2,4\}$ & 0.333 & 0.056 & 0.056 & 0.001 & 0.001 & 0.949 & 0.004 & 0.056 & 0.001 & 0.001 & 0.949 & 0.004 & 0.056 & 0.001 & 0.001 & 0.949 & 0.004 \\
 &  & 0.667 & 0.160 & 0.160 & 0.002 & 0.002 & 0.956 & 0.008 & 0.160 & 0.002 & 0.002 & 0.956 & 0.008 & 0.160 & 0.002 & 0.002 & 0.954 & 0.008 \\
 &  & 1.000 & 0.293 & 0.293 & 0.003 & 0.003 & 0.958 & 0.012 & 0.293 & 0.003 & 0.003 & 0.958 & 0.012 & 0.293 & 0.003 & 0.003 & 0.957 & 0.012 \\
\addlinespace[3pt]
 & $\{1,2,3,4,5\}$ & 0.333 & 0.063 & 0.063 & 0.001 & 0.001 & 0.949 & 0.005 & 0.063 & 0.001 & 0.001 & 0.949 & 0.005 & 0.063 & 0.001 & 0.001 & 0.949 & 0.005 \\
 &  & 0.667 & 0.178 & 0.178 & 0.002 & 0.002 & 0.956 & 0.009 & 0.178 & 0.002 & 0.002 & 0.956 & 0.009 & 0.178 & 0.002 & 0.002 & 0.955 & 0.009 \\
 &  & 1.000 & 0.327 & 0.327 & 0.003 & 0.003 & 0.958 & 0.013 & 0.327 & 0.003 & 0.003 & 0.958 & 0.013 & 0.327 & 0.003 & 0.003 & 0.958 & 0.013 \\
\midrule
$S_0(t\mid x)$ & $\{1,2,3,4\}$ & 0.333 & 0.950 & 0.950 & 0.001 & 0.001 & 0.949 & 0.004 & 0.950 & 0.001 & 0.001 & 0.949 & 0.004 & 0.950 & 0.001 & 0.001 & 0.947 & 0.004 \\
 &  & 0.667 & 0.865 & 0.865 & 0.002 & 0.002 & 0.956 & 0.006 & 0.865 & 0.002 & 0.002 & 0.956 & 0.006 & 0.865 & 0.002 & 0.002 & 0.953 & 0.006 \\
 &  & 1.000 & 0.766 & 0.766 & 0.002 & 0.002 & 0.958 & 0.008 & 0.766 & 0.002 & 0.002 & 0.958 & 0.008 & 0.766 & 0.002 & 0.002 & 0.956 & 0.008 \\
\addlinespace[3pt]
 & $\{1,2,4\}$ & 0.333 & 0.945 & 0.945 & 0.001 & 0.001 & 0.949 & 0.004 & 0.945 & 0.001 & 0.001 & 0.949 & 0.004 & 0.945 & 0.001 & 0.001 & 0.949 & 0.004 \\
 &  & 0.667 & 0.852 & 0.852 & 0.002 & 0.002 & 0.956 & 0.007 & 0.852 & 0.002 & 0.002 & 0.956 & 0.007 & 0.852 & 0.002 & 0.002 & 0.954 & 0.007 \\
 &  & 1.000 & 0.746 & 0.746 & 0.002 & 0.002 & 0.958 & 0.009 & 0.746 & 0.002 & 0.002 & 0.958 & 0.009 & 0.746 & 0.002 & 0.002 & 0.957 & 0.009 \\
\addlinespace[3pt]
 & $\{1,2,3,4,5\}$ & 0.333 & 0.939 & 0.939 & 0.001 & 0.001 & 0.949 & 0.005 & 0.939 & 0.001 & 0.001 & 0.949 & 0.005 & 0.939 & 0.001 & 0.001 & 0.949 & 0.005 \\
 &  & 0.667 & 0.837 & 0.837 & 0.002 & 0.002 & 0.956 & 0.007 & 0.837 & 0.002 & 0.002 & 0.956 & 0.007 & 0.837 & 0.002 & 0.002 & 0.955 & 0.007 \\
 &  & 1.000 & 0.721 & 0.721 & 0.002 & 0.002 & 0.958 & 0.009 & 0.721 & 0.002 & 0.002 & 0.958 & 0.009 & 0.721 & 0.002 & 0.002 & 0.958 & 0.009 \\
\bottomrule
\end{tabular}
\begin{tabnote}
\raggedright
CP denotes coverage probability, Estimate denotes the mean estimate, SD denotes the empirical standard deviation, SE denotes the mean estimated standard error, and Length is the mean interval length, across replicates. The nominal level for all confidence intervals is 0.95.
\end{tabnote}
\end{minipage}
\par
\par\addvspace{6pt}

%% file: s3-bands.tex
\noindent
\begin{minipage}[t]{0.485\linewidth}
\centering
\fontsize{9}{10.5}\selectfont
\setlength{\tabcolsep}{1.3pt}
\renewcommand{\arraystretch}{1.00}
\captionof{table}{Simultaneous confidence bands in Scenario 3 with 20\% censoring and $n\in\{500,2{,}000,5{,}000\}$.}
\label{tab:s3-bands-c20}
\begin{tabular}{@{}cccccccc@{}}
\toprule
 &  & \multicolumn{2}{c}{$\mu_0,\beta_0$ known} & \multicolumn{2}{c}{$\mu_0$ known} & \multicolumn{2}{c}{Both estimated} \\
\cmidrule(lr){3-4}\cmidrule(lr){5-6}\cmidrule(l){7-8}
Function & $x$ & CP & Width & CP & Width & CP & Width \\
\midrule
\multicolumn{8}{c}{$n=500$} \\
$H_0(t)$ & --- & 0.955 & 0.965 & 0.922 & 0.996 & 0.883 & 1.020 \\
\addlinespace[2pt]
$H_0(t\mid x)$ & $\{1,2,3,4\}$ & 0.955 & 0.996 & 0.889 & 1.047 & 0.883 & 1.051 \\
 & $\{1,2,4\}$ & 0.955 & 1.093 & 0.861 & 1.137 & 0.864 & 1.123 \\
 & $\{1,2,3,4,5\}$ & 0.955 & 1.218 & 0.893 & 1.225 & 0.886 & 1.212 \\
\addlinespace[2pt]
$S_0(t\mid x)$ & $\{1,2,3,4\}$ & 0.955 & 0.365 & 0.889 & 0.369 & 0.883 & 0.369 \\
 & $\{1,2,4\}$ & 0.955 & 0.373 & 0.861 & 0.376 & 0.864 & 0.375 \\
 & $\{1,2,3,4,5\}$ & 0.955 & 0.382 & 0.893 & 0.382 & 0.886 & 0.381 \\
\midrule
\multicolumn{8}{c}{$n=2{,}000$} \\
$H_0(t)$ & --- & 0.951 & 0.496 & 0.907 & 0.500 & 0.764 & 0.512 \\
\addlinespace[2pt]
$H_0(t\mid x)$ & $\{1,2,3,4\}$ & 0.951 & 0.512 & 0.900 & 0.518 & 0.832 & 0.524 \\
 & $\{1,2,4\}$ & 0.951 & 0.562 & 0.883 & 0.568 & 0.855 & 0.568 \\
 & $\{1,2,3,4,5\}$ & 0.951 & 0.626 & 0.885 & 0.626 & 0.887 & 0.625 \\
\addlinespace[2pt]
$S_0(t\mid x)$ & $\{1,2,3,4\}$ & 0.951 & 0.202 & 0.900 & 0.202 & 0.832 & 0.203 \\
 & $\{1,2,4\}$ & 0.951 & 0.207 & 0.883 & 0.208 & 0.855 & 0.208 \\
 & $\{1,2,3,4,5\}$ & 0.951 & 0.214 & 0.885 & 0.214 & 0.887 & 0.213 \\
\midrule
\multicolumn{8}{c}{$n=5{,}000$} \\
$H_0(t)$ & --- & 0.959 & 0.320 & 0.953 & 0.320 & 0.790 & 0.326 \\
\addlinespace[2pt]
$H_0(t\mid x)$ & $\{1,2,3,4\}$ & 0.959 & 0.330 & 0.953 & 0.331 & 0.831 & 0.334 \\
 & $\{1,2,4\}$ & 0.959 & 0.363 & 0.952 & 0.363 & 0.919 & 0.364 \\
 & $\{1,2,3,4,5\}$ & 0.959 & 0.404 & 0.945 & 0.404 & 0.940 & 0.404 \\
\addlinespace[2pt]
$S_0(t\mid x)$ & $\{1,2,3,4\}$ & 0.959 & 0.134 & 0.953 & 0.134 & 0.831 & 0.134 \\
 & $\{1,2,4\}$ & 0.959 & 0.138 & 0.952 & 0.138 & 0.919 & 0.138 \\
 & $\{1,2,3,4,5\}$ & 0.959 & 0.143 & 0.945 & 0.143 & 0.940 & 0.143 \\
\bottomrule
\end{tabular}
\begin{tabnote}
\raggedright
CP denotes the coverage probability, and Width is the mean time-averaged width of a simultaneous confidence band across replicates, where the time-averaged width of a confidence band $[L(t),U(t)]$ is defined as $\tau^{-1}\int_{0}^{\tau}\{U(t)-L(t)\}dt$. All bands have nominal coverage 95\%.
\end{tabnote}
\end{minipage}
\hfill
\begin{minipage}[t]{0.485\linewidth}
\centering
\fontsize{9}{10.5}\selectfont
\setlength{\tabcolsep}{1.3pt}
\renewcommand{\arraystretch}{1.00}
\captionof{table}{Simultaneous confidence bands in Scenario 3 with 50\% censoring and $n\in\{500,2{,}000,5{,}000\}$.}
\label{tab:s3-bands-c50}
\begin{tabular}{@{}cccccccc@{}}
\toprule
 &  & \multicolumn{2}{c}{$\mu_0,\beta_0$ known} & \multicolumn{2}{c}{$\mu_0$ known} & \multicolumn{2}{c}{Both estimated} \\
\cmidrule(lr){3-4}\cmidrule(lr){5-6}\cmidrule(l){7-8}
Function & $x$ & CP & Width & CP & Width & CP & Width \\
\midrule
\multicolumn{8}{c}{$n=500$} \\
$H_0(t)$ & --- & 0.951 & 0.250 & 0.852 & 0.260 & 0.794 & 0.266 \\
\addlinespace[2pt]
$H_0(t\mid x)$ & $\{1,2,3,4\}$ & 0.951 & 0.257 & 0.840 & 0.273 & 0.824 & 0.274 \\
 & $\{1,2,4\}$ & 0.951 & 0.283 & 0.796 & 0.295 & 0.799 & 0.291 \\
 & $\{1,2,3,4,5\}$ & 0.951 & 0.315 & 0.834 & 0.315 & 0.828 & 0.311 \\
\addlinespace[2pt]
$S_0(t\mid x)$ & $\{1,2,3,4\}$ & 0.951 & 0.178 & 0.840 & 0.185 & 0.824 & 0.185 \\
 & $\{1,2,4\}$ & 0.951 & 0.189 & 0.796 & 0.194 & 0.799 & 0.192 \\
 & $\{1,2,3,4,5\}$ & 0.951 & 0.202 & 0.834 & 0.202 & 0.828 & 0.201 \\
\midrule
\multicolumn{8}{c}{$n=2{,}000$} \\
$H_0(t)$ & --- & 0.950 & 0.129 & 0.843 & 0.131 & 0.696 & 0.134 \\
\addlinespace[2pt]
$H_0(t\mid x)$ & $\{1,2,3,4\}$ & 0.950 & 0.133 & 0.827 & 0.136 & 0.738 & 0.138 \\
 & $\{1,2,4\}$ & 0.950 & 0.146 & 0.808 & 0.149 & 0.763 & 0.149 \\
 & $\{1,2,3,4,5\}$ & 0.950 & 0.163 & 0.803 & 0.163 & 0.805 & 0.163 \\
\addlinespace[2pt]
$S_0(t\mid x)$ & $\{1,2,3,4\}$ & 0.950 & 0.094 & 0.827 & 0.095 & 0.738 & 0.096 \\
 & $\{1,2,4\}$ & 0.950 & 0.100 & 0.808 & 0.101 & 0.763 & 0.101 \\
 & $\{1,2,3,4,5\}$ & 0.950 & 0.107 & 0.803 & 0.107 & 0.805 & 0.107 \\
\midrule
\multicolumn{8}{c}{$n=5{,}000$} \\
$H_0(t)$ & --- & 0.941 & 0.083 & 0.913 & 0.083 & 0.774 & 0.084 \\
\addlinespace[2pt]
$H_0(t\mid x)$ & $\{1,2,3,4\}$ & 0.941 & 0.086 & 0.916 & 0.086 & 0.791 & 0.087 \\
 & $\{1,2,4\}$ & 0.941 & 0.094 & 0.910 & 0.094 & 0.859 & 0.095 \\
 & $\{1,2,3,4,5\}$ & 0.941 & 0.105 & 0.891 & 0.105 & 0.880 & 0.105 \\
\addlinespace[2pt]
$S_0(t\mid x)$ & $\{1,2,3,4\}$ & 0.941 & 0.061 & 0.916 & 0.061 & 0.791 & 0.061 \\
 & $\{1,2,4\}$ & 0.941 & 0.065 & 0.910 & 0.065 & 0.859 & 0.065 \\
 & $\{1,2,3,4,5\}$ & 0.941 & 0.069 & 0.891 & 0.069 & 0.880 & 0.069 \\
\bottomrule
\end{tabular}
\begin{tabnote}
\raggedright
CP denotes the coverage probability, and Width is the mean time-averaged width of a simultaneous confidence band across replicates, where the time-averaged width of a confidence band $[L(t),U(t)]$ is defined as $\tau^{-1}\int_{0}^{\tau}\{U(t)-L(t)\}dt$. All bands have nominal coverage 95\%.
\end{tabnote}
\end{minipage}
\par
\newpage
\noindent
\begin{minipage}[t]{0.485\linewidth}
\centering
\fontsize{9}{10.5}\selectfont
\setlength{\tabcolsep}{1.3pt}
\renewcommand{\arraystretch}{1.00}
\captionof{table}{Simultaneous confidence bands in Scenario 3 with 80\% censoring and $n\in\{500,2{,}000,5{,}000\}$.}
\label{tab:s3-bands-c80-small}
\par\vspace{12pt}
\begin{tabular}{@{}cccccccc@{}}
\toprule
 &  & \multicolumn{2}{c}{$\mu_0,\beta_0$ known} & \multicolumn{2}{c}{$\mu_0$ known} & \multicolumn{2}{c}{Both estimated} \\
\cmidrule(lr){3-4}\cmidrule(lr){5-6}\cmidrule(l){7-8}
Function & $x$ & CP & Width & CP & Width & CP & Width \\
\midrule
\multicolumn{8}{c}{$n=500$} \\
$H_0(t)$ & --- & 0.945 & 0.105 & 0.907 & 0.111 & 0.882 & 0.113 \\
\addlinespace[2pt]
$H_0(t\mid x)$ & $\{1,2,3,4\}$ & 0.945 & 0.109 & 0.887 & 0.117 & 0.890 & 0.117 \\
 & $\{1,2,4\}$ & 0.945 & 0.119 & 0.859 & 0.126 & 0.861 & 0.124 \\
 & $\{1,2,3,4,5\}$ & 0.945 & 0.133 & 0.900 & 0.132 & 0.888 & 0.130 \\
\addlinespace[2pt]
$S_0(t\mid x)$ & $\{1,2,3,4\}$ & 0.945 & 0.096 & 0.887 & 0.103 & 0.890 & 0.103 \\
 & $\{1,2,4\}$ & 0.945 & 0.104 & 0.859 & 0.110 & 0.861 & 0.108 \\
 & $\{1,2,3,4,5\}$ & 0.945 & 0.115 & 0.900 & 0.114 & 0.888 & 0.113 \\
\midrule
\multicolumn{8}{c}{$n=2{,}000$} \\
$H_0(t)$ & --- & 0.952 & 0.055 & 0.827 & 0.057 & 0.761 & 0.058 \\
\addlinespace[2pt]
$H_0(t\mid x)$ & $\{1,2,3,4\}$ & 0.952 & 0.057 & 0.805 & 0.060 & 0.785 & 0.060 \\
 & $\{1,2,4\}$ & 0.952 & 0.063 & 0.775 & 0.065 & 0.761 & 0.064 \\
 & $\{1,2,3,4,5\}$ & 0.952 & 0.070 & 0.827 & 0.070 & 0.820 & 0.069 \\
\addlinespace[2pt]
$S_0(t\mid x)$ & $\{1,2,3,4\}$ & 0.952 & 0.051 & 0.805 & 0.053 & 0.785 & 0.053 \\
 & $\{1,2,4\}$ & 0.952 & 0.055 & 0.775 & 0.057 & 0.761 & 0.056 \\
 & $\{1,2,3,4,5\}$ & 0.952 & 0.061 & 0.827 & 0.061 & 0.820 & 0.060 \\
\midrule
\multicolumn{8}{c}{$n=5{,}000$} \\
$H_0(t)$ & --- & 0.935 & 0.036 & 0.830 & 0.036 & 0.730 & 0.037 \\
\addlinespace[2pt]
$H_0(t\mid x)$ & $\{1,2,3,4\}$ & 0.935 & 0.037 & 0.818 & 0.038 & 0.757 & 0.038 \\
 & $\{1,2,4\}$ & 0.935 & 0.040 & 0.795 & 0.041 & 0.760 & 0.041 \\
 & $\{1,2,3,4,5\}$ & 0.935 & 0.045 & 0.796 & 0.045 & 0.787 & 0.045 \\
\addlinespace[2pt]
$S_0(t\mid x)$ & $\{1,2,3,4\}$ & 0.935 & 0.033 & 0.818 & 0.034 & 0.757 & 0.034 \\
 & $\{1,2,4\}$ & 0.935 & 0.036 & 0.795 & 0.036 & 0.760 & 0.036 \\
 & $\{1,2,3,4,5\}$ & 0.935 & 0.039 & 0.796 & 0.039 & 0.787 & 0.039 \\
\bottomrule
\end{tabular}
\begin{tabnote}
\raggedright
CP denotes the coverage probability, and Width is the mean time-averaged width of a simultaneous confidence band across replicates, where the time-averaged width of a confidence band $[L(t),U(t)]$ is defined as $\tau^{-1}\int_{0}^{\tau}\{U(t)-L(t)\}dt$. All bands have nominal coverage 95\%.
\end{tabnote}
\end{minipage}
\hfill
\begin{minipage}[t]{0.485\linewidth}
\centering
\fontsize{9}{10.5}\selectfont
\setlength{\tabcolsep}{1.3pt}
\renewcommand{\arraystretch}{1.00}
\captionof{table}{Simultaneous confidence bands in Scenario 3 with 80\% censoring and $n\in\{10{,}000,20{,}000,50{,}000\}$.}
\label{tab:s3-bands-c80-large}
\begin{tabular}{@{}cccccccc@{}}
\toprule
 &  & \multicolumn{2}{c}{$\mu_0,\beta_0$ known} & \multicolumn{2}{c}{$\mu_0$ known} & \multicolumn{2}{c}{Both estimated} \\
\cmidrule(lr){3-4}\cmidrule(lr){5-6}\cmidrule(l){7-8}
Function & $x$ & CP & Width & CP & Width & CP & Width \\
\midrule
\multicolumn{8}{c}{$n=10{,}000$} \\
$H_0(t)$ & --- & 0.955 & 0.025 & 0.906 & 0.026 & 0.826 & 0.026 \\
\addlinespace[2pt]
$H_0(t\mid x)$ & $\{1,2,3,4\}$ & 0.955 & 0.026 & 0.905 & 0.026 & 0.835 & 0.027 \\
 & $\{1,2,4\}$ & 0.955 & 0.029 & 0.895 & 0.029 & 0.853 & 0.029 \\
 & $\{1,2,3,4,5\}$ & 0.955 & 0.032 & 0.885 & 0.032 & 0.877 & 0.032 \\
\addlinespace[2pt]
$S_0(t\mid x)$ & $\{1,2,3,4\}$ & 0.955 & 0.024 & 0.905 & 0.024 & 0.835 & 0.024 \\
 & $\{1,2,4\}$ & 0.955 & 0.026 & 0.895 & 0.026 & 0.853 & 0.026 \\
 & $\{1,2,3,4,5\}$ & 0.955 & 0.028 & 0.885 & 0.028 & 0.877 & 0.028 \\
\midrule
\multicolumn{8}{c}{$n=20{,}000$} \\
$H_0(t)$ & --- & 0.950 & 0.018 & 0.940 & 0.018 & 0.910 & 0.018 \\
\addlinespace[2pt]
$H_0(t\mid x)$ & $\{1,2,3,4\}$ & 0.950 & 0.019 & 0.941 & 0.019 & 0.909 & 0.019 \\
 & $\{1,2,4\}$ & 0.950 & 0.021 & 0.939 & 0.021 & 0.920 & 0.021 \\
 & $\{1,2,3,4,5\}$ & 0.950 & 0.023 & 0.931 & 0.023 & 0.925 & 0.023 \\
\addlinespace[2pt]
$S_0(t\mid x)$ & $\{1,2,3,4\}$ & 0.950 & 0.017 & 0.941 & 0.017 & 0.909 & 0.017 \\
 & $\{1,2,4\}$ & 0.950 & 0.018 & 0.939 & 0.018 & 0.920 & 0.018 \\
 & $\{1,2,3,4,5\}$ & 0.950 & 0.020 & 0.931 & 0.020 & 0.925 & 0.020 \\
\midrule
\multicolumn{8}{c}{$n=50{,}000$} \\
$H_0(t)$ & --- & 0.955 & 0.012 & 0.955 & 0.012 & 0.953 & 0.012 \\
\addlinespace[2pt]
$H_0(t\mid x)$ & $\{1,2,3,4\}$ & 0.955 & 0.012 & 0.955 & 0.012 & 0.953 & 0.012 \\
 & $\{1,2,4\}$ & 0.955 & 0.013 & 0.955 & 0.013 & 0.954 & 0.013 \\
 & $\{1,2,3,4,5\}$ & 0.955 & 0.015 & 0.955 & 0.015 & 0.955 & 0.015 \\
\addlinespace[2pt]
$S_0(t\mid x)$ & $\{1,2,3,4\}$ & 0.955 & 0.011 & 0.955 & 0.011 & 0.953 & 0.011 \\
 & $\{1,2,4\}$ & 0.955 & 0.012 & 0.955 & 0.012 & 0.954 & 0.012 \\
 & $\{1,2,3,4,5\}$ & 0.955 & 0.013 & 0.955 & 0.013 & 0.955 & 0.013 \\
\bottomrule
\end{tabular}
\begin{tabnote}
\raggedright
CP denotes the coverage probability, and Width is the mean time-averaged width of a simultaneous confidence band across replicates, where the time-averaged width of a confidence band $[L(t),U(t)]$ is defined as $\tau^{-1}\int_{0}^{\tau}\{U(t)-L(t)\}dt$. All bands have nominal coverage 95\%.
\end{tabnote}
\end{minipage}
\par

%% file: appendix-scenario4.tex
\clearpage
\section{Simulation Results for Scenario 4}
\label{app:simulation-s4}

Results for Scenario 4 are summarized in
Tables~\ref{tab:s4-parameters-c20}--\ref{tab:s4-bands-c80-large}
and Figs.~\ref{fig:s4-prediction-c20}--\ref{fig:s4-prediction-c80}.
Each configuration uses 2,000 replicates, as described in
Section~\ref{subsec:simulation-design}.
Scenario 4 provides a further setting for examining the effects
of sample size and censoring proportion on parameter estimation
and statistical inference.

Tables~\ref{tab:s4-parameters-c20}--\ref{tab:s4-parameters-c80}
show that the estimated anchor point $\widehat\mu_n$ equals its
true value $\mu_0=\{1,2,3\}$ in every replicate.
Consequently, $\widehat\beta_n(\widehat\mu_n)$ and
$\widehat\beta_n(\mu_0)$ coincide.
The proportions of replicates in which both estimators equal
$\beta_0=\{5,6\}$ range from 0.060 to 0.963,
with mean Jaccard distances from $\beta_0$ ranging from
0.016 to 0.666 across configurations.
Larger sample sizes and lower censoring rates improve
parameter estimation.
At $n=5{,}000$, the proportions of replicates in which
$\widehat\beta_n(\widehat\mu_n)=\beta_0$ are 0.963, 0.888
and 0.602 under 20\%, 50\% and 80\% censoring, respectively.

\input{s4-parameters}

Tables~\ref{tab:s4-inference-c20-n500}--\ref{tab:s4-inference-c80-n5000}
show the results for all three functions $H_0(t)$,
$H_0(t\mid x)$ and $S_0(t\mid x)$ across the evaluated times
and covariate values.
When both $\mu_0$ and $\beta_0$ are known, the mean estimates
are close to the true values, the mean estimated standard
errors closely match the empirical standard deviations,
and coverage probabilities range from 0.935 to 0.962.
When $\beta_0$ is estimated, the empirical standard deviations
increase and generally exceed the mean estimated standard
errors; coverage probabilities range from 0.726 to 0.956.
At $n=5{,}000$, coverage probabilities with both parameters
estimated range from 0.929 to 0.956 under 20\% censoring,
from 0.907 to 0.931 under 50\% censoring, and from 0.812
to 0.934 under 80\% censoring.
Intervals for $H_0(t)$ and $H_0(t\mid x)$ become wider at
later times, whereas the lengths of confidence intervals
for $S_0(t\mid x)$ vary with both time and the covariate value.
The results are identical under known and estimated anchor
points, indicating no additional effect of anchor estimation
on constructing confidence intervals for the three functions
in this scenario.

\begin{widepages}
\input{s4-inference}

Tables~\ref{tab:s4-bands-c20}--\ref{tab:s4-bands-c80-large}
show that, when both $\mu_0$ and $\beta_0$ are known,
the simultaneous confidence bands have coverage probabilities
of 0.946--0.960 across configurations, close to the nominal
level of 0.95.
When $\beta_0$ is estimated by
$\widehat\beta_n(\widehat\mu_n)$ or $\widehat\beta_n(\mu_0)$,
coverage probabilities range from 0.719 to 0.955.
At $n=5{,}000$, these coverage probabilities range from
0.944 to 0.955 under 20\% censoring, from 0.906 to 0.918
under 50\% censoring, and from 0.816 to 0.878 under
80\% censoring.
Simultaneous confidence bands of $H_0(t\mid x)$ and
$S_0(t\mid x)$ have identical coverage probabilities at each
covariate value, although their widths differ.
The results coincide under known and estimated anchor points.

\newpage
\input{s4-bands}
\end{widepages}

Figures~\ref{fig:s4-prediction-c20}--\ref{fig:s4-prediction-c80}
compare survival prediction accuracy for different methods.
Across all configurations, the estimator based on our proposed
MCox model \eqref{eq:metric-cox} has smaller mean ISE than
the Kaplan--Meier, KNN and Gaussian-kernel estimators.
With $n=5{,}000$ and 20\% censoring, the mean ISE values,
multiplied by $10^3$, are 0.0473 for the proposed estimator,
1.8061 for the Kaplan--Meier estimator, 0.9774 for the KNN
estimator, and 0.7072 for the Gaussian-kernel estimator.
The proposed estimator reduces mean ISE by 95.16\% relative
to the KNN estimator and 93.31\% relative to Gaussian-kernel
estimation in this configuration.
As shown in Table~\ref{tab:s4-parameters-c20},
$\widehat\mu_n=\mu_0$ and
$\widehat\beta_n(\widehat\mu_n)=\beta_0$
hold in 96.3\% of replicates in this configuration.
In these replicates, the proposed estimator uses the correct
$q_{\mu_0}(x,\beta_0)$ at every covariate value, leaving only
the cumulative baseline hazard function to be estimated
from the entire sample.
This may help explain why the proposed estimator has a smaller
mean ISE than the KNN and Gaussian-kernel estimators.

\par\addvspace{5pt}
\noindent\begin{minipage}[t]{\linewidth}
\centering
\setlength{\figwidth}{0.97\textwidth}
\includegraphics[width=0.97\textwidth]{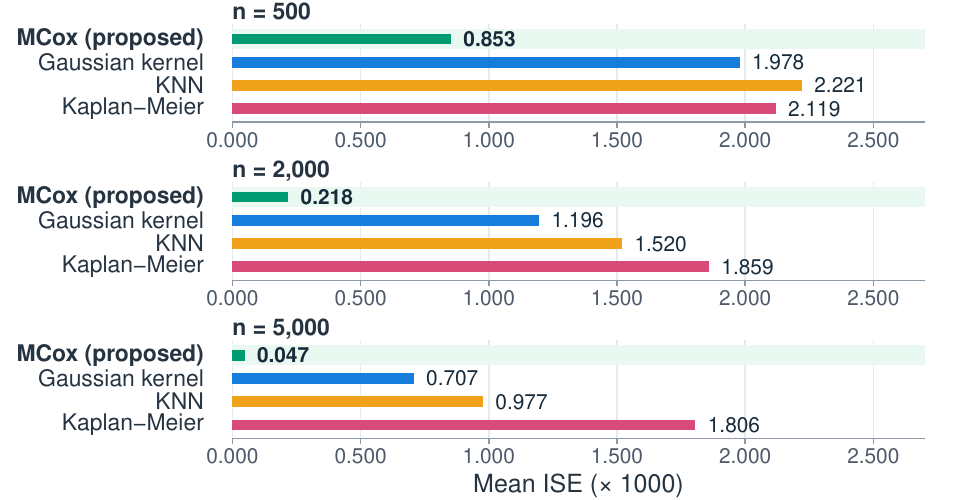}
\captionof{figure}[Mean integrated squared error in Scenario 4 with 20\% censoring]{Mean ISE multiplied by $10^3$ in Scenario 4
with 20\% censoring for different methods, where ISE is defined
in \eqref{eq:simulation-ise}. The proposed method based on the
MCox model \eqref{eq:metric-cox} estimates both the anchor point
$\mu_0$ and the regression parameter $\beta_0$.}
\label{fig:s4-prediction-c20}
\end{minipage}
\par

\newpage
\noindent\begin{minipage}[t]{\linewidth}
\centering
\setlength{\figwidth}{0.97\textwidth}
\includegraphics[width=0.97\textwidth]{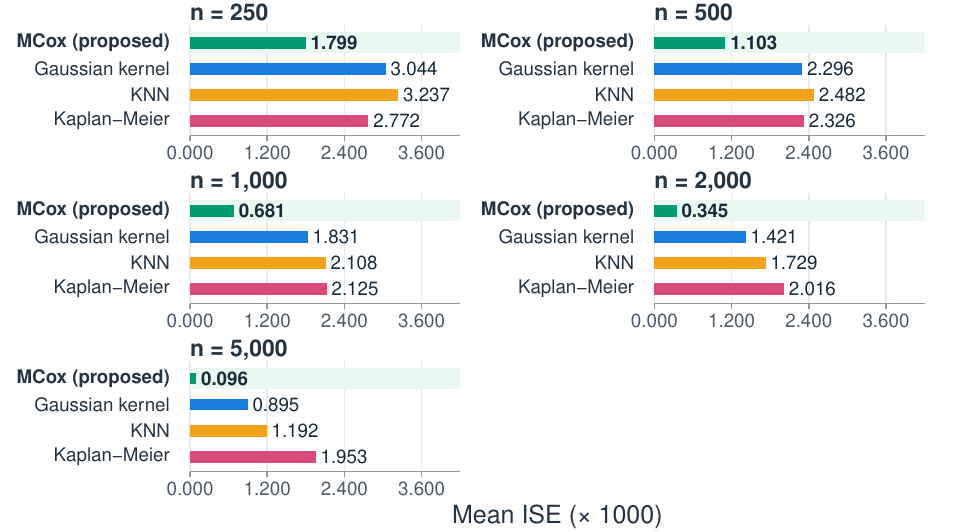}
\captionof{figure}[Mean integrated squared error in Scenario 4 with 50\% censoring]{Mean ISE multiplied by $10^3$ in Scenario 4
with 50\% censoring for different methods, where ISE is defined
in \eqref{eq:simulation-ise}. The proposed method based on the
MCox model \eqref{eq:metric-cox} estimates both the anchor point
$\mu_0$ and the regression parameter $\beta_0$.}
\label{fig:s4-prediction-c50}
\par\vspace{6pt}
\setlength{\figwidth}{0.97\textwidth}
\includegraphics[width=0.97\textwidth]{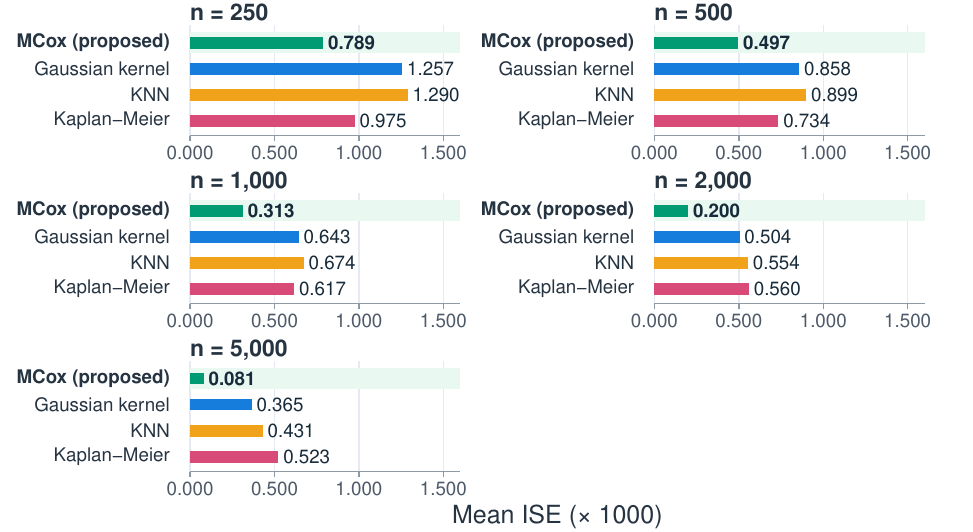}
\captionof{figure}[Mean integrated squared error in Scenario 4 with 80\% censoring]{Mean ISE multiplied by $10^3$ in Scenario 4
with 80\% censoring for different methods, where ISE is defined
in \eqref{eq:simulation-ise}. The proposed method based on the
MCox model \eqref{eq:metric-cox} estimates both the anchor point
$\mu_0$ and the regression parameter $\beta_0$.}
\label{fig:s4-prediction-c80}
\end{minipage}
\par

%% file: s4-parameters.tex
\noindent
\begin{minipage}[t]{0.485\textwidth}
\centering
\fontsize{9}{10.5}\selectfont
\setlength{\tabcolsep}{4pt}
\renewcommand{\arraystretch}{1.18}
\captionof{table}{Parameter estimation in Scenario 4 with 20\% censoring.}
\label{tab:s4-parameters-c20}
\begin{tabular}{@{}cccc@{}}
\toprule
Estimator & True value & \shortstack{Recovery\\frequency} & \shortstack{Mean\\distance} \\
\midrule
\multicolumn{4}{c}{$n=500$} \\
$\widehat\mu_n$ & $\{1,2,3\}$ & 1.000 & 0.000 \\
$\widehat\beta_n(\mu_0)$ & $\{5,6\}$ & 0.265 & 0.387 \\
$\widehat\beta_n(\widehat\mu_n)$ & $\{5,6\}$ & 0.265 & 0.387 \\
\midrule
\multicolumn{4}{c}{$n=2{,}000$} \\
$\widehat\mu_n$ & $\{1,2,3\}$ & 1.000 & 0.000 \\
$\widehat\beta_n(\mu_0)$ & $\{5,6\}$ & 0.725 & 0.124 \\
$\widehat\beta_n(\widehat\mu_n)$ & $\{5,6\}$ & 0.725 & 0.124 \\
\midrule
\multicolumn{4}{c}{$n=5{,}000$} \\
$\widehat\mu_n$ & $\{1,2,3\}$ & 1.000 & 0.000 \\
$\widehat\beta_n(\mu_0)$ & $\{5,6\}$ & 0.963 & 0.016 \\
$\widehat\beta_n(\widehat\mu_n)$ & $\{5,6\}$ & 0.963 & 0.016 \\
\bottomrule
\end{tabular}
\begin{tabnote}
\raggedright
Recovery Frequency denotes the proportions of replicates in which the estimator equals its true value. Mean distances are means of $d_J$ between the estimator and its true value.
\end{tabnote}
\end{minipage}\hfill
\begin{minipage}[t]{0.485\textwidth}
\centering
\fontsize{9}{10.5}\selectfont
\setlength{\tabcolsep}{4pt}
\renewcommand{\arraystretch}{1.18}
\captionof{table}{Parameter estimation in Scenario 4 with 50\% censoring.}
\label{tab:s4-parameters-c50}
\begin{tabular}{@{}cccc@{}}
\toprule
Estimator & True value & \shortstack{Recovery\\frequency} & \shortstack{Mean\\distance} \\
\midrule
\multicolumn{4}{c}{$n=250$} \\
$\widehat\mu_n$ & $\{1,2,3\}$ & 1.000 & 0.000 \\
$\widehat\beta_n(\mu_0)$ & $\{5,6\}$ & 0.096 & 0.576 \\
$\widehat\beta_n(\widehat\mu_n)$ & $\{5,6\}$ & 0.096 & 0.576 \\
\midrule
\multicolumn{4}{c}{$n=500$} \\
$\widehat\mu_n$ & $\{1,2,3\}$ & 1.000 & 0.000 \\
$\widehat\beta_n(\mu_0)$ & $\{5,6\}$ & 0.184 & 0.464 \\
$\widehat\beta_n(\widehat\mu_n)$ & $\{5,6\}$ & 0.184 & 0.464 \\
\midrule
\multicolumn{4}{c}{$n=1{,}000$} \\
$\widehat\mu_n$ & $\{1,2,3\}$ & 1.000 & 0.000 \\
$\widehat\beta_n(\mu_0)$ & $\{5,6\}$ & 0.328 & 0.349 \\
$\widehat\beta_n(\widehat\mu_n)$ & $\{5,6\}$ & 0.328 & 0.349 \\
\midrule
\multicolumn{4}{c}{$n=2{,}000$} \\
$\widehat\mu_n$ & $\{1,2,3\}$ & 1.000 & 0.000 \\
$\widehat\beta_n(\mu_0)$ & $\{5,6\}$ & 0.574 & 0.199 \\
$\widehat\beta_n(\widehat\mu_n)$ & $\{5,6\}$ & 0.574 & 0.199 \\
\midrule
\multicolumn{4}{c}{$n=5{,}000$} \\
$\widehat\mu_n$ & $\{1,2,3\}$ & 1.000 & 0.000 \\
$\widehat\beta_n(\mu_0)$ & $\{5,6\}$ & 0.888 & 0.049 \\
$\widehat\beta_n(\widehat\mu_n)$ & $\{5,6\}$ & 0.888 & 0.049 \\
\bottomrule
\end{tabular}
\begin{tabnote}
\raggedright
Recovery Frequency denotes the proportions of replicates in which the estimator equals its true value. Mean distances are means of $d_J$ between the estimator and its true value.
\end{tabnote}
\end{minipage}
\par\addvspace{9pt}
\noindent\begin{minipage}[t]{\linewidth}
\centering
\fontsize{9}{10.5}\selectfont
\setlength{\tabcolsep}{6pt}
\renewcommand{\arraystretch}{1.18}
\captionof{table}{Parameter estimation in Scenario 4 with 80\% censoring.}
\label{tab:s4-parameters-c80}
\begin{tabular}{@{}cccc@{}}
\toprule
Estimator & True value & Recovery frequency & Mean distance \\
\midrule
\multicolumn{4}{c}{$n=250$} \\
$\widehat\mu_n$ & $\{1,2,3\}$ & 1.000 & 0.000 \\
$\widehat\beta_n(\mu_0)$ & $\{5,6\}$ & 0.060 & 0.666 \\
$\widehat\beta_n(\widehat\mu_n)$ & $\{5,6\}$ & 0.060 & 0.666 \\
\midrule
\multicolumn{4}{c}{$n=500$} \\
$\widehat\mu_n$ & $\{1,2,3\}$ & 1.000 & 0.000 \\
$\widehat\beta_n(\mu_0)$ & $\{5,6\}$ & 0.087 & 0.600 \\
$\widehat\beta_n(\widehat\mu_n)$ & $\{5,6\}$ & 0.087 & 0.600 \\
\midrule
\multicolumn{4}{c}{$n=1{,}000$} \\
$\widehat\mu_n$ & $\{1,2,3\}$ & 1.000 & 0.000 \\
$\widehat\beta_n(\mu_0)$ & $\{5,6\}$ & 0.171 & 0.489 \\
$\widehat\beta_n(\widehat\mu_n)$ & $\{5,6\}$ & 0.171 & 0.489 \\
\midrule
\multicolumn{4}{c}{$n=2{,}000$} \\
$\widehat\mu_n$ & $\{1,2,3\}$ & 1.000 & 0.000 \\
$\widehat\beta_n(\mu_0)$ & $\{5,6\}$ & 0.271 & 0.383 \\
$\widehat\beta_n(\widehat\mu_n)$ & $\{5,6\}$ & 0.271 & 0.383 \\
\midrule
\multicolumn{4}{c}{$n=5{,}000$} \\
$\widehat\mu_n$ & $\{1,2,3\}$ & 1.000 & 0.000 \\
$\widehat\beta_n(\mu_0)$ & $\{5,6\}$ & 0.602 & 0.184 \\
$\widehat\beta_n(\widehat\mu_n)$ & $\{5,6\}$ & 0.602 & 0.184 \\
\bottomrule
\end{tabular}
\begin{tabnote}
\raggedright
Recovery Frequency denotes the proportions of replicates in which the estimator equals its true value. Mean distances are means of $d_J$ between the estimator and its true value.
\end{tabnote}
\end{minipage}
\par\addvspace{6pt}

%% file: s4-inference.tex
\noindent\begin{minipage}[t]{\linewidth}
\centering
\fontsize{9.6}{10.9}\selectfont
\setlength{\tabcolsep}{1.3pt}
\renewcommand{\arraystretch}{1.10}
\captionof{table}{Confidence intervals in Scenario 4 with $n=500$ and 20\% censoring.}
\label{tab:s4-inference-c20-n500}
\begin{tabular}{@{}*{19}{c}@{}}
\toprule
 & & & & \multicolumn{5}{c}{$\mu_0,\beta_0$ known} & \multicolumn{5}{c}{$\mu_0$ known} & \multicolumn{5}{c}{Both estimated} \\
\cmidrule(lr){5-9}\cmidrule(lr){10-14}\cmidrule(l){15-19}
Function & $x$ & $t$ & True & Estimate & SD & SE & CP & Length & Estimate & SD & SE & CP & Length & Estimate & SD & SE & CP & Length \\
\midrule
$H_0(t)$ & --- & 0.333 & 0.543 & 0.545 & 0.039 & 0.038 & 0.935 & 0.149 & 0.565 & 0.049 & 0.040 & 0.867 & 0.155 & 0.565 & 0.049 & 0.040 & 0.867 & 0.155 \\
 &  & 0.667 & 1.536 & 1.534 & 0.097 & 0.097 & 0.953 & 0.382 & 1.589 & 0.126 & 0.101 & 0.872 & 0.396 & 1.589 & 0.126 & 0.101 & 0.872 & 0.396 \\
 &  & 1.000 & 2.822 & 2.814 & 0.243 & 0.239 & 0.941 & 0.938 & 2.917 & 0.288 & 0.248 & 0.928 & 0.973 & 2.917 & 0.288 & 0.248 & 0.928 & 0.973 \\
\midrule
$H_0(t\mid x)$ & $\{1,2,3,4\}$ & 0.333 & 0.560 & 0.562 & 0.040 & 0.039 & 0.935 & 0.154 & 0.595 & 0.058 & 0.042 & 0.805 & 0.163 & 0.595 & 0.058 & 0.042 & 0.805 & 0.163 \\
 &  & 0.667 & 1.585 & 1.582 & 0.101 & 0.101 & 0.953 & 0.394 & 1.673 & 0.149 & 0.106 & 0.811 & 0.417 & 1.673 & 0.149 & 0.106 & 0.811 & 0.417 \\
 &  & 1.000 & 2.912 & 2.903 & 0.251 & 0.247 & 0.941 & 0.968 & 3.071 & 0.332 & 0.261 & 0.883 & 1.024 & 3.071 & 0.332 & 0.261 & 0.883 & 1.024 \\
\addlinespace[3pt]
 & $\{1,2\}$ & 0.333 & 0.574 & 0.576 & 0.041 & 0.040 & 0.935 & 0.158 & 0.586 & 0.053 & 0.041 & 0.872 & 0.161 & 0.586 & 0.053 & 0.041 & 0.872 & 0.161 \\
 &  & 0.667 & 1.624 & 1.621 & 0.103 & 0.103 & 0.953 & 0.404 & 1.650 & 0.141 & 0.105 & 0.854 & 0.411 & 1.650 & 0.141 & 0.105 & 0.854 & 0.411 \\
 &  & 1.000 & 2.984 & 2.975 & 0.257 & 0.253 & 0.941 & 0.992 & 3.027 & 0.312 & 0.258 & 0.906 & 1.009 & 3.027 & 0.312 & 0.258 & 0.906 & 1.009 \\
\addlinespace[3pt]
 & $\{1\}$ & 0.333 & 0.678 & 0.681 & 0.049 & 0.048 & 0.935 & 0.187 & 0.674 & 0.071 & 0.047 & 0.804 & 0.185 & 0.674 & 0.071 & 0.047 & 0.804 & 0.185 \\
 &  & 0.667 & 1.919 & 1.915 & 0.122 & 0.122 & 0.953 & 0.477 & 1.897 & 0.193 & 0.121 & 0.781 & 0.472 & 1.897 & 0.193 & 0.121 & 0.781 & 0.472 \\
 &  & 1.000 & 3.525 & 3.514 & 0.304 & 0.299 & 0.941 & 1.172 & 3.481 & 0.400 & 0.296 & 0.847 & 1.160 & 3.481 & 0.400 & 0.296 & 0.847 & 1.160 \\
\midrule
$S_0(t\mid x)$ & $\{1,2,3,4\}$ & 0.333 & 0.571 & 0.570 & 0.023 & 0.022 & 0.935 & 0.088 & 0.553 & 0.031 & 0.023 & 0.805 & 0.090 & 0.553 & 0.031 & 0.023 & 0.805 & 0.090 \\
 &  & 0.667 & 0.205 & 0.207 & 0.020 & 0.021 & 0.953 & 0.081 & 0.190 & 0.027 & 0.020 & 0.811 & 0.079 & 0.190 & 0.027 & 0.020 & 0.811 & 0.079 \\
 &  & 1.000 & 0.054 & 0.057 & 0.013 & 0.013 & 0.941 & 0.055 & 0.049 & 0.015 & 0.012 & 0.883 & 0.050 & 0.049 & 0.015 & 0.012 & 0.883 & 0.050 \\
\addlinespace[3pt]
 & $\{1,2\}$ & 0.333 & 0.563 & 0.562 & 0.023 & 0.023 & 0.935 & 0.089 & 0.557 & 0.029 & 0.023 & 0.872 & 0.089 & 0.557 & 0.029 & 0.023 & 0.872 & 0.089 \\
 &  & 0.667 & 0.197 & 0.199 & 0.020 & 0.020 & 0.953 & 0.080 & 0.194 & 0.027 & 0.020 & 0.854 & 0.079 & 0.194 & 0.027 & 0.020 & 0.854 & 0.079 \\
 &  & 1.000 & 0.051 & 0.053 & 0.013 & 0.013 & 0.941 & 0.052 & 0.051 & 0.015 & 0.012 & 0.906 & 0.051 & 0.051 & 0.015 & 0.012 & 0.906 & 0.051 \\
\addlinespace[3pt]
 & $\{1\}$ & 0.333 & 0.507 & 0.507 & 0.025 & 0.024 & 0.935 & 0.095 & 0.511 & 0.036 & 0.024 & 0.804 & 0.094 & 0.511 & 0.036 & 0.024 & 0.804 & 0.094 \\
 &  & 0.667 & 0.147 & 0.148 & 0.018 & 0.018 & 0.953 & 0.071 & 0.153 & 0.029 & 0.018 & 0.781 & 0.071 & 0.153 & 0.029 & 0.018 & 0.781 & 0.071 \\
 &  & 1.000 & 0.029 & 0.031 & 0.009 & 0.009 & 0.941 & 0.037 & 0.033 & 0.013 & 0.009 & 0.847 & 0.038 & 0.033 & 0.013 & 0.009 & 0.847 & 0.038 \\
\bottomrule
\end{tabular}
\begin{tabnote}
\raggedright
CP denotes coverage probability, Estimate denotes the mean estimate, SD denotes the empirical standard deviation, SE denotes the mean estimated standard error, and Length is the mean interval length, across replicates. The nominal level for all confidence intervals is 0.95.
\end{tabnote}
\end{minipage}
\par
\newpage
\noindent\begin{minipage}[t]{\linewidth}
\centering
\fontsize{9.6}{10.9}\selectfont
\setlength{\tabcolsep}{1.3pt}
\renewcommand{\arraystretch}{1.10}
\captionof{table}{Confidence intervals in Scenario 4 with $n=2{,}000$ and 20\% censoring.}
\label{tab:s4-inference-c20-n2000}
\begin{tabular}{@{}*{19}{c}@{}}
\toprule
 & & & & \multicolumn{5}{c}{$\mu_0,\beta_0$ known} & \multicolumn{5}{c}{$\mu_0$ known} & \multicolumn{5}{c}{Both estimated} \\
\cmidrule(lr){5-9}\cmidrule(lr){10-14}\cmidrule(l){15-19}
Function & $x$ & $t$ & True & Estimate & SD & SE & CP & Length & Estimate & SD & SE & CP & Length & Estimate & SD & SE & CP & Length \\
\midrule
$H_0(t)$ & --- & 0.333 & 0.543 & 0.542 & 0.019 & 0.019 & 0.947 & 0.075 & 0.547 & 0.024 & 0.019 & 0.903 & 0.075 & 0.547 & 0.024 & 0.019 & 0.903 & 0.075 \\
 &  & 0.667 & 1.536 & 1.536 & 0.049 & 0.049 & 0.948 & 0.191 & 1.548 & 0.061 & 0.049 & 0.900 & 0.193 & 1.548 & 0.061 & 0.049 & 0.900 & 0.193 \\
 &  & 1.000 & 2.822 & 2.822 & 0.121 & 0.119 & 0.951 & 0.468 & 2.843 & 0.136 & 0.120 & 0.927 & 0.471 & 2.843 & 0.136 & 0.120 & 0.927 & 0.471 \\
\midrule
$H_0(t\mid x)$ & $\{1,2,3,4\}$ & 0.333 & 0.560 & 0.560 & 0.020 & 0.020 & 0.947 & 0.077 & 0.569 & 0.031 & 0.020 & 0.856 & 0.078 & 0.569 & 0.031 & 0.020 & 0.856 & 0.078 \\
 &  & 0.667 & 1.585 & 1.585 & 0.051 & 0.050 & 0.948 & 0.197 & 1.612 & 0.085 & 0.051 & 0.855 & 0.201 & 1.612 & 0.085 & 0.051 & 0.855 & 0.201 \\
 &  & 1.000 & 2.912 & 2.912 & 0.125 & 0.123 & 0.951 & 0.483 & 2.961 & 0.179 & 0.125 & 0.873 & 0.491 & 2.961 & 0.179 & 0.125 & 0.873 & 0.491 \\
\addlinespace[3pt]
 & $\{1,2\}$ & 0.333 & 0.574 & 0.573 & 0.020 & 0.020 & 0.947 & 0.079 & 0.576 & 0.026 & 0.020 & 0.885 & 0.079 & 0.576 & 0.026 & 0.020 & 0.885 & 0.079 \\
 &  & 0.667 & 1.624 & 1.624 & 0.052 & 0.052 & 0.948 & 0.202 & 1.630 & 0.070 & 0.052 & 0.881 & 0.203 & 1.630 & 0.070 & 0.052 & 0.881 & 0.203 \\
 &  & 1.000 & 2.984 & 2.983 & 0.128 & 0.126 & 0.951 & 0.495 & 2.993 & 0.154 & 0.127 & 0.904 & 0.496 & 2.993 & 0.154 & 0.127 & 0.904 & 0.496 \\
\addlinespace[3pt]
 & $\{1\}$ & 0.333 & 0.678 & 0.677 & 0.024 & 0.024 & 0.947 & 0.093 & 0.677 & 0.034 & 0.024 & 0.865 & 0.093 & 0.677 & 0.034 & 0.024 & 0.865 & 0.093 \\
 &  & 0.667 & 1.919 & 1.919 & 0.061 & 0.061 & 0.948 & 0.239 & 1.917 & 0.092 & 0.061 & 0.863 & 0.238 & 1.917 & 0.092 & 0.061 & 0.863 & 0.238 \\
 &  & 1.000 & 3.525 & 3.524 & 0.151 & 0.149 & 0.951 & 0.584 & 3.521 & 0.198 & 0.149 & 0.884 & 0.584 & 3.521 & 0.198 & 0.149 & 0.884 & 0.584 \\
\midrule
$S_0(t\mid x)$ & $\{1,2,3,4\}$ & 0.333 & 0.571 & 0.572 & 0.011 & 0.011 & 0.947 & 0.044 & 0.566 & 0.017 & 0.011 & 0.856 & 0.044 & 0.566 & 0.017 & 0.011 & 0.856 & 0.044 \\
 &  & 0.667 & 0.205 & 0.205 & 0.010 & 0.010 & 0.948 & 0.040 & 0.200 & 0.016 & 0.010 & 0.855 & 0.040 & 0.200 & 0.016 & 0.010 & 0.855 & 0.040 \\
 &  & 1.000 & 0.054 & 0.055 & 0.007 & 0.007 & 0.951 & 0.026 & 0.053 & 0.009 & 0.006 & 0.873 & 0.026 & 0.053 & 0.009 & 0.006 & 0.873 & 0.026 \\
\addlinespace[3pt]
 & $\{1,2\}$ & 0.333 & 0.563 & 0.564 & 0.011 & 0.011 & 0.947 & 0.044 & 0.563 & 0.015 & 0.011 & 0.885 & 0.044 & 0.563 & 0.015 & 0.011 & 0.885 & 0.044 \\
 &  & 0.667 & 0.197 & 0.197 & 0.010 & 0.010 & 0.948 & 0.040 & 0.196 & 0.014 & 0.010 & 0.881 & 0.040 & 0.196 & 0.014 & 0.010 & 0.881 & 0.040 \\
 &  & 1.000 & 0.051 & 0.051 & 0.006 & 0.006 & 0.951 & 0.025 & 0.051 & 0.008 & 0.006 & 0.904 & 0.025 & 0.051 & 0.008 & 0.006 & 0.904 & 0.025 \\
\addlinespace[3pt]
 & $\{1\}$ & 0.333 & 0.507 & 0.508 & 0.012 & 0.012 & 0.947 & 0.047 & 0.508 & 0.017 & 0.012 & 0.865 & 0.047 & 0.508 & 0.017 & 0.012 & 0.865 & 0.047 \\
 &  & 0.667 & 0.147 & 0.147 & 0.009 & 0.009 & 0.948 & 0.035 & 0.148 & 0.014 & 0.009 & 0.863 & 0.035 & 0.148 & 0.014 & 0.009 & 0.863 & 0.035 \\
 &  & 1.000 & 0.029 & 0.030 & 0.004 & 0.004 & 0.951 & 0.017 & 0.030 & 0.006 & 0.004 & 0.884 & 0.018 & 0.030 & 0.006 & 0.004 & 0.884 & 0.018 \\
\bottomrule
\end{tabular}
\begin{tabnote}
\raggedright
CP denotes coverage probability, Estimate denotes the mean estimate, SD denotes the empirical standard deviation, SE denotes the mean estimated standard error, and Length is the mean interval length, across replicates. The nominal level for all confidence intervals is 0.95.
\end{tabnote}
\end{minipage}
\par
\newpage
\noindent\begin{minipage}[t]{\linewidth}
\centering
\fontsize{9.6}{10.9}\selectfont
\setlength{\tabcolsep}{1.3pt}
\renewcommand{\arraystretch}{1.10}
\captionof{table}{Confidence intervals in Scenario 4 with $n=5{,}000$ and 20\% censoring.}
\label{tab:s4-inference-c20-n5000}
\begin{tabular}{@{}*{19}{c}@{}}
\toprule
 & & & & \multicolumn{5}{c}{$\mu_0,\beta_0$ known} & \multicolumn{5}{c}{$\mu_0$ known} & \multicolumn{5}{c}{Both estimated} \\
\cmidrule(lr){5-9}\cmidrule(lr){10-14}\cmidrule(l){15-19}
Function & $x$ & $t$ & True & Estimate & SD & SE & CP & Length & Estimate & SD & SE & CP & Length & Estimate & SD & SE & CP & Length \\
\midrule
$H_0(t)$ & --- & 0.333 & 0.543 & 0.543 & 0.012 & 0.012 & 0.955 & 0.047 & 0.543 & 0.012 & 0.012 & 0.947 & 0.047 & 0.543 & 0.012 & 0.012 & 0.947 & 0.047 \\
 &  & 0.667 & 1.536 & 1.536 & 0.031 & 0.031 & 0.945 & 0.121 & 1.537 & 0.032 & 0.031 & 0.937 & 0.121 & 1.537 & 0.032 & 0.031 & 0.937 & 0.121 \\
 &  & 1.000 & 2.822 & 2.825 & 0.074 & 0.076 & 0.957 & 0.296 & 2.826 & 0.075 & 0.076 & 0.956 & 0.296 & 2.826 & 0.075 & 0.076 & 0.956 & 0.296 \\
\midrule
$H_0(t\mid x)$ & $\{1,2,3,4\}$ & 0.333 & 0.560 & 0.560 & 0.012 & 0.012 & 0.955 & 0.049 & 0.562 & 0.015 & 0.012 & 0.939 & 0.049 & 0.562 & 0.015 & 0.012 & 0.939 & 0.049 \\
 &  & 0.667 & 1.585 & 1.585 & 0.032 & 0.032 & 0.945 & 0.125 & 1.589 & 0.041 & 0.032 & 0.929 & 0.125 & 1.589 & 0.041 & 0.032 & 0.929 & 0.125 \\
 &  & 1.000 & 2.912 & 2.915 & 0.077 & 0.078 & 0.957 & 0.306 & 2.922 & 0.090 & 0.078 & 0.945 & 0.306 & 2.922 & 0.090 & 0.078 & 0.945 & 0.306 \\
\addlinespace[3pt]
 & $\{1,2\}$ & 0.333 & 0.574 & 0.574 & 0.012 & 0.013 & 0.955 & 0.050 & 0.574 & 0.013 & 0.013 & 0.946 & 0.050 & 0.574 & 0.013 & 0.013 & 0.946 & 0.050 \\
 &  & 0.667 & 1.624 & 1.624 & 0.033 & 0.033 & 0.945 & 0.128 & 1.624 & 0.035 & 0.033 & 0.936 & 0.128 & 1.624 & 0.035 & 0.033 & 0.936 & 0.128 \\
 &  & 1.000 & 2.984 & 2.987 & 0.078 & 0.080 & 0.957 & 0.313 & 2.987 & 0.080 & 0.080 & 0.954 & 0.313 & 2.987 & 0.080 & 0.080 & 0.954 & 0.313 \\
\addlinespace[3pt]
 & $\{1\}$ & 0.333 & 0.678 & 0.678 & 0.015 & 0.015 & 0.955 & 0.059 & 0.678 & 0.016 & 0.015 & 0.946 & 0.059 & 0.678 & 0.016 & 0.015 & 0.946 & 0.059 \\
 &  & 0.667 & 1.919 & 1.918 & 0.039 & 0.039 & 0.945 & 0.151 & 1.918 & 0.043 & 0.039 & 0.936 & 0.151 & 1.918 & 0.043 & 0.039 & 0.936 & 0.151 \\
 &  & 1.000 & 3.525 & 3.529 & 0.093 & 0.094 & 0.957 & 0.370 & 3.528 & 0.098 & 0.094 & 0.953 & 0.370 & 3.528 & 0.098 & 0.094 & 0.953 & 0.370 \\
\midrule
$S_0(t\mid x)$ & $\{1,2,3,4\}$ & 0.333 & 0.571 & 0.571 & 0.007 & 0.007 & 0.955 & 0.028 & 0.570 & 0.009 & 0.007 & 0.939 & 0.028 & 0.570 & 0.009 & 0.007 & 0.939 & 0.028 \\
 &  & 0.667 & 0.205 & 0.205 & 0.007 & 0.007 & 0.945 & 0.026 & 0.204 & 0.008 & 0.007 & 0.929 & 0.026 & 0.204 & 0.008 & 0.007 & 0.929 & 0.026 \\
 &  & 1.000 & 0.054 & 0.054 & 0.004 & 0.004 & 0.957 & 0.017 & 0.054 & 0.005 & 0.004 & 0.945 & 0.017 & 0.054 & 0.005 & 0.004 & 0.945 & 0.017 \\
\addlinespace[3pt]
 & $\{1,2\}$ & 0.333 & 0.563 & 0.563 & 0.007 & 0.007 & 0.955 & 0.028 & 0.563 & 0.007 & 0.007 & 0.946 & 0.028 & 0.563 & 0.007 & 0.007 & 0.946 & 0.028 \\
 &  & 0.667 & 0.197 & 0.197 & 0.007 & 0.006 & 0.945 & 0.025 & 0.197 & 0.007 & 0.006 & 0.936 & 0.025 & 0.197 & 0.007 & 0.006 & 0.936 & 0.025 \\
 &  & 1.000 & 0.051 & 0.051 & 0.004 & 0.004 & 0.957 & 0.016 & 0.051 & 0.004 & 0.004 & 0.954 & 0.016 & 0.051 & 0.004 & 0.004 & 0.954 & 0.016 \\
\addlinespace[3pt]
 & $\{1\}$ & 0.333 & 0.507 & 0.508 & 0.007 & 0.008 & 0.955 & 0.030 & 0.508 & 0.008 & 0.008 & 0.946 & 0.030 & 0.508 & 0.008 & 0.008 & 0.946 & 0.030 \\
 &  & 0.667 & 0.147 & 0.147 & 0.006 & 0.006 & 0.945 & 0.022 & 0.147 & 0.006 & 0.006 & 0.936 & 0.022 & 0.147 & 0.006 & 0.006 & 0.936 & 0.022 \\
 &  & 1.000 & 0.029 & 0.029 & 0.003 & 0.003 & 0.957 & 0.011 & 0.029 & 0.003 & 0.003 & 0.953 & 0.011 & 0.029 & 0.003 & 0.003 & 0.953 & 0.011 \\
\bottomrule
\end{tabular}
\begin{tabnote}
\raggedright
CP denotes coverage probability, Estimate denotes the mean estimate, SD denotes the empirical standard deviation, SE denotes the mean estimated standard error, and Length is the mean interval length, across replicates. The nominal level for all confidence intervals is 0.95.
\end{tabnote}
\end{minipage}
\par
\newpage
\noindent\begin{minipage}[t]{\linewidth}
\centering
\fontsize{9.6}{10.9}\selectfont
\setlength{\tabcolsep}{1.3pt}
\renewcommand{\arraystretch}{1.10}
\captionof{table}{Confidence intervals in Scenario 4 with $n=250$ and 50\% censoring.}
\label{tab:s4-inference-c50-n250}
\begin{tabular}{@{}*{19}{c}@{}}
\toprule
 & & & & \multicolumn{5}{c}{$\mu_0,\beta_0$ known} & \multicolumn{5}{c}{$\mu_0$ known} & \multicolumn{5}{c}{Both estimated} \\
\cmidrule(lr){5-9}\cmidrule(lr){10-14}\cmidrule(l){15-19}
Function & $x$ & $t$ & True & Estimate & SD & SE & CP & Length & Estimate & SD & SE & CP & Length & Estimate & SD & SE & CP & Length \\
\midrule
$H_0(t)$ & --- & 0.333 & 0.170 & 0.171 & 0.027 & 0.027 & 0.944 & 0.104 & 0.180 & 0.030 & 0.028 & 0.932 & 0.110 & 0.180 & 0.030 & 0.028 & 0.932 & 0.110 \\
 &  & 0.667 & 0.481 & 0.482 & 0.053 & 0.052 & 0.947 & 0.205 & 0.510 & 0.062 & 0.055 & 0.909 & 0.217 & 0.510 & 0.062 & 0.055 & 0.909 & 0.217 \\
 &  & 1.000 & 0.884 & 0.885 & 0.086 & 0.087 & 0.946 & 0.340 & 0.938 & 0.105 & 0.092 & 0.903 & 0.361 & 0.938 & 0.105 & 0.092 & 0.903 & 0.361 \\
\midrule
$H_0(t\mid x)$ & $\{1,2,3,4\}$ & 0.333 & 0.175 & 0.176 & 0.028 & 0.027 & 0.944 & 0.107 & 0.191 & 0.033 & 0.030 & 0.916 & 0.117 & 0.191 & 0.033 & 0.030 & 0.916 & 0.117 \\
 &  & 0.667 & 0.496 & 0.497 & 0.055 & 0.054 & 0.947 & 0.212 & 0.541 & 0.070 & 0.059 & 0.869 & 0.230 & 0.541 & 0.070 & 0.059 & 0.869 & 0.230 \\
 &  & 1.000 & 0.912 & 0.913 & 0.089 & 0.090 & 0.946 & 0.351 & 0.994 & 0.120 & 0.098 & 0.851 & 0.383 & 0.994 & 0.120 & 0.098 & 0.851 & 0.383 \\
\addlinespace[3pt]
 & $\{1,2\}$ & 0.333 & 0.180 & 0.180 & 0.029 & 0.028 & 0.944 & 0.110 & 0.185 & 0.033 & 0.029 & 0.917 & 0.113 & 0.185 & 0.033 & 0.029 & 0.917 & 0.113 \\
 &  & 0.667 & 0.509 & 0.509 & 0.056 & 0.055 & 0.947 & 0.217 & 0.523 & 0.070 & 0.057 & 0.896 & 0.223 & 0.523 & 0.070 & 0.057 & 0.896 & 0.223 \\
 &  & 1.000 & 0.934 & 0.935 & 0.091 & 0.092 & 0.946 & 0.360 & 0.961 & 0.120 & 0.094 & 0.884 & 0.370 & 0.961 & 0.120 & 0.094 & 0.884 & 0.370 \\
\addlinespace[3pt]
 & $\{1\}$ & 0.333 & 0.212 & 0.213 & 0.034 & 0.033 & 0.944 & 0.130 & 0.210 & 0.041 & 0.033 & 0.878 & 0.128 & 0.210 & 0.041 & 0.033 & 0.878 & 0.128 \\
 &  & 0.667 & 0.601 & 0.602 & 0.066 & 0.065 & 0.947 & 0.256 & 0.594 & 0.090 & 0.065 & 0.836 & 0.253 & 0.594 & 0.090 & 0.065 & 0.836 & 0.253 \\
 &  & 1.000 & 1.104 & 1.105 & 0.108 & 0.108 & 0.946 & 0.425 & 1.093 & 0.156 & 0.107 & 0.822 & 0.421 & 1.093 & 0.156 & 0.107 & 0.822 & 0.421 \\
\midrule
$S_0(t\mid x)$ & $\{1,2,3,4\}$ & 0.333 & 0.839 & 0.839 & 0.023 & 0.023 & 0.944 & 0.090 & 0.826 & 0.027 & 0.025 & 0.916 & 0.096 & 0.826 & 0.027 & 0.025 & 0.916 & 0.096 \\
 &  & 0.667 & 0.609 & 0.609 & 0.033 & 0.033 & 0.947 & 0.129 & 0.584 & 0.041 & 0.034 & 0.869 & 0.134 & 0.584 & 0.041 & 0.034 & 0.869 & 0.134 \\
 &  & 1.000 & 0.402 & 0.403 & 0.036 & 0.036 & 0.946 & 0.141 & 0.373 & 0.044 & 0.036 & 0.851 & 0.142 & 0.373 & 0.044 & 0.036 & 0.851 & 0.142 \\
\addlinespace[3pt]
 & $\{1,2\}$ & 0.333 & 0.835 & 0.835 & 0.024 & 0.023 & 0.944 & 0.092 & 0.832 & 0.027 & 0.024 & 0.917 & 0.094 & 0.832 & 0.027 & 0.024 & 0.917 & 0.094 \\
 &  & 0.667 & 0.601 & 0.602 & 0.034 & 0.033 & 0.947 & 0.130 & 0.594 & 0.041 & 0.034 & 0.896 & 0.132 & 0.594 & 0.041 & 0.034 & 0.896 & 0.132 \\
 &  & 1.000 & 0.393 & 0.394 & 0.036 & 0.036 & 0.946 & 0.142 & 0.385 & 0.045 & 0.036 & 0.884 & 0.141 & 0.385 & 0.045 & 0.036 & 0.884 & 0.141 \\
\addlinespace[3pt]
 & $\{1\}$ & 0.333 & 0.809 & 0.809 & 0.027 & 0.027 & 0.944 & 0.105 & 0.811 & 0.033 & 0.026 & 0.878 & 0.104 & 0.811 & 0.033 & 0.026 & 0.878 & 0.104 \\
 &  & 0.667 & 0.548 & 0.549 & 0.036 & 0.036 & 0.947 & 0.140 & 0.554 & 0.049 & 0.035 & 0.836 & 0.139 & 0.554 & 0.049 & 0.035 & 0.836 & 0.139 \\
 &  & 1.000 & 0.332 & 0.333 & 0.036 & 0.036 & 0.946 & 0.141 & 0.339 & 0.051 & 0.036 & 0.822 & 0.141 & 0.339 & 0.051 & 0.036 & 0.822 & 0.141 \\
\bottomrule
\end{tabular}
\begin{tabnote}
\raggedright
CP denotes coverage probability, Estimate denotes the mean estimate, SD denotes the empirical standard deviation, SE denotes the mean estimated standard error, and Length is the mean interval length, across replicates. The nominal level for all confidence intervals is 0.95.
\end{tabnote}
\end{minipage}
\par
\newpage
\noindent\begin{minipage}[t]{\linewidth}
\centering
\fontsize{9.6}{10.9}\selectfont
\setlength{\tabcolsep}{1.3pt}
\renewcommand{\arraystretch}{1.10}
\captionof{table}{Confidence intervals in Scenario 4 with $n=500$ and 50\% censoring.}
\label{tab:s4-inference-c50-n500}
\begin{tabular}{@{}*{19}{c}@{}}
\toprule
 & & & & \multicolumn{5}{c}{$\mu_0,\beta_0$ known} & \multicolumn{5}{c}{$\mu_0$ known} & \multicolumn{5}{c}{Both estimated} \\
\cmidrule(lr){5-9}\cmidrule(lr){10-14}\cmidrule(l){15-19}
Function & $x$ & $t$ & True & Estimate & SD & SE & CP & Length & Estimate & SD & SE & CP & Length & Estimate & SD & SE & CP & Length \\
\midrule
$H_0(t)$ & --- & 0.333 & 0.170 & 0.170 & 0.019 & 0.019 & 0.945 & 0.074 & 0.178 & 0.021 & 0.020 & 0.930 & 0.077 & 0.178 & 0.021 & 0.020 & 0.930 & 0.077 \\
 &  & 0.667 & 0.481 & 0.481 & 0.037 & 0.037 & 0.956 & 0.145 & 0.503 & 0.045 & 0.039 & 0.890 & 0.152 & 0.503 & 0.045 & 0.039 & 0.890 & 0.152 \\
 &  & 1.000 & 0.884 & 0.886 & 0.062 & 0.062 & 0.951 & 0.241 & 0.926 & 0.077 & 0.064 & 0.869 & 0.252 & 0.926 & 0.077 & 0.064 & 0.869 & 0.252 \\
\midrule
$H_0(t\mid x)$ & $\{1,2,3,4\}$ & 0.333 & 0.175 & 0.176 & 0.019 & 0.019 & 0.945 & 0.076 & 0.188 & 0.025 & 0.021 & 0.887 & 0.081 & 0.188 & 0.025 & 0.021 & 0.887 & 0.081 \\
 &  & 0.667 & 0.496 & 0.497 & 0.038 & 0.038 & 0.956 & 0.150 & 0.531 & 0.054 & 0.041 & 0.811 & 0.160 & 0.531 & 0.054 & 0.041 & 0.811 & 0.160 \\
 &  & 1.000 & 0.912 & 0.914 & 0.064 & 0.063 & 0.951 & 0.249 & 0.977 & 0.096 & 0.068 & 0.786 & 0.266 & 0.977 & 0.096 & 0.068 & 0.786 & 0.266 \\
\addlinespace[3pt]
 & $\{1,2\}$ & 0.333 & 0.180 & 0.180 & 0.020 & 0.020 & 0.945 & 0.078 & 0.184 & 0.024 & 0.020 & 0.910 & 0.079 & 0.184 & 0.024 & 0.020 & 0.910 & 0.079 \\
 &  & 0.667 & 0.509 & 0.509 & 0.039 & 0.039 & 0.956 & 0.154 & 0.519 & 0.052 & 0.040 & 0.866 & 0.157 & 0.519 & 0.052 & 0.040 & 0.866 & 0.157 \\
 &  & 1.000 & 0.934 & 0.937 & 0.065 & 0.065 & 0.951 & 0.255 & 0.956 & 0.092 & 0.066 & 0.852 & 0.260 & 0.956 & 0.092 & 0.066 & 0.852 & 0.260 \\
\addlinespace[3pt]
 & $\{1\}$ & 0.333 & 0.212 & 0.213 & 0.024 & 0.023 & 0.945 & 0.092 & 0.210 & 0.030 & 0.023 & 0.859 & 0.091 & 0.210 & 0.030 & 0.023 & 0.859 & 0.091 \\
 &  & 0.667 & 0.601 & 0.601 & 0.046 & 0.046 & 0.956 & 0.181 & 0.594 & 0.069 & 0.046 & 0.804 & 0.179 & 0.594 & 0.069 & 0.046 & 0.804 & 0.179 \\
 &  & 1.000 & 1.104 & 1.106 & 0.077 & 0.077 & 0.951 & 0.301 & 1.094 & 0.124 & 0.076 & 0.773 & 0.298 & 1.094 & 0.124 & 0.076 & 0.773 & 0.298 \\
\midrule
$S_0(t\mid x)$ & $\{1,2,3,4\}$ & 0.333 & 0.839 & 0.839 & 0.016 & 0.016 & 0.945 & 0.064 & 0.829 & 0.020 & 0.017 & 0.887 & 0.067 & 0.829 & 0.020 & 0.017 & 0.887 & 0.067 \\
 &  & 0.667 & 0.609 & 0.609 & 0.023 & 0.023 & 0.956 & 0.091 & 0.589 & 0.032 & 0.024 & 0.811 & 0.094 & 0.589 & 0.032 & 0.024 & 0.811 & 0.094 \\
 &  & 1.000 & 0.402 & 0.402 & 0.026 & 0.025 & 0.951 & 0.100 & 0.378 & 0.036 & 0.025 & 0.786 & 0.100 & 0.378 & 0.036 & 0.025 & 0.786 & 0.100 \\
\addlinespace[3pt]
 & $\{1,2\}$ & 0.333 & 0.835 & 0.836 & 0.017 & 0.017 & 0.945 & 0.065 & 0.833 & 0.020 & 0.017 & 0.910 & 0.066 & 0.833 & 0.020 & 0.017 & 0.910 & 0.066 \\
 &  & 0.667 & 0.601 & 0.602 & 0.023 & 0.024 & 0.956 & 0.092 & 0.596 & 0.031 & 0.024 & 0.866 & 0.093 & 0.596 & 0.031 & 0.024 & 0.866 & 0.093 \\
 &  & 1.000 & 0.393 & 0.393 & 0.026 & 0.025 & 0.951 & 0.100 & 0.386 & 0.035 & 0.025 & 0.852 & 0.100 & 0.386 & 0.035 & 0.025 & 0.852 & 0.100 \\
\addlinespace[3pt]
 & $\{1\}$ & 0.333 & 0.809 & 0.809 & 0.019 & 0.019 & 0.945 & 0.074 & 0.811 & 0.024 & 0.019 & 0.859 & 0.074 & 0.811 & 0.024 & 0.019 & 0.859 & 0.074 \\
 &  & 0.667 & 0.548 & 0.549 & 0.025 & 0.025 & 0.956 & 0.099 & 0.553 & 0.038 & 0.025 & 0.804 & 0.099 & 0.553 & 0.038 & 0.025 & 0.804 & 0.099 \\
 &  & 1.000 & 0.332 & 0.332 & 0.026 & 0.025 & 0.951 & 0.100 & 0.337 & 0.041 & 0.025 & 0.773 & 0.100 & 0.337 & 0.041 & 0.025 & 0.773 & 0.100 \\
\bottomrule
\end{tabular}
\begin{tabnote}
\raggedright
CP denotes coverage probability, Estimate denotes the mean estimate, SD denotes the empirical standard deviation, SE denotes the mean estimated standard error, and Length is the mean interval length, across replicates. The nominal level for all confidence intervals is 0.95.
\end{tabnote}
\end{minipage}
\par
\newpage
\noindent\begin{minipage}[t]{\linewidth}
\centering
\fontsize{9.6}{10.9}\selectfont
\setlength{\tabcolsep}{1.3pt}
\renewcommand{\arraystretch}{1.10}
\captionof{table}{Confidence intervals in Scenario 4 with $n=1{,}000$ and 50\% censoring.}
\label{tab:s4-inference-c50-n1000}
\begin{tabular}{@{}*{19}{c}@{}}
\toprule
 & & & & \multicolumn{5}{c}{$\mu_0,\beta_0$ known} & \multicolumn{5}{c}{$\mu_0$ known} & \multicolumn{5}{c}{Both estimated} \\
\cmidrule(lr){5-9}\cmidrule(lr){10-14}\cmidrule(l){15-19}
Function & $x$ & $t$ & True & Estimate & SD & SE & CP & Length & Estimate & SD & SE & CP & Length & Estimate & SD & SE & CP & Length \\
\midrule
$H_0(t)$ & --- & 0.333 & 0.170 & 0.170 & 0.013 & 0.013 & 0.951 & 0.052 & 0.175 & 0.015 & 0.014 & 0.917 & 0.054 & 0.175 & 0.015 & 0.014 & 0.917 & 0.054 \\
 &  & 0.667 & 0.481 & 0.481 & 0.026 & 0.026 & 0.945 & 0.103 & 0.495 & 0.033 & 0.027 & 0.869 & 0.106 & 0.495 & 0.033 & 0.027 & 0.869 & 0.106 \\
 &  & 1.000 & 0.884 & 0.883 & 0.044 & 0.043 & 0.942 & 0.170 & 0.910 & 0.058 & 0.045 & 0.852 & 0.175 & 0.910 & 0.058 & 0.045 & 0.852 & 0.175 \\
\midrule
$H_0(t\mid x)$ & $\{1,2,3,4\}$ & 0.333 & 0.175 & 0.175 & 0.014 & 0.014 & 0.951 & 0.054 & 0.184 & 0.018 & 0.014 & 0.861 & 0.056 & 0.184 & 0.018 & 0.014 & 0.861 & 0.056 \\
 &  & 0.667 & 0.496 & 0.496 & 0.027 & 0.027 & 0.945 & 0.106 & 0.521 & 0.043 & 0.028 & 0.784 & 0.111 & 0.521 & 0.043 & 0.028 & 0.784 & 0.111 \\
 &  & 1.000 & 0.912 & 0.911 & 0.046 & 0.045 & 0.942 & 0.175 & 0.958 & 0.076 & 0.047 & 0.760 & 0.184 & 0.958 & 0.076 & 0.047 & 0.760 & 0.184 \\
\addlinespace[3pt]
 & $\{1,2\}$ & 0.333 & 0.180 & 0.180 & 0.014 & 0.014 & 0.951 & 0.055 & 0.183 & 0.017 & 0.014 & 0.894 & 0.056 & 0.183 & 0.017 & 0.014 & 0.894 & 0.056 \\
 &  & 0.667 & 0.509 & 0.508 & 0.028 & 0.028 & 0.945 & 0.108 & 0.517 & 0.039 & 0.028 & 0.837 & 0.110 & 0.517 & 0.039 & 0.028 & 0.837 & 0.110 \\
 &  & 1.000 & 0.934 & 0.934 & 0.047 & 0.046 & 0.942 & 0.180 & 0.949 & 0.069 & 0.047 & 0.817 & 0.183 & 0.949 & 0.069 & 0.047 & 0.817 & 0.183 \\
\addlinespace[3pt]
 & $\{1\}$ & 0.333 & 0.212 & 0.212 & 0.017 & 0.017 & 0.951 & 0.065 & 0.210 & 0.023 & 0.016 & 0.832 & 0.064 & 0.210 & 0.023 & 0.016 & 0.832 & 0.064 \\
 &  & 0.667 & 0.601 & 0.600 & 0.033 & 0.033 & 0.945 & 0.128 & 0.595 & 0.056 & 0.032 & 0.738 & 0.127 & 0.595 & 0.056 & 0.032 & 0.738 & 0.127 \\
 &  & 1.000 & 1.104 & 1.103 & 0.055 & 0.054 & 0.942 & 0.212 & 1.094 & 0.100 & 0.054 & 0.726 & 0.211 & 1.094 & 0.100 & 0.054 & 0.726 & 0.211 \\
\midrule
$S_0(t\mid x)$ & $\{1,2,3,4\}$ & 0.333 & 0.839 & 0.839 & 0.011 & 0.011 & 0.951 & 0.045 & 0.832 & 0.015 & 0.012 & 0.861 & 0.047 & 0.832 & 0.015 & 0.012 & 0.861 & 0.047 \\
 &  & 0.667 & 0.609 & 0.609 & 0.017 & 0.016 & 0.945 & 0.064 & 0.594 & 0.025 & 0.017 & 0.784 & 0.066 & 0.594 & 0.025 & 0.017 & 0.784 & 0.066 \\
 &  & 1.000 & 0.402 & 0.402 & 0.018 & 0.018 & 0.942 & 0.071 & 0.385 & 0.028 & 0.018 & 0.760 & 0.071 & 0.385 & 0.028 & 0.018 & 0.760 & 0.071 \\
\addlinespace[3pt]
 & $\{1,2\}$ & 0.333 & 0.835 & 0.836 & 0.012 & 0.012 & 0.951 & 0.046 & 0.833 & 0.014 & 0.012 & 0.894 & 0.047 & 0.833 & 0.014 & 0.012 & 0.894 & 0.047 \\
 &  & 0.667 & 0.601 & 0.602 & 0.017 & 0.017 & 0.945 & 0.065 & 0.597 & 0.024 & 0.017 & 0.837 & 0.066 & 0.597 & 0.024 & 0.017 & 0.837 & 0.066 \\
 &  & 1.000 & 0.393 & 0.394 & 0.018 & 0.018 & 0.942 & 0.071 & 0.388 & 0.027 & 0.018 & 0.817 & 0.071 & 0.388 & 0.027 & 0.018 & 0.817 & 0.071 \\
\addlinespace[3pt]
 & $\{1\}$ & 0.333 & 0.809 & 0.809 & 0.013 & 0.013 & 0.951 & 0.053 & 0.810 & 0.019 & 0.013 & 0.832 & 0.052 & 0.810 & 0.019 & 0.013 & 0.832 & 0.052 \\
 &  & 0.667 & 0.548 & 0.549 & 0.018 & 0.018 & 0.945 & 0.070 & 0.552 & 0.031 & 0.018 & 0.738 & 0.070 & 0.552 & 0.031 & 0.018 & 0.738 & 0.070 \\
 &  & 1.000 & 0.332 & 0.332 & 0.018 & 0.018 & 0.942 & 0.071 & 0.337 & 0.033 & 0.018 & 0.726 & 0.070 & 0.337 & 0.033 & 0.018 & 0.726 & 0.070 \\
\bottomrule
\end{tabular}
\begin{tabnote}
\raggedright
CP denotes coverage probability, Estimate denotes the mean estimate, SD denotes the empirical standard deviation, SE denotes the mean estimated standard error, and Length is the mean interval length, across replicates. The nominal level for all confidence intervals is 0.95.
\end{tabnote}
\end{minipage}
\par
\newpage
\noindent\begin{minipage}[t]{\linewidth}
\centering
\fontsize{9.6}{10.9}\selectfont
\setlength{\tabcolsep}{1.3pt}
\renewcommand{\arraystretch}{1.10}
\captionof{table}{Confidence intervals in Scenario 4 with $n=2{,}000$ and 50\% censoring.}
\label{tab:s4-inference-c50-n2000}
\begin{tabular}{@{}*{19}{c}@{}}
\toprule
 & & & & \multicolumn{5}{c}{$\mu_0,\beta_0$ known} & \multicolumn{5}{c}{$\mu_0$ known} & \multicolumn{5}{c}{Both estimated} \\
\cmidrule(lr){5-9}\cmidrule(lr){10-14}\cmidrule(l){15-19}
Function & $x$ & $t$ & True & Estimate & SD & SE & CP & Length & Estimate & SD & SE & CP & Length & Estimate & SD & SE & CP & Length \\
\midrule
$H_0(t)$ & --- & 0.333 & 0.170 & 0.170 & 0.009 & 0.009 & 0.950 & 0.037 & 0.173 & 0.011 & 0.010 & 0.914 & 0.037 & 0.173 & 0.011 & 0.010 & 0.914 & 0.037 \\
 &  & 0.667 & 0.481 & 0.481 & 0.019 & 0.019 & 0.952 & 0.073 & 0.487 & 0.024 & 0.019 & 0.881 & 0.074 & 0.487 & 0.024 & 0.019 & 0.881 & 0.074 \\
 &  & 1.000 & 0.884 & 0.883 & 0.031 & 0.031 & 0.951 & 0.120 & 0.895 & 0.042 & 0.031 & 0.873 & 0.122 & 0.895 & 0.042 & 0.031 & 0.873 & 0.122 \\
\midrule
$H_0(t\mid x)$ & $\{1,2,3,4\}$ & 0.333 & 0.175 & 0.176 & 0.009 & 0.010 & 0.950 & 0.038 & 0.181 & 0.013 & 0.010 & 0.854 & 0.039 & 0.181 & 0.013 & 0.010 & 0.854 & 0.039 \\
 &  & 0.667 & 0.496 & 0.496 & 0.019 & 0.019 & 0.952 & 0.075 & 0.510 & 0.032 & 0.020 & 0.812 & 0.077 & 0.510 & 0.032 & 0.020 & 0.812 & 0.077 \\
 &  & 1.000 & 0.912 & 0.911 & 0.032 & 0.032 & 0.951 & 0.124 & 0.938 & 0.058 & 0.033 & 0.796 & 0.128 & 0.938 & 0.058 & 0.033 & 0.796 & 0.128 \\
\addlinespace[3pt]
 & $\{1,2\}$ & 0.333 & 0.180 & 0.180 & 0.010 & 0.010 & 0.950 & 0.039 & 0.181 & 0.012 & 0.010 & 0.901 & 0.039 & 0.181 & 0.012 & 0.010 & 0.901 & 0.039 \\
 &  & 0.667 & 0.509 & 0.508 & 0.020 & 0.020 & 0.952 & 0.077 & 0.511 & 0.027 & 0.020 & 0.859 & 0.077 & 0.511 & 0.027 & 0.020 & 0.859 & 0.077 \\
 &  & 1.000 & 0.934 & 0.934 & 0.033 & 0.032 & 0.951 & 0.127 & 0.939 & 0.048 & 0.033 & 0.846 & 0.128 & 0.939 & 0.048 & 0.033 & 0.846 & 0.128 \\
\addlinespace[3pt]
 & $\{1\}$ & 0.333 & 0.212 & 0.213 & 0.011 & 0.012 & 0.950 & 0.046 & 0.212 & 0.016 & 0.012 & 0.866 & 0.046 & 0.212 & 0.016 & 0.012 & 0.866 & 0.046 \\
 &  & 0.667 & 0.601 & 0.600 & 0.023 & 0.023 & 0.952 & 0.091 & 0.599 & 0.038 & 0.023 & 0.817 & 0.090 & 0.599 & 0.038 & 0.023 & 0.817 & 0.090 \\
 &  & 1.000 & 1.104 & 1.103 & 0.039 & 0.038 & 0.951 & 0.150 & 1.100 & 0.067 & 0.038 & 0.808 & 0.150 & 1.100 & 0.067 & 0.038 & 0.808 & 0.150 \\
\midrule
$S_0(t\mid x)$ & $\{1,2,3,4\}$ & 0.333 & 0.839 & 0.839 & 0.008 & 0.008 & 0.950 & 0.032 & 0.835 & 0.011 & 0.008 & 0.854 & 0.033 & 0.835 & 0.011 & 0.008 & 0.854 & 0.033 \\
 &  & 0.667 & 0.609 & 0.609 & 0.012 & 0.012 & 0.952 & 0.046 & 0.601 & 0.019 & 0.012 & 0.812 & 0.046 & 0.601 & 0.019 & 0.012 & 0.812 & 0.046 \\
 &  & 1.000 & 0.402 & 0.402 & 0.013 & 0.013 & 0.951 & 0.050 & 0.392 & 0.022 & 0.013 & 0.796 & 0.050 & 0.392 & 0.022 & 0.013 & 0.796 & 0.050 \\
\addlinespace[3pt]
 & $\{1,2\}$ & 0.333 & 0.835 & 0.835 & 0.008 & 0.008 & 0.950 & 0.033 & 0.834 & 0.010 & 0.008 & 0.901 & 0.033 & 0.834 & 0.010 & 0.008 & 0.901 & 0.033 \\
 &  & 0.667 & 0.601 & 0.602 & 0.012 & 0.012 & 0.952 & 0.046 & 0.600 & 0.016 & 0.012 & 0.859 & 0.046 & 0.600 & 0.016 & 0.012 & 0.859 & 0.046 \\
 &  & 1.000 & 0.393 & 0.393 & 0.013 & 0.013 & 0.951 & 0.050 & 0.391 & 0.019 & 0.013 & 0.846 & 0.050 & 0.391 & 0.019 & 0.013 & 0.846 & 0.050 \\
\addlinespace[3pt]
 & $\{1\}$ & 0.333 & 0.809 & 0.809 & 0.009 & 0.009 & 0.950 & 0.037 & 0.809 & 0.013 & 0.009 & 0.866 & 0.037 & 0.809 & 0.013 & 0.009 & 0.866 & 0.037 \\
 &  & 0.667 & 0.548 & 0.549 & 0.013 & 0.013 & 0.952 & 0.050 & 0.550 & 0.021 & 0.013 & 0.817 & 0.050 & 0.550 & 0.021 & 0.013 & 0.817 & 0.050 \\
 &  & 1.000 & 0.332 & 0.332 & 0.013 & 0.013 & 0.951 & 0.050 & 0.333 & 0.022 & 0.013 & 0.808 & 0.050 & 0.333 & 0.022 & 0.013 & 0.808 & 0.050 \\
\bottomrule
\end{tabular}
\begin{tabnote}
\raggedright
CP denotes coverage probability, Estimate denotes the mean estimate, SD denotes the empirical standard deviation, SE denotes the mean estimated standard error, and Length is the mean interval length, across replicates. The nominal level for all confidence intervals is 0.95.
\end{tabnote}
\end{minipage}
\par
\newpage
\noindent\begin{minipage}[t]{\linewidth}
\centering
\fontsize{9.6}{10.9}\selectfont
\setlength{\tabcolsep}{1.3pt}
\renewcommand{\arraystretch}{1.10}
\captionof{table}{Confidence intervals in Scenario 4 with $n=5{,}000$ and 50\% censoring.}
\label{tab:s4-inference-c50-n5000}
\begin{tabular}{@{}*{19}{c}@{}}
\toprule
 & & & & \multicolumn{5}{c}{$\mu_0,\beta_0$ known} & \multicolumn{5}{c}{$\mu_0$ known} & \multicolumn{5}{c}{Both estimated} \\
\cmidrule(lr){5-9}\cmidrule(lr){10-14}\cmidrule(l){15-19}
Function & $x$ & $t$ & True & Estimate & SD & SE & CP & Length & Estimate & SD & SE & CP & Length & Estimate & SD & SE & CP & Length \\
\midrule
$H_0(t)$ & --- & 0.333 & 0.170 & 0.170 & 0.006 & 0.006 & 0.943 & 0.023 & 0.171 & 0.007 & 0.006 & 0.931 & 0.023 & 0.171 & 0.007 & 0.006 & 0.931 & 0.023 \\
 &  & 0.667 & 0.481 & 0.481 & 0.012 & 0.012 & 0.950 & 0.046 & 0.482 & 0.013 & 0.012 & 0.931 & 0.046 & 0.482 & 0.013 & 0.012 & 0.931 & 0.046 \\
 &  & 1.000 & 0.884 & 0.884 & 0.020 & 0.019 & 0.949 & 0.076 & 0.886 & 0.023 & 0.019 & 0.923 & 0.076 & 0.886 & 0.023 & 0.019 & 0.923 & 0.076 \\
\midrule
$H_0(t\mid x)$ & $\{1,2,3,4\}$ & 0.333 & 0.175 & 0.176 & 0.006 & 0.006 & 0.943 & 0.024 & 0.177 & 0.008 & 0.006 & 0.910 & 0.024 & 0.177 & 0.008 & 0.006 & 0.910 & 0.024 \\
 &  & 0.667 & 0.496 & 0.496 & 0.012 & 0.012 & 0.950 & 0.047 & 0.499 & 0.018 & 0.012 & 0.914 & 0.048 & 0.499 & 0.018 & 0.012 & 0.914 & 0.048 \\
 &  & 1.000 & 0.912 & 0.912 & 0.020 & 0.020 & 0.949 & 0.079 & 0.917 & 0.031 & 0.020 & 0.907 & 0.079 & 0.917 & 0.031 & 0.020 & 0.907 & 0.079 \\
\addlinespace[3pt]
 & $\{1,2\}$ & 0.333 & 0.180 & 0.180 & 0.006 & 0.006 & 0.943 & 0.025 & 0.180 & 0.007 & 0.006 & 0.922 & 0.025 & 0.180 & 0.007 & 0.006 & 0.922 & 0.025 \\
 &  & 0.667 & 0.509 & 0.508 & 0.013 & 0.012 & 0.950 & 0.049 & 0.509 & 0.015 & 0.012 & 0.921 & 0.049 & 0.509 & 0.015 & 0.012 & 0.921 & 0.049 \\
 &  & 1.000 & 0.934 & 0.934 & 0.021 & 0.021 & 0.949 & 0.080 & 0.936 & 0.026 & 0.021 & 0.914 & 0.081 & 0.936 & 0.026 & 0.021 & 0.914 & 0.081 \\
\addlinespace[3pt]
 & $\{1\}$ & 0.333 & 0.212 & 0.213 & 0.008 & 0.007 & 0.943 & 0.029 & 0.213 & 0.009 & 0.007 & 0.914 & 0.029 & 0.213 & 0.009 & 0.007 & 0.914 & 0.029 \\
 &  & 0.667 & 0.601 & 0.600 & 0.015 & 0.015 & 0.950 & 0.057 & 0.601 & 0.020 & 0.015 & 0.916 & 0.057 & 0.601 & 0.020 & 0.015 & 0.916 & 0.057 \\
 &  & 1.000 & 1.104 & 1.104 & 0.025 & 0.024 & 0.949 & 0.095 & 1.105 & 0.036 & 0.024 & 0.911 & 0.095 & 1.105 & 0.036 & 0.024 & 0.911 & 0.095 \\
\midrule
$S_0(t\mid x)$ & $\{1,2,3,4\}$ & 0.333 & 0.839 & 0.839 & 0.005 & 0.005 & 0.943 & 0.020 & 0.838 & 0.006 & 0.005 & 0.910 & 0.020 & 0.838 & 0.006 & 0.005 & 0.910 & 0.020 \\
 &  & 0.667 & 0.609 & 0.609 & 0.007 & 0.007 & 0.950 & 0.029 & 0.607 & 0.011 & 0.007 & 0.914 & 0.029 & 0.607 & 0.011 & 0.007 & 0.914 & 0.029 \\
 &  & 1.000 & 0.402 & 0.402 & 0.008 & 0.008 & 0.949 & 0.032 & 0.400 & 0.012 & 0.008 & 0.907 & 0.032 & 0.400 & 0.012 & 0.008 & 0.907 & 0.032 \\
\addlinespace[3pt]
 & $\{1,2\}$ & 0.333 & 0.835 & 0.835 & 0.005 & 0.005 & 0.943 & 0.021 & 0.835 & 0.006 & 0.005 & 0.922 & 0.021 & 0.835 & 0.006 & 0.005 & 0.922 & 0.021 \\
 &  & 0.667 & 0.601 & 0.602 & 0.008 & 0.007 & 0.950 & 0.029 & 0.601 & 0.009 & 0.007 & 0.921 & 0.029 & 0.601 & 0.009 & 0.007 & 0.921 & 0.029 \\
 &  & 1.000 & 0.393 & 0.393 & 0.008 & 0.008 & 0.949 & 0.032 & 0.392 & 0.010 & 0.008 & 0.914 & 0.032 & 0.392 & 0.010 & 0.008 & 0.914 & 0.032 \\
\addlinespace[3pt]
 & $\{1\}$ & 0.333 & 0.809 & 0.809 & 0.006 & 0.006 & 0.943 & 0.024 & 0.808 & 0.007 & 0.006 & 0.914 & 0.024 & 0.808 & 0.007 & 0.006 & 0.914 & 0.024 \\
 &  & 0.667 & 0.548 & 0.549 & 0.008 & 0.008 & 0.950 & 0.031 & 0.548 & 0.011 & 0.008 & 0.916 & 0.031 & 0.548 & 0.011 & 0.008 & 0.916 & 0.031 \\
 &  & 1.000 & 0.332 & 0.332 & 0.008 & 0.008 & 0.949 & 0.032 & 0.332 & 0.012 & 0.008 & 0.911 & 0.032 & 0.332 & 0.012 & 0.008 & 0.911 & 0.032 \\
\bottomrule
\end{tabular}
\begin{tabnote}
\raggedright
CP denotes coverage probability, Estimate denotes the mean estimate, SD denotes the empirical standard deviation, SE denotes the mean estimated standard error, and Length is the mean interval length, across replicates. The nominal level for all confidence intervals is 0.95.
\end{tabnote}
\end{minipage}
\par
\newpage
\noindent\begin{minipage}[t]{\linewidth}
\centering
\fontsize{9.6}{10.9}\selectfont
\setlength{\tabcolsep}{1.3pt}
\renewcommand{\arraystretch}{1.10}
\captionof{table}{Confidence intervals in Scenario 4 with $n=250$ and 80\% censoring.}
\label{tab:s4-inference-c80-n250}
\begin{tabular}{@{}*{19}{c}@{}}
\toprule
 & & & & \multicolumn{5}{c}{$\mu_0,\beta_0$ known} & \multicolumn{5}{c}{$\mu_0$ known} & \multicolumn{5}{c}{Both estimated} \\
\cmidrule(lr){5-9}\cmidrule(lr){10-14}\cmidrule(l){15-19}
Function & $x$ & $t$ & True & Estimate & SD & SE & CP & Length & Estimate & SD & SE & CP & Length & Estimate & SD & SE & CP & Length \\
\midrule
$H_0(t)$ & --- & 0.333 & 0.050 & 0.051 & 0.014 & 0.014 & 0.935 & 0.054 & 0.054 & 0.015 & 0.015 & 0.943 & 0.058 & 0.054 & 0.015 & 0.015 & 0.943 & 0.058 \\
 &  & 0.667 & 0.142 & 0.143 & 0.025 & 0.025 & 0.949 & 0.100 & 0.153 & 0.028 & 0.027 & 0.943 & 0.107 & 0.153 & 0.028 & 0.027 & 0.943 & 0.107 \\
 &  & 1.000 & 0.261 & 0.262 & 0.039 & 0.038 & 0.942 & 0.148 & 0.281 & 0.044 & 0.041 & 0.918 & 0.159 & 0.281 & 0.044 & 0.041 & 0.918 & 0.159 \\
\midrule
$H_0(t\mid x)$ & $\{1,2,3,4\}$ & 0.333 & 0.052 & 0.052 & 0.015 & 0.014 & 0.935 & 0.056 & 0.057 & 0.016 & 0.016 & 0.940 & 0.061 & 0.057 & 0.016 & 0.016 & 0.940 & 0.061 \\
 &  & 0.667 & 0.146 & 0.148 & 0.026 & 0.026 & 0.949 & 0.103 & 0.161 & 0.031 & 0.029 & 0.928 & 0.112 & 0.161 & 0.031 & 0.029 & 0.928 & 0.112 \\
 &  & 1.000 & 0.269 & 0.270 & 0.040 & 0.039 & 0.942 & 0.153 & 0.296 & 0.048 & 0.043 & 0.898 & 0.168 & 0.296 & 0.048 & 0.043 & 0.898 & 0.168 \\
\addlinespace[3pt]
 & $\{1,2\}$ & 0.333 & 0.053 & 0.054 & 0.015 & 0.015 & 0.935 & 0.057 & 0.056 & 0.016 & 0.015 & 0.930 & 0.060 & 0.056 & 0.016 & 0.015 & 0.930 & 0.060 \\
 &  & 0.667 & 0.150 & 0.151 & 0.027 & 0.027 & 0.949 & 0.105 & 0.157 & 0.031 & 0.028 & 0.923 & 0.109 & 0.157 & 0.031 & 0.028 & 0.923 & 0.109 \\
 &  & 1.000 & 0.275 & 0.277 & 0.041 & 0.040 & 0.942 & 0.157 & 0.288 & 0.050 & 0.042 & 0.906 & 0.163 & 0.288 & 0.050 & 0.042 & 0.906 & 0.163 \\
\addlinespace[3pt]
 & $\{1\}$ & 0.333 & 0.063 & 0.063 & 0.018 & 0.017 & 0.935 & 0.068 & 0.063 & 0.019 & 0.017 & 0.907 & 0.067 & 0.063 & 0.019 & 0.017 & 0.907 & 0.067 \\
 &  & 0.667 & 0.177 & 0.179 & 0.032 & 0.032 & 0.949 & 0.124 & 0.177 & 0.039 & 0.031 & 0.883 & 0.123 & 0.177 & 0.039 & 0.031 & 0.883 & 0.123 \\
 &  & 1.000 & 0.325 & 0.327 & 0.048 & 0.047 & 0.942 & 0.185 & 0.325 & 0.065 & 0.047 & 0.848 & 0.184 & 0.325 & 0.065 & 0.047 & 0.848 & 0.184 \\
\midrule
$S_0(t\mid x)$ & $\{1,2,3,4\}$ & 0.333 & 0.950 & 0.949 & 0.014 & 0.014 & 0.935 & 0.053 & 0.945 & 0.015 & 0.015 & 0.940 & 0.058 & 0.945 & 0.015 & 0.015 & 0.940 & 0.058 \\
 &  & 0.667 & 0.864 & 0.863 & 0.022 & 0.023 & 0.949 & 0.088 & 0.851 & 0.026 & 0.024 & 0.928 & 0.095 & 0.851 & 0.026 & 0.024 & 0.928 & 0.095 \\
 &  & 1.000 & 0.764 & 0.764 & 0.030 & 0.030 & 0.942 & 0.116 & 0.745 & 0.036 & 0.032 & 0.898 & 0.124 & 0.745 & 0.036 & 0.032 & 0.898 & 0.124 \\
\addlinespace[3pt]
 & $\{1,2\}$ & 0.333 & 0.948 & 0.948 & 0.014 & 0.014 & 0.935 & 0.054 & 0.946 & 0.016 & 0.014 & 0.930 & 0.056 & 0.946 & 0.016 & 0.014 & 0.930 & 0.056 \\
 &  & 0.667 & 0.861 & 0.860 & 0.023 & 0.023 & 0.949 & 0.090 & 0.855 & 0.027 & 0.024 & 0.923 & 0.093 & 0.855 & 0.027 & 0.024 & 0.923 & 0.093 \\
 &  & 1.000 & 0.759 & 0.759 & 0.031 & 0.030 & 0.942 & 0.119 & 0.751 & 0.037 & 0.031 & 0.906 & 0.122 & 0.751 & 0.037 & 0.031 & 0.906 & 0.122 \\
\addlinespace[3pt]
 & $\{1\}$ & 0.333 & 0.939 & 0.939 & 0.017 & 0.016 & 0.935 & 0.063 & 0.939 & 0.018 & 0.016 & 0.907 & 0.063 & 0.939 & 0.018 & 0.016 & 0.907 & 0.063 \\
 &  & 0.667 & 0.838 & 0.837 & 0.026 & 0.026 & 0.949 & 0.104 & 0.838 & 0.033 & 0.026 & 0.883 & 0.103 & 0.838 & 0.033 & 0.026 & 0.883 & 0.103 \\
 &  & 1.000 & 0.722 & 0.722 & 0.035 & 0.034 & 0.942 & 0.133 & 0.724 & 0.046 & 0.034 & 0.848 & 0.132 & 0.724 & 0.046 & 0.034 & 0.848 & 0.132 \\
\bottomrule
\end{tabular}
\begin{tabnote}
\raggedright
CP denotes coverage probability, Estimate denotes the mean estimate, SD denotes the empirical standard deviation, SE denotes the mean estimated standard error, and Length is the mean interval length, across replicates. The nominal level for all confidence intervals is 0.95.
\end{tabnote}
\end{minipage}
\par
\newpage
\noindent\begin{minipage}[t]{\linewidth}
\centering
\fontsize{9.6}{10.9}\selectfont
\setlength{\tabcolsep}{1.3pt}
\renewcommand{\arraystretch}{1.10}
\captionof{table}{Confidence intervals in Scenario 4 with $n=500$ and 80\% censoring.}
\label{tab:s4-inference-c80-n500}
\begin{tabular}{@{}*{19}{c}@{}}
\toprule
 & & & & \multicolumn{5}{c}{$\mu_0,\beta_0$ known} & \multicolumn{5}{c}{$\mu_0$ known} & \multicolumn{5}{c}{Both estimated} \\
\cmidrule(lr){5-9}\cmidrule(lr){10-14}\cmidrule(l){15-19}
Function & $x$ & $t$ & True & Estimate & SD & SE & CP & Length & Estimate & SD & SE & CP & Length & Estimate & SD & SE & CP & Length \\
\midrule
$H_0(t)$ & --- & 0.333 & 0.050 & 0.050 & 0.010 & 0.010 & 0.950 & 0.038 & 0.053 & 0.011 & 0.010 & 0.951 & 0.041 & 0.053 & 0.011 & 0.010 & 0.951 & 0.041 \\
 &  & 0.667 & 0.142 & 0.142 & 0.018 & 0.018 & 0.946 & 0.070 & 0.151 & 0.020 & 0.019 & 0.924 & 0.075 & 0.151 & 0.020 & 0.019 & 0.924 & 0.075 \\
 &  & 1.000 & 0.261 & 0.261 & 0.027 & 0.027 & 0.951 & 0.105 & 0.277 & 0.032 & 0.028 & 0.904 & 0.111 & 0.277 & 0.032 & 0.028 & 0.904 & 0.111 \\
\midrule
$H_0(t\mid x)$ & $\{1,2,3,4\}$ & 0.333 & 0.052 & 0.052 & 0.010 & 0.010 & 0.950 & 0.040 & 0.056 & 0.012 & 0.011 & 0.936 & 0.043 & 0.056 & 0.012 & 0.011 & 0.936 & 0.043 \\
 &  & 0.667 & 0.146 & 0.147 & 0.019 & 0.018 & 0.946 & 0.072 & 0.159 & 0.023 & 0.020 & 0.888 & 0.079 & 0.159 & 0.023 & 0.020 & 0.888 & 0.079 \\
 &  & 1.000 & 0.269 & 0.269 & 0.028 & 0.028 & 0.951 & 0.108 & 0.292 & 0.036 & 0.030 & 0.857 & 0.117 & 0.292 & 0.036 & 0.030 & 0.857 & 0.117 \\
\addlinespace[3pt]
 & $\{1,2\}$ & 0.333 & 0.053 & 0.053 & 0.010 & 0.010 & 0.950 & 0.040 & 0.055 & 0.011 & 0.011 & 0.941 & 0.042 & 0.055 & 0.011 & 0.011 & 0.941 & 0.042 \\
 &  & 0.667 & 0.150 & 0.150 & 0.019 & 0.019 & 0.946 & 0.074 & 0.155 & 0.023 & 0.020 & 0.900 & 0.077 & 0.155 & 0.023 & 0.020 & 0.900 & 0.077 \\
 &  & 1.000 & 0.275 & 0.276 & 0.029 & 0.028 & 0.951 & 0.111 & 0.285 & 0.037 & 0.029 & 0.870 & 0.114 & 0.285 & 0.037 & 0.029 & 0.870 & 0.114 \\
\addlinespace[3pt]
 & $\{1\}$ & 0.333 & 0.063 & 0.062 & 0.012 & 0.012 & 0.950 & 0.048 & 0.062 & 0.014 & 0.012 & 0.909 & 0.047 & 0.062 & 0.014 & 0.012 & 0.909 & 0.047 \\
 &  & 0.667 & 0.177 & 0.177 & 0.022 & 0.022 & 0.946 & 0.088 & 0.176 & 0.030 & 0.022 & 0.848 & 0.087 & 0.176 & 0.030 & 0.022 & 0.848 & 0.087 \\
 &  & 1.000 & 0.325 & 0.326 & 0.034 & 0.033 & 0.951 & 0.131 & 0.324 & 0.051 & 0.033 & 0.800 & 0.130 & 0.324 & 0.051 & 0.033 & 0.800 & 0.130 \\
\midrule
$S_0(t\mid x)$ & $\{1,2,3,4\}$ & 0.333 & 0.950 & 0.950 & 0.009 & 0.010 & 0.950 & 0.037 & 0.946 & 0.011 & 0.010 & 0.936 & 0.040 & 0.946 & 0.011 & 0.010 & 0.936 & 0.040 \\
 &  & 0.667 & 0.864 & 0.864 & 0.016 & 0.016 & 0.946 & 0.063 & 0.853 & 0.020 & 0.017 & 0.888 & 0.067 & 0.853 & 0.020 & 0.017 & 0.888 & 0.067 \\
 &  & 1.000 & 0.764 & 0.764 & 0.021 & 0.021 & 0.951 & 0.082 & 0.747 & 0.027 & 0.022 & 0.857 & 0.087 & 0.747 & 0.027 & 0.022 & 0.857 & 0.087 \\
\addlinespace[3pt]
 & $\{1,2\}$ & 0.333 & 0.948 & 0.949 & 0.010 & 0.010 & 0.950 & 0.038 & 0.947 & 0.011 & 0.010 & 0.941 & 0.040 & 0.947 & 0.011 & 0.010 & 0.941 & 0.040 \\
 &  & 0.667 & 0.861 & 0.861 & 0.016 & 0.016 & 0.946 & 0.064 & 0.857 & 0.020 & 0.017 & 0.900 & 0.066 & 0.857 & 0.020 & 0.017 & 0.900 & 0.066 \\
 &  & 1.000 & 0.759 & 0.759 & 0.022 & 0.021 & 0.951 & 0.084 & 0.753 & 0.028 & 0.022 & 0.870 & 0.086 & 0.753 & 0.028 & 0.022 & 0.870 & 0.086 \\
\addlinespace[3pt]
 & $\{1\}$ & 0.333 & 0.939 & 0.940 & 0.011 & 0.011 & 0.950 & 0.045 & 0.940 & 0.013 & 0.011 & 0.909 & 0.045 & 0.940 & 0.013 & 0.011 & 0.909 & 0.045 \\
 &  & 0.667 & 0.838 & 0.838 & 0.019 & 0.019 & 0.946 & 0.073 & 0.839 & 0.025 & 0.019 & 0.848 & 0.073 & 0.839 & 0.025 & 0.019 & 0.848 & 0.073 \\
 &  & 1.000 & 0.722 & 0.723 & 0.025 & 0.024 & 0.951 & 0.094 & 0.724 & 0.036 & 0.024 & 0.800 & 0.094 & 0.724 & 0.036 & 0.024 & 0.800 & 0.094 \\
\bottomrule
\end{tabular}
\begin{tabnote}
\raggedright
CP denotes coverage probability, Estimate denotes the mean estimate, SD denotes the empirical standard deviation, SE denotes the mean estimated standard error, and Length is the mean interval length, across replicates. The nominal level for all confidence intervals is 0.95.
\end{tabnote}
\end{minipage}
\par
\newpage
\noindent\begin{minipage}[t]{\linewidth}
\centering
\fontsize{9.6}{10.9}\selectfont
\setlength{\tabcolsep}{1.3pt}
\renewcommand{\arraystretch}{1.10}
\captionof{table}{Confidence intervals in Scenario 4 with $n=1{,}000$ and 80\% censoring.}
\label{tab:s4-inference-c80-n1000}
\begin{tabular}{@{}*{19}{c}@{}}
\toprule
 & & & & \multicolumn{5}{c}{$\mu_0,\beta_0$ known} & \multicolumn{5}{c}{$\mu_0$ known} & \multicolumn{5}{c}{Both estimated} \\
\cmidrule(lr){5-9}\cmidrule(lr){10-14}\cmidrule(l){15-19}
Function & $x$ & $t$ & True & Estimate & SD & SE & CP & Length & Estimate & SD & SE & CP & Length & Estimate & SD & SE & CP & Length \\
\midrule
$H_0(t)$ & --- & 0.333 & 0.050 & 0.050 & 0.007 & 0.007 & 0.946 & 0.027 & 0.052 & 0.008 & 0.007 & 0.934 & 0.028 & 0.052 & 0.008 & 0.007 & 0.934 & 0.028 \\
 &  & 0.667 & 0.142 & 0.142 & 0.013 & 0.013 & 0.944 & 0.050 & 0.149 & 0.015 & 0.013 & 0.897 & 0.052 & 0.149 & 0.015 & 0.013 & 0.897 & 0.052 \\
 &  & 1.000 & 0.261 & 0.261 & 0.019 & 0.019 & 0.950 & 0.074 & 0.273 & 0.024 & 0.020 & 0.874 & 0.078 & 0.273 & 0.024 & 0.020 & 0.874 & 0.078 \\
\midrule
$H_0(t\mid x)$ & $\{1,2,3,4\}$ & 0.333 & 0.052 & 0.052 & 0.007 & 0.007 & 0.946 & 0.028 & 0.056 & 0.009 & 0.008 & 0.907 & 0.030 & 0.056 & 0.009 & 0.008 & 0.907 & 0.030 \\
 &  & 0.667 & 0.146 & 0.146 & 0.013 & 0.013 & 0.944 & 0.051 & 0.157 & 0.018 & 0.014 & 0.828 & 0.055 & 0.157 & 0.018 & 0.014 & 0.828 & 0.055 \\
 &  & 1.000 & 0.269 & 0.269 & 0.019 & 0.019 & 0.950 & 0.076 & 0.289 & 0.029 & 0.021 & 0.790 & 0.082 & 0.289 & 0.029 & 0.021 & 0.790 & 0.082 \\
\addlinespace[3pt]
 & $\{1,2\}$ & 0.333 & 0.053 & 0.053 & 0.007 & 0.007 & 0.946 & 0.029 & 0.054 & 0.008 & 0.007 & 0.919 & 0.029 & 0.054 & 0.008 & 0.007 & 0.919 & 0.029 \\
 &  & 0.667 & 0.150 & 0.150 & 0.013 & 0.013 & 0.944 & 0.053 & 0.153 & 0.017 & 0.014 & 0.869 & 0.054 & 0.153 & 0.017 & 0.014 & 0.869 & 0.054 \\
 &  & 1.000 & 0.275 & 0.275 & 0.020 & 0.020 & 0.950 & 0.078 & 0.282 & 0.028 & 0.020 & 0.843 & 0.080 & 0.282 & 0.028 & 0.020 & 0.843 & 0.080 \\
\addlinespace[3pt]
 & $\{1\}$ & 0.333 & 0.063 & 0.063 & 0.009 & 0.009 & 0.946 & 0.034 & 0.062 & 0.010 & 0.009 & 0.874 & 0.034 & 0.062 & 0.010 & 0.009 & 0.874 & 0.034 \\
 &  & 0.667 & 0.177 & 0.177 & 0.016 & 0.016 & 0.944 & 0.062 & 0.175 & 0.023 & 0.016 & 0.817 & 0.061 & 0.175 & 0.023 & 0.016 & 0.817 & 0.061 \\
 &  & 1.000 & 0.325 & 0.325 & 0.023 & 0.024 & 0.950 & 0.092 & 0.322 & 0.038 & 0.023 & 0.774 & 0.091 & 0.322 & 0.038 & 0.023 & 0.774 & 0.091 \\
\midrule
$S_0(t\mid x)$ & $\{1,2,3,4\}$ & 0.333 & 0.950 & 0.950 & 0.007 & 0.007 & 0.946 & 0.027 & 0.946 & 0.008 & 0.007 & 0.907 & 0.028 & 0.946 & 0.008 & 0.007 & 0.907 & 0.028 \\
 &  & 0.667 & 0.864 & 0.864 & 0.011 & 0.011 & 0.944 & 0.044 & 0.855 & 0.015 & 0.012 & 0.828 & 0.047 & 0.855 & 0.015 & 0.012 & 0.828 & 0.047 \\
 &  & 1.000 & 0.764 & 0.764 & 0.015 & 0.015 & 0.950 & 0.058 & 0.749 & 0.021 & 0.016 & 0.790 & 0.061 & 0.749 & 0.021 & 0.016 & 0.790 & 0.061 \\
\addlinespace[3pt]
 & $\{1,2\}$ & 0.333 & 0.948 & 0.948 & 0.007 & 0.007 & 0.946 & 0.027 & 0.947 & 0.008 & 0.007 & 0.919 & 0.028 & 0.947 & 0.008 & 0.007 & 0.919 & 0.028 \\
 &  & 0.667 & 0.861 & 0.861 & 0.012 & 0.012 & 0.944 & 0.045 & 0.858 & 0.015 & 0.012 & 0.869 & 0.046 & 0.858 & 0.015 & 0.012 & 0.869 & 0.046 \\
 &  & 1.000 & 0.759 & 0.759 & 0.015 & 0.015 & 0.950 & 0.059 & 0.755 & 0.021 & 0.015 & 0.843 & 0.060 & 0.755 & 0.021 & 0.015 & 0.843 & 0.060 \\
\addlinespace[3pt]
 & $\{1\}$ & 0.333 & 0.939 & 0.939 & 0.008 & 0.008 & 0.946 & 0.032 & 0.940 & 0.010 & 0.008 & 0.874 & 0.031 & 0.940 & 0.010 & 0.008 & 0.874 & 0.031 \\
 &  & 0.667 & 0.838 & 0.838 & 0.013 & 0.013 & 0.944 & 0.052 & 0.840 & 0.019 & 0.013 & 0.817 & 0.051 & 0.840 & 0.019 & 0.013 & 0.817 & 0.051 \\
 &  & 1.000 & 0.722 & 0.722 & 0.017 & 0.017 & 0.950 & 0.067 & 0.726 & 0.027 & 0.017 & 0.774 & 0.066 & 0.726 & 0.027 & 0.017 & 0.774 & 0.066 \\
\bottomrule
\end{tabular}
\begin{tabnote}
\raggedright
CP denotes coverage probability, Estimate denotes the mean estimate, SD denotes the empirical standard deviation, SE denotes the mean estimated standard error, and Length is the mean interval length, across replicates. The nominal level for all confidence intervals is 0.95.
\end{tabnote}
\end{minipage}
\par
\newpage
\noindent\begin{minipage}[t]{\linewidth}
\centering
\fontsize{9.6}{10.9}\selectfont
\setlength{\tabcolsep}{1.3pt}
\renewcommand{\arraystretch}{1.10}
\captionof{table}{Confidence intervals in Scenario 4 with $n=2{,}000$ and 80\% censoring.}
\label{tab:s4-inference-c80-n2000}
\begin{tabular}{@{}*{19}{c}@{}}
\toprule
 & & & & \multicolumn{5}{c}{$\mu_0,\beta_0$ known} & \multicolumn{5}{c}{$\mu_0$ known} & \multicolumn{5}{c}{Both estimated} \\
\cmidrule(lr){5-9}\cmidrule(lr){10-14}\cmidrule(l){15-19}
Function & $x$ & $t$ & True & Estimate & SD & SE & CP & Length & Estimate & SD & SE & CP & Length & Estimate & SD & SE & CP & Length \\
\midrule
$H_0(t)$ & --- & 0.333 & 0.050 & 0.050 & 0.005 & 0.005 & 0.950 & 0.019 & 0.052 & 0.005 & 0.005 & 0.930 & 0.020 & 0.052 & 0.005 & 0.005 & 0.930 & 0.020 \\
 &  & 0.667 & 0.142 & 0.142 & 0.009 & 0.009 & 0.947 & 0.035 & 0.147 & 0.011 & 0.009 & 0.876 & 0.036 & 0.147 & 0.011 & 0.009 & 0.876 & 0.036 \\
 &  & 1.000 & 0.261 & 0.261 & 0.013 & 0.013 & 0.951 & 0.052 & 0.270 & 0.018 & 0.014 & 0.841 & 0.054 & 0.270 & 0.018 & 0.014 & 0.841 & 0.054 \\
\midrule
$H_0(t\mid x)$ & $\{1,2,3,4\}$ & 0.333 & 0.052 & 0.052 & 0.005 & 0.005 & 0.950 & 0.020 & 0.055 & 0.006 & 0.005 & 0.896 & 0.021 & 0.055 & 0.006 & 0.005 & 0.896 & 0.021 \\
 &  & 0.667 & 0.146 & 0.146 & 0.009 & 0.009 & 0.947 & 0.036 & 0.154 & 0.014 & 0.010 & 0.810 & 0.038 & 0.154 & 0.014 & 0.010 & 0.810 & 0.038 \\
 &  & 1.000 & 0.269 & 0.269 & 0.014 & 0.014 & 0.951 & 0.054 & 0.284 & 0.023 & 0.015 & 0.747 & 0.057 & 0.284 & 0.023 & 0.015 & 0.747 & 0.057 \\
\addlinespace[3pt]
 & $\{1,2\}$ & 0.333 & 0.053 & 0.053 & 0.005 & 0.005 & 0.950 & 0.020 & 0.054 & 0.006 & 0.005 & 0.908 & 0.021 & 0.054 & 0.006 & 0.005 & 0.908 & 0.021 \\
 &  & 0.667 & 0.150 & 0.150 & 0.010 & 0.009 & 0.947 & 0.037 & 0.153 & 0.013 & 0.010 & 0.852 & 0.038 & 0.153 & 0.013 & 0.010 & 0.852 & 0.038 \\
 &  & 1.000 & 0.275 & 0.276 & 0.014 & 0.014 & 0.951 & 0.055 & 0.281 & 0.022 & 0.014 & 0.807 & 0.056 & 0.281 & 0.022 & 0.014 & 0.807 & 0.056 \\
\addlinespace[3pt]
 & $\{1\}$ & 0.333 & 0.063 & 0.063 & 0.006 & 0.006 & 0.950 & 0.024 & 0.062 & 0.008 & 0.006 & 0.855 & 0.024 & 0.062 & 0.008 & 0.006 & 0.855 & 0.024 \\
 &  & 0.667 & 0.177 & 0.177 & 0.011 & 0.011 & 0.947 & 0.044 & 0.175 & 0.018 & 0.011 & 0.776 & 0.043 & 0.175 & 0.018 & 0.011 & 0.776 & 0.043 \\
 &  & 1.000 & 0.325 & 0.326 & 0.017 & 0.017 & 0.951 & 0.065 & 0.322 & 0.030 & 0.016 & 0.727 & 0.065 & 0.322 & 0.030 & 0.016 & 0.727 & 0.065 \\
\midrule
$S_0(t\mid x)$ & $\{1,2,3,4\}$ & 0.333 & 0.950 & 0.950 & 0.005 & 0.005 & 0.950 & 0.019 & 0.947 & 0.006 & 0.005 & 0.896 & 0.020 & 0.947 & 0.006 & 0.005 & 0.896 & 0.020 \\
 &  & 0.667 & 0.864 & 0.864 & 0.008 & 0.008 & 0.947 & 0.031 & 0.857 & 0.012 & 0.008 & 0.810 & 0.033 & 0.857 & 0.012 & 0.008 & 0.810 & 0.033 \\
 &  & 1.000 & 0.764 & 0.764 & 0.011 & 0.011 & 0.951 & 0.041 & 0.753 & 0.017 & 0.011 & 0.747 & 0.043 & 0.753 & 0.017 & 0.011 & 0.747 & 0.043 \\
\addlinespace[3pt]
 & $\{1,2\}$ & 0.333 & 0.948 & 0.948 & 0.005 & 0.005 & 0.950 & 0.019 & 0.948 & 0.006 & 0.005 & 0.908 & 0.020 & 0.948 & 0.006 & 0.005 & 0.908 & 0.020 \\
 &  & 0.667 & 0.861 & 0.861 & 0.008 & 0.008 & 0.947 & 0.032 & 0.859 & 0.011 & 0.008 & 0.852 & 0.032 & 0.859 & 0.011 & 0.008 & 0.852 & 0.032 \\
 &  & 1.000 & 0.759 & 0.759 & 0.011 & 0.011 & 0.951 & 0.042 & 0.756 & 0.016 & 0.011 & 0.807 & 0.042 & 0.756 & 0.016 & 0.011 & 0.807 & 0.042 \\
\addlinespace[3pt]
 & $\{1\}$ & 0.333 & 0.939 & 0.939 & 0.006 & 0.006 & 0.950 & 0.023 & 0.940 & 0.007 & 0.006 & 0.855 & 0.022 & 0.940 & 0.007 & 0.006 & 0.855 & 0.022 \\
 &  & 0.667 & 0.838 & 0.838 & 0.009 & 0.009 & 0.947 & 0.037 & 0.839 & 0.015 & 0.009 & 0.776 & 0.036 & 0.839 & 0.015 & 0.009 & 0.776 & 0.036 \\
 &  & 1.000 & 0.722 & 0.722 & 0.012 & 0.012 & 0.951 & 0.047 & 0.725 & 0.021 & 0.012 & 0.727 & 0.047 & 0.725 & 0.021 & 0.012 & 0.727 & 0.047 \\
\bottomrule
\end{tabular}
\begin{tabnote}
\raggedright
CP denotes coverage probability, Estimate denotes the mean estimate, SD denotes the empirical standard deviation, SE denotes the mean estimated standard error, and Length is the mean interval length, across replicates. The nominal level for all confidence intervals is 0.95.
\end{tabnote}
\end{minipage}
\par
\newpage
\noindent\begin{minipage}[t]{\linewidth}
\centering
\fontsize{9.6}{10.9}\selectfont
\setlength{\tabcolsep}{1.3pt}
\renewcommand{\arraystretch}{1.00}
\captionof{table}{Confidence intervals in Scenario 4 with $n=5{,}000$ and 80\% censoring.}
\label{tab:s4-inference-c80-n5000}
\begin{tabular}{@{}*{19}{c}@{}}
\toprule
 & & & & \multicolumn{5}{c}{$\mu_0,\beta_0$ known} & \multicolumn{5}{c}{$\mu_0$ known} & \multicolumn{5}{c}{Both estimated} \\
\cmidrule(lr){5-9}\cmidrule(lr){10-14}\cmidrule(l){15-19}
Function & $x$ & $t$ & True & Estimate & SD & SE & CP & Length & Estimate & SD & SE & CP & Length & Estimate & SD & SE & CP & Length \\
\midrule
$H_0(t)$ & --- & 0.333 & 0.050 & 0.050 & 0.003 & 0.003 & 0.962 & 0.012 & 0.051 & 0.003 & 0.003 & 0.934 & 0.012 & 0.051 & 0.003 & 0.003 & 0.934 & 0.012 \\
 &  & 0.667 & 0.142 & 0.142 & 0.006 & 0.006 & 0.956 & 0.022 & 0.144 & 0.007 & 0.006 & 0.895 & 0.023 & 0.144 & 0.007 & 0.006 & 0.895 & 0.023 \\
 &  & 1.000 & 0.261 & 0.260 & 0.008 & 0.008 & 0.953 & 0.033 & 0.264 & 0.012 & 0.009 & 0.872 & 0.034 & 0.264 & 0.012 & 0.009 & 0.872 & 0.034 \\
\midrule
$H_0(t\mid x)$ & $\{1,2,3,4\}$ & 0.333 & 0.052 & 0.052 & 0.003 & 0.003 & 0.962 & 0.013 & 0.053 & 0.004 & 0.003 & 0.887 & 0.013 & 0.053 & 0.004 & 0.003 & 0.887 & 0.013 \\
 &  & 0.667 & 0.146 & 0.146 & 0.006 & 0.006 & 0.956 & 0.023 & 0.150 & 0.009 & 0.006 & 0.839 & 0.024 & 0.150 & 0.009 & 0.006 & 0.839 & 0.024 \\
 &  & 1.000 & 0.269 & 0.269 & 0.009 & 0.009 & 0.953 & 0.034 & 0.276 & 0.016 & 0.009 & 0.813 & 0.035 & 0.276 & 0.016 & 0.009 & 0.813 & 0.035 \\
\addlinespace[3pt]
 & $\{1,2\}$ & 0.333 & 0.053 & 0.053 & 0.003 & 0.003 & 0.962 & 0.013 & 0.053 & 0.004 & 0.003 & 0.933 & 0.013 & 0.053 & 0.004 & 0.003 & 0.933 & 0.013 \\
 &  & 0.667 & 0.150 & 0.150 & 0.006 & 0.006 & 0.956 & 0.023 & 0.151 & 0.008 & 0.006 & 0.874 & 0.024 & 0.151 & 0.008 & 0.006 & 0.874 & 0.024 \\
 &  & 1.000 & 0.275 & 0.275 & 0.009 & 0.009 & 0.953 & 0.035 & 0.277 & 0.014 & 0.009 & 0.849 & 0.035 & 0.277 & 0.014 & 0.009 & 0.849 & 0.035 \\
\addlinespace[3pt]
 & $\{1\}$ & 0.333 & 0.063 & 0.063 & 0.004 & 0.004 & 0.962 & 0.015 & 0.062 & 0.005 & 0.004 & 0.894 & 0.015 & 0.062 & 0.005 & 0.004 & 0.894 & 0.015 \\
 &  & 0.667 & 0.177 & 0.177 & 0.007 & 0.007 & 0.956 & 0.028 & 0.176 & 0.011 & 0.007 & 0.833 & 0.028 & 0.176 & 0.011 & 0.007 & 0.833 & 0.028 \\
 &  & 1.000 & 0.325 & 0.325 & 0.011 & 0.011 & 0.953 & 0.041 & 0.324 & 0.019 & 0.011 & 0.812 & 0.041 & 0.324 & 0.019 & 0.011 & 0.812 & 0.041 \\
\midrule
$S_0(t\mid x)$ & $\{1,2,3,4\}$ & 0.333 & 0.950 & 0.950 & 0.003 & 0.003 & 0.962 & 0.012 & 0.948 & 0.004 & 0.003 & 0.887 & 0.012 & 0.948 & 0.004 & 0.003 & 0.887 & 0.012 \\
 &  & 0.667 & 0.864 & 0.864 & 0.005 & 0.005 & 0.956 & 0.020 & 0.861 & 0.008 & 0.005 & 0.839 & 0.020 & 0.861 & 0.008 & 0.005 & 0.839 & 0.020 \\
 &  & 1.000 & 0.764 & 0.764 & 0.007 & 0.007 & 0.953 & 0.026 & 0.759 & 0.012 & 0.007 & 0.813 & 0.027 & 0.759 & 0.012 & 0.007 & 0.813 & 0.027 \\
\addlinespace[3pt]
 & $\{1,2\}$ & 0.333 & 0.948 & 0.948 & 0.003 & 0.003 & 0.962 & 0.012 & 0.948 & 0.003 & 0.003 & 0.933 & 0.012 & 0.948 & 0.003 & 0.003 & 0.933 & 0.012 \\
 &  & 0.667 & 0.861 & 0.861 & 0.005 & 0.005 & 0.956 & 0.020 & 0.860 & 0.007 & 0.005 & 0.874 & 0.020 & 0.860 & 0.007 & 0.005 & 0.874 & 0.020 \\
 &  & 1.000 & 0.759 & 0.759 & 0.007 & 0.007 & 0.953 & 0.027 & 0.758 & 0.010 & 0.007 & 0.849 & 0.027 & 0.758 & 0.010 & 0.007 & 0.849 & 0.027 \\
\addlinespace[3pt]
 & $\{1\}$ & 0.333 & 0.939 & 0.939 & 0.003 & 0.004 & 0.962 & 0.014 & 0.940 & 0.004 & 0.004 & 0.894 & 0.014 & 0.940 & 0.004 & 0.004 & 0.894 & 0.014 \\
 &  & 0.667 & 0.838 & 0.838 & 0.006 & 0.006 & 0.956 & 0.023 & 0.838 & 0.009 & 0.006 & 0.833 & 0.023 & 0.838 & 0.009 & 0.006 & 0.833 & 0.023 \\
 &  & 1.000 & 0.722 & 0.722 & 0.008 & 0.008 & 0.953 & 0.030 & 0.723 & 0.014 & 0.008 & 0.812 & 0.030 & 0.723 & 0.014 & 0.008 & 0.812 & 0.030 \\
\bottomrule
\end{tabular}
\begin{tabnote}
\raggedright
CP denotes coverage probability, Estimate denotes the mean estimate, SD denotes the empirical standard deviation, SE denotes the mean estimated standard error, and Length is the mean interval length, across replicates. The nominal level for all confidence intervals is 0.95.
\end{tabnote}
\end{minipage}
\par
\par\addvspace{6pt}

%% file: s4-bands.tex
\noindent
\begin{minipage}[t]{\linewidth}
\centering
\fontsize{9}{10.5}\selectfont
\setlength{\tabcolsep}{3pt}
\renewcommand{\arraystretch}{1.00}
\captionof{table}{Simultaneous confidence bands in Scenario 4 with 20\% censoring and $n\in\{500,2{,}000,5{,}000\}$.}
\label{tab:s4-bands-c20}
\begin{tabular}{@{}cccccccc@{}}
\toprule
 &  & \multicolumn{2}{c}{$\mu_0,\beta_0$ known} & \multicolumn{2}{c}{$\mu_0$ known} & \multicolumn{2}{c}{Both estimated} \\
\cmidrule(lr){3-4}\cmidrule(lr){5-6}\cmidrule(l){7-8}
Function & $x$ & CP & Width & CP & Width & CP & Width \\
\midrule
\multicolumn{8}{c}{$n=500$} \\
$H_0(t)$ & --- & 0.946 & 0.965 & 0.923 & 1.001 & 0.923 & 1.001 \\
\addlinespace[2pt]
$H_0(t\mid x)$ & $\{1,2,3,4\}$ & 0.946 & 0.996 & 0.874 & 1.054 & 0.874 & 1.054 \\
 & $\{1,2\}$ & 0.946 & 1.020 & 0.901 & 1.038 & 0.901 & 1.038 \\
 & $\{1\}$ & 0.946 & 1.205 & 0.832 & 1.194 & 0.832 & 1.194 \\
\addlinespace[2pt]
$S_0(t\mid x)$ & $\{1,2,3,4\}$ & 0.946 & 0.364 & 0.874 & 0.369 & 0.874 & 0.369 \\
 & $\{1,2\}$ & 0.946 & 0.366 & 0.901 & 0.368 & 0.901 & 0.368 \\
 & $\{1\}$ & 0.946 & 0.380 & 0.832 & 0.379 & 0.832 & 0.379 \\
\midrule
\multicolumn{8}{c}{$n=2{,}000$} \\
$H_0(t)$ & --- & 0.952 & 0.502 & 0.923 & 0.505 & 0.923 & 0.505 \\
\addlinespace[2pt]
$H_0(t\mid x)$ & $\{1,2,3,4\}$ & 0.952 & 0.518 & 0.868 & 0.526 & 0.868 & 0.526 \\
 & $\{1,2\}$ & 0.952 & 0.530 & 0.897 & 0.532 & 0.897 & 0.532 \\
 & $\{1\}$ & 0.952 & 0.626 & 0.881 & 0.626 & 0.881 & 0.626 \\
\addlinespace[2pt]
$S_0(t\mid x)$ & $\{1,2,3,4\}$ & 0.952 & 0.203 & 0.868 & 0.204 & 0.868 & 0.204 \\
 & $\{1,2\}$ & 0.952 & 0.204 & 0.897 & 0.204 & 0.897 & 0.204 \\
 & $\{1\}$ & 0.952 & 0.214 & 0.881 & 0.214 & 0.881 & 0.214 \\
\midrule
\multicolumn{8}{c}{$n=5{,}000$} \\
$H_0(t)$ & --- & 0.957 & 0.323 & 0.955 & 0.323 & 0.955 & 0.323 \\
\addlinespace[2pt]
$H_0(t\mid x)$ & $\{1,2,3,4\}$ & 0.957 & 0.333 & 0.944 & 0.334 & 0.944 & 0.334 \\
 & $\{1,2\}$ & 0.957 & 0.342 & 0.952 & 0.342 & 0.952 & 0.342 \\
 & $\{1\}$ & 0.957 & 0.403 & 0.951 & 0.403 & 0.951 & 0.403 \\
\addlinespace[2pt]
$S_0(t\mid x)$ & $\{1,2,3,4\}$ & 0.957 & 0.134 & 0.944 & 0.134 & 0.944 & 0.134 \\
 & $\{1,2\}$ & 0.957 & 0.135 & 0.952 & 0.135 & 0.952 & 0.135 \\
 & $\{1\}$ & 0.957 & 0.143 & 0.951 & 0.143 & 0.951 & 0.143 \\
\bottomrule
\end{tabular}
\begin{tabnote}
\raggedright
CP denotes the coverage probability, and Width is the mean time-averaged width of a simultaneous confidence band across replicates, where the time-averaged width of a confidence band $[L(t),U(t)]$ is defined as $\tau^{-1}\int_{0}^{\tau}\{U(t)-L(t)\}dt$. All bands have nominal coverage 95\%.
\end{tabnote}
\end{minipage}
\par\newpage
\noindent
\begin{minipage}[t]{0.485\linewidth}
\centering
\fontsize{9}{10.5}\selectfont
\setlength{\tabcolsep}{1.3pt}
\renewcommand{\arraystretch}{1.00}
\captionof{table}{Simultaneous confidence bands in Scenario 4 with 50\% censoring and $n\in\{250,500,1{,}000\}$.}
\label{tab:s4-bands-c50-small}
\begin{tabular}{@{}cccccccc@{}}
\toprule
 &  & \multicolumn{2}{c}{$\mu_0,\beta_0$ known} & \multicolumn{2}{c}{$\mu_0$ known} & \multicolumn{2}{c}{Both estimated} \\
\cmidrule(lr){3-4}\cmidrule(lr){5-6}\cmidrule(l){7-8}
Function & $x$ & CP & Width & CP & Width & CP & Width \\
\midrule
\multicolumn{8}{c}{$n=250$} \\
$H_0(t)$ & --- & 0.956 & 0.346 & 0.906 & 0.367 & 0.906 & 0.367 \\
\addlinespace[2pt]
$H_0(t\mid x)$ & $\{1,2,3,4\}$ & 0.956 & 0.357 & 0.853 & 0.389 & 0.853 & 0.389 \\
 & $\{1,2\}$ & 0.956 & 0.366 & 0.878 & 0.376 & 0.878 & 0.376 \\
 & $\{1\}$ & 0.956 & 0.432 & 0.816 & 0.428 & 0.816 & 0.428 \\
\addlinespace[2pt]
$S_0(t\mid x)$ & $\{1,2,3,4\}$ & 0.956 & 0.243 & 0.853 & 0.256 & 0.853 & 0.256 \\
 & $\{1,2\}$ & 0.956 & 0.247 & 0.878 & 0.251 & 0.878 & 0.251 \\
 & $\{1\}$ & 0.956 & 0.273 & 0.816 & 0.271 & 0.816 & 0.271 \\
\midrule
\multicolumn{8}{c}{$n=500$} \\
$H_0(t)$ & --- & 0.960 & 0.252 & 0.869 & 0.263 & 0.869 & 0.263 \\
\addlinespace[2pt]
$H_0(t\mid x)$ & $\{1,2,3,4\}$ & 0.960 & 0.260 & 0.785 & 0.278 & 0.785 & 0.278 \\
 & $\{1,2\}$ & 0.960 & 0.266 & 0.846 & 0.272 & 0.846 & 0.272 \\
 & $\{1\}$ & 0.960 & 0.314 & 0.775 & 0.311 & 0.775 & 0.311 \\
\addlinespace[2pt]
$S_0(t\mid x)$ & $\{1,2,3,4\}$ & 0.960 & 0.179 & 0.785 & 0.187 & 0.785 & 0.187 \\
 & $\{1,2\}$ & 0.960 & 0.182 & 0.846 & 0.184 & 0.846 & 0.184 \\
 & $\{1\}$ & 0.960 & 0.202 & 0.775 & 0.200 & 0.775 & 0.200 \\
\midrule
\multicolumn{8}{c}{$n=1{,}000$} \\
$H_0(t)$ & --- & 0.947 & 0.181 & 0.857 & 0.186 & 0.857 & 0.186 \\
\addlinespace[2pt]
$H_0(t\mid x)$ & $\{1,2,3,4\}$ & 0.947 & 0.187 & 0.758 & 0.196 & 0.758 & 0.196 \\
 & $\{1,2\}$ & 0.947 & 0.191 & 0.814 & 0.194 & 0.814 & 0.194 \\
 & $\{1\}$ & 0.947 & 0.226 & 0.719 & 0.224 & 0.719 & 0.224 \\
\addlinespace[2pt]
$S_0(t\mid x)$ & $\{1,2,3,4\}$ & 0.947 & 0.130 & 0.758 & 0.134 & 0.758 & 0.134 \\
 & $\{1,2\}$ & 0.947 & 0.132 & 0.814 & 0.134 & 0.814 & 0.134 \\
 & $\{1\}$ & 0.947 & 0.147 & 0.719 & 0.146 & 0.719 & 0.146 \\
\bottomrule
\end{tabular}
\begin{tabnote}
\raggedright
CP denotes the coverage probability, and Width is the mean time-averaged width of a simultaneous confidence band across replicates, where the time-averaged width of a confidence band $[L(t),U(t)]$ is defined as $\tau^{-1}\int_{0}^{\tau}\{U(t)-L(t)\}dt$. All bands have nominal coverage 95\%.
\end{tabnote}
\end{minipage}\hfill
\begin{minipage}[t]{0.485\linewidth}
\centering
\fontsize{9}{10.5}\selectfont
\setlength{\tabcolsep}{1.3pt}
\renewcommand{\arraystretch}{1.00}
\captionof{table}{Simultaneous confidence bands in Scenario 4 with 50\% censoring and $n\in\{2{,}000,5{,}000\}$.}
\label{tab:s4-bands-c50-large}
\begin{tabular}{@{}cccccccc@{}}
\toprule
 &  & \multicolumn{2}{c}{$\mu_0,\beta_0$ known} & \multicolumn{2}{c}{$\mu_0$ known} & \multicolumn{2}{c}{Both estimated} \\
\cmidrule(lr){3-4}\cmidrule(lr){5-6}\cmidrule(l){7-8}
Function & $x$ & CP & Width & CP & Width & CP & Width \\
\midrule
\multicolumn{8}{c}{$n=2{,}000$} \\
$H_0(t)$ & --- & 0.948 & 0.130 & 0.873 & 0.132 & 0.873 & 0.132 \\
\addlinespace[2pt]
$H_0(t\mid x)$ & $\{1,2,3,4\}$ & 0.948 & 0.134 & 0.796 & 0.138 & 0.796 & 0.138 \\
 & $\{1,2\}$ & 0.948 & 0.137 & 0.842 & 0.138 & 0.842 & 0.138 \\
 & $\{1\}$ & 0.948 & 0.162 & 0.805 & 0.162 & 0.805 & 0.162 \\
\addlinespace[2pt]
$S_0(t\mid x)$ & $\{1,2,3,4\}$ & 0.948 & 0.094 & 0.796 & 0.096 & 0.796 & 0.096 \\
 & $\{1,2\}$ & 0.948 & 0.096 & 0.842 & 0.096 & 0.842 & 0.096 \\
 & $\{1\}$ & 0.948 & 0.107 & 0.805 & 0.107 & 0.805 & 0.107 \\
\midrule
\multicolumn{8}{c}{$n=5{,}000$} \\
$H_0(t)$ & --- & 0.949 & 0.084 & 0.918 & 0.084 & 0.918 & 0.084 \\
\addlinespace[2pt]
$H_0(t\mid x)$ & $\{1,2,3,4\}$ & 0.949 & 0.086 & 0.906 & 0.087 & 0.906 & 0.087 \\
 & $\{1,2\}$ & 0.949 & 0.088 & 0.912 & 0.088 & 0.912 & 0.088 \\
 & $\{1\}$ & 0.949 & 0.104 & 0.908 & 0.104 & 0.908 & 0.104 \\
\addlinespace[2pt]
$S_0(t\mid x)$ & $\{1,2,3,4\}$ & 0.949 & 0.061 & 0.906 & 0.061 & 0.906 & 0.061 \\
 & $\{1,2\}$ & 0.949 & 0.062 & 0.912 & 0.062 & 0.912 & 0.062 \\
 & $\{1\}$ & 0.949 & 0.069 & 0.908 & 0.069 & 0.908 & 0.069 \\
\bottomrule
\end{tabular}
\begin{tabnote}
\raggedright
CP denotes the coverage probability, and Width is the mean time-averaged width of a simultaneous confidence band across replicates, where the time-averaged width of a confidence band $[L(t),U(t)]$ is defined as $\tau^{-1}\int_{0}^{\tau}\{U(t)-L(t)\}dt$. All bands have nominal coverage 95\%.
\end{tabnote}
\end{minipage}
\par\newpage
\noindent
\begin{minipage}[t]{0.485\linewidth}
\centering
\fontsize{9}{10.5}\selectfont
\setlength{\tabcolsep}{1.3pt}
\renewcommand{\arraystretch}{1.00}
\captionof{table}{Simultaneous confidence bands in Scenario 4 with 80\% censoring and $n\in\{250,500,1{,}000\}$.}
\label{tab:s4-bands-c80-small}
\begin{tabular}{@{}cccccccc@{}}
\toprule
 &  & \multicolumn{2}{c}{$\mu_0,\beta_0$ known} & \multicolumn{2}{c}{$\mu_0$ known} & \multicolumn{2}{c}{Both estimated} \\
\cmidrule(lr){3-4}\cmidrule(lr){5-6}\cmidrule(l){7-8}
Function & $x$ & CP & Width & CP & Width & CP & Width \\
\midrule
\multicolumn{8}{c}{$n=250$} \\
$H_0(t)$ & --- & 0.949 & 0.145 & 0.931 & 0.156 & 0.931 & 0.156 \\
\addlinespace[2pt]
$H_0(t\mid x)$ & $\{1,2,3,4\}$ & 0.949 & 0.150 & 0.908 & 0.164 & 0.908 & 0.164 \\
 & $\{1,2\}$ & 0.949 & 0.153 & 0.914 & 0.160 & 0.914 & 0.160 \\
 & $\{1\}$ & 0.949 & 0.181 & 0.862 & 0.180 & 0.862 & 0.180 \\
\addlinespace[2pt]
$S_0(t\mid x)$ & $\{1,2,3,4\}$ & 0.949 & 0.131 & 0.908 & 0.142 & 0.908 & 0.142 \\
 & $\{1,2\}$ & 0.949 & 0.134 & 0.914 & 0.139 & 0.914 & 0.139 \\
 & $\{1\}$ & 0.949 & 0.155 & 0.862 & 0.154 & 0.862 & 0.154 \\
\midrule
\multicolumn{8}{c}{$n=500$} \\
$H_0(t)$ & --- & 0.952 & 0.106 & 0.907 & 0.112 & 0.907 & 0.112 \\
\addlinespace[2pt]
$H_0(t\mid x)$ & $\{1,2,3,4\}$ & 0.952 & 0.109 & 0.866 & 0.119 & 0.866 & 0.119 \\
 & $\{1,2\}$ & 0.952 & 0.112 & 0.876 & 0.116 & 0.876 & 0.116 \\
 & $\{1\}$ & 0.952 & 0.132 & 0.803 & 0.132 & 0.803 & 0.132 \\
\addlinespace[2pt]
$S_0(t\mid x)$ & $\{1,2,3,4\}$ & 0.952 & 0.097 & 0.866 & 0.104 & 0.866 & 0.104 \\
 & $\{1,2\}$ & 0.952 & 0.099 & 0.876 & 0.102 & 0.876 & 0.102 \\
 & $\{1\}$ & 0.952 & 0.114 & 0.803 & 0.113 & 0.803 & 0.113 \\
\midrule
\multicolumn{8}{c}{$n=1{,}000$} \\
$H_0(t)$ & --- & 0.950 & 0.077 & 0.877 & 0.081 & 0.877 & 0.081 \\
\addlinespace[2pt]
$H_0(t\mid x)$ & $\{1,2,3,4\}$ & 0.950 & 0.079 & 0.795 & 0.085 & 0.795 & 0.085 \\
 & $\{1,2\}$ & 0.950 & 0.081 & 0.842 & 0.083 & 0.842 & 0.083 \\
 & $\{1\}$ & 0.950 & 0.096 & 0.769 & 0.095 & 0.769 & 0.095 \\
\addlinespace[2pt]
$S_0(t\mid x)$ & $\{1,2,3,4\}$ & 0.950 & 0.071 & 0.795 & 0.075 & 0.795 & 0.075 \\
 & $\{1,2\}$ & 0.950 & 0.072 & 0.842 & 0.074 & 0.842 & 0.074 \\
 & $\{1\}$ & 0.950 & 0.083 & 0.769 & 0.083 & 0.769 & 0.083 \\
\bottomrule
\end{tabular}
\begin{tabnote}
\raggedright
CP denotes the coverage probability, and Width is the mean time-averaged width of a simultaneous confidence band across replicates, where the time-averaged width of a confidence band $[L(t),U(t)]$ is defined as $\tau^{-1}\int_{0}^{\tau}\{U(t)-L(t)\}dt$. All bands have nominal coverage 95\%.
\end{tabnote}
\end{minipage}\hfill
\begin{minipage}[t]{0.485\linewidth}
\centering
\fontsize{9}{10.5}\selectfont
\setlength{\tabcolsep}{1.3pt}
\renewcommand{\arraystretch}{1.00}
\captionof{table}{Simultaneous confidence bands in Scenario 4 with 80\% censoring and $n\in\{2{,}000,5{,}000\}$.}
\label{tab:s4-bands-c80-large}
\begin{tabular}{@{}cccccccc@{}}
\toprule
 &  & \multicolumn{2}{c}{$\mu_0,\beta_0$ known} & \multicolumn{2}{c}{$\mu_0$ known} & \multicolumn{2}{c}{Both estimated} \\
\cmidrule(lr){3-4}\cmidrule(lr){5-6}\cmidrule(l){7-8}
Function & $x$ & CP & Width & CP & Width & CP & Width \\
\midrule
\multicolumn{8}{c}{$n=2{,}000$} \\
$H_0(t)$ & --- & 0.956 & 0.056 & 0.841 & 0.058 & 0.841 & 0.058 \\
\addlinespace[2pt]
$H_0(t\mid x)$ & $\{1,2,3,4\}$ & 0.956 & 0.057 & 0.757 & 0.061 & 0.757 & 0.061 \\
 & $\{1,2\}$ & 0.956 & 0.059 & 0.812 & 0.060 & 0.812 & 0.060 \\
 & $\{1\}$ & 0.956 & 0.069 & 0.735 & 0.069 & 0.735 & 0.069 \\
\addlinespace[2pt]
$S_0(t\mid x)$ & $\{1,2,3,4\}$ & 0.956 & 0.051 & 0.757 & 0.054 & 0.757 & 0.054 \\
 & $\{1,2\}$ & 0.956 & 0.052 & 0.812 & 0.053 & 0.812 & 0.053 \\
 & $\{1\}$ & 0.956 & 0.061 & 0.735 & 0.060 & 0.735 & 0.060 \\
\midrule
\multicolumn{8}{c}{$n=5{,}000$} \\
$H_0(t)$ & --- & 0.958 & 0.036 & 0.878 & 0.036 & 0.878 & 0.036 \\
\addlinespace[2pt]
$H_0(t\mid x)$ & $\{1,2,3,4\}$ & 0.958 & 0.037 & 0.817 & 0.038 & 0.817 & 0.038 \\
 & $\{1,2\}$ & 0.958 & 0.038 & 0.850 & 0.038 & 0.850 & 0.038 \\
 & $\{1\}$ & 0.958 & 0.045 & 0.816 & 0.045 & 0.816 & 0.045 \\
\addlinespace[2pt]
$S_0(t\mid x)$ & $\{1,2,3,4\}$ & 0.958 & 0.033 & 0.817 & 0.034 & 0.817 & 0.034 \\
 & $\{1,2\}$ & 0.958 & 0.034 & 0.850 & 0.034 & 0.850 & 0.034 \\
 & $\{1\}$ & 0.958 & 0.039 & 0.816 & 0.039 & 0.816 & 0.039 \\
\bottomrule
\end{tabular}
\begin{tabnote}
\raggedright
CP denotes the coverage probability, and Width is the mean time-averaged width of a simultaneous confidence band across replicates, where the time-averaged width of a confidence band $[L(t),U(t)]$ is defined as $\tau^{-1}\int_{0}^{\tau}\{U(t)-L(t)\}dt$. All bands have nominal coverage 95\%.
\end{tabnote}
\end{minipage}
\par\addvspace{6pt}

%% file: appendix-application.tex
\clearpage
\section{Additional Results for Application to Gut Microbiome Data}
\label{app:application-additional}

\subsection{Bootstrap Method}
\label{app:application-bootstrap}

We use 1,000 bootstrap resamples to assess the stability of
parameter estimation in Section~\ref{sec:application}.
Each resample consists of 262 patient records drawn independently
with replacement from the original data, retaining
$(X_i,U_i,\delta_i)$ together for each selected patient.
The estimated anchor $\widehat\mu_n$, containing 107 species,
and the parameter space $\mathcal B$, consisting of the 260
distinct observed microbial communities, are held fixed.
In each bootstrap resample, we evaluate the log partial likelihood
at every $\beta\in\mathcal B$ and select a maximizer.
Repeated patient records contribute to both the events and
the risk sets each time they are selected.
We then reestimate the cumulative baseline hazard function
using the Breslow estimator in \eqref{eq:breslow} and calculate
the conditional survival function at the original covariate
values using \eqref{eq:fitted-survival}.

Table~\ref{tab:application-bootstrap} reports the five communities
most frequently selected as the estimated regression parameter.
The three-species community in \eqref{eq:three species} is
selected in 20.1\% of bootstrap resamples, compared with 19.0\%
for the community containing only \textit{Enterococcus faecium}.
In total, 34 different communities are selected.
The median Jaccard distance between the regression parameter
estimated from a bootstrap resample and
$\widehat\beta_n(\widehat\mu_n)$ is 0.750.
These results suggest that the available data provide limited
information for distinguishing among candidate communities
for the regression parameter.
The estimated regression parameter varies across bootstrap resamples.
For the community observed for LD-155, the mean estimated
90-day survival probability across bootstrap resamples is 0.768,
with a standard deviation of 0.049, compared with 0.704
in the original data.
Thus, the estimated survival probability for this community
also varies across bootstrap resamples.

\input{application-bootstrap-table}

\subsection{The Empty Set as the Anchor Point}
\label{app:application-empty-anchor}

For the gut microbiome data, the empty set represents a
microbiome sample in which no microbial species in the
specified species catalogue are detected.
We therefore also fit the MCox model in \eqref{eq:metric-cox}
with $\mu=\varnothing$, using the same 262 patients,
Jaccard distance and parameter space $\mathcal B$.
All observed communities and all candidates in $\mathcal B$
are nonempty, so $d_J(x,\varnothing)=d_J(\beta,\varnothing)=1$
for these values of $x$ and $\beta$. Consequently,
\[
q_{\varnothing}(x,\beta)
=1-\frac12d_J^2(x,\beta).
\]
Among the observed communities, a smaller Jaccard distance
from $\beta$ therefore corresponds to a larger hazard
and a lower survival probability.

Maximizing $\ell_n(\beta;\varnothing)$ over $\mathcal B$
gives the same estimated regression parameter as in
\eqref{eq:three species}:
\[
\widehat\beta_n(\varnothing)
=\widehat\beta_n(\widehat\mu_n)
=\{\textit{Enterococcus faecium},\ \textit{Escherichia coli},\
\textit{Lactococcus lactis}\}.
\]
We reestimate the cumulative baseline hazard function using
\eqref{eq:breslow} with $\mu=\varnothing$.
Table~\ref{tab:application-empty-anchor} compares the estimated
conditional cumulative hazard function, conditional survival
function and mortality risk at day 90 under the two anchor
points for the four communities in
Table~\ref{tab:application-survival}.
The nominal 95\% pointwise confidence intervals are calculated
from \eqref{eq:hazard-ci} and \eqref{eq:survival-ci}, using
the corresponding anchor point.

\input{application-empty-anchor-table}

With $\varnothing$ as the anchor point, the estimated 90-day
mortality risk for LD-155 decreases from 29.6\% to 25.3\%.
For LD-271, LD-180 and LD-124, the estimated mortality risks
change from 15.1\%, 16.0\% and 18.1\% to 16.3\%, 16.3\%
and 17.2\%, respectively.
The mean predicted 90-day survival probability across the
262 patients changes only slightly, from
$n^{-1}\sum_{i=1}^n\widehat S_n(90\mid X_i;\widehat\mu_n)=0.831$
to $n^{-1}\sum_{i=1}^n\widehat S_n(90\mid X_i;\varnothing)=0.832$.
Thus, the estimated regression parameter is unchanged under
these two anchor points, whereas the predicted survival
probabilities for individual communities depend on the
choice of anchor point.

We recommend using $\widehat\mu_n$ as the anchor point.
It summarizes the observed covariate distribution by numerically
minimizing the mean squared Jaccard distance $F_n(a)$ in
\eqref{eq:estimated-anchor}.
With this anchor point, $q_{\widehat\mu_n}(x,\beta)$ includes
both the distance from the observed community to
$\widehat\mu_n$ and its distance to the regression parameter
$\beta$. This is appropriate for studying how differences
among observed microbial communities relate to mortality risk.
For nonempty $x$ and $\beta$, the expression
$q_{\varnothing}(x,\beta)=1-d_J^2(x,\beta)/2$,
together with $0\leq d_J(x,\beta)\leq1$ from the definition
in \eqref{eq:Jdistance}, implies
$q_{\varnothing}(x,\beta)\in[1/2,1]$.
Thus, the relative risks between nonempty communities
cannot exceed $e^{1/2}\approx1.649$,
by \eqref{eq:hazard-ratio}.
This restriction is imposed by the model.
In the current data, the largest estimated relative risk
between observed communities is 2.345
with $\widehat\mu_n$ as the anchor point, compared with
1.649 with $\varnothing$ as the anchor point.
Thus, the empty anchor point restricts the differences in
hazard that the model can represent among patients.
Although both anchor points give the same estimated regression
parameter, the maximized values of
$\log L_n(\beta;\mu)$ in \eqref{eq:partial-likelihood}
are $-238.191$ for $\mu=\widehat\mu_n$ and $-239.791$
for $\mu=\varnothing$, indicating a better fit to the
observed data with $\widehat\mu_n$ as the anchor point.

\input{application-prediction-validation}

%% file: application-bootstrap-table.tex
\begin{table}[!htbp]
\centering
\caption{The five communities most frequently selected as the estimated
regression parameter across 1,000 bootstrap resamples.}
\label{tab:application-bootstrap}
\small
\setlength{\tabcolsep}{7pt}
\renewcommand{\arraystretch}{1.08}
\begin{tabular}{@{}cccc@{}}
\toprule
Patient & Number of species & Times selected & Proportion \\
\midrule
LD-155 & 3 & 201 & 0.201 \\
LD-285 & 1 & 190 & 0.190 \\
LD-268 & 7 & 91 & 0.091 \\
LD-080 & 2 & 89 & 0.089 \\
LD-043 & 11 & 61 & 0.061 \\
\bottomrule
\end{tabular}
\begin{tabnote}
\raggedright
Patient identifies the original patient whose observed community
is the candidate regression parameter.
Proportion is the number of bootstrap resamples in which the community
is selected, divided by 1,000.
\end{tabnote}
\end{table}

%% file: application-empty-anchor-table.tex
\begin{table}[!htbp]
\centering
\caption{Conditional cumulative hazard function, conditional survival
function and mortality risk at day 90 for four observed microbial
communities under two anchor points.}
\label{tab:application-empty-anchor}
\small
\setlength{\tabcolsep}{4pt}
\renewcommand{\arraystretch}{1.08}
\begin{tabular}{@{}ccccccc@{}}
\toprule
& & \multicolumn{2}{c}{Conditional cumulative hazard function}
& \multicolumn{2}{c}{Conditional survival function} & \\
\cmidrule(lr){3-4}\cmidrule(lr){5-6}
Anchor & Patient & Estimate & 95\% CI & Estimate & 95\% CI & Mortality risk \\
\midrule
$\widehat\mu_n$ & LD-271 & 0.164 & [0.115, 0.212] & 0.849 & [0.809, 0.891] & 0.151 \\
 & LD-180 & 0.174 & [0.122, 0.225] & 0.840 & [0.798, 0.885] & 0.160 \\
 & LD-124 & 0.199 & [0.140, 0.258] & 0.819 & [0.772, 0.869] & 0.181 \\
 & LD-155 & 0.351 & [0.247, 0.455] & 0.704 & [0.634, 0.781] & 0.296 \\
\midrule
$\varnothing$ & LD-271 & 0.178 & [0.125, 0.231] & 0.837 & [0.794, 0.882] & 0.163 \\
 & LD-180 & 0.178 & [0.125, 0.231] & 0.837 & [0.794, 0.882] & 0.163 \\
 & LD-124 & 0.188 & [0.133, 0.244] & 0.828 & [0.784, 0.876] & 0.172 \\
 & LD-155 & 0.292 & [0.205, 0.378] & 0.747 & [0.685, 0.814] & 0.253 \\
\bottomrule
\end{tabular}
\begin{tabnote}
\raggedright
Estimate reports $\widehat H_n(90\mid x;\mu)$ and
$\widehat S_n(90\mid x;\mu)$, respectively.
Mortality risk is $1-\widehat S_n(90\mid x;\mu)$.
CI denotes a nominal 95\% pointwise confidence interval.
\end{tabnote}
\end{table}

%% file: application-prediction-validation.tex
\subsection{Definition of 90-day Brier Score over 262 patients in Gut Microbiome Data Application}
\label{app:application-prediction-validation}
Let $\widehat S^{(-i,r)}(90\mid X_i)$ denote the estimated survival probability at day 90
for the $i$th patient from the training set that excludes that
patient's fold in repetition $r$. We calculate
\[
\operatorname{BS}_{90}^{(r)}
=\frac{1}{262}\sum_{i=1}^{262}
\left[\delta_i-\{1-\widehat S^{(-i,r)}(90\mid X_i)\}\right]^2
\]
to assess the performance of survival prediction.
Because all censoring occurs at day 90, the 90-day death status is observed for every patient, and no inverse probability of censoring weighting is required.